\documentclass[11pt,a4paper]{article}
\usepackage[utf8]{inputenc}
\usepackage[T1]{fontenc}
\usepackage{amsmath,amssymb,amsthm,amsfonts}
\usepackage{graphicx}
\usepackage{cite}
\usepackage{bm}
\usepackage{booktabs}
\usepackage{slashed}
\usepackage{subcaption} 
\usepackage{array}
\usepackage{float}
\usepackage{geometry}
\usepackage{authblk}
\usepackage[unicode,psdextra,bookmarks=false,colorlinks=true,
            linkcolor=blue,citecolor=blue,urlcolor=blue]{hyperref}
\usepackage[section]{placeins}

\usepackage{microtype} 
\providecommand{\Tr}{\operatorname{Tr}}
\providecommand{\Re}{\operatorname{Re}}
\renewcommand{\Re}{\operatorname{Re}}
\providecommand{\Im}{\operatorname{Im}}
\renewcommand{\Im}{\operatorname{Im}}
\newtheorem{proposition}{Proposition}

\title{\textbf{Pseudo-Entropy in Non-Local Gaussian Quantum Systems: Quench Dynamics, R\'enyi Measures, and Thermofield-Double States}}

\author[1]{Reza Pirmoradian\thanks{email: rezapirmoradian@ipm.ir}}
\author[1]{Elham Sadoogh\thanks{email: sadooghelham@gmail.com}}
\author[2]{Negar Abolghasemiazad\thanks{email: n.abolghasemiazad@iau.ir}}
\author[3]{M. Hossein Bek-Khoshnevis\thanks{email: mh.bkhoshnevis@gmail.com}}
\author[4]{Farzaneh Ghazi-Maghrebi\thanks{email: Far.ghazi.m@gmail.com}}

\affil[1]{Faculty of Engineering, Ershad Damavand Institute of Higher Education, Tehran, Iran}
\affil[2]{Department of Mathematics, SR.C., Islamic Azad University, Tehran, Iran.}
\affil[3]{Department of Physics, Central Tehran Branch, Islamic Azad University (IAUCTB)}
\affil[4]{Department of Physics, Varamin-Pishva Branch, Islamic Azad University, Varamin-Pishva, Iran}

\date{\today}

\begin{document}
\maketitle

\begin{abstract}
We study how non-locality shapes the pseudo-entropy and the multipartite pseudo-information of transition matrices in Gaussian systems. For ground states of a non-local free scalar with different non-locality scales, we derive the overlap and the transition correlators exactly; at fixed average kernel, the block pseudo-entropy depends on the mismatch only through its cross-block part. Numerically, the real part of the pseudo-entropy has a smooth maximum slightly above equal scales, without a cusp, is suppressed at large mismatch, and is not bounded by the smaller single-state entropy. In long-range fermionic chains quenched from a product state, the effect of the pairing exponent and the effect of the reference state can be read separately: ground-state references give ground-state late-time values, and the late-time block pseudo-entropy decreases with the pairing exponent. Thermofield-double evolution of the long-range Kitaev chain yields block-resolved thermal pseudo-entropy at complex inverse temperature, together with an exact late-time return rate. Sign changes of the multipartite pseudo-information occur in these integrable chains, so they do not require chaotic dynamics.

\end{abstract}

\newpage

\tableofcontents

\newpage

\vspace{0.5cm}


\section{Introduction}
\label{sec:intro}

Entanglement entropy (EE), the von Neumann entropy of a reduced density matrix, is a basic probe of quantum many-body systems, quantum field theories and the holographic emergence of spacetime, where extremal surfaces compute it \cite{Ryu:2006bv,Hubeny:2007xt}. In gapped local systems the ground-state EE obeys an area law \cite{Eisert:2008ur,Hastings:2007iok}. After a global quench the EE of a finite block grows ballistically, as the quasiparticle picture describes \cite{Calabrese:2005in,Calabrese:2006rx,Calabrese:2007rg}, in line with the finite propagation velocity set by Lieb--Robinson bounds \cite{Lieb:1972wy}. The same picture captures the mutual information and the negativity in integrable systems \cite{Alba:2018hie}.

Long-range couplings and explicit non-locality can change this picture (see, e.g., Refs.~\cite{Defenu:2021gzg,Hauke:2013acj}), but the effect depends on the model. In a class of non-local free scalar theories, the ground-state EE of a block of $\ell$ sites follows a volume law for $\ell\ll\Lambda$ and saturates for $\ell\gg\Lambda$, where $\Lambda$ is the non-locality scale of the kernel \cite{Shiba:2013jja,Pirmoradian:2025nxw,Pirmoradian:2023uvt,Casini:2009sr,Plenio:2004he}; this kernel is not a power-law pair interaction. For Kitaev chains with power-law hopping and pairing, logarithmic, fractal and volume-law regimes have been reported, depending on the exponents \cite{Solfanelli:2023vav,Francica:2022mev}. Neither result implies that power-law interactions generically produce volume-law entanglement.

\emph{Pseudo-entropy} generalises EE to a pair of states \cite{Nakata:2020luh}. It originates in holographic extensions of the Ryu--Takayanagi formula to time-like and Euclidean setups with distinct initial and final boundary conditions \cite{Nakata:2020luh,Kanda:2026jyk,Kanda:2023jyi,Akal:2021dqt}, and has been studied in free field theories \cite{Mollabashi:2020yie,Mollabashi:2021xsd,Mukherjee:2022jac,He:2023wko,Nishioka:2021cxe}, random-matrix ensembles, amplification phenomena \cite{Ishiyama:2022odv}, time-like and de~Sitter settings \cite{Doi:2022iyj,Narayan:2023ebn,Anastasiou:2026bbf,Hao:2026xtk,Anastasiou:2025rvz}, thermofield-double (TFD) states \cite{Caputa:2024gve} and real-time evolution \cite{Misumi:2026jha,Shinmyo:2023eci,Guo:2022sfl}. For two normalised states $|\psi_1\rangle$, $|\psi_2\rangle$ with $\langle\psi_2|\psi_1\rangle\neq0$, the transition matrix and its reduction to a region $A$ are
\begin{equation}
  \tau^{1|2}=\frac{|\psi_1\rangle\langle\psi_2|}{\langle\psi_2|\psi_1\rangle},
  \qquad
  \tau_A^{1|2}=\operatorname{Tr}_{\bar A}\tau^{1|2},
  \qquad
  S(\tau_A^{1|2})=-\operatorname{Tr}\!\big[\tau_A^{1|2}\operatorname{Log}\tau_A^{1|2}\big].
  \label{eq:intro_transition}
\end{equation}
The operator $\tau_A^{1|2}$ has unit trace but is in general neither Hermitian nor positive semi-definite, so its spectrum and $S(\tau_A^{1|2})$ are complex \cite{Guo:2023tjv,Guo:2022jzs}, and $S(\tau_A^{1|2})$ depends on the logarithm convention fixed in Sec.~\ref{sec:framework}. For $|\psi_1\rangle=|\psi_2\rangle$ one recovers the ordinary EE. Inclusion--exclusion combinations of pseudo-entropies define the mutual pseudo-information $I$ and the multipartite pseudo-information $I_m$ (Sec.~\ref{subsec:fw_inclusion}).

\paragraph{Central question.}
How does non-locality shape the transition matrix, that is, its spectrum, its pseudo-entropy and the pseudo-information $I_m$ of several regions? In a non-local theory the two states entering $\tau^{1|2}$ can differ in the non-locality scale, the range of the couplings or, for a time-evolved state, the reference state it is compared with. Temperature, taken complex, adds a fourth ingredient. The main sections take these in turn. Sec.~\ref{sec:nonlocal_pseudo} varies the non-locality scale of a free scalar. Sec.~\ref{sec:ising_model} introduces the long-range fermionic chains, where the range of the couplings fixes the single-particle spectrum, and Sec.~\ref{sec:quench_dynamics} follows quenches in these chains while the pairing exponent and the reference state vary. Sec.~\ref{sec:tfd_unified} varies the temperature in thermal and TFD constructions. The answer does not reduce to a single ordering in the non-locality parameter: pseudo-entropy and $I_m$ depend jointly on the non-locality, the reference state and the protocol (Secs.~\ref{sec:quench_dynamics} and~\ref{sec:tfd_unified}).

Quadratic (Gaussian) systems are the natural setting for this question. All block quantities follow from covariance matrices \cite{Peschel:2003,Vidal:2002rm,Eisler:2009vye,Bravyi:2004bud,Guo:2021nmx}, chains of $N\sim10^{4}$ sites are accessible, and we use the Gaussian method of Refs.~\cite{Mollabashi:2020yie,Mollabashi:2021xsd}.

\paragraph{Main result.}
For two ground states of the non-local free scalar with different non-locality scales $\Lambda_1\neq\Lambda_2$, we find numerically, in the ranges scanned, that $\operatorname{Re}S(\tau_A^{1|2})$ is non-monotonic in $\Lambda_2$: it has a smooth maximum slightly above $\Lambda_2=\Lambda_1$ with no cusp, is suppressed at large mismatch, and is not bounded by $\min(S_1,S_2)$, while the overlap and the transition correlators on which this rests are derived exactly (Sec.~\ref{sec:nonlocal_pseudo}). The results for the long-range chains and the TFD construction are supporting (Secs.~\ref{sec:quench_dynamics} and~\ref{sec:tfd_unified}).

The two fermionic models are a long-range Ising-type chain and the Kitaev chain with long-range pairing \cite{Vodola:2014cgw}. The Ising-type couplings are dressed with Jordan--Wigner strings, $Z_i\big(\prod_{k=i+1}^{j-1}X_k\big)Z_j$, which keeps the Hamiltonian quadratic in Majorana operators. It therefore differs from the standard long-range Ising chain with bare $Z_iZ_j$ couplings, which is interacting and has been reported to show level statistics consistent with chaos \cite{Russomanno:2020fnj,Pirmoradian:2025xxl}.

\paragraph{Contribution of this paper.}
The central contribution is a controlled description of how non-locality enters the transition matrix and its pseudo-entropy, first for ground states and then in time-dependent settings. Each statement carries the status used throughout the paper (exact, numerical or hypothesis).
\begin{itemize}
  \item \emph{Ground states with different non-locality scales} (Sec.~\ref{sec:nonlocal_pseudo}). For the non-local free scalar, the overlap, the transition correlators, the overlap rate and the fidelity susceptibility between two ground states with $\Lambda_1\neq\Lambda_2$ are derived exactly (exact). Numerically, $\operatorname{Re}S(\tau_A^{1|2})$ is non-monotonic in $\Lambda_2$, with a smooth maximum slightly above $\Lambda_1$ and no cusp at $\Lambda_2=\Lambda_1$; it is suppressed at large mismatch, satisfies $\Delta S_{12}\le0$ on the scanned grid, and is not bounded by $\min(S_1,S_2)$ (numerical). The classification of the block-size dependence into four regimes is a hypothesis, and its bottleneck form is rejected by the data.
  \item \emph{Quench in long-range chains} (Sec.~\ref{sec:quench_dynamics}). In the long-range Kitaev chain quenched from a product state, the late-time pseudo-quantities approach the ground-state values of $|\mathrm{GS}_1\rangle$ ($N\to\infty$ then $t\to\infty$, fixed block; exact limit), while their dependence on the pairing exponent $\alpha$ and on the reference state is numerical. Only $\alpha$ and the reference are varied in this protocol, so the effect of non-locality and the effect of the reference can be read separately (Sec.~\ref{sec:quench_comparison}).
  \item \emph{Thermal and TFD constructions} (Sec.~\ref{sec:tfd_unified}). In the doubled-space evolution the one-sided block quantities are block-resolved thermal pseudo-entropies at complex inverse temperature $\beta+2it$, and the global return rate and its late-time mean are exact, mode by mode.
\end{itemize}

\paragraph{Relation to earlier work.}
\begin{itemize}
  \item Ref.~\cite{Shiba:2013jja} computes the EE of \emph{one} ground state of the non-local scalar. We study the transition matrix between two ground states with \emph{different} non-locality scales $\Lambda_1\neq\Lambda_2$ and derive the overlap and the transition correlators exactly. At fixed average kernel, the block pseudo-entropy depends on the mismatch only through the cross-block part of the mismatch kernel. This statement is exact but elementary, and its general form is not new: related results for $\eta$-pseudo-Hermitian transition matrices are in Ref.~\cite{Guo:2024wmj} (Sec.~\ref{sec:nonlocal_pseudo}, App.~\ref{app:asymptotic_pseudo}).
  \item Refs.~\cite{Mollabashi:2020yie,Mollabashi:2021xsd} develop the Gaussian pseudo-entropy of free fields and give an example of strong-subadditivity violation. We apply it to non-local kernels and long-range fermionic chains, add the exact complementarity and branch relations of Sec.~\ref{sec:framework}, and study how multi-region quantities depend on the reference state and the R\'enyi index in time-dependent settings.
  \item Refs.~\cite{Goto:2021kln,Caputa:2024gve} relate the pseudo-entropy between a TFD state and its time-evolved state to the spectral form factor (SFF). Ref.~\cite{Goto:2021kln} follows a single interval in two-dimensional Conformal Field Theories (CFTs), where the real part of the pseudo-entropy starts at the thermal entropy, drops to a minimum, rises again and approaches the vacuum EE, and Ref.~\cite{Caputa:2024gve} introduces thermal pseudo-entropy at complex inverse temperature. We use this construction for the doubled-space evolution of the long-range Kitaev chain. What is new here is the non-local lattice setting: block-resolved quantities of several regions, including the multipartite $I_m$, with the pairing range as a parameter, and the exact late-time return rate obtained mode by mode.
  \item Ref.~\cite{He:2024jog} relates pseudo-entropy and pseudo-negativity to the SFF and to out-of-time-order correlators (OTOCs) in SYK-type models, as probes of chaos. We compute neither and make no claim about chaos in the interacting case; our models give an integrable, non-local baseline for the same observables.
\end{itemize}

\paragraph{Non-locality, integrability and chaos.}
Non-locality is distinct from non-integrability and from quantum chaos: a non-local Hamiltonian can be integrable, and long-range interactions do not by themselves imply fast scrambling \cite{Sekino:2008he,Kuwahara:2021,Guo:2019uup}. Chaos is diagnosed by OTOCs \cite{Maldacena:2015waa,Pirmoradian:2026dyi} and by level-spacing statistics \cite{Oganesyan:2007wpd,Pirmoradian:2026dyi,Atas:2013gvn,Haake:2010fgh,DAlessio:2015qtq,Cotler:2016fpe,Bohigas:1983er}, which refer to different objects and are not equivalent.

Since $\tau_A^{1|2}$ is not a density matrix, strong subadditivity (SSA) and monogamy of mutual information are not guaranteed \cite{Hayden:2011ag,Mollabashi:2021xsd}, and the signs of $I$ and $I_3$ are unconstrained. Sign-changing multipartite pseudo-information does arise in integrable Gaussian systems. In our long-range Kitaev quench the self-reference $I_3$ has a negative transient with minimum $-0.24$ at $\alpha=1.5$ (Sec.~\ref{sec:lrk_multi_results}), as known for integrable quenches \cite{Alba:2017ekd,Caceffo:2023hns,Santalla:2022ygq} but not universal \cite{Nie:2018dfe}. With the reference $|\mathrm{GS}_1\rangle$, $\operatorname{Re}I_3$ and $\operatorname{Re}I_4$ oscillate between about $-0.11$ and $+0.14$, and the sign changes persist at $n=2,3$ independently of the logarithm branch. The sign depends on the reference state, the R\'enyi index and the block geometry, so negativity of multipartite pseudo-information is not by itself evidence of chaos in the cases studied. We do not claim it is absent in non-integrable systems, and we do not address the thermodynamic limit of the interacting case.

\paragraph{Summary of results.}
Each result carries a status: \emph{exact} (derived, with the numerical checks stated in the text), \emph{numerical} (observed in the parameter range scanned), or \emph{hypothesis}.
\begin{itemize}
  \item \emph{Framework} (Sec.~\ref{sec:framework}, App.~\ref{app:sec2_checks}). Exact: complementarity $S_X=S_{\bar X}$, hence $I_3\equiv0$ for a complete partition; the distinction between the spectral and the mode-wise $S^{(1)}$; branch independence of $\operatorname{Re}S^{(n)}$ for integer $n\ge2$.
  \item \emph{Non-local scalar} (Sec.~\ref{sec:nonlocal_pseudo}, App.~\ref{app:asymptotic_pseudo}). Exact: the transition correlators, the overlap rate, the fidelity susceptibility, the similarity relation, and the dependence on the mismatch only through $\Delta_{AB}$ at fixed average kernel $\bar W$. Numerical: $\operatorname{Re}S(\tau_A^{1|2})$ is non-monotonic in $\Lambda_2$ with a smooth maximum slightly above $\Lambda_1$, is suppressed at large mismatch, satisfies $\Delta S_{12}\le0$ on the grid and violates $\operatorname{Re}S\le\min(S_1,S_2)$ (Sec.~\ref{subsec:s3_numerics}, App.~\ref{app:delta_S12}); the symplectic spectrum is real and $\ge\tfrac12$ for $w=2$ in the scan, but not for $w=1$ at $\Lambda_2<\Lambda_1$ (Sec.~\ref{subsec:s3_spectrum}). Hypothesis: a four-regime classification of the $\ell$ dependence, for which the bottleneck form is rejected (Sec.~\ref{subsec:asymptotic_regimes}).
  \item \emph{Quench dynamics} (Sec.~\ref{sec:quench_dynamics}). In the long-range Kitaev quench the late-time pseudo-quantities approach the ground-state values of $\mathrm{GS}_1$ ($N\to\infty$ then $t\to\infty$, fixed block), an exact limit; the dependence on the reference and on the pairing exponent $\alpha$ is numerical (Sec.~\ref{sec:longrange_kitaev_results}). In the long-range Ising-type chain (Protocol~I), the suppression with the tail strength $g$ is numerically not explained by the injected energy.
  \item \emph{Thermal and TFD constructions} (Sec.~\ref{sec:tfd_unified}). Exact: the thermal transition matrices $\tau_L=e^{-zH}/Z(z)$ at $z=\beta+2it$, with their return rate and its late-time mean. Numerical: in Protocol~A the thermal quench approaches the pure-state quench for $\beta\ge5$.
  \item \emph{Sign of multipartite pseudo-information} (Secs.~\ref{sec:quench_dynamics}, \ref{sec:tfd_unified}). Numerical: $\operatorname{Re}I_3$ and $\operatorname{Re}I_4$ change sign in integrable Gaussian chains, depending on the reference and the R\'enyi index.
  \item \emph{Interacting chain} (App.~\ref{appc:archive}). Numerical, at finite size: for $N\le16$ the non-local Ising chain shows Gaussian Orthogonal Ensemble (GOE)-like level statistics with a small positive $\operatorname{Re}I_3$.
\end{itemize}

\paragraph{Organisation.}
Section~\ref{sec:framework} fixes the definitions, the logarithm convention and the Gaussian transition-covariance formalism, including disjoint blocks \cite{Fagotti:2010yr}, and summarises the exact diagonalisation method. Section~\ref{sec:nonlocal_pseudo} treats the non-local scalar, Sec.~\ref{sec:ising_model} the long-range fermionic chains, Sec.~\ref{sec:quench_dynamics} the quench protocols, and Sec.~\ref{sec:tfd_unified} the thermal and TFD constructions \cite{Hartman:2013qma}. Section~\ref{sec:conclusions} gives the conclusions. Appendix~\ref{app:eigenvalues} collects spectral properties of transition matrices, Appendix~\ref{app:asymptotic_pseudo} the Gaussian algebra and scaling expectations for the scalar model, and Appendix~\ref{appc:archive} the exact diagonalisation study of the interacting chain.


\section{Formalism: Transition Matrices and Pseudo-Entropy}
\label{sec:framework}

This section fixes the definitions and conventions used throughout and collects the exact statements on which the numerics rest: the transition matrix, the R\'enyi pseudo-entropies and the branch convention (Sec.~\ref{subsec:fw_definitions}); the multipartite pseudo-information and a complementarity constraint (Sec.~\ref{subsec:fw_inclusion}); and the Gaussian formalism for fermionic chains of $N\sim10^{4}$ sites~\cite{Mollabashi:2020yie,Mollabashi:2021xsd,Peschel:2003,Vidal:2002rm}, including the relation between the two ways of evaluating the logarithm (Sec.~\ref{subsec:fw_gaussian}).
Throughout, $n$ is the R\'enyi index, $m$ the number of regions in an inclusion--exclusion sum, $q$ the momentum in the scalar model and $k$ the momentum in the fermionic chains (elsewhere $k$ also labels single-particle modes), $A,B,C,\dots$ are blocks of sites and $\bar X$ is the complement of a set $X$.

\subsection{Transition matrices and pseudo-entropy}
\label{subsec:fw_definitions}

Let $|\psi_1\rangle,|\psi_2\rangle\in\mathcal H=\mathcal H_A\otimes\mathcal H_{\bar A}$ be normalized with $\langle\psi_2|\psi_1\rangle\neq0$. The transition matrix and its reduction to $A$ are~\cite{Nakata:2020luh}
\begin{equation}
  \tau^{1|2}=\frac{|\psi_1\rangle\langle\psi_2|}{\langle\psi_2|\psi_1\rangle},
  \qquad
  \tau_A^{1|2}=\operatorname{Tr}_{\bar A}\tau^{1|2}\,.
  \label{eq:transition_matrix}
\end{equation}
They satisfy $\operatorname{Tr}\tau^{1|2}=\operatorname{Tr}\tau_A^{1|2}=1$ and $\tau^{2|1}=(\tau^{1|2})^\dagger$, and $\tau_A^{1|2}=\rho_A$ for $|\psi_1\rangle=|\psi_2\rangle$.
For $|\psi_1\rangle\neq|\psi_2\rangle$ the operator $\tau_A^{1|2}$ is in general neither Hermitian nor positive semi-definite, and its spectrum $\{\lambda_i\}$, counted with algebraic multiplicity, is generically complex with $\sum_i\lambda_i=1$.

\paragraph{Branch convention.}
For non-Hermitian $\tau_A^{1|2}$ the logarithm needs a branch choice. We use the principal branch,
\begin{equation}
  \operatorname{Log}\lambda=\ln|\lambda|+i\operatorname{Arg}\lambda,
  \qquad \operatorname{Arg}\lambda\in(-\pi,\pi],
  \label{eq:branch}
\end{equation}
define $\lambda^{n}\equiv e^{\,n\operatorname{Log}\lambda}$ for $\lambda\neq0$, and set $0\operatorname{Log}0\equiv0$ and $0^{n}\equiv0$ for $n>0$.
The R\'enyi pseudo-entropies and the pseudo-entropy are~\cite{Guo:2023aio}
\begin{align}
  S^{(n)}(\tau_A^{1|2})&=\frac{1}{1-n}\operatorname{Log}\operatorname{Tr}\big(\tau_A^{1|2}\big)^{n},
  \qquad \operatorname{Tr}\big(\tau_A^{1|2}\big)^{n}=\sum_i\lambda_i^{\,n},
  \label{eq:pseudo_entropy_def}\\
  S(\tau_A^{1|2})&=\lim_{n\to1}S^{(n)}(\tau_A^{1|2})=-\sum_i\lambda_i\operatorname{Log}\lambda_i\,,
  \label{eq:entropy_sum}
\end{align}
where the second equality uses $\sum_i\lambda_i=1$.
Integer-$n$ data do not fix the continuation to $n\to1$ for a complex spectrum, so we define it through the spectrum~\cite{Guo:2024edr}.
We call Eq.~\eqref{eq:entropy_sum} the \emph{spectral} definition, $S_{\rm spec}$, to distinguish it from the mode-wise expression $S_{\rm mode}$ of Sec.~\ref{subsec:fw_gaussian}.
Four remarks apply.
\begin{enumerate}
  \item[(i)] For integer $n$, $\operatorname{Re}S^{(n)}=\frac{1}{1-n}\ln\big|\operatorname{Tr}(\tau_A^{1|2})^n\big|$ is branch independent, because $\operatorname{Re}\operatorname{Log}z=\ln|z|$. Only $\operatorname{Im}S^{(n)}$ (defined modulo $2\pi/|1-n|$) and the limit $n\to1$ depend on Eq.~\eqref{eq:branch}.
  \item[(ii)] For $\lambda=re^{i\theta}$, $\operatorname{Re}[-\lambda\operatorname{Log}\lambda]=-r(\ln r\cos\theta-\theta\sin\theta)$ is even in $\theta$ (Appendix~\ref{app:eigenvalues}).
  \item[(iii)] Since $\tau_A^{2|1}=(\tau_A^{1|2})^\dagger$, $\operatorname{spec}\tau_A^{2|1}=\overline{\operatorname{spec}\tau_A^{1|2}}$. Hence $\operatorname{Re}S^{(n)}$ is exactly symmetric under $1\leftrightarrow2$ and $\operatorname{Im}S^{(n)}$ is odd.
  \item[(iv)] $S^{(n)}$ is logarithmically singular wherever $\operatorname{Tr}(\tau_A^{1|2})^n=0$, and $\operatorname{Re}S^{(n)}\to+\infty$ there for $n>1$. This is a codimension-two condition in the complex plane, so a one-parameter family such as time evolution generically avoids it, but near-misses produce sharp peaks of $\operatorname{Re}S^{(n)}$.
\end{enumerate}

\paragraph{Reported observables.}
We report the real parts
\begin{equation}
  \operatorname{Re}S^{(n)}(\tau_X^{1|2}),\qquad n=1,2,3,\qquad S^{(1)}\equiv S\,.
  \label{eq:physical_entropy}
\end{equation}
Every $n=1$ quantity is complemented by $n=2,3$, which by remark~(i) are branch independent and, for Gaussian states, independent of the choice between $S_{\rm spec}$ and $S_{\rm mode}$ (Proposition~\ref{prop:spec_mode}).
The $n\to1$ results of Secs.~\ref{sec:ising_model} to~\ref{sec:tfd_unified} are mode-wise and depend on the branch convention (Appendix~\ref{app:eigenvalues} quantifies this), so we make sign statements only where they hold at $n=2,3$ or where the dependence is shown to be small.
We assign no geometric meaning to $\operatorname{Im}S$, although such interpretations exist in specific holographic and time-like settings~\cite{Nakata:2020luh,Doi:2022iyj}.

\subsection{Multipartite pseudo-information and complementarity}
\label{subsec:fw_inclusion}

For disjoint regions $A_1,\dots,A_m$ and $A_X\equiv\bigcup_{i\in X}A_i$ we define
\begin{equation}
  I_m(A_1\!:\!\cdots\!:\!A_m)=\sum_{r=1}^{m}(-1)^{r+1}\sum_{\substack{X\subseteq\{1,\dots,m\}\\|X|=r}}\operatorname{Re}S(\tau_{A_X}^{1|2}),
  \label{eq:fw_In}
\end{equation}
and $I_m^{(n)}$ by replacing $S$ with $S^{(n)}$.
With $S_X\equiv S(\tau_X^{1|2})$,
\begin{align}
  I(A\!:\!B)&=I_2=\operatorname{Re}\big(S_A+S_B-S_{AB}\big),\label{eq:fw_MI}\\
  I_3(A\!:\!B\!:\!C)&=\operatorname{Re}\big(S_A+S_B+S_C-S_{AB}-S_{AC}-S_{BC}+S_{ABC}\big).\label{eq:fw_I3}
\end{align}
We call $I$ the mutual pseudo-information and $I_3$, $I_4$ the tripartite and four-partite pseudo-information.
The $I_m$ are linear in the entropies, so Eq.~\eqref{eq:fw_In} is the real part of the same combination of the complex entropies $S(\tau_{A_X}^{1|2})$.

\paragraph{Sign constraints.}
For a density matrix, subadditivity $I(A\!:\!B)\ge0$ and SSA ~\cite{Lieb:1973cp},
\begin{equation}
  I(A\!:\!C|B)=S_{AB}+S_{BC}-S_B-S_{ABC}\ge0,
\end{equation}
hold, and
\begin{equation}
  I_3(A\!:\!B\!:\!C)=I(A\!:\!B)-I(A\!:\!B|C).
  \label{eq:fw_I3_cmi}
\end{equation}
Monogamy of mutual information, $I_3\le0$, does not follow from SSA; it holds for holographic states~\cite{Hayden:2011ag} and fails for generic many-body states.
For $\tau_A^{1|2}$ none of these proofs applies, because they use positivity~\cite{Mollabashi:2020yie,Mollabashi:2021xsd}. The signs of $I$, $I_3$ and $I_4$ built from pseudo-entropies are therefore unconstrained, and a negative value is not an SSA violation. We interpret such values case by case in Secs.~\ref{sec:nonlocal_pseudo} to~\ref{sec:tfd_unified}.
One exact constraint survives.

\begin{proposition}[Complementarity]\label{prop:complementarity}
Let $|\psi_1\rangle,|\psi_2\rangle\in\mathcal H_X\otimes\mathcal H_{\bar X}$ with $\langle\psi_2|\psi_1\rangle\neq0$.
Then $\tau_X^{1|2}$ and $\tau_{\bar X}^{1|2}$ have the same non-zero spectrum with the same algebraic multiplicities.
Consequently $S^{(n)}(\tau_X^{1|2})=S^{(n)}(\tau_{\bar X}^{1|2})$ for all $n$, and $S(\tau^{1|2})=0$ for the total system.
\end{proposition}

\begin{proof}
Write $|\psi_a\rangle=\sum_{\sigma,\sigma'}C^{(a)}_{\sigma\sigma'}|\sigma\rangle_X|\sigma'\rangle_{\bar X}$. Then
\begin{equation}
  \tau_X^{1|2}=\frac{C^{(1)}C^{(2)\dagger}}{\langle\psi_2|\psi_1\rangle},
  \qquad
  \tau_{\bar X}^{1|2}=\frac{\big(C^{(2)\dagger}C^{(1)}\big)^{T}}{\langle\psi_2|\psi_1\rangle}.
  \label{eq:fw_complement}
\end{equation}
The products $C^{(1)}C^{(2)\dagger}$ and $C^{(2)\dagger}C^{(1)}$ have the same non-zero eigenvalues with the same algebraic multiplicities, and transposition leaves the spectrum unchanged.
Zero eigenvalues do not contribute for $n>0$ by the convention $0^n=0$, $0\operatorname{Log}0=0$.
Finally, $\tau^{1|2}$ has rank one and unit trace, so its only non-zero eigenvalue is $1$ and $S=0$.
\end{proof}

\paragraph{Corollary.}
Let $A,B,C$ be disjoint and $D=\overline{A\cup B\cup C}$.
\begin{enumerate}
  \item[(a)] If $D=\emptyset$ (a complete partition), then $I_3^{(n)}(A\!:\!B\!:\!C)\equiv0$ for every $n$ and every pair of states.
  \item[(b)] If $D\neq\emptyset$, then $I_3(A\!:\!B\!:\!C)=\operatorname{Re}\big(S_A+S_B+S_C+S_D-S_{AB}-S_{AC}-S_{AD}\big)$, so $I_3$ is symmetric under exchanging any of the three blocks with $D$: $I_3(A\!:\!B\!:\!C)=I_3(A\!:\!B\!:\!D)$.
\end{enumerate}
Statement~(a) follows from $S_X=S_{\bar X}$ and $S_{ABC}=0$, and~(b) from $S_{ABC}=S_D$, $S_{BC}=S_{AD}$ and $S_{AC}=S_{BD}$.
Our blocks are small compared with the system, so $D\neq\emptyset$ in all calculations; in exact diagonalization (ED), statement~(a) serves as a code test (Appendix~\ref{appc:archive}).

\subsection{Gaussian transition covariance matrices}
\label{subsec:fw_gaussian}

Consider $N$ fermionic modes with $2N$ Majorana operators $\gamma_i=\gamma_i^\dagger$, $\{\gamma_i,\gamma_j\}=2\delta_{ij}$.
For an operator $\tau$ with $\operatorname{Tr}\tau=1$ the covariance matrix is
\begin{equation}
  \Gamma_{ij}[\tau]=\tfrac12\operatorname{Tr}\big(\tau\,[\gamma_i,\gamma_j]\big)=\operatorname{Tr}\big(\tau\,\gamma_i\gamma_j\big)-\delta_{ij}\,,
  \label{eq:fw_cov_def}
\end{equation}
which is antisymmetric for any $\tau$.
For a density matrix it is Hermitian, hence purely imaginary, and $\Gamma^2=\mathbb 1$ for pure Gaussian states.
The transition matrix between two Gaussian states is a Gaussian operator (the exponential of a bilinear in the $\gamma_i$ with complex coefficients, possibly as a limit), so Wick's theorem fixes it completely through $\Gamma[\tau^{1|2}]$.
Exchanging the states gives $\Gamma[\tau^{2|1}]=\Gamma[\tau^{1|2}]^\dagger$.
Table~\ref{tab:fw_conventions} collects the notation.

\begin{table}[tbp]
\centering
\small
\begin{tabular}{@{}l p{4.4cm} p{7.6cm}@{}}
\toprule
Symbol & Meaning & Properties \\
\midrule
$\gamma_i$ & Majorana operators, $i=1,\dots,2N$ & $\gamma_i^\dagger=\gamma_i$, $\{\gamma_i,\gamma_j\}=2\delta_{ij}$ \\
$\Gamma[\tau]$ & covariance matrix, Eq.~\eqref{eq:fw_cov_def} & antisymmetric; imaginary and Hermitian for $\tau=\rho$ \\
$\Gamma_\tau$ & $\Gamma[\tau^{1|2}]$ & complex antisymmetric; $\Gamma_\tau^2=\mathbb 1$ for pure states; $\Gamma[\tau^{2|1}]=\Gamma_\tau^\dagger$ \\
$\Gamma_X$ & restriction of $\Gamma_\tau$ to the modes of $X$ & $2|X|\times2|X|$, antisymmetric \\
$\pm\nu_k$ & eigenvalues of $\Gamma_X$, $k=1,\dots,|X|$ & complex in general; real with $|\nu_k|\le1$ for $\tau=\rho$ \\
$a_k,\,b_k$ & $\tfrac12(1\pm\nu_k)$ & $a_k+b_k=1$; single-mode eigenvalues of $\tau_X$ \\
$s_k\in\{0,1\}$ & mode occupations & $\lambda_{\boldsymbol s}=\prod_k a_k^{\,s_k}b_k^{\,1-s_k}$ \\
\bottomrule
\end{tabular}
\caption{Notation for the Gaussian formalism.}
\label{tab:fw_conventions}
\end{table}

\paragraph{Composition rule.}
Let $\Gamma_1,\Gamma_2$ be the covariance matrices of two Gaussian operators $\rho_1,\rho_2$ in the same Majorana basis.
The normalized product $\rho_1\rho_2/\operatorname{Tr}(\rho_1\rho_2)$ has covariance matrix~\cite{Fagotti:2010yr}
\begin{align}
  \Gamma_1\star\Gamma_2&\equiv\mathbb 1-(\mathbb 1-\Gamma_1)\big(\mathbb 1+\Gamma_2\Gamma_1\big)^{-1}(\mathbb 1-\Gamma_2),
  \label{eq:fw_Gamma_tau}\\
  \operatorname{Tr}(\rho_1\rho_2)&=2^{-N}\sqrt{\det(\mathbb 1+\Gamma_1\Gamma_2)}\,.
  \nonumber
\end{align}
The order of the factors matters: $\Gamma_2\star\Gamma_1=(\Gamma_1\star\Gamma_2)^\dagger$.
Eq.~\eqref{eq:fw_Gamma_tau} follows from the definition~\eqref{eq:fw_cov_def} for the convention $\rho\,\gamma_i\rho^{-1}=\sum_j\mathsf Y_{ij}\gamma_j$, and corresponds to the form in Ref.~\cite{Fagotti:2010yr} with the two factors interchanged.
The interchange is a matter of transposition: writing $\rho\propto\exp(\tfrac14\gamma^{T}\mathsf Q\gamma)$ with $\mathsf Q$ antisymmetric, one has $\Gamma[\rho]^{T}=-\Gamma[\rho]=\tanh(\mathsf Q/2)$, and the product rule in the form $\Gamma\times\Gamma'=\mathbb 1-(\mathbb 1-\Gamma')(\mathbb 1+\Gamma\Gamma')^{-1}(\mathbb 1-\Gamma)$ of Ref.~\cite{Fagotti:2010yr} holds for these transposed matrices. Transposing it exchanges the order of the factors and gives Eq.~\eqref{eq:fw_Gamma_tau}.
For two pure Gaussian states of the same fermion parity, $\rho_a=|\psi_a\rangle\langle\psi_a|$ and $\rho_1\rho_2=\langle\psi_1|\psi_2\rangle\,|\psi_1\rangle\langle\psi_2|$, hence
\begin{align}
  \Gamma_\tau\equiv\Gamma[\tau^{1|2}]&=\Gamma_1\star\Gamma_2,
  \label{eq:fw_overlap_cov}\\
  |\langle\psi_2|\psi_1\rangle|^{2}&=2^{-N}\sqrt{\det(\mathbb 1+\Gamma_1\Gamma_2)}\,,
  \label{eq:fw_overlap}
\end{align}
with $\Gamma_\tau^2=\mathbb 1$, and $\Gamma_\tau=\Gamma_1$ for $\Gamma_1=\Gamma_2$.
States of opposite fermion parity are orthogonal and the determinant vanishes, so both states must lie in the same parity sector.
For mixed Gaussian operators the same rule gives the transition matrices between thermal states of Sec.~\ref{sec:tfd_unified}, where the inverse-temperature convention of the factors is fixed.
We checked Eqs.~\eqref{eq:fw_Gamma_tau} and~\eqref{eq:fw_overlap} against the direct evaluation of $\langle\psi_2|\gamma_i\gamma_j|\psi_1\rangle/\langle\psi_2|\psi_1\rangle-\delta_{ij}$ for random pure and thermal Gaussian operators with $N=2,3$ and found agreement to machine precision.

\paragraph{Time evolution.}
Let $H=\frac i4\gamma^T\mathsf A\gamma$ with $\mathsf A$ real antisymmetric, $U(t)=e^{-iHt}$ and $U^\dagger\gamma_iU=\sum_k\mathcal R_{ik}(t)\gamma_k$ with $\mathcal R(t)\in SO(2N)$.
If both states evolve, $\Gamma_\tau(t)=\mathcal R(t)\,\Gamma_\tau(0)\,\mathcal R(t)^{T}$; the overlap is constant and $\Gamma[\tau^{2|1}(t)]=\Gamma[\tau^{1|2}(t)]^\dagger$ is preserved.
If only $|\psi_1\rangle$ evolves against a fixed reference $|\psi_2\rangle$, then $\Gamma_\tau(t)=\big(\mathcal R\,\Gamma_1\mathcal R^{T}\big)\star\Gamma_2$ and the overlap~\eqref{eq:fw_overlap} depends on $t$.

\paragraph{Numerical conditioning.}
The matrix $\mathbb 1+\Gamma_2\Gamma_1$ is singular if and only if $\langle\psi_2|\psi_1\rangle=0$, since $\det(\mathbb 1+\Gamma_1\Gamma_2)=2^{2N}|\langle\psi_2|\psi_1\rangle|^{4}$.
A small overlap does not by itself make it ill conditioned, because $\|\mathbb 1+\Gamma_1\Gamma_2\|\le2$, so we monitor $\kappa(\mathbb 1+\Gamma_2\Gamma_1)$ together with the overlap in all numerical results.

\paragraph{Pseudo-entropy of a Gaussian subsystem.}
For a set $X$ of fermionic modes, $\tau_X$ is Gaussian with covariance matrix $\Gamma_X$, the restriction of $\Gamma_\tau$ to the Majorana indices of $X$. Restrict after the composition~\eqref{eq:fw_Gamma_tau}, never before.
The eigenvalues of the antisymmetric matrix $\Gamma_X$ come in pairs $\pm\nu_k$, $k=1,\dots,|X|$, and the many-body spectrum is $\lambda_{\boldsymbol s}=\prod_ka_k^{\,s_k}b_k^{\,1-s_k}$ (Table~\ref{tab:fw_conventions}).
The mode-wise pseudo-entropies are
\begin{equation}
  S_{\rm mode}(\tau_X)=-\sum_{k=1}^{|X|}\big[a_k\operatorname{Log}a_k+b_k\operatorname{Log}b_k\big],
  \qquad
  S^{(n)}_{\rm mode}(\tau_X)=\frac{1}{1-n}\sum_{k=1}^{|X|}\operatorname{Log}\big(a_k^{\,n}+b_k^{\,n}\big),
  \label{eq:fw_gaussian_entropy}
\end{equation}
both invariant under $\nu_k\to-\nu_k$.
Eq.~\eqref{eq:fw_gaussian_entropy} is the analytic continuation in $n$ of the mode-wise replica trace and applies the principal branch~\eqref{eq:branch} to the single-mode quantities $a_k,b_k$, whereas $S_{\rm spec}$ applies it to the $2^{|X|}$ products $\lambda_{\boldsymbol s}$. The principal logarithm of a product is not the sum of the principal logarithms, so the two differ, but their relation is exact.

\begin{proposition}[Spectral versus mode-wise definition]\label{prop:spec_mode}
For $\lambda_{\boldsymbol s}\neq0$ define integers $m_{\boldsymbol s}$ by
\begin{equation}
  \operatorname{Log}\lambda_{\boldsymbol s}=\sum_k\big[s_k\operatorname{Log}a_k+(1-s_k)\operatorname{Log}b_k\big]+2\pi i\,m_{\boldsymbol s},
\end{equation}
and $m_{\boldsymbol s}=0$ otherwise. Then
\begin{equation}
  S_{\rm spec}(\tau_X)-S_{\rm mode}(\tau_X)=-2\pi i\sum_{\boldsymbol s}m_{\boldsymbol s}\lambda_{\boldsymbol s},
  \qquad
  \operatorname{Re}\big(S_{\rm spec}-S_{\rm mode}\big)=2\pi\sum_{\boldsymbol s}m_{\boldsymbol s}\operatorname{Im}\lambda_{\boldsymbol s}.
  \label{eq:fw_spec_mode}
\end{equation}
In particular $S_{\rm spec}=S_{\rm mode}$ if all $m_{\boldsymbol s}=0$. This holds if $\tau_X$ is Hermitian and positive, and more generally if $\sum_k\max(|\operatorname{Arg}a_k|,|\operatorname{Arg}b_k|)<\pi$ over the non-vanishing factors. For integer $n$ the real parts of $S^{(n)}_{\rm spec}$ and $S^{(n)}_{\rm mode}$ coincide for every $\tau_X$.
\end{proposition}

\begin{proof}
Insert the definition of $m_{\boldsymbol s}$ into $S_{\rm spec}=-\sum_{\boldsymbol s}\lambda_{\boldsymbol s}\operatorname{Log}\lambda_{\boldsymbol s}$.
The first part gives
\begin{equation}
  -\sum_k\Big[\operatorname{Log}a_k\sum_{\boldsymbol s}s_k\lambda_{\boldsymbol s}+\operatorname{Log}b_k\sum_{\boldsymbol s}(1-s_k)\lambda_{\boldsymbol s}\Big]=S_{\rm mode},
\end{equation}
because $\sum_{\boldsymbol s}s_k\lambda_{\boldsymbol s}=a_k\prod_{j\neq k}(a_j+b_j)=a_k$, and likewise for $b_k$.
The remainder is $-2\pi i\sum_{\boldsymbol s}m_{\boldsymbol s}\lambda_{\boldsymbol s}$.
If the principal arguments of the factors sum to a value in $(-\pi,\pi)$, that sum equals $\operatorname{Arg}\lambda_{\boldsymbol s}$ and $m_{\boldsymbol s}=0$.
For integer $n$, $\operatorname{Tr}\tau_X^{n}=\prod_k(a_k^n+b_k^n)$ holds without any branch choice, and its real part depends only on the modulus.
\end{proof}

Eq.~\eqref{eq:fw_spec_mode} measures the convention dependence of the $n\to1$ results.
For the long-range Kitaev quench of Sec.~\ref{sec:longrange_kitaev_results} ($N=10^{4}$, $h_1=1.5J$, reference $|{\rm GS}_1\rangle$) we enumerated the $2^{\ell}$ eigenvalues for blocks of $\ell=2,\dots,6$ sites (Appendix~\ref{app:eigenvalues}, Table~\ref{tab:specmode}) and confirmed Eq.~\eqref{eq:fw_spec_mode} to $1.6\times10^{-13}$.
Some $m_{\boldsymbol s}\neq0$ occurs at a fraction of the sampled times that rises from between $0$ and $24\%$ for $\ell\le3$ to between $50$ and $60\%$ for $\ell=6$, while $|\operatorname{Re}(S_{\rm spec}-S_{\rm mode})|\le1.8\times10^{-3}$ and $|\operatorname{Im}(S_{\rm spec}-S_{\rm mode})|\le1.3\times10^{-2}$ in all cases.
For the reference $|\psi(t)\rangle$, $\tau_X$ is Hermitian and the difference vanishes to round-off.
These numbers are small compared with the signals discussed below but not zero, and we have not evaluated them for $\ell=10$.
Gaussian-route results below are $S_{\rm mode}$ and exact-diagonalization results (Appendix~\ref{appc:archive}) are $S_{\rm spec}$.

\paragraph{Branch-independent closed forms.}
Using $a_k^2+b_k^2=\tfrac12(1+\nu_k^2)$ and $a_k^3+b_k^3=\tfrac14(1+3\nu_k^2)$,
\begin{equation}
  \begin{aligned}
  \operatorname{Re}S^{(2)}(\tau_X)&=-\sum_{k=1}^{|X|}\ln\Big|\frac{1+\nu_k^2}{2}\Big|=-\ln\Big|\det\frac{\mathbb 1+\Gamma_X^2}{2}\Big|^{1/2},\\
  \operatorname{Re}S^{(3)}(\tau_X)&=-\frac12\sum_{k=1}^{|X|}\ln\Big|\frac{1+3\nu_k^2}{4}\Big|.
  \end{aligned}
  \label{eq:fw_renyi23}
\end{equation}
These depend only on $\Gamma_X^2$ and need neither a diagonalization nor a branch choice.
They are singular, in the sense of remark~(iv), exactly when $\nu_k^2=-1$ ($n=2$) or $\nu_k^2=-\tfrac13$ ($n=3$) for some $k$.

\paragraph{Complementarity at the Gaussian level.}
For a pure Gaussian transition matrix, $\Gamma_\tau^2=\mathbb 1$ and the block form $\Gamma_\tau=\begin{pmatrix}\Gamma_X&M\\-M^{T}&\Gamma_{\bar X}\end{pmatrix}$ give $\Gamma_X^2-\mathbb 1=MM^{T}$ and $\Gamma_{\bar X}^2-\mathbb 1=M^{T}M$.
Hence all $\nu_k^2\neq1$ of $X$ and $\bar X$ coincide, and modes with $\nu_k^2=1$ do not contribute, in agreement with Proposition~\ref{prop:complementarity}.

\paragraph{Fermionic versus spin subsystems.}
For states of equal fermion parity, the Jordan--Wigner reduced operator of one contiguous block of spins coincides with the fermionic reduced operator of the same modes.
For disjoint blocks it does not, because the Jordan--Wigner string crosses the intermediate region~\cite{Fagotti:2010yr}, and Eq.~\eqref{eq:fw_gaussian_entropy} then gives the entropy of the fermionic modes in the union.
Among three adjacent blocks only $S_{AC}$ is fermionic, and for four adjacent blocks every union containing a gap is.
We therefore report $I_3$ and $I_4$ computed with Eq.~\eqref{eq:fw_gaussian_entropy} as fermionic.

The remaining numerical checks of this section (closed forms for $n=2,3$, absence of near-singular points, branch-independent sign changes) are collected in Appendix~\ref{app:sec2_checks}. The Gaussian reduction is also compared with exact diagonalisation at $N=8$ in Sec.~\ref{sec:longrange_kitaev_protocol}, and for the scalar field with arbitrary-precision lattice calculations in Sec.~\ref{sec:nonlocal_pseudo}.
Appendix~\ref{appc:archive} describes the interacting benchmark by ED, which uses the spectral definition~\eqref{eq:entropy_sum}.
Section~\ref{sec:nonlocal_pseudo} turns to the non-local free scalar field, where the effect of non-locality can be separated from the choice of reference states.


\section{Pseudo-Entropy in a Non-Local Free Scalar Field}
\label{sec:nonlocal_pseudo}

This section studies the pseudo-entropy of the transition matrix between two ground states of a non-local free scalar field whose non-locality is set by one parameter. The model is quadratic, so every quantity follows from covariance matrices, and none of the effects below should be read as a signature of chaos or scrambling. It is the bosonic counterpart of the fermionic Gaussian construction of Secs.~\ref{sec:ising_model}--\ref{sec:tfd_unified} \cite{Pirmoradian:2025dco}. The results are of three kinds:
\begin{enumerate}
  \item[(i)] \emph{exact results}: the overlap rate, a similarity relation showing that at fixed average kernel $\bar W$ the block pseudo-entropy depends on the mismatch only through its cross-block part $\Delta_{AB}$, the transition correlators, and the purity of the full-lattice transition matrix (Secs.~\ref{subsec:s3_hamiltonian}--\ref{subsec:s3_gaussian});
  \item[(ii)] \emph{numerical results} in the parameter ranges scanned (Secs.~\ref{subsec:s3_spectrum}--\ref{subsec:s3_numerics});
  \item[(iii)] a \emph{phenomenological classification} of the block-size dependence into four regimes. It is a hypothesis: its bottleneck form is rejected by the data and its scaling-collapse form holds only approximately (Secs.~\ref{subsec:s3_single_state}--\ref{subsec:asymptotic_regimes}).
\end{enumerate}

\subsection{The non-local scalar field and its Gaussian ground states}
\label{subsec:s3_hamiltonian}

Consider a free real scalar on a one-dimensional lattice with unit spacing and dimensionless Hamiltonian \cite{Shiba:2013jja,Pirmoradian:2025nxw}
\begin{equation}
  H_0 = \sum_{n}\tfrac12\,\pi_n^{2} + \tfrac12\sum_{m,n}\phi_m V_{mn}\,\phi_n\,,
  \qquad [\phi_m,\pi_n]=i\,\delta_{mn}\,.
  \label{eq:nonlocal_hamiltonian}
\end{equation}
With $W\equiv V^{1/2}>0$ the ground state is the Gaussian wave functional
\begin{equation}
  \Omega(\phi)\;\propto\;\exp\!\Big(-\tfrac12\,\phi^{T}W\,\phi\Big),
  \label{eq:s3_ground_state}
\end{equation}
and $W$ is the frequency matrix. Non-locality enters through
\begin{align}
  W_{mn} &= \int_{-\pi}^{\pi}\frac{dq}{2\pi}\,e^{iq(m-n)}\,\omega_{\Lambda}(q),
  \qquad
  (W^{-1})_{mn} = \int_{-\pi}^{\pi}\frac{dq}{2\pi}\,\frac{e^{iq(m-n)}}{\omega_{\Lambda}(q)},
  \label{eq:W_matrix}\\
  \omega_{\Lambda}(q) &\equiv \exp\!\Big[\tfrac{\Lambda}{2}\,f_w(q)\Big],
  \qquad f_w(q)\equiv(2-2\cos q)^{w/2},
  \label{eq:s3_kernel}
\end{align}
with $\Lambda\ge0$ and $w\in\{1,2\}$, so $f_1=2|\sin(q/2)|$ and $f_2=2-2\cos q$. This kernel, with the factor $\Lambda/2$, is that of Eqs.~(3.20)--(3.21) of Ref.~\cite{Shiba:2013jja}; at unit spacing our $\Lambda$ is their $A$. We work on the infinite lattice, where $W$ and $W^{-1}$ are Toeplitz. On a periodic ring of $N$ sites the integrals become $N^{-1}\sum_q$ and the matrices circulant; for $N=256$, $\Lambda_1=50$, $\ell=20$, $w=1$ the ring and infinite-lattice values of $\operatorname{Re}S(\tau_A^{1|2})$ differ by $0.1$--$0.2\%$.

\paragraph{Basic properties.}
Since $f_w\in[0,2^{w}]$,
\begin{equation}
  1=\omega_\Lambda(0)\;\le\;\omega_\Lambda(q)\;\le\;\omega_\Lambda(\pi)=e^{w\Lambda},
  \label{eq:s3_omega_range}
\end{equation}
so $W$ has lower spectral edge $1$ and condition number $e^{w\Lambda}$. The theory is gapped for every $\Lambda$ and is not a deformation of a massless scalar: for $\Lambda\to0$ one gets $H_0\to\frac12\sum_n(\pi_n^2+\phi_n^2)$, decoupled oscillators with a product ground state. The large entropies below belong to the large-$\Lambda$ regime. For $w=2$ the Fourier coefficients are modified Bessel functions,
\begin{equation}
  W_{n}=(-1)^{n}e^{\Lambda}I_{n}(\Lambda),\qquad (W^{-1})_{n}=e^{-\Lambda}I_{n}(\Lambda),
  \label{eq:s3_bessel_w2}
\end{equation}
with $W_n\equiv W_{m,m+n}$ (Eqs.~(3.28)--(3.29) of Ref.~\cite{Shiba:2013jja}), and $|W_n|\propto e^{-n^2/2\Lambda}$ for $1\ll n\ll\Lambda$. For $w=1$ the symbol has a cusp at $q=0$ and $W_n=O(n^{-2})$. The small-$q$ form $\omega_\Lambda\simeq e^{\Lambda|q|^{w}/2}$ suggests an infrared length $\xi_{\rm IR}\sim\Lambda^{1/w}$, which does not control the single-state crossover at $\ell\sim\Lambda$ (Sec.~\ref{subsec:s3_single_state}).

\paragraph{Reference states and overlap.}
We take the ground states
\begin{equation}
  |\psi_1\rangle=|\Omega(\Lambda_1,w)\rangle,\qquad |\psi_2\rangle=|\Omega(\Lambda_2,w)\rangle,\qquad \delta\equiv\Lambda_1-\Lambda_2\ne0,
  \label{eq:s3_states}
\end{equation}
with a common $w$. Both $W_i$ are functions of the same translation-invariant operator, so $[W_1,W_2]=0$. For normalized states on $N$ sites,
\begin{equation}
  \big|\langle\psi_2|\psi_1\rangle\big|
  =\prod_{q}\Big[\frac{4\,\omega_{\Lambda_1}(q)\,\omega_{\Lambda_2}(q)}{(\omega_{\Lambda_1}(q)+\omega_{\Lambda_2}(q))^{2}}\Big]^{1/4}
  \equiv e^{-N\,\varepsilon_{12}}\,.
  \label{eq:s3_overlap}
\end{equation}
Each factor equals $\operatorname{sech}^{1/2}(\delta f_w/4)$, so the overlap rate has the closed form
\begin{equation}
  \varepsilon_{12}=\frac12\int_{-\pi}^{\pi}\frac{dq}{2\pi}\,\ln\cosh\frac{\delta\, f_w(q)}{4}\;\ge0\,,
  \label{eq:s3_eps12}
\end{equation}
which vanishes only for $\Lambda_1=\Lambda_2$ and depends on the pair only through $\delta$. Its expansions are
\begin{equation}
  \begin{aligned}
  \varepsilon_{12}&=\frac{\delta^{2}}{64}\int\!\frac{dq}{2\pi}\,f_w^{2}+O(\delta^{4})
  =\begin{cases}\delta^{2}/32 & (w=1),\\ 3\delta^{2}/32 & (w=2),\end{cases}\\[4pt]
  \varepsilon_{12}&\simeq\frac{|\delta|}{8}\int\!\frac{dq}{2\pi}\,f_w-\frac{\ln2}{2}
  =\begin{cases}|\delta|/2\pi-\tfrac12\ln2 & (w=1),\\ |\delta|/4-\tfrac12\ln2 & (w=2),\end{cases}
  \end{aligned}
  \label{eq:s3_eps12_exp}
\end{equation}
the second line holding for $|\delta|\to\infty$. Here $N\varepsilon_{12}$ is the log-fidelity of the two states, and the quadratic coefficient is the fidelity-susceptibility density,
\begin{equation}
  \ln\big|\langle\psi(\Lambda)|\psi(\Lambda+\delta)\rangle\big|=-\tfrac12\chi_F\,\delta^{2}+\dots,
  \qquad
  \frac{\chi_F}{N}=\frac{2\varepsilon_{12}}{\delta^{2}}=\frac1{16}\ (w=1),\ \ \frac3{16}\ (w=2).
  \label{eq:s3_chiF}
\end{equation}
The overlap decays exponentially with $N$, but pseudo-entropies are defined through ratios and do not depend on this factor.

We checked Eqs.~\eqref{eq:s3_eps12} and \eqref{eq:s3_eps12_exp} against the determinant formula
\begin{equation}
  \big|\langle\psi_2|\psi_1\rangle\big|=\frac{\det(4W_1W_2)^{1/4}}{\det(W_1+W_2)^{1/2}},
  \label{eq:s3_det}
\end{equation}
evaluated from real-space circulant matrices in arbitrary precision on rings of $N=32,64$ for $\delta=0.05,\,0.2,\,1,\,10,\,50$ and $w=1,2$. The determinant matches the per-mode product to relative accuracy $6\times10^{-50}$ or better in all ten cases and is unchanged to $3\times10^{-47}$ when the precision is raised by $60$ digits. Quadrature of Eq.~\eqref{eq:s3_eps12} gives $\varepsilon_{12}/\delta^{2}=0.0312500$ ($w=1$) and $0.0937500$ ($w=2$) at $\delta=10^{-3}$, and large-$|\delta|$ slopes $0.159152$ and $0.249984$ (from $\delta=200,400$) against $1/2\pi=0.159155$ and $1/4$. The small $w=2$ difference is a power-law correction.

\subsection{Exact structure of the transition matrix and its covariance matrix}
\label{subsec:s3_gaussian}

For an operator $O$ we write $\langle O\rangle_\tau\equiv\Tr(\tau^{1|2}O)=\langle\psi_2|O|\psi_1\rangle/\langle\psi_2|\psi_1\rangle$.

\paragraph{A similarity relation.}
Let $W_1,W_2$ be real, symmetric and positive definite. Commutation of $W_1$ and $W_2$ is not needed for what follows. Define
\begin{equation}
  \Delta\equiv W_1-W_2,\qquad \bar W\equiv\tfrac12(W_1+W_2),\qquad
  \mathsf S\equiv e^{-\frac14\phi^{T}\Delta\,\phi},
  \label{eq:s3_DeltaWbar}
\end{equation}
so $W_{1,2}=\bar W\pm\frac12\Delta$, $\psi_1=\mathsf S\,\bar\psi$ and $\psi_2=\mathsf S^{-1}\bar\psi$, where $\bar\psi\propto\exp(-\frac12\phi^{T}\bar W\phi)$ is normalizable because $\bar W>0$. Since $\mathsf S$ is a real function of the $\phi_n$ only, $\langle\psi_2|\psi_1\rangle=\langle\bar\psi|\bar\psi\rangle>0$ and
\begin{equation}
  \tau^{1|2}=\mathsf S\,\bar\rho\,\mathsf S^{-1},\qquad
  \bar\rho\equiv\frac{|\bar\psi\rangle\langle\bar\psi|}{\langle\bar\psi|\bar\psi\rangle}\,.
  \label{eq:s3_similarity}
\end{equation}
The transition matrix is the image of a pure Hermitian Gaussian state under a non-unitary similarity transformation that is diagonal in the field basis. In the translation-invariant family used here, $\bar\rho$ is the ground state with kernel
\begin{equation}
  \bar\omega(q)=\tfrac12\big(\omega_{\Lambda_1}+\omega_{\Lambda_2}\big)=e^{\Lambda_{\rm m} f_w(q)/2}\cosh\frac{\delta f_w(q)}{4},\qquad \Lambda_{\rm m}=\tfrac12(\Lambda_1+\Lambda_2),
  \label{eq:s3_omegabar}
\end{equation}
which lies outside the family $\omega_\Lambda$ for $\delta\ne0$, so in general $S(\bar\rho_A)\ne S_{\rm EE}(\Lambda_{\rm m})$.

Let $A$ be a block of $\ell$ contiguous sites and $B$ its complement. Splitting $\phi=(\phi_A,\phi_B)$,
\begin{equation}
  \mathsf S=\mathsf S_A\,\mathsf S_B\,\mathsf S_{AB},\quad
  \mathsf S_A=e^{-\frac14\phi_A^{T}\Delta_{AA}\phi_A},\quad
  \mathsf S_B=e^{-\frac14\phi_B^{T}\Delta_{BB}\phi_B},\quad
  \mathsf S_{AB}=e^{-\frac12\phi_A^{T}\Delta_{AB}\phi_B},
\end{equation}
and the three factors commute because they are functions of the $\phi_n$. In the field basis $\mathsf S_B$ is multiplication by a function of $\phi_B$ and cancels in the diagonal element $\langle\phi_B|\cdot|\phi_B\rangle$ that defines $\Tr_B$, while $\mathsf S_A$ remains as a similarity transformation on $A$:
\begin{equation}
  \tau_A^{1|2}=\mathsf S_A\,\hat\tau_A\,\mathsf S_A^{-1},\qquad
  \hat\tau_A\equiv\Tr_B\!\big[\mathsf S_{AB}\,\bar\rho\,\mathsf S_{AB}^{-1}\big].
  \label{eq:s3_tauA_hat}
\end{equation}
Thus $\tau_A^{1|2}$ and $\hat\tau_A$ have the same spectrum. In expectation values, $\Tr(\tau_A^{1|2}O)=\Tr(\hat\tau_A\,\mathsf S_A^{-1}O\,\mathsf S_A)$ with $\mathsf S_A^{-1}\pi_A\,\mathsf S_A=\pi_A+\frac i2\Delta_{AA}\phi_A$. On covariance matrices this is a complex symplectic shear, which preserves symplectic eigenvalues.

\begin{proposition}
Let $W_1,W_2$ be real, symmetric and positive definite. For fixed $\bar W$, the spectrum of $\tau_A^{1|2}$, and with it $S^{(n)}(\tau_A^{1|2})$ for every $n$ (imaginary parts included), depends on $\Delta=W_1-W_2$ only through its off-diagonal block $\Delta_{AB}$. In particular, if $\Delta_{AB}=0$ then $S^{(n)}(\tau_A^{1|2})=S^{(n)}(\bar\rho_A)$.
\end{proposition}

The argument uses only that $W_{1,2}$ are real symmetric, so the wave functionals are real Gaussians with quadratic forms in $\phi$, and positive definite, so $\psi_1,\psi_2,\bar\psi$ are normalizable and $\langle\psi_2|\psi_1\rangle>0$. Commutation of $W_1$ and $W_2$ is used only below, for the symmetry of $R$ and the momentum-space purity formula. Because $\tau^{1|2}$ has rank one, $\tau_A^{1|2}$ and $\tau_B^{1|2}$ share their non-zero spectrum, so the statement also holds with $A\leftrightarrow B$.

The Proposition concerns bosonic Gaussian wave functionals, where the similarity factor is a function of the commuting variables $\phi_n$. It does not carry over to the fermionic chains of Secs.~\ref{sec:ising_model}--\ref{sec:tfd_unified} without a separate derivation. Related statements are the invariance of the entropy under product-form similarity transformations for $\eta$-pseudo-Hermitian transition matrices \cite{Guo:2024wmj} and the behavior of pseudo-entropy under local unitaries \cite{Nakata:2020luh}; we do not claim novelty for the general form. In the present model $\Delta_{mn}=\int\frac{dq}{2\pi}e^{iq(m-n)}[\omega_{\Lambda_1}(q)-\omega_{\Lambda_2}(q)]$ enters $\Delta_{AB}$ only for $m\in A$, $n\in B$, whereas $\varepsilon_{12}$ is an extensive bulk rate, so $S(\tau_A^{1|2})$ need not be a function of $\varepsilon_{12}$ alone.

\emph{Numerical verification.} Equation~\eqref{eq:s3_tauA_hat} is exact on any finite lattice, so we tested it on periodic rings in arbitrary precision, forming $X,P,R$ on the full ring and restricting to $A$ afterwards. On $N=12$, $\ell=4$, $w=1,2$ and $(\Lambda_1,\Lambda_2)=(1.0,0.4),(0.8,0.3)$, replacing $\Delta$ by $\Delta_{AB}\oplus\Delta_{BA}$ at fixed $\bar W$ changes $S(\tau_A^{1|2})$ by less than $10^{-12}$. For the parameters of Fig.~\ref{fig:pe_scalar_combined} ($N=256$, $\Lambda_1=50$, $\Lambda_2\le200$, $\ell=20,80$), the covariance matrix with $X'=X$, $R'=\frac i4\bar W^{-1}\Delta'$, $P'=\frac12\bar W-\frac18\Delta'\bar W^{-1}\Delta'$ ($\Delta'$ keeps only the $AB$ and $BA$ blocks) agrees with the full one to $10^{-75}$ or better for $w=1$ and $10^{-170}$ for $w=2$ at the higher precision, and the lower-precision differences shrink with precision (Table~\ref{tab:s3_similarity}). The pseudo-R\'enyi entropy $S^{(2)}=\sum_k\ln(2\nu_k)$ agrees equally well, while the control $\Delta=0$, that is $S(\bar\rho_A)$, differs strongly from $S(\tau_A^{1|2})$.

\begin{table}[tbp]
\centering
\small
\begin{tabular}{@{}cccccccc@{}}
\toprule
$w$ & $\Lambda_2$ & $\ell$ & $\operatorname{Re}S(\tau_A^{1|2})$ & $\operatorname{Re}S(\Delta')$ & $\operatorname{Re}S(\Delta{=}0)$ & $|S-S(\Delta')|_{\rm low}$ & $|S-S(\Delta')|_{\rm high}$\\
\midrule
1 & 15  & 20 & 9.886724   & 9.886724   & 124.663  & $3\times10^{-33}$ & $10^{-83}$\\
1 & 30  & 20 & 42.745408  & 42.745408  & 124.339  & $10^{-44}$ & $6\times10^{-94}$\\
1 & 70  & 80 & 123.325928 & 123.325928 & 252.298  & $5\times10^{-28}$ & $10^{-77}$\\
1 & 200 & 20 & 79.024003  & 79.024003  & 1226.861 & $2\times10^{-36}$ & $2\times10^{-86}$\\
2 & 15  & 20 & 50.776335  & 50.776335  & 520.932  & $3\times10^{-142}$ & $10^{-191}$\\
2 & 70  & 20 & 500.265660 & 500.265660 & 852.742  & $2\times10^{-123}$ & $10^{-173}$\\
\bottomrule
\end{tabular}
\caption{Test of Eq.~\eqref{eq:s3_tauA_hat} on a ring of $N=256$ with $\Lambda_1=50$. ``Low'' and ``high'' are two working precisions $50$ digits apart ($190/240$ digits for $\Lambda_2=200$, $220/270$ for $w=2$). $S(\Delta')$ keeps only the cross-blocks of $\Delta$ at fixed $\bar W$, and $S(\Delta{=}0)=S(\bar\rho_A)$ is the control.}
\label{tab:s3_similarity}
\end{table}

\paragraph{Transition correlators.}
In the field representation $\pi_n=-i\,\partial/\partial\phi_n$ and the Gaussian weight is
\begin{equation}
  \psi_2^{*}\psi_1\propto e^{-\frac12\phi^{T}(W_1+W_2)\phi}.
\end{equation}
Using $\partial_i\psi_1=-(W_1\phi)_i\,\psi_1$, a Gaussian integration gives, for any real symmetric positive-definite $W_{1,2}$,
\begin{align}
  X_{ij}&\equiv\langle\phi_i\phi_j\rangle_\tau=\big[(W_1+W_2)^{-1}\big]_{ij}=\tfrac12\big[\bar W^{-1}\big]_{ij},\label{eq:s3_X}\\
  P_{ij}&\equiv\langle\pi_i\pi_j\rangle_\tau=\big[(W_1^{-1}+W_2^{-1})^{-1}\big]_{ij}=\big[\tfrac12\bar W-\tfrac18\,\Delta\bar W^{-1}\Delta\big]_{ij},\label{eq:s3_P}\\
  R_{ij}&\equiv\tfrac12\langle\phi_i\pi_j+\pi_j\phi_i\rangle_\tau=\tfrac{i}{2}\big[(W_1+W_2)^{-1}(W_1-W_2)\big]_{ij}=\tfrac{i}{4}\big[\bar W^{-1}\Delta\big]_{ij}.\label{eq:s3_R}
\end{align}
Here $P=W_1-W_1(W_1+W_2)^{-1}W_1=W_1(W_1+W_2)^{-1}W_2$ is the parallel sum, valid without commutation, and $R$ follows from $\langle\phi_i\pi_j\rangle_\tau=i\,[(W_1+W_2)^{-1}W_1]_{ij}$ and $[\phi_i,\pi_j]=i\delta_{ij}$. The right-hand forms also follow from Eq.~\eqref{eq:s3_similarity}: expectation values obey $\langle O\rangle_\tau=\Tr(\bar\rho\,\mathsf S^{-1}O\,\mathsf S)$, with $\mathsf S^{-1}\phi\,\mathsf S=\phi$ and $\mathsf S^{-1}\pi\,\mathsf S=\pi+\frac i2\Delta\phi$, so $\Gamma_\tau=\Sigma\,\bar\Gamma\,\Sigma^{T}$ with $\bar\Gamma=\mathrm{diag}(\tfrac12\bar W^{-1},\tfrac12\bar W)$ and $\Sigma=\begin{pmatrix}\mathbb 1&0\\ \tfrac i2\Delta&\mathbb 1\end{pmatrix}$. For $W_1=W_2$ one recovers $X=\frac12W^{-1}$, $P=\frac12W$, $R=0$.

For $\Lambda_1\ne\Lambda_2$ the matrix $R$ is non-zero, symmetric (here $W_1,W_2$ commute) and purely imaginary, which reflects the non-Hermiticity of $\tau^{1|2}$. Under $1\leftrightarrow2$ its sign flips, which complex-conjugates the spectrum of $\tau_A^{1|2}$ and leaves $\Re S$ invariant (Sec.~\ref{sec:framework}).

\paragraph{Purity on the full lattice.}
In momentum space, with $\omega_i\equiv\omega_{\Lambda_i}(q)$,
\begin{equation}
  x_q=\frac{1}{\omega_1+\omega_2},\quad
  p_q=\frac{\omega_1\omega_2}{\omega_1+\omega_2},\quad
  r_q=\frac{i}{2}\,\frac{\omega_1-\omega_2}{\omega_1+\omega_2},
  \qquad
  x_qp_q-r_q^{2}=\frac14\,,
  \label{eq:s3_purity}
\end{equation}
so every mode has symplectic eigenvalue $\frac12$ and $\tau^{1|2}$ is a rank-one Gaussian operator. Numerically, $|x_qp_q-r_q^2-\frac14|<1.2\times10^{-61}$ for all modes of rings with $N=64$ and $(\Lambda_1,\Lambda_2)=(50,15),(50,200),(400,20)$, and a full ring with $N=\ell=16$ has all symplectic eigenvalues equal to $\frac12$ within $3.3\times10^{-60}$. This checks an implementation of Eqs.~\eqref{eq:s3_X}--\eqref{eq:s3_R} and says nothing about subsystem spectra.

\subsection{Subsystem spectrum and numerical implementation}
\label{subsec:s3_spectrum}

For a block $A$ of $\ell$ sites the covariance matrix of the transition operator is
\begin{equation}
  \Gamma_A=\begin{pmatrix}X_A&R_A\\ R_A^{T}&P_A\end{pmatrix},
  \label{eq:s3_Gamma}
\end{equation}
with $X_A,P_A,R_A$ the $\ell\times\ell$ blocks of the full-lattice matrices \eqref{eq:s3_X}--\eqref{eq:s3_R} (Toeplitz, with the symbols of Appendix~\ref{app:asymptotic_pseudo}). The restriction must follow the construction on the whole lattice, since the restricted blocks of $(W_1+W_2)^{-1}$ are not the inverse of the restricted blocks of $W_1+W_2$. We define the symplectic spectrum $\{\pm\nu_k\}_{k=1}^{\ell}$ as the eigenvalues of
\begin{equation}
  M_A=i\,\mathbb{J}\,\Gamma_A
  =\begin{pmatrix} iR_A^{T} & iP_A\\ -iX_A & -iR_A\end{pmatrix},
  \qquad
  \mathbb{J}=\begin{pmatrix}0&\mathbb 1_\ell\\-\mathbb 1_\ell&0\end{pmatrix}.
  \label{eq:s3_M}
\end{equation}
For a real positive-definite covariance matrix this is the Williamson spectrum \cite{Williamson:1936}, with $\nu_k\ge\frac12$. Since $\Gamma_A$ is complex here, Eq.~\eqref{eq:s3_M} is the definition, and reality and $\nu_k\ge\frac12$ are numerical questions treated below. The pseudo-entropy and pseudo-R\'enyi entropies are
\begin{align}
  S(\tau_A^{1|2}) &=\sum_{k=1}^{\ell}\Big[\big(\nu_k+\tfrac12\big)\operatorname{Log}\big(\nu_k+\tfrac12\big)-\big(\nu_k-\tfrac12\big)\operatorname{Log}\big(\nu_k-\tfrac12\big)\Big],\label{eq:pseudo_entropy_gaussian}\\
  S^{(n)}(\tau_A^{1|2}) &=\frac{1}{n-1}\sum_{k=1}^{\ell}\operatorname{Log}\Big[\big(\nu_k+\tfrac12\big)^{n}-\big(\nu_k-\tfrac12\big)^{n}\Big],\label{eq:s3_renyi}
\end{align}
with the principal branch \eqref{eq:branch} for complex arguments; if all $\nu_k$ are real and $\ge\frac12$ the branch is immaterial.

\paragraph{Implementation and checks.}
The kernel overflows double precision already for $\Lambda\gtrsim710$ ($w=1$) and $\Lambda\gtrsim355$ ($w=2$), and significance is lost in the inversions at smaller $\Lambda$, so all matrices are evaluated in arbitrary precision. For the infinite-lattice figures the Toeplitz entries are Fourier coefficients of the symbols \eqref{eq:s3_purity}, computed by Gauss--Legendre quadrature on geometrically refined panels that resolve the peak of width $\sim1/\Lambda$ at $q=0$. All full-lattice tests (similarity, range truncation, bottleneck, $\Delta S_{12}$, scaling test, large-$\ell$ comparison, reproduction of Fig.~\ref{fig:pe_scalar_combined}) use rings with $N\ge6\max(\Lambda_1,\Lambda_2)$, where the matrices are exact circulants and there is no quadrature error. The eigenvalues of $M_A$ come from a QR-type algorithm at the working precision, taking one from each pair $\pm\nu$. For physical covariance matrices the pairs have non-zero real part. For the non-physical matrices from truncated $\Delta$ (Sec.~\ref{subsec:s3_numerics}) some pairs are purely imaginary; $\Re S$ is then the same for either member, since $f(\bar\nu)=\overline{f(\nu)}$ on the principal branch, and $\Im S$ is not quoted.

We use $\approx0.52\,w\Lambda_{\max}+60$ digits and recompute every production number at $30$--$50$ digits more. A rule based on $\Lambda_{\min}$ fails when $\Lambda_{\max}\gg\Lambda_{\min}$ and for $w=2$, and results that failed this comparison are not quoted. Symmetric points with large blocks need more: for $\Lambda_1=\Lambda_2=200$, $\ell=80$ the rule ($164$ digits) gave $1987.3$, while $300$ and $360$ digits agree on $1956.383$, and for $\Lambda_1=\Lambda_2=400$, $\ell=40$ the value is stable ($4898.8256$) at $420$ and $480$ digits. Elsewhere $\Re S$ agrees between two precisions to $3\times10^{-10}$ or better, typically to $10^{-30}$--$10^{-250}$. In the self-reference limit $\Lambda_1=\Lambda_2$, where $S$ is the single-state entropy, $\Lambda_1=\Lambda_2=50$ gives the plateau $S\simeq130.91$ ($\ell=80$; $130.910$ at $N=1024$, $130.907$ at $N=4096$), and $(\Lambda_1,\Lambda_2)=(50,15)$ gives $\operatorname{Re}S\simeq10.21$.

\paragraph{Reality and positivity of the spectrum.}
For $w=2$ and the parameters scanned, all $\nu_k$ are real ($|\Im\nu_k|\lesssim10^{-140}$ at $120$--$150$ digits) and $\nu_k\ge\frac12$. For $w=1$, the exponent of Fig.~\ref{fig:pe_scalar_combined}, the condition $\nu_k\ge\frac12$ is violated for $\Lambda_2<\Lambda_1$. For $\Lambda_1=50$, $\ell=20$ (ring $N=512$) the quantity $\min_k\Re\nu_k-\frac12$ is $-8.2\times10^{-4}$, $-3.6\times10^{-7}$, $-1.6\times10^{-5}$, $-1.4\times10^{-5}$, $-5.6\times10^{-10}$ for $\Lambda_2=5,10,15,20,30$, and $+2.8\times10^{-11}$ for $\Lambda_2=70>\Lambda_1$. At $\Lambda_2=20$ there is also a complex pair with $|\Im\nu|=1.1\times10^{-5}$; for the other $\Lambda_2$ one has $\max|\Im\nu|\lesssim4\times10^{-70}$.

The bound $\nu_k\ge\frac12$ follows from positivity of a density operator, and $\tau_A^{1|2}$ is neither Hermitian nor positive. We attribute the violations to this property of the transition matrix and not to numerical error: the values are identical at two working precisions and do not change with the quadrature resolution. The violations are small, and $\Re S$ is stable under all numerical changes. A mode with $\nu<\frac12$ makes $\operatorname{Log}(\nu-\tfrac12)$ complex, so $\Im S$ depends on the branch, with size of order $\pi\sum_k|\nu_k-\frac12|$ over the violating modes and undetermined sign. Its values at $\ell=20$, $\Lambda_1=50$ are $2.8\times10^{-3}$, $-9.7\times10^{-7}$, $-5.4\times10^{-5}$, $2.4\times10^{-8}$, $1.8\times10^{-9}$, $\sim10^{-77}$ for $\Lambda_2=5,10,15,20,30,70$, and $|\Im S|\lesssim6\times10^{-3}$ over the whole $\Delta S_{12}$ grid of Sec.~\ref{subsec:asymptotic_regimes}. We therefore quote $\Re S$ throughout. For $w=2$, $|\Im S|\lesssim10^{-56}$ in all scans. All of this is numerical evidence in the tested range and not a proof.

\subsection{Numerical results}
\label{subsec:s3_numerics}

\begin{figure}[tbp]
\centering
\begin{minipage}[b]{\textwidth}
  \centering
  \includegraphics[width=0.75\textwidth]{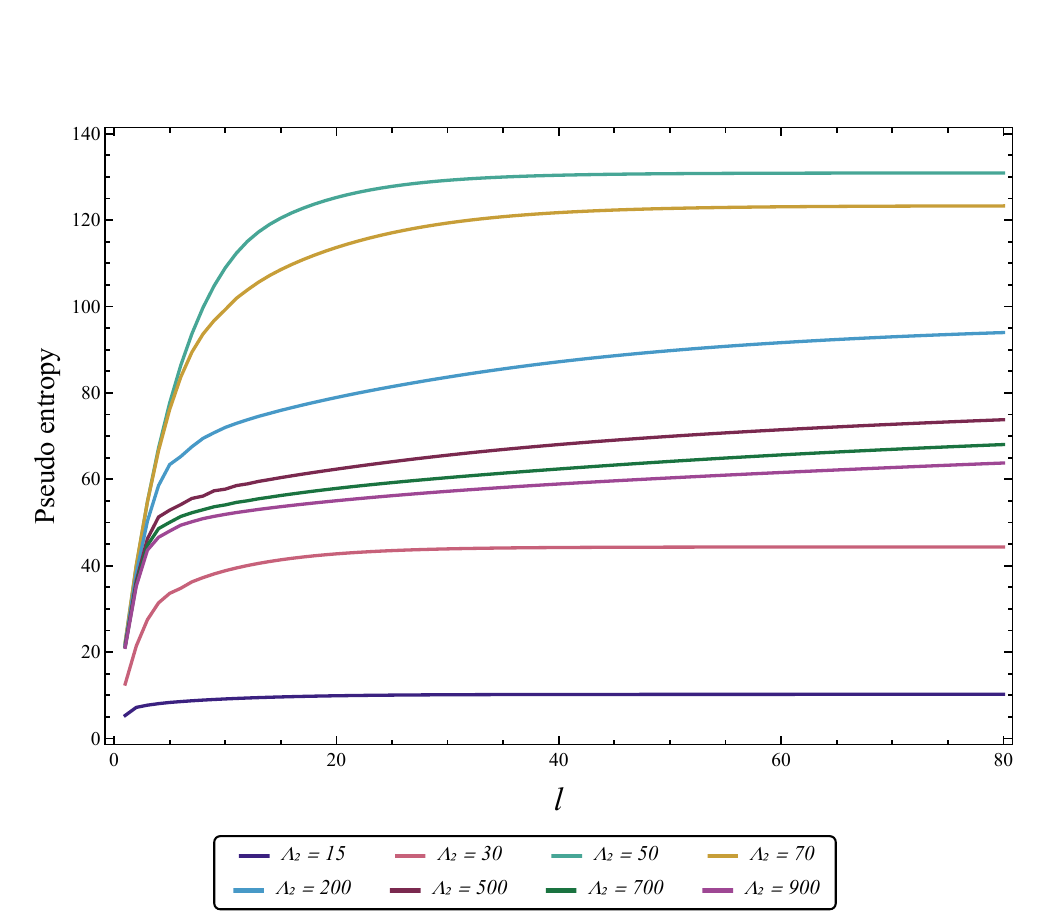}
  \vspace{0.1cm}
  \centerline{(a)}
\end{minipage}\\[0.6cm]
\begin{minipage}[b]{0.48\textwidth}
  \centering
  \includegraphics[width=\textwidth]{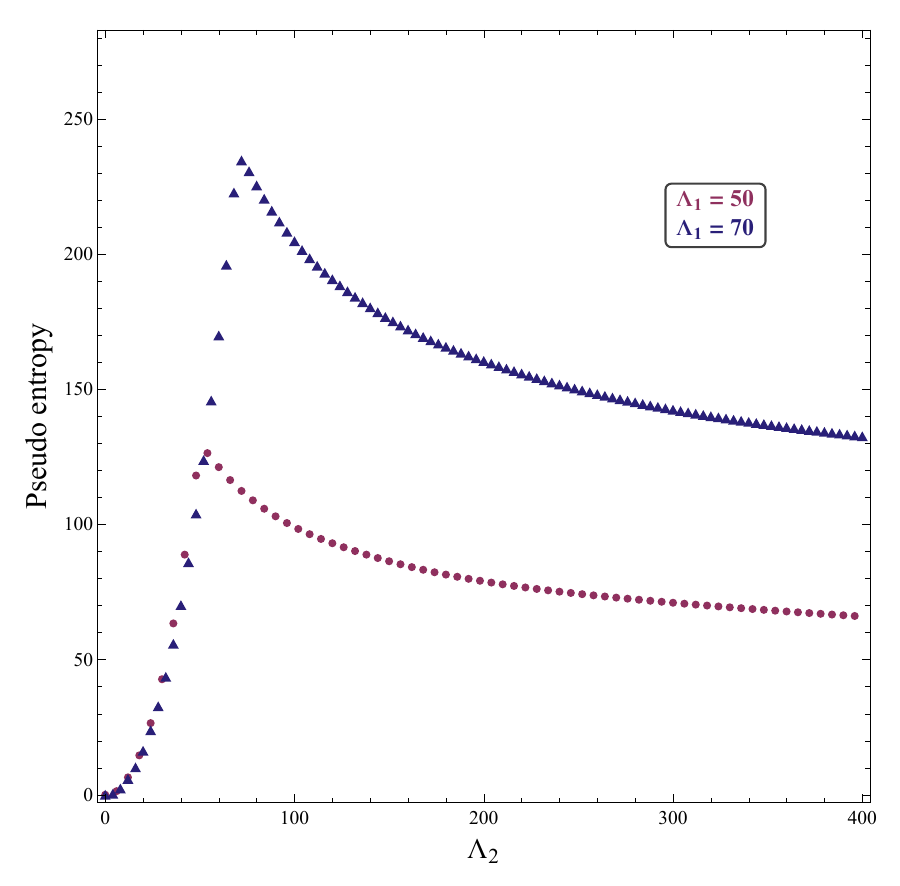}
  \vspace{0.1cm}
  \centerline{(b)}
\end{minipage}
\hfill
\begin{minipage}[b]{0.48\textwidth}
  \centering
  \includegraphics[width=\textwidth]{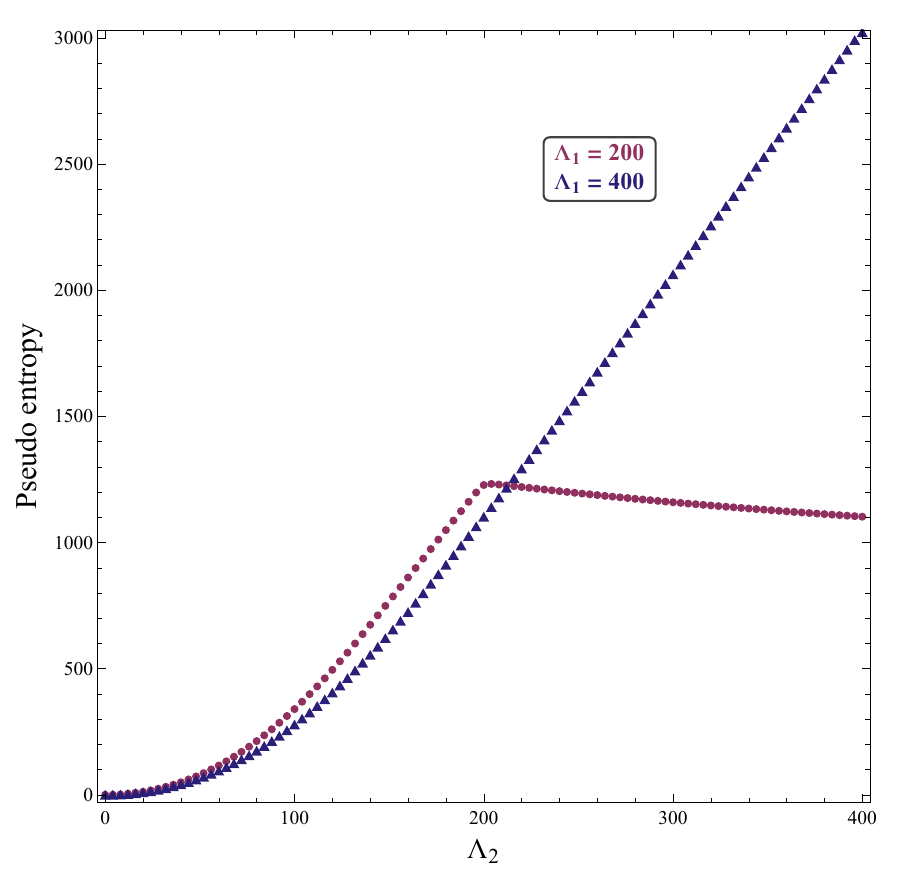}
  \vspace{0.1cm}
  \centerline{(c)}
\end{minipage}
\caption{Pseudo-entropy $\operatorname{Re}S(\tau_A^{1|2})$ between two ground states of the non-local scalar with $w=1$.
\textbf{(a)} Block-size dependence at $\Lambda_1=50$ for $\Lambda_2=15,30,50,70,200,500,700,900$.
\textbf{(b)} Dependence on $\Lambda_2$ at $\ell=\ell_0=20$ for $\Lambda_1=50$ (red squares) and $70$ (blue triangles). A finer scan places the maximum slightly above $\Lambda_1$.
\textbf{(c)} Same as (b) for $\Lambda_1=200$ (red) and $400$ (blue); for $\Lambda_2<\Lambda_1$ the curves differ visibly.}
\label{fig:pe_scalar_combined}
\end{figure}

We evaluate $\Re S(\tau_A^{1|2})$ from Eqs.~\eqref{eq:s3_X}--\eqref{eq:pseudo_entropy_gaussian} for $w=1$ and $\Lambda_{1,2}\sim10^{1}$--$10^{3}$ (Fig.~\ref{fig:pe_scalar_combined}). The exponent $w=1$ is identified from the plateau at $\Lambda_1=\Lambda_2=50$, $S\simeq131\simeq0.052\,\Lambda^2$, which matches $c_2^{(1)}\approx0.055$ and not $c_2^{(2)}\Lambda^2\approx650$. The block size in panels (b) and (c) is $\ell_0=20$; our own values $S(\Lambda,\Lambda,\ell=20)=125.23$, $232.14$, $1227.52$, $3022.11$ for $\Lambda=50,70,200,400$ match those read off the plotted curves. Our own code (ring, $w=1$, $25$ values of $\Lambda_2$ between $1$ and $400$) reproduces all three panels. At $\ell=80$ it gives $10.21$, $44.33$, $130.92$, $123.29$, $93.96$, $73.78$, $68.03$ for $\Lambda_2=15,\,30,\,50,\,70,\,200,\,500,\,700$.

\paragraph{Block-size dependence.}
Figure~\ref{fig:pe_scalar_combined}(a) shows $\operatorname{Re}S(\tau_A^{1|2})$ against $\ell$ at $\Lambda_1=50$. For all $\Lambda_2$ it rises steeply at small $\ell$ and then crosses over to much slower growth. For $\Lambda_2\lesssim\Lambda_1$ the curves essentially saturate, with saturation values growing rapidly with $\Lambda_2$ (by a factor of about $13$ between $\Lambda_2=15$ and $50$). For $\Lambda_2>\Lambda_1$ the saturation values decrease with $\Lambda_2$ and the curves keep growing slowly instead of reaching an abrupt plateau. The steep initial rise is compatible with the volume-law window $\ell\lesssim\ell_*$ of Sec.~\ref{subsec:s3_single_state}, but we extract no linear coefficient. The suppression at large $\Lambda_2$ is the qualitative behavior suggested by the mixed-regime hypothesis \eqref{eq:PE_mixed}, whose quantitative form fails (Sec.~\ref{subsec:asymptotic_regimes}).

\paragraph{Dependence on the mismatch.}
In panel (b) ($\Lambda_1=50,70$, $\ell=20$) the two curves coincide for $\Lambda_2<\Lambda_1$, so $\operatorname{Re}S$ is set mainly by $\Lambda_2$. For larger $\Lambda_1$ this fails: in panel (c) the $\Lambda_1=200$ curve lies about $20\%$ above the $\Lambda_1=400$ one at $\Lambda_2\approx150$, in line with the explicit $\Lambda_1$ dependence found in Sec.~\ref{subsec:asymptotic_regimes} (here $\ell_0\ll\Lambda_2<\Lambda_1$, Regime~I). For $\Lambda_2>\Lambda_1$ the pseudo-entropy depends on $\Lambda_1$ and decreases slowly with $\Lambda_2$; in panel (b) the values at the largest sampled $\Lambda_2$ for $\Lambda_1=50,70$ are in a ratio close to $(70/50)^2$, as expected for a plateau $\propto\Lambda_1^2$.

A finer scan at $\ell=\ell_0$ shows no cusp at $\Lambda_2=\Lambda_1$. For $\Lambda_1=50$ and $200$ and $10^{-3}\le|\delta|/\Lambda_1\le10^{-1}$, $\operatorname{Re}[S(\Lambda_2)-S(\Lambda_1)]$ is odd under $\delta\to-\delta$ and linear for $|\delta|/\Lambda_1\lesssim10^{-2}$ (log--log slope $0.92$--$1.02$): it equals $+0.115$ and $-0.118$ at $\delta/\Lambda_1=\pm10^{-3}$ for $\Lambda_1=50$, and $+0.81$ and $-0.90$ for $\Lambda_1=200$. The maximum therefore lies slightly above $\Lambda_1$, at $\Lambda_2/\Lambda_1\approx1.02$--$1.10$ for $\Lambda_1=50$ (on our grid $127.30$ at $\Lambda_2=52$ against $125.24$ at $\Lambda_2=50$) and $1.01$--$1.03$ for $\Lambda_1=200$ (grid-limited). We claim a non-monotonic dependence on $\Lambda_2$ with a maximum near but not at $\Lambda_1$ in the sampled range, and no global maximum.

\paragraph{Interpretation.}
The suppression of $\operatorname{Re}S$ for dissimilar states accompanies the growth of $\varepsilon_{12}$, but we do not claim the reduced overlap causes it: by the Proposition $S(\tau_A^{1|2})$ is controlled at fixed $\bar W$ by $\Delta_{AB}$, while $\varepsilon_{12}$ is extensive. A mechanism requires an analysis of the spectrum $\{\nu_k\}$, which we leave open.

\paragraph{Role of the range of the mismatch kernel.}
To test how much sits in the non-local tail of $\Delta_{AB}$, we replaced it by $\Delta^{(r)}_{mn}=\Delta_{mn}\,\Theta(r-|m-n|)$ ($m\in A$, $n\in B$, ring distance), keeping $\bar W$ exact, with $\ell=20$. By the Proposition $r=0$ gives $S(\bar\rho_A)$ and $r\ge N/2$ gives the full $S(\tau_A^{1|2})$. For intermediate $r$ the truncated covariance matrix does not describe a transition matrix between two Gaussian ground states: $M_A$ has purely imaginary pairs $\pm i\beta$ (up to $\beta\sim10^{17}$ for $\Lambda_1=50$, $\Lambda_2=15$, $r=8$), so $S(r)$ is a formal diagnostic given by Eq.~\eqref{eq:pseudo_entropy_gaussian}, with $\Re S$ well defined. These matrices need much more precision (up to $\sim1100$ digits at small $r$ for $\Lambda_1=200$, $N=2048$), and a value is accepted only when two consecutive rungs of a precision ladder agree to $10^{-8}$ relative.

Table~\ref{tab:s3_range} lists the end points and the smallest range $r_{1\%}$ for which $\operatorname{Re}S(r)$ is within $1\%$ of $\operatorname{Re}S_{\rm full}$ and stays there. The dependence on $r$ is strongly non-monotonic: for $w=1$, $\Lambda_1=50$, $\Lambda_2=15$ the values at $r=4,\,8,\,16,\,24$ are $238.2$, $307.0$, $254.6$, $115.6$, and the maximum reaches $31$, $7.2$, $4.8$ times the full value for $\Lambda_2=15,30,70$ ($22.1$, $5.2$, $3.4$ for $\Lambda_1=200$, $\Lambda_2=60,120,280$; $26$, $6.5$, $4.1$ for $w=2$, $\Lambda_1=50$).

\begin{table}[tbp]
\centering
\small
\begin{tabular}{@{}cccccccc@{}}
\toprule
$w$ & $\Lambda_1$ & $\Lambda_2$ & $N$ & $\Re S(r{=}0)$ & $\Re S_{\rm full}$ & $r_{1\%}$ & $r_{1\%}/\Lambda_1$\\
\midrule
1 & 50 & 15 & 512 & 124.65 & 9.88 & 35 & 0.70\\
1 & 50 & 30 & 512 & 124.33 & 42.73 & 34 & 0.68\\
1 & 50 & 70 & 512 & 230.97 & 113.66 & 45 & 0.90\\
1 & 70 & 42 & 512 & 231.24 & 77.86 & 46 & 0.66\\
1 & 70 & 98 & 1024 & 415.03 & 206.49 & 64 & 0.91\\
1 & 200 & 60 & 2048 & 1226.95 & 115.92 & 141 & 0.70\\
1 & 200 & 120 & 2048 & 1226.62 & 495.02 & $(128,192]$ & $\le0.96$\\
1 & 200 & 280 & 2048 & 1926.87 & 1172.93 & $(128,192]$ & $\le0.96$\\
2 & 50 & 15 & 512 & 520.93 & 50.78 & 109 & 2.18\\
2 & 50 & 30 & 512 & 520.43 & 205.25 & 102 & 2.04\\
2 & 50 & 70 & 512 & 852.74 & 500.27 & 141 & 2.82\\
2 & 70 & 21 & 512 & 853.62 & 94.20 & 154 & 2.20\\
2 & 70 & 42 & 512 & 853.11 & 363.58 & 141 & 2.01\\
2 & 70 & 98 & 1024 & 1345.43 & 832.95 & 186 & 2.66\\
2 & 200 & 60 & 2048 & 3243.62 & 578.74 & $(384,512]$ & $\le2.56$\\
\bottomrule
\end{tabular}
\caption{Smallest range $r_{1\%}$ of the truncated block $\Delta^{(r)}_{AB}$ for which $\Re S(\tau_A^{1|2})$ is within $1\%$ of its full value ($\ell=20$, ring of $N$ sites). An integer is the value refined over ten equally spaced $r$ inside the coarse bracket, each accepted at two precisions (agreement $\lesssim10^{-270}$). An interval $(r_a,r_b]$ is the unrefined bracket on the grid $r=0,1,2,4,6,8,12,16,24,32,48,64,96,128,192,\dots$, so the last column is an upper bound. On this grid $\operatorname{Re}S(r)$ stays within $1\%$ for all larger $r$ in every case.}
\label{tab:s3_range}
\end{table}

In all refined cases $r_{1\%}/\Lambda_1$ lies between $0.66$ and $0.91$ for $w=1$ ($\Lambda_1=50,70,200$) and between $2.0$ and $2.8$ for $w=2$ ($\Lambda_1=50,70$), rising mildly with $\Lambda_2/\Lambda_1$. The pseudo-entropy is therefore not carried by the short-range part of $\Delta_{AB}$ and needs the non-local tail, whose length grows linearly with $\Lambda_1$ over $\Lambda_1=50$--$200$ with a coefficient about three times larger for $w=2$. This is an observation for the sampled cases ($\ell=20$, $\Lambda_2/\Lambda_1\le1.4$), not a scaling law.

\begin{figure}[tbp]
\centering
\includegraphics[width=1.0\textwidth]{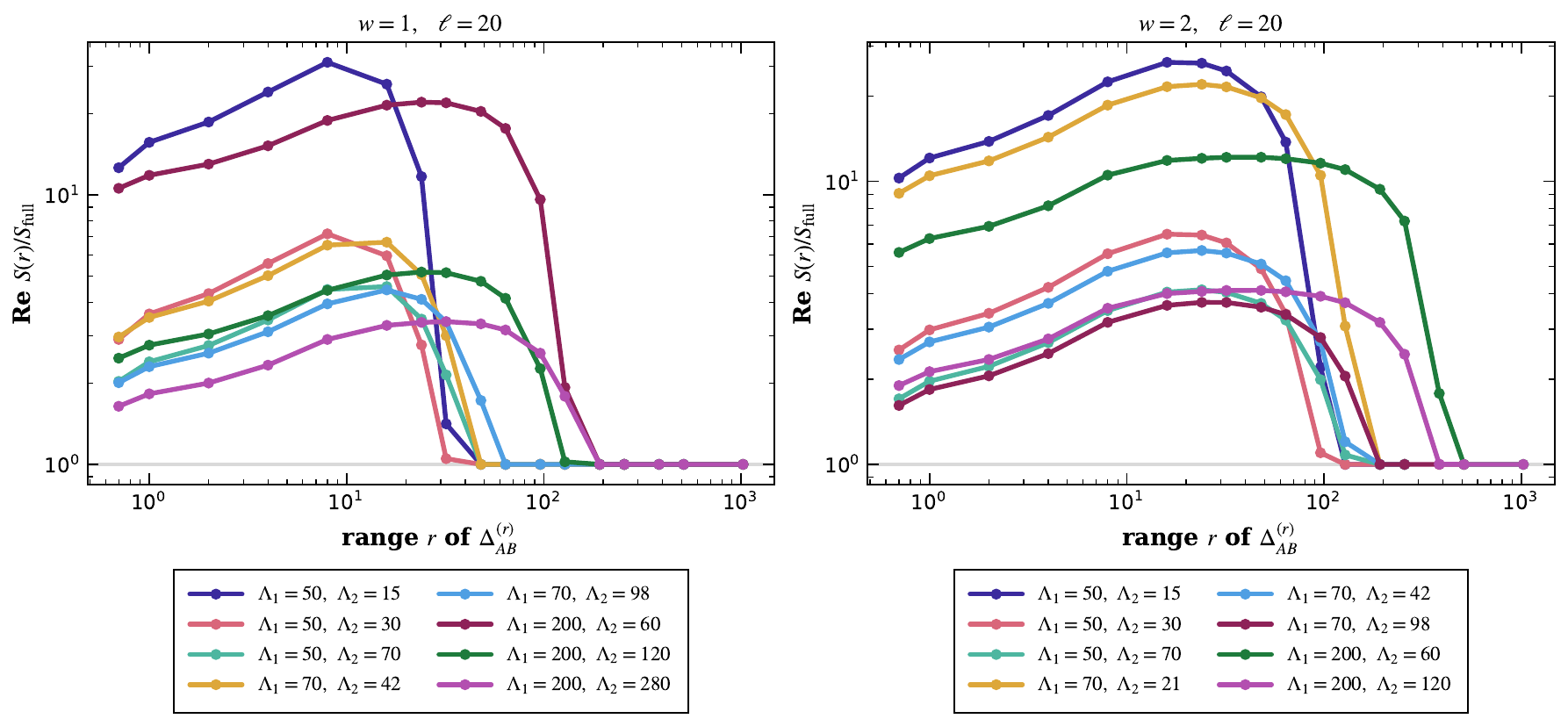}
\caption{$\Re S(\tau_A^{1|2})$ divided by its full value against the range $r$ of the truncated block $\Delta^{(r)}_{AB}$ ($\ell=20$; left $w=1$, right $w=2$). Only values accepted by the precision-ladder criterion are shown; the grey band is $\pm1\%$.}
\label{fig:scalar_range}
\end{figure}

\subsection{Single-state input and the non-locality scale}
\label{subsec:s3_single_state}

As input we use the EE $S_i(\ell)\equiv S(\rho_A^{(i)})$ of the single states. According to Ref.~\cite{Shiba:2013jja} (numerics supported by analytic estimates),
\begin{align}
  S_i(\ell)&\simeq c_1^{(w)}\,\Lambda_i\,\ell,\qquad c_1^{(w)}=\tfrac{w}{2},\qquad \ell\ll \Lambda_i,\label{eq:s3_volume_law}\\
  S_i(\ell)&\simeq c_2^{(w)}\,\Lambda_i^{2},\qquad\qquad\qquad\ \ \ell\gg \Lambda_i,\label{eq:single_state_saturation}
\end{align}
with $c_2^{(1)}\approx0.055$ and $c_2^{(2)}\approx0.26$ fitted from $S\simeq0.055\,\Lambda^{2.0}$ and $0.26\,\Lambda^{2.0}$ at $100\le\Lambda\le200$. The identification $c_1=w/2$ comes from the fits $S\simeq0.48\,\Lambda\ell$ ($w=1$) and $0.98\,\Lambda\ell$ ($w=2$) at $2000\le\Lambda\le3000$, $1\le\ell\le20$, together with the estimate that each of $\ell$ eigenvalues of order $e^{w\Lambda}$ contributes $w\Lambda/2$; it is numerical, not exact. Our own single-state runs ($\Lambda_1=\Lambda_2$, $\ell=2\Lambda$ and $3\Lambda$) give $S/\Lambda^2=0.0536$ for $w=1$ ($\Lambda=30$) and $0.2602$ for $w=2$ ($\Lambda=20$), stable to $10^{-4}$ between the two block sizes. Matching the two lines suggests a crossover at $\ell_*\sim(c_2^{(w)}/c_1^{(w)})\Lambda_i$, that is $\ell_*\approx0.1\Lambda_i$ ($w=1$) and $0.3\Lambda_i$ ($w=2$); below, ``$\ell\ll\Lambda_i$'' and ``$\ell\gg\Lambda_i$'' hold up to such $\mathcal O(1)$ factors. We have not recomputed $c_1^{(w)}$ at $\Lambda\sim10^3$ (it needs $\gtrsim600$ digits and $N\gtrsim10^4$), and no result below depends on it.

Both forms are of the scaling type $S_i(\ell)=\Lambda_i^{2}\,s_w(\ell/\Lambda_i)$ with $s_w(x)\to c_1^{(w)}x$ for $x\to0$ and $s_w(x)\to c_2^{(w)}$ for $x\to\infty$. Our data follow it with $O(1/\Lambda)$ corrections: at $x=0.1$, $S/\Lambda^2=0.03106,\,0.03082,\,0.03069,\,0.03062$ for $\Lambda=50,100,200,400$, with differences that roughly halve at each doubling of $\Lambda$. The crossover scale $\ell_*\propto\Lambda$ and $\xi_{\rm IR}\sim\Lambda^{1/w}$ are distinct, and we assume no relation between them.

\subsection{A classification of subsystem-size scaling}
\label{subsec:asymptotic_regimes}

Pseudo-entropy depends on the full transition covariance and cannot be obtained by averaging $S_1$ and $S_2$. The single-state scalings nevertheless suggest organizing the $\ell$ dependence of $\operatorname{Re}S(\tau_A^{1|2})$ by the ordering of $\ell$, $\Lambda_1$ and $\Lambda_2$ (Table~\ref{tab:s3_regimes}). This is a hypothesis, only partly tested and not derived; qualitative arguments are in Appendix~\ref{app:asymptotic_pseudo}.

\begin{description}
  \item[Regime I ($\Lambda_1,\Lambda_2\gg\ell$).] Both states are in their volume-law regime, and we expect
  \begin{equation}
    \operatorname{Re}S(\tau_A^{1|2})\sim C_{12}(\Lambda_1,\Lambda_2)\,\ell\,,\label{eq:PE_double_nonlocal}
  \end{equation}
  with $C_{12}$ depending on the transition spectrum and not fixed by $S_1,S_2$ alone.
  \item[Regime II ($\Lambda_1,\Lambda_2\ll\ell$).] Both single-state entropies are saturated, and we expect an $\ell$-independent value
  \begin{equation}
    \operatorname{Re}S(\tau_A^{1|2})\;\longrightarrow\;S_\infty(\Lambda_1,\Lambda_2)\,,\label{eq:PE_double_saturated}
  \end{equation}
  whose $\Lambda_{1,2}$ dependence must come from the transition covariance.
  \item[Regimes III and IV ($\Lambda_1\gg\ell\gg \Lambda_2$ and $\Lambda_2\gg\ell\gg \Lambda_1$).] One state is in the volume-law regime and the other is saturated. The natural first guess, the \emph{bottleneck hypothesis}, is that the more non-local state does not pass on its extensive growth, so the smaller scale sets the pseudo-entropy,
  \begin{equation}
    \operatorname{Re}S(\tau_A^{1|2})\sim\mathcal F\big(\min(\Lambda_1,\Lambda_2)\big),\label{eq:PE_mixed}
  \end{equation}
  with $\mathcal F$ independent of $\ell$ at leading order. The numerics reject it.
\end{description}

\paragraph{Test of the bottleneck hypothesis.}
We computed $\operatorname{Re}S(\tau_A^{1|2})$ for $w=1$, $\Lambda_2=10$, $\ell=40,\,70,\,100$ and $\Lambda_1=50,\,100,\,200,\,400$ on rings of $N=512,\,1024,\,2048,\,4096$ (two precisions, agreement $\lesssim10^{-76}$):
\begin{center}
\small
\begin{tabular}{@{}ccccc@{}}
\toprule
$\ell$ & $\Lambda_1=50$ & $\Lambda_1=100$ & $\Lambda_1=200$ & $\Lambda_1=400$\\
\midrule
$40$  & $4.638$ & $3.819$ & $2.825$ & $1.935$\\
$70$  & $4.654$ & $3.935$ & $3.116$ & $2.175$\\
$100$ & $4.656$ & $3.953$ & $3.228$ & $2.348$\\
\bottomrule
\end{tabular}
\end{center}
At fixed $\ell$ the pseudo-entropy decreases with $\Lambda_1$, by roughly $1$ per doubling at $\ell=40$, so it is not a function of $\Lambda_2$ alone although $\Lambda_1\gg\ell\gg\Lambda_2$ holds in most cases. The $\ell$ dependence between $\ell=40$ and $100$ is $0.4\%$, $3.5\%$, $14\%$ and $21\%$ for $\Lambda_1=50,\,100,\,200,\,400$, so it grows with $\Lambda_1$. For $\Lambda_1=400$, $\ell=40$ the value is $1.9336$ on $N=8192$ against $1.935$ on $N=4096$. At $\ell=40$ the same trend holds for other $\Lambda_2$, with $\Lambda_1=100,200,400$ giving $0.5623,\,0.3293,\,0.1923$ for $\Lambda_2=5$ and $15.595,\,12.691,\,11.004$ for $\Lambda_2=20$ (precision mismatches $\le10^{-94}$). Equation~\eqref{eq:PE_mixed} is therefore invalid in the tested range, and we replace it by
\begin{equation}
  \operatorname{Re}S(\tau_A^{1|2})\sim\mathcal F\big(\Lambda_1,\Lambda_2;\ell\big)\qquad(\Lambda_1\gg\ell\gg \Lambda_2),
  \label{eq:PE_mixed_revised}
\end{equation}
which asserts only that $\operatorname{Re}S$ stays far below $S_1\simeq c_1\Lambda_1\ell$, is of the order of the saturated value of the smaller scale ($c_2^{(1)}\Lambda_2^2\approx1.4,\,5.5,\,22$ for $\Lambda_2=5,10,20$), and decreases slowly with $\Lambda_1$ in this window. We propose no functional form.

\paragraph{Test of the scaling hypothesis.}
Since the single-state entropies obey the scaling form of Sec.~\ref{subsec:s3_single_state}, a natural extension is
\begin{equation}
  \operatorname{Re}S(\tau_A^{1|2})\;\simeq\;\Lambda_1^{2}\,\Phi_w\!\Big(\frac{\ell}{\Lambda_1},\frac{\Lambda_2}{\Lambda_1}\Big)\qquad(\ell,\Lambda_1,\Lambda_2\gg1),
  \label{eq:s3_scaling_hyp}
\end{equation}
where the symmetry $\Re S(\tau^{1|2}_A)=\Re S(\tau^{2|1}_A)$ implies $\Phi_w(x,y)=y^{2}\Phi_w(x/y,1/y)$. We tested it for $w=1$ with $y=\Lambda_2/\Lambda_1\in\{0.1,0.3,0.6,1,1.5,3,6\}$ and $x=\ell/\Lambda_1\in\{0.1,0.2,0.4,0.8,1.6\}$ subject to $\ell\le80$ ($\ell\le40$ for $\Lambda_1=400$). The values $\Lambda_1=50,100,200,400$ are then compared at $x=0.1$, $\Lambda_1=50,100,200$ at $x=0.2,0.4$, and $\Lambda_1=50,100$ at $x=0.8$, while $x=1.6$ exists for $\Lambda_1=50$ only. All points use rings with $N\ge6\max(\Lambda_1,\Lambda_2)$ at two precisions (mismatch $\le4\times10^{-10}$).

The curves do not collapse. Defining the spread as $(\max-\min)/\text{mean}$ of $\operatorname{Re}S/\Lambda_1^2$ over $\Lambda_1$ at fixed $(x,y)$, its largest values are $17.1\%$ ($x=0.1$, $y=0.3$), $13.5\%$ ($x=0.2$, $y=0.3$), $13.3\%$ ($x=0.4$, $y=0.3$) and $12.7\%$ ($x=0.4$, $y=0.1$). It is $1.4$--$1.9\%$ at $y=1$ (the single-state entropy), $3$--$6\%$ for $y=1.5,3,6$ and $6$--$17\%$ for $y\le0.6$ at $x\le0.4$. For all $y\ge0.3$, $\operatorname{Re}S/\Lambda_1^2$ decreases monotonically with $\Lambda_1$, for example $0.00333,\,0.00305,\,0.00290,\,0.00281$ at $(x,y)=(0.1,0.3)$ for $\Lambda_1=50,100,200,400$, while for $y=0.1$ it is not monotonic ($0.000280,\,0.000298,\,0.000296,\,0.000280$ at $x=0.1$). In the monotonic cases the differences roughly halve at each doubling of $\Lambda_1$, as for $O(1/\Lambda_1)$ corrections to a limiting $\Phi_w$, but with four values at one $x$ this is an observation and not a demonstration. We regard Eq.~\eqref{eq:s3_scaling_hyp} as an approximate organizing form, valid at the $\sim5$--$17\%$ level for $w=1$, $\Lambda_1\le400$ and $x\le0.8$, and quote no $\Phi_w$. The values $x\ge1.6$ for $\Lambda_1>50$, $x=3.2,4$ and $w=2$ were not computed.

\begin{figure}[tbp]
\centering
\includegraphics[width=0.95\textwidth]{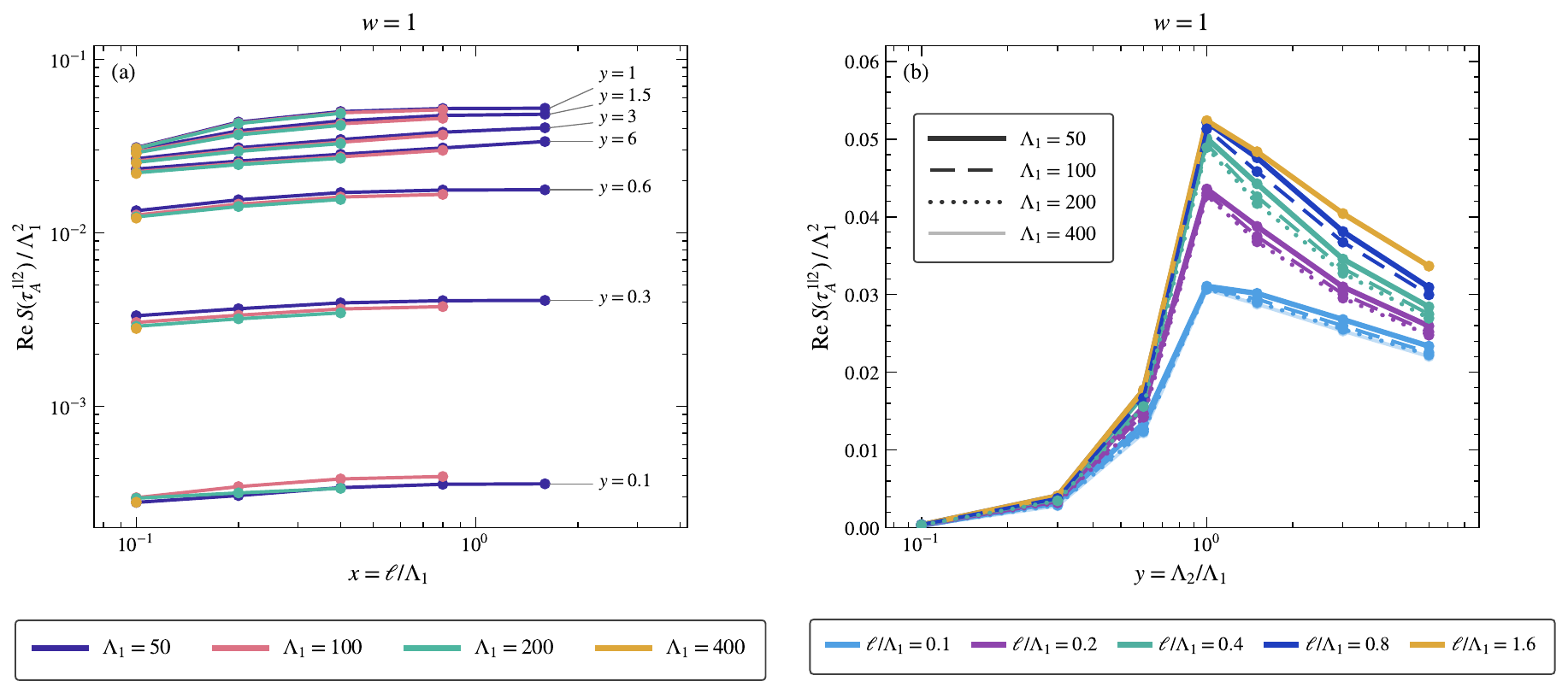}
\caption{Scaling test of Eq.~\eqref{eq:s3_scaling_hyp} ($w=1$). Left: $\operatorname{Re}S/\Lambda_1^2$ against $x=\ell/\Lambda_1$ for $y=\Lambda_2/\Lambda_1\in\{0.1,0.3,0.6,1,1.5,3,6\}$; colours $\Lambda_1=50,100,200,400$ (blue, orange, green, red). Right: $\operatorname{Re}S/\Lambda_1^2$ against $y$ at fixed $x$. An exact collapse would make curves of different colour coincide.}
\label{fig:scalar_collapse}
\end{figure}

\begin{table}[tbp]
\centering
\small
\begin{tabular}{@{}lllll@{}}
\toprule
Regime & Condition & Single-state entropies & Expected $\operatorname{Re}S(\tau_A^{1|2})$ & Status\\
\midrule
I   & $\Lambda_1,\Lambda_2\gg\ell$    & $c_1^{(w)}\Lambda_i\ell$ (both)                & $\sim C_{12}\,\ell$             & hypothesis\\
II  & $\Lambda_1,\Lambda_2\ll\ell$    & $c_2^{(w)}\Lambda_i^{2}$ (both)                & $\to S_\infty(\Lambda_1,\Lambda_2)$         & hypothesis\\
III & $\Lambda_1\gg\ell\gg \Lambda_2$ & $c_1^{(w)}\Lambda_1\ell$; $c_2^{(w)}\Lambda_2^{2}$   & $\sim\mathcal F(\Lambda_1,\Lambda_2;\ell)$  & $\mathcal F(\Lambda_2)$ rejected ($w=1$)\\
IV  & $\Lambda_2\gg\ell\gg \Lambda_1$ & $c_2^{(w)}\Lambda_1^{2}$; $c_1^{(w)}\Lambda_2\ell$   & $\sim\mathcal F(\Lambda_1,\Lambda_2;\ell)$  & by $1\leftrightarrow2$ symmetry\\
\bottomrule
\end{tabular}
\caption{Proposed organization of the $\ell$ dependence of the pseudo-entropy for a common $w\in\{1,2\}$. Single-state scalings are from Ref.~\cite{Shiba:2013jja}. In Regime~III the bottleneck form $\mathcal F(\Lambda_2)$ is rejected, since $\operatorname{Re}S$ decreases with $\Lambda_1$ at fixed $\Lambda_2$ and $\ell$ and its $\ell$ dependence grows with $\Lambda_1$. Regime~IV follows from III by the $1\leftrightarrow2$ symmetry of $\Re S$ and is covered by Fig.~\ref{fig:pe_scalar_combined} only qualitatively.}
\label{tab:s3_regimes}
\end{table}

\paragraph{Saturation value and reference state.}
By Eq.~\eqref{eq:s3_similarity}, $S(\bar\rho_A)$ for the ground state with kernel $\bar\omega$ equals $S(\tau_A^{1|2})$ when $\Delta_{AB}=0$. Neither it nor $S_{\rm EE}(\Lambda_{\rm m})$, the entropy of the family member with the averaged scale, approximates the saturated value. For $w=1$, $\Lambda_1=50$, $\ell=60$ and $\Lambda_2=15,30,70$ we find $\operatorname{Re}S(\tau_A^{1|2})=10.2,\,44.3,\,123.1$ against $S(\bar\rho_A)=130.0,\,129.6,\,251.8$ and $S_{\rm EE}(\Lambda_{\rm m})=56.3,\,84.5,\,187.2$, slightly below $\min(S_1,S_2)=12.8,\,48.2,\,130.8$. The cross-block $\Delta_{AB}$ thus reduces the entropy strongly, and $S(\bar\rho_A)$ is the $r=0$ end of the truncation scan.

The comparison at $\ell=4\max(\Lambda_1,\Lambda_2)$, deep in the saturated regime, needs $2\ell\times2\ell$ eigenproblems with $2\ell=400$--$560$ for $\Lambda_1=50$, so we ran it for $\Lambda_1=20,30$ (ring $N\ge4\ell$, two precisions, mismatch $<10^{-12}$; ring effects $\sim10^{-3}$ on single-state values):
\begin{center}
\small
\begin{tabular}{@{}cccccc@{}}
\toprule
$w$ & $(\Lambda_1,\Lambda_2)$ & $\operatorname{Re}S(\tau_A^{1|2})$ & $S(\bar\rho_A)$ & $S_{\rm EE}(\Lambda_{\rm m})$ & $\min(S_1,S_2)$\\
\midrule
1 & $(20,6)$  & $2.104$  & $21.40$  & $9.76$   & $2.418$\\
1 & $(20,12)$ & $8.371$  & $21.14$  & $14.41$  & $8.411$\\
1 & $(20,28)$ & $21.92$  & $40.89$  & $31.30$  & $22.05$\\
1 & $(30,9)$  & $4.267$  & $47.47$  & $21.01$  & $4.944$\\
1 & $(30,18)$ & $17.25$  & $47.13$  & $31.30$  & $18.03$\\
1 & $(30,42)$ & $46.55$  & $91.47$  & $68.77$  & $48.21$\\
2 & $(20,6)$  & $9.376$  & $102.51$ & $44.94$  & $10.29$\\
2 & $(20,12)$ & $37.52$  & $102.04$ & $67.28$  & $38.49$\\
2 & $(20,28)$ & $101.96$ & $198.80$ & $148.85$ & $104.07$\\
\bottomrule
\end{tabular}
\end{center}
In all nine cases the transition pseudo-entropy is far below both references and slightly below $\min(S_1,S_2)$, by $0.5$--$14\%$ for $w=1$ and $2$--$9\%$ for $w=2$. $S_{\rm EE}(\Lambda_{\rm m})$ is the closer reference (deviations $7.7,\,6.0,\,9.4$ against $19.3,\,12.8,\,19.0$ for $S(\bar\rho_A)$ at $w=1$, $\Lambda_1=20$), but neither is close, and the closest simple reference is $\min(S_1,S_2)$. The coefficient of $\Lambda^2$ in the saturated $S(\bar\rho_A)$ grows with the mismatch: $S(\bar\rho_A)/\Lambda_{\rm m}^2=0.0536,\,0.0626,\,0.0814,\,0.1173,\,0.1593$ for $\delta/\Lambda_{\rm m}=0,\,0.2,\,0.5,\,1,\,1.5$ at $w=1$ ($\Lambda_{\rm m}=30$, $\ell=90$), and $0.2602,\,0.3062,\,0.3975,\,0.5726,\,0.7784$ at $w=2$ ($\Lambda_{\rm m}=20$, $\ell=60$). These conclusions are stated for the nine cases above.

\paragraph{Comparison with the average entropy.}
A useful measure against ordinary entanglement is
\begin{equation}
  \Delta S_{12}\equiv\operatorname{Re}S(\tau_A^{1|2})-\tfrac12\big[S(\rho_A^{(1)})+S(\rho_A^{(2)})\big].
  \label{eq:s3_DeltaS}
\end{equation}
For transitions within one phase of free scalar theories $\Delta S_{12}\le0$ has been observed and conjectured to hold generally, and violations occur only between different phases \cite{Mollabashi:2020yie,Mollabashi:2021xsd}. This is an empirical property and unrelated to SSA.

We tested it for $w=1$ and $2$ with $\Lambda_1=50$, $70$, $200$, $400$ at the ratios $\Lambda_2/\Lambda_1=0.1$, $0.3$, $0.7$, $0.9$, $1$, $1.1$, $1.5$, $3$ (up to $1.5$ for $w=2$ with $\Lambda_1\ge200$), using $\ell=20$ and $40$, plus $\ell=80$ for $w=1$, $\Lambda_1=50$; the case $w=2$, $\Lambda_1=400$ has $\ell=20$ only (Appendix~\ref{app:delta_S12}). For $w=1$, $\Lambda_1=50$ the grid is refined to every ratio from $0.1$ to $3.0$ in steps of $0.1$ at $\ell=20,40,80$, and for $w=2$, $\Lambda_1=50$ to $12$ ratios between $0.1$ and $3$ at $\ell=20,40$. In every case $\Delta S_{12}\le0$, with $\max\Delta S_{12}=0$ only at $\Lambda_2=\Lambda_1$ (numerically $\lesssim10^{-14}$). For $w=1$, $\Lambda_1=50$, $\ell=80$ the values are $-65.5$, $-61.6$, $-45.2$, $-11.0$, $0$, $-12.1$, $-69.2$, $-529.8$ at $\Lambda_2/\Lambda_1=0.1$, $0.3$, $0.6$, $0.9$, $1$, $1.1$, $1.4$, $3$. Two precisions were compared for $\Lambda_1\le70$ (agreement $\lesssim3\times10^{-30}$) and not for $\Lambda_1=200,400$ or $\ell=80$. The inequality is therefore established only on these grids.

The inequality $\Delta S_{12}\le0$ is weaker than the saturation-type bound $\operatorname{Re}S(\tau_A^{1|2})\le\min(S_1,S_2)$, which fails in general. At small non-locality ($\Lambda_1=5$, $\ell=6,16$, $\Lambda_2=2,\dots,9$ in steps of $0.25$, two precisions) $\operatorname{Re}S$ exceeds $\min(S_1,S_2)$ for $28$ of the $29$ sampled $\Lambda_2$, by up to $0.283$ for $w=1$ (at $\Lambda_2\approx7.25$) and $0.772$ for $w=2$ (at $\Lambda_2\approx6.5$), while $\Delta S_{12}\le0$ still holds. At large $\Lambda$ the excess appears only at $\Lambda_2/\Lambda_1=0.9$ and $1.1$ for $w=1$, $\Lambda_1=50$, with maxima $0.450$ ($\ell=20$), $1.238$ ($\ell=40$) and $1.411$ ($\ell=80$), and $0.23$ for $w=2$ at $\ell=20$ (the same for each $\Lambda_1=50,70,200,400$ on the coarse grid). On the sampled ratios it vanishes for $w=1$ at $\Lambda_1\ge70$ and for $w=2$ at $\ell=40$. This fits the maximum of $\operatorname{Re}S(\tau_A^{1|2})$ lying slightly above $\Lambda_2=\Lambda_1$ (Sec.~\ref{subsec:s3_numerics}). The excess is small compared with $\operatorname{Re}S$ at large $\Lambda$, but it excludes the bound as a general property.

\subsection{Summary of the section}
\label{subsec:s3_role}

For non-local free scalar ground states we derived the overlap rate \eqref{eq:s3_eps12}, the similarity relation \eqref{eq:s3_similarity} with the resulting statement that $S^{(n)}(\tau_A^{1|2})$ depends at fixed $\bar W$ on the mismatch only through $\Delta_{AB}$ (for real symmetric positive-definite $W_{1,2}$, bosonic construction only), and the transition correlators \eqref{eq:s3_X}--\eqref{eq:s3_R}. The overlap rate and the similarity relation were confirmed to the working precision, the latter for $w=1$ up to $\Lambda_2=200$, $\ell=80$ and for $w=2$.

In the ranges scanned, $\Re S(\tau_A^{1|2})$ is largest for comparable scales (the maximum lies slightly above $\Lambda_2=\Lambda_1$, with no cusp), is suppressed when the scales differ, and satisfies $\Delta S_{12}\le0$ but not $\operatorname{Re}S(\tau_A^{1|2})\le\min(S_1,S_2)$ (violated by up to $0.28$ for $w=1$ and $0.77$ for $w=2$ at $\Lambda_1=5$, and by $\lesssim1.4$ at $\Lambda_1=50$). For $w=1$ and $\Lambda_2<\Lambda_1$ the symplectic spectrum violates $\nu_k\ge\frac12$, which we attribute to the non-positivity of the transition matrix; it makes $\Im S$ branch dependent at the $10^{-3}$ level. Neither $S(\bar\rho_A)$ nor $S_{\rm EE}(\Lambda_{\rm m})$ captures the pseudo-entropy, which sits just below $\min(S_1,S_2)$ in the nine cases at $\ell=4\max\Lambda$, and it requires the long-range tail of $\Delta_{AB}$ (range of order $\Lambda_1$ for $w=1$ and a few times $\Lambda_1$ for $w=2$ in the cases checked). The four-regime classification stays a hypothesis: its bottleneck form is rejected, and the scaling collapse has spreads of $5$--$17\%$ for $\Lambda_1\le400$, $x\le0.8$. These are properties of Gaussian transition matrices in a free theory, and neither here nor in Secs.~\ref{sec:ising_model}--\ref{sec:tfd_unified} do the effects require or indicate many-body chaos. The interacting, non-integrable counterpart is treated in Appendix~\ref{appc:archive}.


\section{Long-range free-fermion chains}
\label{sec:ising_model}

The Gaussian transition-covariance formalism of Sec.~\ref{subsec:fw_gaussian} is exact for every quasi-free Hamiltonian, so quenches and TFD evolution can be followed at $N=10^{4}$ sites. We use two integrable families. Model~I (Protocols~I and~A) has equal hopping and pairing amplitudes with a power-law tail $\propto|i-j|^{-\alpha}$ at fixed $\alpha=1$; its parameter $g$ sets the strength of the tail, not its range. Model~II (Protocols~II and~B) is the long-range Kitaev chain \cite{Vodola:2014cgw}, in which the pairing exponent $\alpha$ is varied, so the range of the coupling is the control parameter. Both differ from the interacting spin chain of Appendix~\ref{appc:sec:ising_model}, whose bare $Z_iZ_j$ couplings are not bilinear in Jordan--Wigner fermions \cite{Russomanno:2020fnj}.

\subsection{Model I: long-range chain with equal hopping and pairing}
\label{subsec:s4_hamiltonian}

On an open chain of $N$ sites with fermions $c_j$ and $n_j=c_j^\dagger c_j$ we take
\begin{equation}
  H=\sum_{1\le i<j\le N}J_{ij}\big(c_i^\dagger c_j+c_i^\dagger c_j^\dagger+\mathrm{h.c.}\big)-2h_x\sum_{j=1}^{N}\Big(n_j-\tfrac12\Big),
  \qquad
  J_{ij}=\begin{cases}J,&|i-j|=1,\\[2pt] g\,|i-j|^{-\alpha},&|i-j|\ge2,\end{cases}
  \label{eq:lr_ising}
\end{equation}
with $J=1$ and $\alpha=1$ throughout. The nearest-neighbour amplitude is $J$ for every $g$, and $g=0$ is the fermionic form of the transverse-field Ising chain (TFIM). With the Jordan--Wigner map $c_j=\big(\prod_{m<j}X_m\big)(Z_j+iY_j)/2$, so that $X_j=2n_j-1$,
\begin{equation}
  H=-\sum_{i<j}J_{ij}\,Z_i\Big(\prod_{k=i+1}^{j-1}X_k\Big)Z_j-h_x\sum_{j}X_j .
  \label{eq:lr_ising_spin}
\end{equation}
For $g\ne0$ the strings have support $|i-j|+1$, so this is not a conventional power-law spin chain; the fermionic definition~\eqref{eq:lr_ising} is the primary one \cite{Koffel:2012cu}.

\paragraph{Majorana form and ground state.}
Let $a_j=c_j+c_j^\dagger$, $b_j=-i(c_j-c_j^\dagger)$ and $\gamma=(a_1,\dots,a_N,b_1,\dots,b_N)^T$, with $\{\gamma_\mu,\gamma_\nu\}=2\delta_{\mu\nu}$. Then $X_j=i\,a_jb_j$ and $Z_i\big(\prod_{k=i+1}^{j-1}X_k\big)Z_j=i\,b_ia_j$ for $i<j$, and
\begin{equation}
  H=\frac i2\sum_{p,q=1}^{N}a_pK_{pq}b_q=\frac i4\,\gamma^{T}\mathsf A\,\gamma,
  \qquad
  \mathsf A=\begin{pmatrix}0&K\\-K^{T}&0\end{pmatrix},
  \label{eq:H_majorana}
\end{equation}
where $K$ is lower-triangular Toeplitz, $K_{pq}=\kappa_{p-q}$, with
\begin{equation}
  \kappa_0=-2h_x,\qquad \kappa_1=2J,\qquad \kappa_r=2g\,r^{-\alpha}\ (r\ge2),\qquad K_{pq}=0\ (q>p).
  \label{eq:K_entries}
\end{equation}
Write $K=U\,\mathrm{diag}(\epsilon_k)\,V^{T}$ with $U,V\in O(N)$ and $f_k=(\tilde a_k+i\tilde b_k)/2$, where $\tilde a=U^Ta$ and $\tilde b=V^Tb$. Then
\begin{equation}
  H=\sum_{k=1}^{N}\epsilon_k\Big(f_k^\dagger f_k-\tfrac12\Big).
  \label{eq:H_diag}
\end{equation}
For $h_x\ne0$, $\det K=(-2h_x)^N\ne0$, so all $\epsilon_k>0$ and the ground state is a unique Gaussian state with covariance (conventions of Sec.~\ref{subsec:fw_gaussian})
\begin{equation}
  \Gamma_\Omega=i\begin{pmatrix}0&G\\-G^{T}&0\end{pmatrix},\qquad
  G=UV^{T}=K\,(K^{T}K)^{-1/2}\in O(N),\qquad\Gamma_\Omega^{2}=\mathbb 1 .
  \label{eq:Gamma_gs}
\end{equation}

\paragraph{Tail strength and range.}
The coupling strength per site, $\sum_{j\ne i}|J_{ij}|\simeq2g\ln N$, diverges with $N$ and is not rescaled, so $g$ and $N$ are not independent controls. The largest single-particle energy grows as $2g\ln N$, while the gap and the energy density converge because the logarithmic singularity of the bulk symbol is integrable (Table~\ref{tab:K_spectrum}).

\begin{table}[tbp]
\centering
\begin{tabular}{@{}ccccc@{}}
\toprule
$g$ & $N$ & $\epsilon_{\min}$ & $\epsilon_{\max}$ & $E_0/N$\\
\midrule
0    & 1000 & 0.1002 & 4.100  & $-1.3065$\\
0    & 4000 & 0.1000 & 4.100  & $-1.3068$\\
0.25 & 1000 & 0.2535 & 6.901  & $-1.2972$\\
0.25 & 4000 & 0.2534 & 7.591  & $-1.2975$\\
0.5  & 1000 & 0.4069 & 9.720  & $-1.2992$\\
0.5  & 4000 & 0.4069 & 11.098 & $-1.2995$\\
\bottomrule
\end{tabular}
\caption{Singular values of $K$ and ground-state energy density for $J=1$, $\alpha=1$, $h_x=-1.05$ (dense singular values decomposition). $\epsilon_{\max}$ grows by $\simeq2g\ln2$ per doubling of $N$, while $\epsilon_{\min}$ and $E_0/N=-\frac1{2N}\sum_k\epsilon_k$ converge. The values of $\epsilon_{\min}$ agree with $|K_\infty(\pi)|=2(|h_x|-J)+2g(1-\ln2)$.}
\label{tab:K_spectrum}
\end{table}

\subsection{Model II: long-range Kitaev chain}
\label{subsec:model2}

On a ring of $N$ sites with antiperiodic boundary conditions we take \cite{Vodola:2014cgw}
\begin{equation}
  H=\sum_k\xi_k\,c_k^\dagger c_k+\tfrac12\sum_k\big(i\,d_k\,c_k^\dagger c_{-k}^\dagger+\mathrm{h.c.}\big),\qquad
  \xi_k=2(h-J\cos k),\quad d_k=2D\,\operatorname{Im}\mathrm{Li}_\alpha(e^{ik}),
  \label{eq:lrk_ham}
\end{equation}
with $\epsilon_k=(\xi_k^2+d_k^2)^{1/2}$. Hopping is nearest-neighbour with amplitude $J$, and the real-space pairing is proportional to $D\,r^{-\alpha}$. For $\alpha\to\infty$, $d_k\to2D\sin k$, which is the TFIM for $J=D$. We fix $J=D=1$ and $h=1.5J$, where the spectrum is gapped for every $\alpha$, with $\epsilon_k\ge2(h-J)=1$. The gap is used only as a bound on single-particle energies. It is not used to infer entanglement saturation, since the area law is reported to be violated only for $\alpha\lesssim1$, even in the gapped phase \cite{Vodola:2014cgw}. For $\alpha>1$ we make no statement about saturation from the spectrum, and saturation in the data below is read off the computed block entropies. Fermionic correlators of this model decay algebraically even away from critical points \cite{Mitra:2024zgv}, so algebraic behaviour in the data below is not read as a signature of criticality. The dispersion $d_k$ of the infinite chain is sampled at the antiperiodic momenta $k=2\pi(m+\tfrac12)/N$. This avoids truncating the pairing kernel in space, which would make the Hamiltonian depend on $N$ at the $2\times10^{-2}$ level for $\alpha=0.5$.

\subsection{Spectra, group velocities and information propagation}
\label{sec:lrk_spectrum}

\paragraph{Model I.}
In the bulk the singular values of $K$ follow the symbol
\begin{equation}
  K_\infty(k)=-2h_x+2J\,e^{-ik}+2g\sum_{r\ge2}\frac{e^{-ikr}}{r^{\alpha}}
  \overset{\alpha=1}{=}-2h_x+2(J-g)\,e^{-ik}-2g\ln\!\big(1-e^{-ik}\big),
\end{equation}
with $\epsilon(k)=|K_\infty(k)|$. As $k\to0$, $\epsilon\simeq2g\,|\ln|k||$ and $|\partial_k\epsilon|\simeq2g/|k|$; for general $\alpha<2$, $|\partial_k\epsilon|\sim|k|^{\alpha-2}$. The symbol is a bulk quantity: on the open chain momentum is not a good quantum number, and all numerical results use the exact singular values of $K$.

\paragraph{Model II.}
For $k\to0^+$ and non-integer $\alpha<2$, $\operatorname{Im}\mathrm{Li}_\alpha(e^{ik})\simeq\Gamma(1-\alpha)\cos(\pi\alpha/2)\,k^{\alpha-1}$. In the gapped phase, for $1<\alpha<2$,
\begin{equation}
  \epsilon_k-\epsilon_0\simeq\frac{d_k^2}{2\epsilon_0}\propto|k|^{2\alpha-2},\qquad
  v_k\simeq\frac{2(\alpha-1)D^{2}\,\Gamma(1-\alpha)^{2}\cos^{2}(\pi\alpha/2)}{h-J}\,|k|^{2\alpha-3}.
\end{equation}
The maximal group velocity is finite for $\alpha\ge3/2$ and diverges as $k\to0$ for $\alpha<3/2$. At $\alpha=3/2$ the limit is $v_k\to4\pi J$, consistent with the grid value $11.8$ of Table~\ref{tab:vmax}. For $\alpha<1$ the pairing itself diverges, $d_k\propto|k|^{\alpha-1}$, and the single-particle energies at the smallest momenta grow as $N^{1-\alpha}$, while the energy density stays finite because the singularity is integrable.

\begin{table}[tbp]
\centering
\small
\begin{tabular}{@{}lcccc@{}}
\toprule
$\alpha$ & $0.5$ & $1.5$ & $3$ & $\infty$\\
\midrule
$v_{\max}$ (all $k$)                          & $6.2\times10^{4}$ & $11.8$ & $2.01$ & $2.00$\\
$N/(2v_{\max})$ (all $k$)                     & $0.08$ & $4.2\times10^{2}$ & $2.5\times10^{3}$ & $2.5\times10^{3}$\\
$v_{\max}$ ($|k|>2\pi/\ell$)                  & $2.14$ & $1.40$ & $1.91$ & $2.00$\\
$N/(2v_{\max})$ ($|k|>2\pi/\ell$)             & $2.3\times10^{3}$ & $3.6\times10^{3}$ & $2.6\times10^{3}$ & $2.5\times10^{3}$\\
\bottomrule
\end{tabular}
\caption{Maximal group velocity (units of $J$) of Model~II on the $N=10^{4}$ antiperiodic momentum grid, with and without the modes $|k|\le2\pi/\ell$ ($\ell=10$), and the revival-time estimate $N/(2v_{\max})$ (units of $J^{-1}$). The $\alpha=0.5$ entries are not reliable recurrence times (see text).}
\label{tab:vmax}
\end{table}

\paragraph{Group velocity and information cone.}
A divergent $v_{\max}$ does not rule out an information cone \cite{VanRegemortel:2016}, and a finite $v_{\max}$ is not by itself the bound relevant for a given observable \cite{Kuwahara:2019rlw}. Group velocities control single-particle wave packets, Lieb--Robinson bounds constrain commutator norms of arbitrary operators \cite{Foss-Feig:2014erw}, and the quasiparticle picture, Eq.~\eqref{eq:qp}, describes entanglement spreading from a given Gaussian state; a violation of one need not show up in another. Here $v_{\max}$ enters only through the revival-time estimate of Table~\ref{tab:vmax}.

Most of the entropy sits in slow modes. With $H(n)=-n\ln n-(1-n)\ln(1-n)\le\ln2$, the entropy weight of modes faster than $v$ obeys $\int\frac{dk}{2\pi}H(n_k)\Theta(|v_k|-v)\lesssim(\ln2/\pi)\,k_v$, where $k_v$ is the momentum below which $|v_k|>v$. This gives $k_v\sim v^{-1/(3-2\alpha)}$ in Model~II for $1<\alpha<3/2$ and $k_v=2g/v$ in Model~I, a power-law decay in $v$. The bound is not small for $\alpha=0.5$, where the smallest-momentum modes are nearly maximally mixed ($n_k\simeq\tfrac12$).

The exclusion of $|k|\le2\pi/\ell$ in Table~\ref{tab:vmax} is a diagnostic convention, not a Lieb--Robinson bound, since the excluded modes remain in the dynamics. It is justified only if they carry little entropy. This holds for $\alpha=1.5$, where $H(n_k)$ at the smallest momentum is of order $10^{-2}$ and the $H(n_k)$-weighted mean $|v_k|\simeq1.5$ is close to the cutoff value. It fails for $\alpha=0.5$, where the weighted velocity is of order $10^{2}$ and grid dependent, so the entry $2.3\times10^{3}$ is not a reliable recurrence time. For $\alpha=3,\infty$ the revival time $t_{\rm rev}\approx2.5$ to $2.6\times10^{3}$ lies outside the plotted window of Sec.~\ref{sec:longrange_kitaev_results}; for $\alpha=1.5$ the all-$k$ estimate, $4.2\times10^{2}$ at $N=10^{4}$ and half of it at $N=5000$, is consistent with the late-time $N$ dependence reported there.

\paragraph{String terms and spin-language bounds.}
Light-cone bounds for two-body power-law interactions \cite{Tran:2021ogo,Guo:2019uup} do not apply to Eq.~\eqref{eq:lr_ising_spin}, because the terms $Z_i\prod_kX_kZ_j$ have support $|i-j|+1$ and norm $|J_{ij}|$. A site lies inside $r-1$ terms of separation $r$, so $\sum_{X\ni m}\|h_X\|\sim g\,N^{2-\alpha}$ for $\alpha<2$, which grows with $N$ at $\alpha=1$, and the hypotheses of bounded, summable local strength fail. In the fermionic language the spreading of Majorana operators is fixed exactly by $\mathcal R(t)=e^{\mathsf At}$, Eq.~\eqref{eq:Gamma_evolve}. Since $Z_j=\big(\prod_{m<j}X_m\big)a_j$, operators local in the fermions are strings in the spins, so any statement about an information cone must specify the operator algebra. All light-cone statements in this paper are numerical diagnostics (Secs.~\ref{sec:quench_dynamics} and~\ref{sec:longrange_kitaev_results}).

\subsection{Transition covariance, time evolution and pseudo-information}
\label{subsec:s4_transition}

\paragraph{Reference states and overlap (Model I).}
Let $|\psi_a\rangle$, $a=1,2$, be the ground states of the local ($g=0$) chains with fields $h_{x,a}$ and covariances $\Gamma_a$ from Eq.~\eqref{eq:Gamma_gs}. All matrices $K$ involved have $\det K>0$, so the states share the parity $P=\prod_jX_j$ and $\langle\psi_2|\psi_1\rangle\ne0$ generically. The composition rule of Sec.~\ref{subsec:fw_gaussian} gives the covariance of $\tau^{1|2}=|\psi_1\rangle\langle\psi_2|/\langle\psi_2|\psi_1\rangle$,
\begin{equation}
  \Gamma_\tau(0)=\Gamma_1\star\Gamma_2=\mathbb 1-(\mathbb 1-\Gamma_1)(\mathbb 1+\Gamma_2\Gamma_1)^{-1}(\mathbb 1-\Gamma_2),\qquad
  |\langle\psi_2|\psi_1\rangle|^{2}=2^{-N}\sqrt{\det(\mathbb 1+\Gamma_1\Gamma_2)} .
  \label{eq:Gamma_tau}
\end{equation}
If both states evolve with the same post-quench $H$, then $\tau(t)=e^{-iHt}\tau(0)\,e^{iHt}$ stays Gaussian and the overlap is time independent. For the covariances~\eqref{eq:Gamma_gs}, $|\langle\psi_2|\psi_1\rangle|^{2}=|\det\frac{G_1+G_2}{2}|$. In the bulk $G_a\to e^{i\varphi_a(k)}$ with $\varphi_a=\arg K_\infty^{(a)}(k)$, and $|\langle\psi_2|\psi_1\rangle|\sim e^{-\varepsilon_{12}N}$ with
\begin{equation}
  \varepsilon_{12}=-\frac12\int_{-\pi}^{\pi}\frac{dk}{2\pi}\,\ln\Big|\cos\frac{\varphi_1(k)-\varphi_2(k)}{2}\Big|
  \simeq\frac{(h_{x,1}-h_{x,2})^2}{32\,\bar h_x^{2}(\bar h_x^{2}-1)},\qquad \bar h_x=\tfrac12(h_{x,1}+h_{x,2}),\ |\bar h_x|>1.
\end{equation}
For $h_{x,1},h_{x,2}=-2.1,-1.9$ the closed form gives $\varepsilon_{12}\simeq1.04\times10^{-4}$, against the numerical $1.05\times10^{-4}$.

\paragraph{Numerical control.}
A small overlap does not by itself make the inversion ill conditioned: $\|\mathbb 1+\Gamma_2\Gamma_1\|\le2$, and the matrix is singular only if the overlap vanishes. We monitor the overlap and $\kappa_2(\mathbb 1+\Gamma_2\Gamma_1)$ separately. For the reference pair above, $\sigma_{\min}(\mathbb 1+\Gamma_2\Gamma_1)=1.9989$ and $\kappa_2=1.0006$, independent of $N$ for $N\le4\times10^{3}$. All computations use double precision.

\paragraph{Time evolution and implementation.}
From $[H,\gamma]=-i\mathsf A\gamma$ one has $e^{iHt}\gamma\,e^{-iHt}=e^{\mathsf At}\gamma$, hence
\begin{equation}
  \Gamma_\tau(t)=\mathcal R(t)\,\Gamma_\tau(0)\,\mathcal R(t)^{T},\qquad
  \mathcal R(t)=e^{\mathsf At}=\begin{pmatrix}U\cos(\mathsf Et)\,U^{T}&U\sin(\mathsf Et)\,V^{T}\\-V\sin(\mathsf Et)\,U^{T}&V\cos(\mathsf Et)\,V^{T}\end{pmatrix},
  \label{eq:Gamma_evolve}
\end{equation}
with $\mathsf E=\mathrm{diag}(\epsilon_k)$ and $\mathcal R(t)\in O(2N)$. For a set $X$ of sites with Majorana index set $I_X=\{p,N+p\}_{p\in X}$ only the rows $\mathcal R_{I_X,\cdot}$ are needed, $\Gamma_X(t)=[\mathcal R\,\Gamma_\tau(0)\,\mathcal R^{T}]_{I_XI_X}$. The decomposition of $K$ costs $\mathcal O(N^3)$ once per $(h_x,g)$. Since the reference states of Model~I are gapped local ground states, $\Gamma_\tau(0)$ is exponentially banded and is stored with a cutoff of $10^{-14}$ (largest discarded element $1.2\times10^{-16}$ at $N=300$). The implementation agrees with exact diagonalisation of the spin chain ($N=8$) and with dense Gaussian evolution ($N=300$) to better than $10^{-12}$. For Model~II the covariance is assembled per momentum pair and Fourier transformed (Sec.~\ref{sec:longrange_kitaev_protocol}).

\paragraph{Pseudo-R\'enyi entropies.}
The eigenvalues $\pm\nu_k$ of $\Gamma_X(t)$ give $a_k=(1+\nu_k)/2$ and $b_k=(1-\nu_k)/2$, and the pseudo-R\'enyi entropies $S^{(n)}_X$ follow from Eq.~\eqref{eq:fw_gaussian_entropy} with the principal branch of Eq.~\eqref{eq:branch}. By Sec.~\ref{sec:framework}, $\operatorname{Re}S^{(n)}_X$ is symmetric under $1\leftrightarrow2$, and we report real parts only. The mutual and multipartite pseudo-information $I^{(n)}$, $I_3^{(n)}$, $I_4^{(n)}$ are the inclusion--exclusion sums of Eq.~\eqref{eq:fw_In}.

\paragraph{Block geometry: fermionic and spin subsystems.}
In Protocol~I the blocks $A=\{1,\dots,\ell\}$, $B=\{\ell+1,\dots,2\ell\}$ and $C=\{2\ell+1,\dots,3\ell\}$ are consecutive and anchored at the left end of the open chain. The blocks $A$, $AB$, $ABC$ have one entangling cut, $B$, $C$, $BC$ have two, and $A\cup C$ has three. Both references have the same parity, so $\langle\psi_2|O|\psi_1\rangle=0$ for every spin operator $O$ that anticommutes with $P$, and for a contiguous block the spin and fermionic reduced transition operators have the same spectrum. For $A\cup C$ the string $\prod_{k\in B}X_k$ enters spin correlators such as $\langle Z_aZ_c\rangle$, so Eq.~\eqref{eq:Gamma_tau} restricted to the Majorana indices of $A\cup C$ gives the entropy of the fermionic modes in the union, not of the spin subsystem \cite{Fagotti:2010yr}. The spin counterpart would need an extension of the Fagotti--Calabrese construction to transition operators, which we do not pursue; all $I_3^{(n)}$ and $I_4^{(n)}$ in this paper use the fermionic-mode factorisation.


\section{Quench Dynamics and Pseudo-Entropic Information in Non-Local Gaussian Chains}
\label{sec:quench_dynamics}

This section follows the real-time evolution of the pseudo-entropy $S_A$ after a global quench in two non-local free-fermion chains \cite{Fagotti:2008mlc,Calabrese:2011vdk}, together with the mutual pseudo-information $I_2$, the pseudo-conditional entropy $S(A|B)\equiv\operatorname{Re}(S_{AB}-S_B)$, and the tripartite and four-partite pseudo-informations $I_3$, $I_4$ of Eq.~\eqref{eq:fw_In}. Both models are Gaussian, so every quantity follows exactly from the transition covariance of Sec.~\ref{sec:framework}. We ask how the reference state reshapes the dynamics, how the range of the coupling controls the transient and the late-time values, how the R\'enyi index reweights the transition spectrum, and which late-time numbers are finite-ring averages and with what uncertainty. The main calculation is Protocol~II (Sec.~\ref{sec:longrange_kitaev_results}), where the pairing exponent $\alpha$ is varied. Protocol~I (Sec.~\ref{sec:numerical}) is a short complement in which the strength $g$ of a fixed-exponent tail is varied. Both chains are integrable, so sign-changing multipartite signals are properties of Gaussian transition spectra, and we draw no conclusion about chaos or scrambling from them (see the Introduction and Appendix~\ref{appc:archive}).

\subsection{Setup, observables and late-time quantification}
\label{sec:diagnostics}

The two protocols (Table~\ref{tab:protocols}) differ in Hamiltonian, initial state, reference state, boundary conditions and block geometry, so they are separate calculations and absolute entropies are not compared across them. The models are defined in Sec.~\ref{sec:ising_model}.

\begin{table}[tbp]
\centering
\small
\resizebox{\textwidth}{!}{%
\begin{tabular}{@{}p{0.13\textwidth}p{0.38\textwidth}p{0.35\textwidth}@{}}
\toprule
 & \textbf{Protocol II} (main; Sec.~\ref{sec:longrange_kitaev_results}) & \textbf{Protocol I} (Sec.~\ref{sec:numerical}) \\
\midrule
Model & Long-range-pairing Kitaev chain (Model~II), Eq.~\eqref{eq:lrk_ham} & Long-range Ising-type chain (Model~I), Eq.~\eqref{eq:lr_ising}, $\alpha=1$ \\
Initial state(s) & Fully polarised product state & Ground states of the local ($g=0$) chain at $h_{x,1}=-2.1$, $h_{x,2}=-1.9$ \\
Dynamics & $H(h_1=1.5J,\alpha)$ & Both states evolve under $H(h_x=-1.05,g)$ \\
Reference $\phi$ & EE: $|\psi(t)\rangle$; PE: $|\mathrm{GS}_1\rangle$ & The second initial state \\
Geometry & Antiperiodic ring, $N=10^4$ (also $5\times10^3$, $2\times10^4$); consecutive bulk blocks, $\ell=10$ ($20,40$ for $S(A|B)$, $I_3$) & Open chain, $N=10^4$; $A,B,C$ consecutive at the left end, $\ell=10$ \\
Controls & $\alpha\in\{0.5,1.5,3,\infty\}$ & $g\in\{0,0.25,0.5\}$, $n\in\{1,2,3\}$ \\
Time grids & 1500 log-spaced points on $Jt\in[10^{-2},10^{3}]$ (figures); uniform grids in the averaging windows (tables) & log-spaced, $t\in[10^{-2},10^{6}]$ \\
Observables & $S_A$, $S(A|B)$, $I_2$, $I_3$, $I_4$ ($n=1$); quasiparticle and GGE comparison; ground-state comparison & $S_A^{(n)}$, $I_2^{(n)}$, $I_3^{(n)}$ \\
\bottomrule
\end{tabular}}
\caption{The two quench protocols.}
\label{tab:protocols}
\end{table}

\paragraph{Observables and notation.}
The R\'enyi index is $n$ (the momentum of the fermionic chains is $k$). For a set $X$ of fermionic modes let $G_X$ be the restricted pseudo-correlation matrix of the Nambu spinor, unitarily equivalent to $\tfrac12(\mathbb 1+\Gamma_X)$ with $\Gamma_X$ the restriction of $\Gamma_\tau$ taken after composition (Sec.~\ref{subsec:fw_gaussian}). Its eigenvalues are $\{a_k,b_k=1-a_k\}$, and
\begin{equation}
  \begin{gathered}
  S_X=-\tfrac12\operatorname{Tr}\!\big[G_X\operatorname{Log}G_X+(\mathbb 1-G_X)\operatorname{Log}(\mathbb 1-G_X)\big],\\
  S_X^{(n)}=\frac{1}{2(1-n)}\operatorname{Tr}\operatorname{Log}\!\big[G_X^{\,n}+(\mathbb 1-G_X)^{n}\big],
  \end{gathered}
  \label{eq:lrk_entropy}
\end{equation}
with the principal branch of Eq.~\eqref{eq:branch} applied mode by mode (Eq.~\eqref{eq:fw_gaussian_entropy}). We report $\operatorname{Re}S$. Integer-$n$ values ($n=2,3$) are branch independent, whereas the $n=1$ values are the mode-wise ones (Proposition~\ref{prop:spec_mode}). For adjacent blocks of equal size on the translation-invariant ring,
\begin{equation}
  S(A|B)\equiv\operatorname{Re}(S_{AB}-S_B)=\operatorname{Re}(S_{AB}-S_A),\qquad I_2(A\!:\!B)=\operatorname{Re}S_A-S(A|B),
  \label{eq:cond_pe}
\end{equation}
and for $\ell$-site blocks $S(A|B)=\operatorname{Re}[S(2\ell)-S(\ell)]$ is the discrete derivative of the block entropy with respect to $\ln\ell$, up to a factor $\ln2$ per doubling.

Protocol~II uses two references. \emph{EE} denotes $|\phi\rangle=|\psi(t)\rangle$: then $\tau_X=\rho_X$ is a density matrix, and $S$, $I_2$, $I_3$, $I_4$ are the ordinary entanglement quantities of the evolved pure Gaussian state, evaluated on fermionic modes. \emph{PE} denotes $|\phi\rangle=|\mathrm{GS}_1\rangle$, the ground state of the post-quench Hamiltonian. Only PE is a genuine pseudo-entropy, and only for PE are the signs of $I_3$ and $I_4$ unconstrained by SSA or monogamy (Sec.~\ref{subsec:fw_inclusion}). For disjoint unions such as $A\cup C$ the entropies refer to fermionic modes, not spins (Sec.~\ref{subsec:s4_transition}).

\paragraph{Time scales.}
We distinguish early-time local rearrangement, propagation and redistribution of correlations among the blocks, and a late-time regime that on a finite ring ends at the first revival. In the quasiparticle picture the EE block entropy is
\begin{equation}
  S_A(t)\simeq\int_{-\pi}^{\pi}\!\frac{dk}{2\pi}\,H(n_k)\,\min\!\big(2|v_k|t,\ell\big),\qquad v_k=\partial_k\epsilon_k,
  \label{eq:qp}
\end{equation}
where $H(x)=-x\ln x-(1-x)\ln(1-x)$ and $n_k$ is the post-quench occupation. The stationary value is $\ell s_{\rm GGE}=\ell\int\frac{dk}{2\pi}H(n_k)$. At fixed block size the revival time is set by the velocities of the entropy-carrying modes, $t_{\rm rev}\sim N/(2v_{\rm eff})$. The bare maximum of $v_k$ is unreliable when fast modes have small weight $H(n_k)$ (Sec.~\ref{sec:lrk_spectrum}, Table~\ref{tab:vmax}).

\paragraph{Definition of late-time values.}
``Late-time value'' means a \emph{finite-ring average over a stated window}, not a limit $t\to\infty$ and not a plateau. We use two windows ($J=1$),
\begin{equation}
  W_{\rm pre}=[10^{2},10^{3}],\qquad W_{\rm post}=[4\times10^{3},10^{4}] ,
  \label{eq:windows}
\end{equation}
and for each window the linear and logarithmic averages of an observable $X$ on $W=[t_a,t_b]$,
\begin{equation}
  \overline{X}^{\rm lin}=\frac{1}{t_b-t_a}\int_{t_a}^{t_b}\!X\,dt,\qquad
  \overline{X}^{\rm log}=\frac{1}{\ln(t_b/t_a)}\int_{t_a}^{t_b}\!X\,d\ln t .
  \label{eq:averages}
\end{equation}
Averages use the trapezoid rule on a \emph{uniform} grid of step $0.5$ ($\ell=10$) or $1$ ($\ell=20,40$). The log-spaced figure grid is unsuitable, since its spacing at $t=10^3$ ($\simeq7.7$) exceeds the oscillation period $\pi/\epsilon_{\max}\simeq0.6$. Comparing steps $0.1$ and $0.5$ on $[100,200]$ gives a step error below $8\times10^{-5}$ for $\alpha=0.5$ and below $5\times10^{-8}$ otherwise, for $S_A$, $S(A|B)$, $I_3$, $I_4$ and both references.

$W_{\rm pre}$ lies after the transient and before the first revival of the entropy-carrying modes at $N=10^4$ (for $\alpha=3,\infty$, $t_{\rm rev}\simeq2.5\times10^{3}$, Table~\ref{tab:vmax}; for $N=5000$ it is $\simeq1.3\times10^{3}>10^{3}$). $W_{\rm post}$ lies after the estimated revival times of all four exponents and contains repeated revivals for $\alpha=3,\infty$. It is evaluated at $N=10^4$ only and is a finite-$N$ long-time average, reported with that label. At fixed $\ell=10$ the revival is weak in the EE block entropy, which changes by at most $5\times10^{-3}$ over $10^{2}\le t\le3\times10^{4}$ for all four $\alpha$, but it is not weak in the small quantities $I_3$, $I_4$ (Table~\ref{tab:post}).

\paragraph{Error budget.}
Every uncertainty is measured on the quoted combination itself ($I_3$, $I_4$, $S(A|B)$) and not propagated from single entropies, whose finite-size errors are strongly correlated. For an average over $W_{\rm pre}$ we define
\begin{itemize}
  \item $\sigma_t$, the temporal standard deviation of $X$ in the window;
  \item $u_t=\max(\mathrm{sem},\,\delta_{\Delta t},\,\delta_{\rm half})$, the largest of the standard error from ten equal-time blocks, the step error $|\overline X(\Delta t)-\overline X(2\Delta t)|$, and the difference between the averages over the halves $[t_a,\sqrt{t_at_b}]$ and $[\sqrt{t_at_b},t_b]$ (a stationarity indicator);
  \item $\delta_N=\max|\overline X_N-\overline X_{N'}|$ over $N,N'\in\{5\times10^3,10^4,2\times10^4\}$ (all pre-revival in $W_{\rm pre}$ for every $\alpha$ at $\ell\le40$).
\end{itemize}
We quote $\overline X(U)$ with $U=u_t+\delta_N$, an uncertainty estimate and not a confidence interval. An entry is marked n.s.\ (not stationary) if $\delta_{\rm half}$ exceeds $|\overline X|$ for the EE reference, and is replaced by an upper bound $\lesssim U$ if $|\overline X|<U$.

\subsection{Protocol II: long-range Kitaev chain quenched from a product state}
\label{sec:longrange_kitaev_results}

Protocol~II places the blocks in the bulk of a translation-invariant ring, which removes boundary reflections, and varies the pairing exponent $\alpha$ at fixed $h_1=1.5J$.

\subsubsection{Reference states and numerical protocol}
\label{sec:longrange_kitaev_protocol}

We use Model~II of Sec.~\ref{subsec:model2}, Eq.~\eqref{eq:lrk_ham}, on a ring of $N=10^4$ sites with $J=D=1$ and $\alpha\in\{0.5,1.5,3,\infty\}$ (spectrum and group velocities in Sec.~\ref{sec:lrk_spectrum}). The system starts in the fully polarised product state (the $h_0\to\infty$ vacuum) and evolves with $H(h_1=1.5J,\alpha)$; no critical point is crossed, since $\epsilon_k\ge2(h_1-J)=1$. The blocks $A=\{1,\dots,\ell\}$, $B$, $C$, $D$ are consecutive, and their position is immaterial. For a reference $|\phi\rangle$ the transition operator is
\begin{equation}
 \tau(t)=\frac{|\psi(t)\rangle\langle\phi|}{\langle\phi|\psi(t)\rangle},\qquad |\psi(t)\rangle=e^{-iHt}|\psi_0\rangle .
 \label{eq:lrk_transition}
\end{equation}
The two references, EE ($|\phi\rangle=|\psi(t)\rangle$) and PE ($|\phi\rangle=|\mathrm{GS}_1\rangle$), are never mixed in a figure. The reference $|\psi_0\rangle$ gives a rank-one $\tau$ and $S\equiv0$, so it is not used. The overlap per momentum pair satisfies $\min_k|\langle\mathrm{GS}_{1,k}|\psi_{0,k}\rangle|\ge0.71$ for all four $\alpha$, so $\tau$ is regular and there are no Loschmidt zeros. The kernel $d_k=2D\operatorname{Im}\mathrm{Li}_\alpha(e^{ik})$ is evaluated on the antiperiodic momenta $k=2\pi(m+\tfrac12)/N$. An independent evaluation of $\operatorname{Im}\mathrm{Li}_\alpha$ (Jonqui\`ere inversion with Hurwitz zeta functions, closed form at $\alpha=3$) agrees with brute-force sums to $\lesssim10^{-12}$, and the resulting $S_A,I_2,I_3,I_4$ reproduce the production data for all eight (reference, $\alpha$) cases to $2\times10^{-11}$.

Further checks: exact diagonalisation at $N=8$ (agreement $\lesssim10^{-14}$ at most points, isolated differences up to $10^{-4}$ from the logarithm branch), and the $\alpha\to\infty$ limit, where the maximal deviation of $S_A$ over $t$ from the $\alpha=\infty$ curve is $2.6\times10^{-2}$, $3.7\times10^{-4}$, $9\times10^{-8}$ for $\alpha=6,12,24$. The reduction of $I_3,I_4$ to translation-inequivalent subsets used at large $\ell$ agrees with the brute-force 15-subset evaluation to $4\times10^{-15}$. Checks of the statements of Sec.~\ref{sec:framework} for this quench are given in Appendix~\ref{app:sec2_checks}.

\subsubsection{Block pseudo-entropy and mutual pseudo-information}
\label{sec:lrk_entropy_results}

\begin{figure}[tbp]
\centering
\includegraphics[width=0.96\textwidth,keepaspectratio]{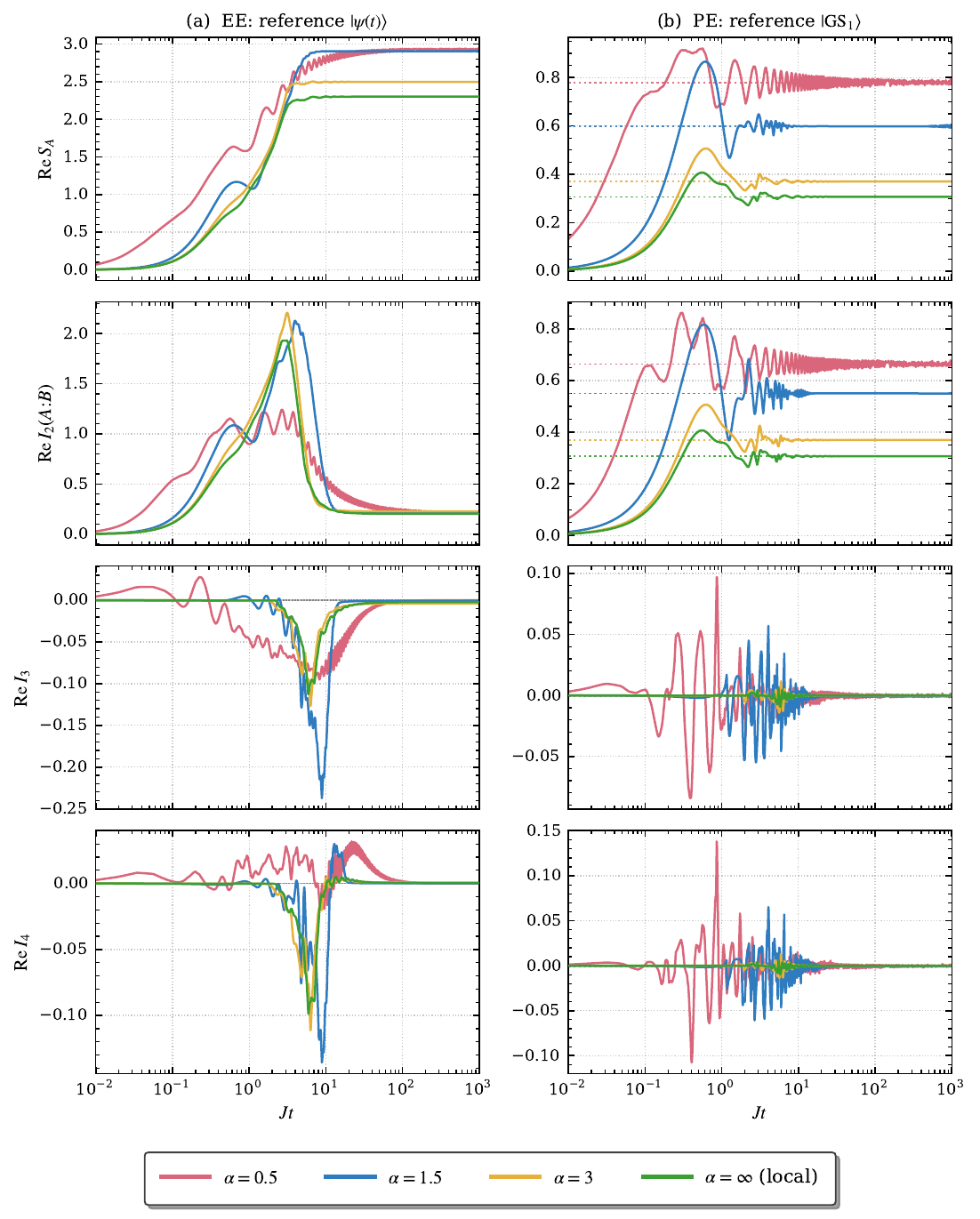}
\caption{Protocol~II, $N=10^4$, $\ell=10$, quench from the polarised product state to $h_1=1.5J$; curves $\alpha=0.5,1.5,3,\infty$. \textbf{(a)} EE reference $|\psi(t)\rangle$ (ordinary entanglement quantities); \textbf{(b)} PE reference $|\mathrm{GS}_1\rangle$. Rows: $\operatorname{Re}S_A$, $\operatorname{Re}I_2(A\!:\!B)$, $\operatorname{Re}I_3(A\!:\!B\!:\!C)$, $\operatorname{Re}I_4(A\!:\!B\!:\!C\!:\!D)$ for adjacent bulk blocks. Dotted horizontal lines in (b): the exact ground-state values of $\mathrm{GS}_1$ (same colour), Table~\ref{tab:sa} and Sec.~\ref{sec:lrk_late}.}
\label{fig:lrk_main}
\end{figure}

The reference changes both the amplitude and the time dependence of $S_A$ (Fig.~\ref{fig:lrk_main}, first row; Table~\ref{tab:sa}). For EE, $\operatorname{Re}S_A$ grows to a stationary value ($2.93$, $2.91$, $2.50$, $2.30$ for $\alpha=0.5,1.5,3,\infty$) with oscillations most visible at small $\alpha$. For PE the transient is oscillatory and non-monotonic, and the late-time values are much smaller ($0.780$, $0.598$, $0.370$, $0.307$). The late-time $S_A$ decreases strictly with $\alpha$ for both references. For EE, $I_2$ has a dominant peak at $Jt\sim3$, when correlated pairs are shared between adjacent blocks, and its late-time value is \emph{not} monotonic in $\alpha$ ($0.213$, $0.222$, $0.227$, $0.203$), whereas for PE it is ($0.664$, $0.550$, $0.370$, $0.307$). The ordering in $\alpha$ of $S_A$ (both references) and of the PE $I_2$ persists for $h_1\in\{1.25,1.5,2,3\}$, with one exception: the EE $S_A$ at $h_1=1.25$ is larger at $\alpha=1.5$ than at $\alpha=0.5$ ($3.41$ versus $3.25$). Because $\tau_X$ is not positive for PE, the $I_2$ built from it is not constrained by subadditivity, and its oscillations are interference effects of free fermions.

\begin{table}[tbp]
\centering
\small
\resizebox{\textwidth}{!}{%
\begin{tabular}{@{}llcccc@{}}
\toprule
 & & $\alpha=0.5$ & $\alpha=1.5$ & $\alpha=3$ & $\alpha=\infty$ \\
\midrule
$\overline{\operatorname{Re}S_A}$ & EE & $2.9293(59)$ & $2.90552(30)$ & $2.49780118(7)$ & $2.30193246(49)$ \\
$\overline{\operatorname{Re}S_A}$ & PE & $0.77976(24)$ & $0.5984630(42)$ & $0.37024836(20)$ & $0.30696598(19)$ \\
$\overline{\operatorname{Re}S_A}$ & GS$_1$ & $0.7797$ & $0.5985$ & $0.3702$ & $0.3070$ \\
\addlinespace
$\overline{\operatorname{Re}I_2}$ & EE & $0.213(12)$ & $0.22193(77)$ & $0.2269948(58)$ & $0.202693(15)$ \\
$\overline{\operatorname{Re}I_2}$ & PE & $0.66412(27)$ & $0.5503472(29)$ & $0.36986140(8)$ & $0.30694938(16)$ \\
$\overline{\operatorname{Re}I_2}$ & GS$_1$ & $0.6640$ & $0.5503$ & $0.3699$ & $0.3069$ \\
\bottomrule
\end{tabular}}
\caption{Late-time (finite-ring, pre-revival) linear averages over $W_{\rm pre}=[10^2,10^3]\,J^{-1}$, $\ell=10$, $N=10^4$, quoted as $\overline X(U)$, $U=u_t+\delta_N$ (Sec.~\ref{sec:diagnostics}); the GS$_1$ rows are the exact ground-state values of the post-quench ground state (Sec.~\ref{sec:lrk_late}).}
\label{tab:sa}
\end{table}

\paragraph{Finite-size sensitivity.}
Pointwise in time, the maximal deviations between $N=5000$ and $N=10^4$ over $t\le10^3$ are $1.3\times10^{-2}$ ($\alpha=0.5$) and $1.7\times10^{-2}$ ($\alpha=1.5$) for $S_A$, and $1.4\times10^{-2}$, $9.7\times10^{-3}$ for $I_2$ (PE reference); inside $W_{\rm pre}$ they reach $3\times10^{-2}$ ($\alpha=0.5$, PE $I_2$) and $2.3\times10^{-2}$ ($\alpha=1.5$, PE $S_A$). For $\alpha=3,\infty$ they are below $10^{-12}$. Pointwise values for $\alpha<2$ therefore carry a finite-size uncertainty of $(1$ to $3)\times10^{-2}$, which comes from fast, low-weight modes (Sec.~\ref{sec:lrk_spectrum}) whose return times depend on $N$. These deviations are isolated spikes. The \emph{window average} of the PE $S_A$ shifts by only $1.0\times10^{-4}$ ($\alpha=0.5$) and $2.8\times10^{-6}$ ($\alpha=1.5$), and that of the PE $S(A|B)$ by $1.1\times10^{-4}$ and $1.6\times10^{-6}$ (Table~\ref{tab:err}). For EE the average shifts are larger ($1.2\times10^{-3}$ for $S_A$ at $\alpha=0.5$, $2.5\times10^{-4}$ at $\alpha=1.5$). Late-time averages are therefore quoted without the $10^{-2}$ uncertainty that applies to pointwise values.

\subsubsection{Late-time pseudo-entropy as a ground-state quantity}
\label{sec:lrk_late}

The late-time PE values have a simple origin. In the post-quench Bogoliubov basis the polarised state is
\begin{equation}
 |\psi(t)\rangle\propto\prod_{k>0}\Big(u_k+v_k\,e^{-2i\epsilon_kt}\,\gamma_k^\dagger\gamma_{-k}^\dagger\Big)|\mathrm{GS}_1\rangle ,
\end{equation}
where the $\gamma_k$ are the Bogoliubov quasiparticles of $H(h_1,\alpha)$ annihilating $|\mathrm{GS}_1\rangle$. Then $\langle\mathrm{GS}_1|\psi(t)\rangle=\prod_ku_k$, and since $\langle\mathrm{GS}_1|\gamma_k^\dagger=0$ the only non-vanishing weak values are
\begin{equation}
 \langle\gamma_{-k}\gamma_k\rangle_\tau=\frac{v_k}{u_k}\,e^{-2i\epsilon_kt},\qquad
 \langle\gamma_k^\dagger\gamma_k\rangle_\tau=\langle\gamma_k^\dagger\gamma_{-k}^\dagger\rangle_\tau=0 .
\end{equation}
Hence $\Gamma_\tau(t)=\Gamma_{\mathrm{GS}_1}+\Gamma^{\rm osc}(t)$, whose real-space entries are Fourier integrals $\int\frac{dk}{2\pi}\,e^{ikr}F(k)\,e^{-2i\epsilon_kt}$ with bounded $F$. These vanish for $t\to\infty$ at fixed $r$ by the Riemann--Lebesgue lemma. For a block of fixed size, in the limit $N\to\infty$ followed by $t\to\infty$,
\begin{equation}
 \begin{gathered}
 \tau_X(t)\;\longrightarrow\;\rho_X^{\mathrm{GS}_1},\qquad
 S_X^{(n)}\to S^{(n)}_{\rm EE}(\mathrm{GS}_1;X),\\
 S(A|B),\,I_m\;\to\;S(A|B),\,I_m\big|_{\mathrm{GS}_1}.
 \end{gathered}
 \label{eq:late_gs}
\end{equation}
This is a dephasing argument, not a theorem. We do not derive the rate, which is a power of $t$ for analytic dispersions and may be slower for $\alpha<2$, where $\epsilon_k$ is non-analytic at $k=0$. On a finite ring, Eq.~\eqref{eq:late_gs} can hold only before the revival. The right-hand sides are ordinary entanglement quantities of the Gaussian ground state and can be computed exactly and independently ($N=5\times10^3$ to $4\times10^4$, $\ell=5$ to $80$); comparing them with the dynamics is the numerical test of Eq.~\eqref{eq:late_gs}.

\paragraph{Test of Eq.~\eqref{eq:late_gs}.}
For $\ell=10$ the PE window averages agree with the ground-state values (Tables~\ref{tab:sa} and~\ref{tab:late}): $S_A$ to within $2.4\times10^{-4}$ ($\alpha=0.5$) and $\le5\times10^{-6}$ for $\alpha\ge1.5$, $I_2$ likewise, $S(A|B)$ (Table~\ref{tab:cond}) within the quoted uncertainty for every $\alpha$ at $\ell=10,20$ (and at $\ell=40$ for $\alpha=0.5,1.5$), and $I_3$, $I_4$ within $U$ in every case, for example $\overline{\operatorname{Re}I_3}=-7.773(35)\times10^{-4}$ against $-7.773\times10^{-4}$ at $\alpha=1.5$. The late-time PE $S_A$ ($0.780$, $0.598$, $0.370$, $0.307$) is thus the ground-state block entropy of $H(h_1,\alpha)$ at $\ell=10$, and it coincides with the late-time one-sided entropies of the TFD evolution at $\beta J\ge5$ (Sec.~\ref{sec:tfd_kitaev}), where the state is the ground state. The ground-state values are $N$-independent to $\lesssim10^{-5}$ at $\ell\le10$ and $\lesssim2\times10^{-4}$ at $\ell\le80$. In the post-revival window the statement fails for the small quantities, as it must on a finite ring: the PE $I_3$ at $\alpha=\infty$ is $-3.4(16)\times10^{-6}$ in $W_{\rm post}$ against $-8\times10^{-8}$ in $W_{\rm pre}$ and in the ground state (Table~\ref{tab:post}).

The late-time PE therefore carries no information about the quench. It measures the structure of the ground state, and the content of the PE dynamics lies in the transient, whose time scale is set by the phases $e^{-2i\epsilon_kt}$. The natural late-time diagnostic is $S(A|B)$, Eq.~\eqref{eq:cond_pe}, which isolates the block-size dependence of the ground-state entropy.

\begin{table}[tbp]
\centering
\small
\begin{tabular}{@{}llccc@{}}
\toprule
 & & $\ell=10$ & $\ell=20$ & $\ell=40$ \\
\midrule
$\alpha=0.5$ & PE, $W_{\rm pre}$ & $0.11565(16)$ & $0.11550(54)$ & $0.11532(84)$ \\
 & GS$_1$ & $0.1156$ & $0.1155$ & $0.1155$ \\
\addlinespace
$\alpha=1.5$ & PE, $W_{\rm pre}$ & $0.0481158(65)$ & $0.032276(43)$ & $0.019685(54)$ \\
 & GS$_1$ & $0.04812$ & $0.03228$ & $0.01968$ \\
\addlinespace
$\alpha=3$ & PE, $W_{\rm pre}$ & $3.8696(12)\times10^{-4}$ & $7.32(67)\times10^{-6}$ & $\lesssim1\times10^{-6}$ \\
 & GS$_1$ & $3.869\times10^{-4}$ & $7.121\times10^{-6}$ & $2.266\times10^{-7}$ \\
\addlinespace
$\alpha=\infty$ & PE, $W_{\rm pre}$ & $1.6594(30)\times10^{-5}$ & $\lesssim5\times10^{-8}$ & $\lesssim2\times10^{-7}$ \\
 & GS$_1$ & $1.658\times10^{-5}$ & $3.549\times10^{-9}$ & $-7.697\times10^{-13}$ \\
\bottomrule
\end{tabular}
\caption{Pseudo-conditional entropy $S(A|B)=\operatorname{Re}(S_{AB}-S_B)$ for the PE reference: late-time linear average over $W_{\rm pre}$ ($N=10^4$, quoted as $\overline X(U)$, or as an upper bound $\lesssim U$ when $|\overline X|<U$) and exact ground-state value of $\mathrm{GS}_1$ ($N=10^4$).}
\label{tab:cond}
\end{table}

\paragraph{Pseudo-conditional entropy and block-size dependence.}
Table~\ref{tab:cond} gives the late-time $S(A|B)$ for $\ell=10,20,40$. For $\alpha=3,\infty$ it is an area-law residual, exponentially small in $\ell$ (the late-time $S_A$ is saturated and $I_2\simeq S_A$). At $\ell=20,40$ the dynamical averages are noise-limited and consistent with the ground-state values $7.1\times10^{-6}$, $2.3\times10^{-7}$ ($\alpha=3$) and $3.5\times10^{-9}$, $<10^{-10}$ ($\alpha=\infty$). For $\alpha=0.5$ and $1.5$ the late-time values are non-zero, and the ground-state scan in $\ell$ (Table~\ref{tab:gsscan}) separates two behaviours.
For $\alpha=1.5$, $S(A|B)$ decreases with $\ell$ (successive ratios $0.74$, $0.67$, $0.61$, $0.57$ for $\ell=5\to10\to20\to40\to80$), so the ground-state entropy saturates, with an approach to the area law that is algebraic and not exponential. This is a numerical observation, consistent with the mixed exponential and algebraic correlations known for gapped long-range Kitaev chains \cite{Vodola:2014cgw}. For $\alpha=0.5$, $S(A|B)$ stays at $0.1155$ for $\ell\ge20$, so the ground-state block entropy grows as $S_A(\ell)\simeq0.1666\,\ln\ell+\mathrm{const}$ over $\ell=20$ to $80$. Logarithmic growth with a non-universal coefficient is established for strongly long-range pairing \cite{Ares:2018}; our slope is $1/6$ to $2\times10^{-4}$ and we make no claim that it is universal. The non-locality of the pairing thus appears in the late-time PE data as a failure of block-size saturation whose strength is set by $\alpha$, and in the transient as the oscillation pattern of Fig.~\ref{fig:lrk_main}(b).

\begin{table}[tbp]
\centering
\small
\resizebox{\textwidth}{!}{%
\begin{tabular}{@{}lccccc@{}}
\toprule
 & $\ell=5$ & $\ell=10$ & $\ell=20$ & $\ell=40$ & $\ell=80$ \\
\midrule
$\alpha=0.5$ & $0.1164$ & $0.1156$ & $0.1155$ & $0.1155$ & $0.1155$ \\
$\alpha=1.5$ & $0.06545$ & $0.04812$ & $0.03227$ & $0.01968$ & $0.01115$ \\
$\alpha=3$ & $5.79\times10^{-3}$ & $3.87\times10^{-4}$ & $7.12\times10^{-6}$ & $2.27\times10^{-7}$ & $1.45\times10^{-8}$ \\
$\alpha=\infty$ & $1.33\times10^{-3}$ & $1.66\times10^{-5}$ & $3.55\times10^{-9}$ & $<10^{-10}$ & $<10^{-10}$ \\
\bottomrule
\end{tabular}}
\caption{Exact ground-state $S(A|B)=S(2\ell)-S(\ell)$ of $\mathrm{GS}_1$ versus block size, $N=4\times10^4$ (values at $N=10^4$ differ by $<5\times10^{-5}$ for $\ell\le40$ and by $2\times10^{-4}$ at $\ell=80$, $\alpha=0.5$).}
\label{tab:gsscan}
\end{table}

\subsubsection{Tripartite and four-partite pseudo-information}
\label{sec:lrk_multi_results}

Figure~\ref{fig:lrk_main} (third and fourth rows) shows $I_3$ and $I_4$. For EE, $I_3$ has a deep negative transient (minimum $-0.24$ for $\alpha=1.5$, and $-0.13$, $-0.11$, $-0.095$ for $\alpha=3,\infty,0.5$), and $I_4$ a negative transient of similar shape (minimum $-0.14$ for $\alpha=1.5$). For PE both quantities oscillate with changing sign between about $-0.11$ and $+0.14$ (largest for $\alpha=0.5$) and decay at late times to the ground-state values. The sign changes of the PE $I_3$ are not an artefact of the principal branch: $\operatorname{Re}I_3^{(2)}$ and $\operatorname{Re}I_3^{(3)}$, which are branch independent, also change sign for all four $\alpha$ (Table~\ref{tab:specmode}(b)).

\begin{table}[tbp]
\centering
\small
\resizebox{\textwidth}{!}{%
\begin{tabular}{@{}llcccc@{}}
\toprule
 & & $\alpha=0.5$ & $\alpha=1.5$ & $\alpha=3$ & $\alpha=\infty$ \\
\midrule
$\overline{\operatorname{Re}I_3}$ & EE & n.s. & $-7.09(45)\times10^{-4}$ & $-3.8932(49)\times10^{-3}$ & $-2.190(13)\times10^{-3}$ \\
$\overline{\operatorname{Re}I_3}$ & PE & $-3.0(14)\times10^{-4}$ & $-7.773(35)\times10^{-4}$ & $-1.514(23)\times10^{-5}$ & $-8.4(13)\times10^{-8}$ \\
$\overline{\operatorname{Re}I_3}$ & GS$_1$ & $-2.131\times10^{-4}$ & $-7.773\times10^{-4}$ & $-1.52\times10^{-5}$ & $-8.025\times10^{-8}$ \\
\addlinespace
$\overline{\operatorname{Re}I_4}$ & EE & n.s. & $1.74(17)\times10^{-4}$ & $7.820(36)\times10^{-4}$ & $3.966(92)\times10^{-4}$ \\
$\overline{\operatorname{Re}I_4}$ & PE & $-2.9(25)\times10^{-4}$ & $-7.47(15)\times10^{-4}$ & $-1.4588(76)\times10^{-5}$ & $-8.15(65)\times10^{-8}$ \\
$\overline{\operatorname{Re}I_4}$ & GS$_1$ & $-1.241\times10^{-4}$ & $-7.465\times10^{-4}$ & $-1.455\times10^{-5}$ & $-7.947\times10^{-8}$ \\
\bottomrule
\end{tabular}}
\caption{Late-time (finite-ring, pre-revival) linear averages $\overline{\operatorname{Re}I_m}^{\rm lin}$ over $W_{\rm pre}$, $\ell=10$, $N=10^4$, for EE and PE, quoted as $\overline X(U)$, $U=u_t+\delta_N$; n.s.\ = not stationary in $W_{\rm pre}$ (drift between the two halves exceeds the value; the EE $I_3$ at $\alpha=0.5$ is still relaxing from $-6\times10^{-4}$ at $t\simeq100$ to $+8\times10^{-5}$ at $t\simeq10^{3}$). GS$_1$: exact ground-state value.}
\label{tab:late}
\end{table}

\begin{table}[tbp]
\centering
\small
\resizebox{\textwidth}{!}{%
\begin{tabular}{@{}lllcccc@{}}
\toprule
 & & & $\alpha=0.5$ & $\alpha=1.5$ & $\alpha=3$ & $\alpha=\infty$ \\
\midrule
$I_3$ & EE & $u_t$ & $2.42\times10^{-4}$ & $8.14\times10^{-6}$ & $4.93\times10^{-6}$ & $1.31\times10^{-5}$ \\
 & & $\delta_N^{5\text{k}\to10\text{k}}$ & $7.37\times10^{-5}$ & $3\times10^{-5}$ & $1.05\times10^{-13}$ & $3.38\times10^{-15}$ \\
 & & $\delta_N^{10\text{k}\to20\text{k}}$ & $2.56\times10^{-5}$ & $7.36\times10^{-6}$ & $7.44\times10^{-15}$ & $5.85\times10^{-16}$ \\
 & & $\sigma_t$ & $1.76\times10^{-4}$ & $5.34\times10^{-5}$ & $3.71\times10^{-6}$ & $9.82\times10^{-6}$ \\
\addlinespace
$I_3$ & PE & $u_t$ & $8.22\times10^{-5}$ & $2.08\times10^{-7}$ & $2.31\times10^{-7}$ & $1.29\times10^{-8}$ \\
 & & $\delta_N^{5\text{k}\to10\text{k}}$ & $5.88\times10^{-5}$ & $3.31\times10^{-6}$ & $9.94\times10^{-15}$ & $2.77\times10^{-15}$ \\
 & & $\delta_N^{10\text{k}\to20\text{k}}$ & $8.16\times10^{-7}$ & $3.5\times10^{-9}$ & $4.29\times10^{-15}$ & $5.57\times10^{-16}$ \\
 & & $\sigma_t$ & $6.58\times10^{-4}$ & $2.55\times10^{-5}$ & $9.87\times10^{-7}$ & $2.03\times10^{-7}$ \\
\addlinespace
$I_4$ & EE & $u_t$ & $3.07\times10^{-4}$ & $4.15\times10^{-6}$ & $3.56\times10^{-6}$ & $9.21\times10^{-6}$ \\
 & & $\delta_N^{5\text{k}\to10\text{k}}$ & $2.32\times10^{-7}$ & $8.83\times10^{-6}$ & $8.09\times10^{-14}$ & $6.93\times10^{-15}$ \\
 & & $\delta_N^{10\text{k}\to20\text{k}}$ & $2.48\times10^{-8}$ & $3.98\times10^{-6}$ & $3.5\times10^{-15}$ & $2.21\times10^{-15}$ \\
 & & $\sigma_t$ & $2.16\times10^{-4}$ & $1.28\times10^{-5}$ & $2.45\times10^{-6}$ & $6.37\times10^{-6}$ \\
\addlinespace
$I_4$ & PE & $u_t$ & $1.85\times10^{-4}$ & $3.25\times10^{-7}$ & $7.63\times10^{-8}$ & $6.53\times10^{-9}$ \\
 & & $\delta_N^{5\text{k}\to10\text{k}}$ & $5.71\times10^{-5}$ & $1.42\times10^{-5}$ & $1.23\times10^{-14}$ & $1.11\times10^{-14}$ \\
 & & $\delta_N^{10\text{k}\to20\text{k}}$ & $4.54\times10^{-6}$ & $4.96\times10^{-8}$ & $3.97\times10^{-15}$ & $1.86\times10^{-16}$ \\
 & & $\sigma_t$ & $6.82\times10^{-4}$ & $2.66\times10^{-5}$ & $7.38\times10^{-7}$ & $2.02\times10^{-7}$ \\
\addlinespace
$S(A|B)$ & PE & $u_t$ & $4.36\times10^{-5}$ & $2.43\times10^{-6}$ & $1.16\times10^{-7}$ & $3.02\times10^{-8}$ \\
 & & $\delta_N^{5\text{k}\to10\text{k}}$ & $1.12\times10^{-4}$ & $4.05\times10^{-6}$ & $9.73\times10^{-14}$ & $1.24\times10^{-15}$ \\
 & & $\delta_N^{10\text{k}\to20\text{k}}$ & $2.59\times10^{-5}$ & $9.39\times10^{-7}$ & $8.24\times10^{-15}$ & $1.55\times10^{-15}$ \\
 & & $\sigma_t$ & $1.19\times10^{-3}$ & $2.03\times10^{-3}$ & $8.67\times10^{-6}$ & $1.25\times10^{-6}$ \\
\bottomrule
\end{tabular}}
\caption{Error budget of the late-time averages of Table~\ref{tab:late} and of $S(A|B)$ (Table~\ref{tab:cond}), $\ell=10$, $W_{\rm pre}$, $N=10^4$: temporal uncertainty $u_t$, finite-size shifts $\delta_N$ between $N=5\times10^3$ and $10^4$ and between $10^4$ and $2\times10^4$, and temporal standard deviation $\sigma_t$. All are measured on the combination itself. The $\delta_N$ for $\alpha=3,\infty$ are at round-off level.}
\label{tab:err}
\end{table}

\paragraph{Direct errors and convergence in $N$.}
For $\alpha=3,\infty$ the finite-size shift of $I_3$, $I_4$ and $S(A|B)$ is at round-off ($\lesssim10^{-13}$, Table~\ref{tab:err}), because all sizes are pre-revival and the tails are summable, so the uncertainty is purely temporal ($u_t\lesssim5\times10^{-6}$ for EE, $\lesssim2\times10^{-7}$ for PE). For $\alpha=1.5$ the shifts decrease with $N$ (for example $3\times10^{-5}\to7\times10^{-6}$ for EE $I_3$ and $3.3\times10^{-6}\to3.5\times10^{-9}$ for PE $I_3$) and stay below $5\%$ of the value. For $\alpha=0.5$ the late-time $I_3$, $I_4$ are of order $10^{-4}$, comparable to $\sigma_t\sim(2$ to $7)\times10^{-4}$: the EE values are not stationary and their sign is undetermined, while the PE values, $-3.0(14)\times10^{-4}$ and $-2.9(25)\times10^{-4}$, are consistent with the ground-state values ($-2.13\times10^{-4}$, $-1.24\times10^{-4}$). Over $W_{\rm post}$ the means shift by $\lesssim5\%$ for the EE $I_3$ at $\alpha=1.5,3,\infty$, but by a factor $2$ and $\sim40$ for the PE $I_3$, $I_4$ at $\alpha=3,\infty$ (Table~\ref{tab:post}). This is the finite-ring revival acting on quantities that are exponentially small in the ground state.

\paragraph{Block-size dependence.}
Table~\ref{tab:ell} gives $I_3$ at $\ell=10,20,40$. For PE the values are those of the ground state: at $\alpha=1.5$ they decrease slowly in magnitude ($-7.77$, $-7.34$, $-5.7\times10^{-4}$), and for $\alpha=3,\infty$ they fall below the noise floor at $\ell\ge20$, as expected for an area-law ground state. For EE, the stationary $I_3$ shrinks with $\ell$ at $\alpha=3,\infty$ ($-3.89\times10^{-3}\to-1.51\times10^{-3}$ and $-2.19\times10^{-3}\to-7.5\times10^{-4}$ for $\ell=10\to20$; n.s.\ at $\ell=40$) and grows in magnitude at $\alpha=1.5$ ($-7.1\times10^{-4}$, $-2.10\times10^{-3}$, $-3.0\times10^{-3}$, with the $\ell=40$ finite-size shift $-3.32$, $-3.04$, $-2.92\times10^{-3}$ for $N=5\times10^3,10^4,2\times10^4$ included in $U$). For EE at $\alpha=0.5$ no stationary value is reached in $W_{\rm pre}$ at any $\ell$: $I_3$ relaxes monotonically towards zero from below, with a relaxation time that grows with $\ell$ (at $\ell=40$ the successive sub-window averages go from $-9.4\times10^{-2}$ to $-5.5\times10^{-3}$). The apparent growth with $\ell$ there is a relaxation-time effect and not a stationary volume-like term. This is the ordinary tripartite information of a Gaussian pure state, not a pseudo-entropy quantity.

\begin{table}[tbp]
\centering
\small
\resizebox{\textwidth}{!}{%
\begin{tabular}{@{}llccc@{}}
\toprule
 & & $\ell=10$ & $\ell=20$ & $\ell=40$ \\
\midrule
$\alpha=0.5$ & EE & n.s. & n.s. & n.s. \\
 & PE & $-3.0(14)\times10^{-4}$ & $\lesssim5\times10^{-4}$ & $\lesssim8\times10^{-4}$ \\
 & GS$_1$ & $-2.131\times10^{-4}$ & $-3.11\times10^{-5}$ & $5.184\times10^{-6}$ \\
\addlinespace
$\alpha=1.5$ & EE & $-7.09(45)\times10^{-4}$ & $-2.10(10)\times10^{-3}$ & $-3.04(44)\times10^{-3}$ \\
 & PE & $-7.773(35)\times10^{-4}$ & $-7.34(37)\times10^{-4}$ & $-5.70(57)\times10^{-4}$ \\
 & GS$_1$ & $-7.773\times10^{-4}$ & $-7.34\times10^{-4}$ & $-5.9\times10^{-4}$ \\
\addlinespace
$\alpha=3$ & EE & $-3.8932(49)\times10^{-3}$ & $-1.505(70)\times10^{-3}$ & n.s. \\
 & PE & $-1.514(23)\times10^{-5}$ & $-3.77(98)\times10^{-7}$ & $\lesssim2\times10^{-6}$ \\
 & GS$_1$ & $-1.52\times10^{-5}$ & $-4.215\times10^{-7}$ & $-1.755\times10^{-8}$ \\
\addlinespace
$\alpha=\infty$ & EE & $-2.190(13)\times10^{-3}$ & $-7.5(18)\times10^{-4}$ & n.s. \\
 & PE & $-8.4(13)\times10^{-8}$ & $\lesssim1\times10^{-7}$ & $\lesssim5\times10^{-7}$ \\
 & GS$_1$ & $-8.025\times10^{-8}$ & $5.488\times10^{-13}$ & $-4.252\times10^{-13}$ \\
\bottomrule
\end{tabular}}
\caption{Late-time $\overline{\operatorname{Re}I_3}^{\rm lin}$ versus block size over $W_{\rm pre}$, $N=10^4$, quoted as in Table~\ref{tab:late} (n.s.: not stationary; $\lesssim U$: noise-limited). GS$_1$: exact ground-state value. For disjoint unions the quantities refer to fermionic modes.}
\label{tab:ell}
\end{table}

\begin{table}[tbp]
\centering
\small
\resizebox{\textwidth}{!}{%
\begin{tabular}{@{}lllcccc@{}}
\toprule
 & & & $\alpha=0.5$ & $\alpha=1.5$ & $\alpha=3$ & $\alpha=\infty$ \\
\midrule
EE, $S_A$ & $W_{\rm pre}$ & lin & $2.9293(45)$ & $2.905521(30)$ & $2.49780118(7)$ & $2.30193246(49)$ \\
 & $W_{\rm pre}$ & log & $2.93$ & $2.91$ & $2.50$ & $2.30$ \\
 & $W_{\rm post}$ & lin & $2.93119(19)$ & $2.9035(10)$ & $2.49620(31)$ & $2.30044(27)$ \\
 & $W_{\rm post}$ & log & $2.93$ & $2.90$ & $2.50$ & $2.30$ \\
\addlinespace
EE, $I_3$ & $W_{\rm pre}$ & lin & $0.2(24)\times10^{-4}$ & $-7.094(81)\times10^{-4}$ & $-3.8932(49)\times10^{-3}$ & $-2.190(13)\times10^{-3}$ \\
 & $W_{\rm pre}$ & log & $-8.16\times10^{-5}$ & $-7.06\times10^{-4}$ & $-3.9\times10^{-3}$ & $-2.2\times10^{-3}$ \\
 & $W_{\rm post}$ & lin & $6.6(23)\times10^{-5}$ & $-6.79(88)\times10^{-4}$ & $-3.856(13)\times10^{-3}$ & $-2.163(11)\times10^{-3}$ \\
 & $W_{\rm post}$ & log & $6.77\times10^{-5}$ & $-6.76\times10^{-4}$ & $-3.86\times10^{-3}$ & $-2.16\times10^{-3}$ \\
\addlinespace
EE, $I_4$ & $W_{\rm pre}$ & lin & $1.0(31)\times10^{-4}$ & $1.742(42)\times10^{-4}$ & $7.820(36)\times10^{-4}$ & $3.966(92)\times10^{-4}$ \\
 & $W_{\rm pre}$ & log & $2.25\times10^{-4}$ & $1.73\times10^{-4}$ & $7.84\times10^{-4}$ & $4.01\times10^{-4}$ \\
 & $W_{\rm post}$ & lin & $5.0(21)\times10^{-6}$ & $1.74(14)\times10^{-4}$ & $7.801(37)\times10^{-4}$ & $4.04(10)\times10^{-4}$ \\
 & $W_{\rm post}$ & log & $5.04\times10^{-6}$ & $1.75\times10^{-4}$ & $7.81\times10^{-4}$ & $4.05\times10^{-4}$ \\
\addlinespace
PE, $S_A$ & $W_{\rm pre}$ & lin & $0.77976(11)$ & $0.5984630(23)$ & $0.37024836(20)$ & $0.30696598(19)$ \\
 & $W_{\rm pre}$ & log & $0.780$ & $0.598$ & $0.370$ & $0.307$ \\
 & $W_{\rm post}$ & lin & $0.77965(13)$ & $0.5984683(81)$ & $0.370254(56)$ & $0.3069681(37)$ \\
 & $W_{\rm post}$ & log & $0.780$ & $0.598$ & $0.370$ & $0.307$ \\
\addlinespace
PE, $S(A|B)$ & $W_{\rm pre}$ & lin & $0.115646(44)$ & $0.0481158(24)$ & $3.8696(12)\times10^{-4}$ & $1.6594(30)\times10^{-5}$ \\
 & $W_{\rm pre}$ & log & $0.116$ & $0.0481$ & $3.87\times10^{-4}$ & $1.66\times10^{-5}$ \\
 & $W_{\rm post}$ & lin & $0.115641(22)$ & $0.0481255(53)$ & $3.8825(82)\times10^{-4}$ & $1.681(49)\times10^{-5}$ \\
 & $W_{\rm post}$ & log & $0.116$ & $0.0481$ & $3.88\times10^{-4}$ & $1.68\times10^{-5}$ \\
\addlinespace
PE, $I_3$ & $W_{\rm pre}$ & lin & $-2.98(82)\times10^{-4}$ & $-7.7733(21)\times10^{-4}$ & $-1.514(23)\times10^{-5}$ & $-8.4(13)\times10^{-8}$ \\
 & $W_{\rm pre}$ & log & $-3.27\times10^{-4}$ & $-7.77\times10^{-4}$ & $-1.51\times10^{-5}$ & $-9.19\times10^{-8}$ \\
 & $W_{\rm post}$ & lin & $-2.172(81)\times10^{-4}$ & $-8.01(47)\times10^{-4}$ & $-3.07(36)\times10^{-5}$ & $-3.4(16)\times10^{-6}$ \\
 & $W_{\rm post}$ & log & $-2.17\times10^{-4}$ & $-8.04\times10^{-4}$ & $-3.06\times10^{-5}$ & $-3.57\times10^{-6}$ \\
\addlinespace
PE, $I_4$ & $W_{\rm pre}$ & lin & $-2.9(19)\times10^{-4}$ & $-7.4652(32)\times10^{-4}$ & $-1.4588(76)\times10^{-5}$ & $-8.15(65)\times10^{-8}$ \\
 & $W_{\rm pre}$ & log & $-3.51\times10^{-4}$ & $-7.46\times10^{-4}$ & $-1.46\times10^{-5}$ & $-8.64\times10^{-8}$ \\
 & $W_{\rm post}$ & lin & $-1.27(11)\times10^{-4}$ & $-7.81(58)\times10^{-4}$ & $-3.07(34)\times10^{-5}$ & $-4.1(23)\times10^{-6}$ \\
 & $W_{\rm post}$ & log & $-1.27\times10^{-4}$ & $-7.84\times10^{-4}$ & $-3.06\times10^{-5}$ & $-4.35\times10^{-6}$ \\
\bottomrule
\end{tabular}}
\caption{Pre- and post-revival windows, $\ell=10$, $N=10^4$: linear (lin) and logarithmic (log) averages over $W_{\rm pre}=[10^2,10^3]$ and $W_{\rm post}=[4\times10^3,10^4]$, in units $J^{-1}$. The lin entries carry the temporal uncertainty $u_t$ only (no $N$ comparison is available for $W_{\rm post}$).}
\label{tab:post}
\end{table}

\subsubsection{Quasiparticle and GGE comparison}
\label{sec:lrk_quasiparticle}

\begin{figure}[tbp]
\centering
\includegraphics[width=0.96\textwidth,keepaspectratio]{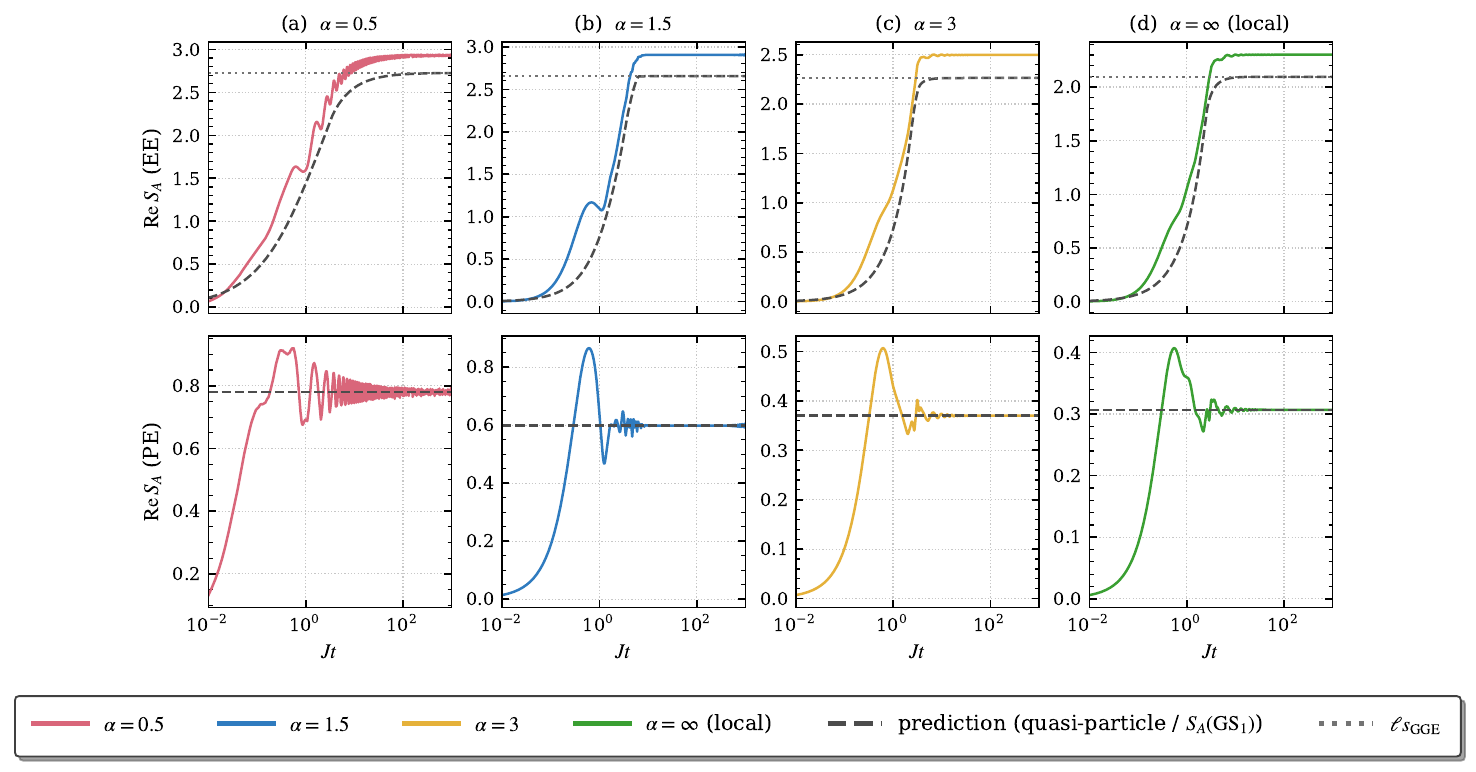}
\caption{$N=10^4$, $\ell=10$. \textbf{Top:} EE block entropy, exact Gaussian result (solid), quasiparticle prediction of Eq.~\eqref{eq:qp} (dashed) and GGE value $\ell s_{\rm GGE}$ (dotted). \textbf{Bottom:} PE block entropy (solid) and its prediction, the ground-state block entropy $S_A(\mathrm{GS}_1)$ (dashed), Eq.~\eqref{eq:late_gs}. Columns (a) to (d): $\alpha=0.5,1.5,3,\infty$.}
\label{fig:lrk_qp}
\end{figure}

For the EE reference, Fig.~\ref{fig:lrk_qp} (top) compares the exact block entropy with Eq.~\eqref{eq:qp}, evaluated with the full $v_k$. For all four $\alpha$ the prediction reproduces the saturation time but lags the exact curve at early times, as expected for a short block ($\ell=10$) where the linear-in-$t$ form is inaccurate. The $\alpha$-dependent transient structure (bumps for $\alpha=0.5,1.5$) is not captured, and at $\alpha=0.5$ the late-time curve shows persistent small fluctuations. The agreement is similar for all $\alpha$, and we ascribe no deviation to a diverging group velocity. The late-time value exceeds $\ell s_{\rm GGE}$ by an $O(1)$ amount, $0.20$, $0.25$, $0.23$, $0.21$ for $\alpha=0.5,1.5,3,\infty$ at $\ell=10$. In the ratio of the late-time $S_A$ to $\ell s_{\rm GGE}$ this is $1.07$ to $1.10$ (the $t>30$ means of the validation run give $1.071$, $1.094$, $1.103$, $1.098$), as expected for a translation-invariant state with $S(\ell)\ge\ell s$. The excess is $\ell$-independent only for short-range-like exponents: for $\alpha=\infty$ it is $0.206$, $0.208$, $0.209$ at $\ell=10,20,40$ and for $\alpha=3$ it is $0.233$, $0.239$, $0.241$, while for $\alpha=1.5$ it grows ($0.249$, $0.277$, $0.300$) and for $\alpha=0.5$ it decreases ($0.202$, $0.190$, $0.143$; at $\ell\ge20$ these averages are affected by the slow relaxation of Sec.~\ref{sec:lrk_multi_results}).

For the PE reference there is no light-cone growth $\propto\min(2|v_k|t,\ell)$ to compare with, and the relevant prediction is the late-time statement of Sec.~\ref{sec:lrk_late}, $\operatorname{Re}S_A\to S_A(\mathrm{GS}_1)$. Figure~\ref{fig:lrk_qp} (bottom) and Table~\ref{tab:sa} show that it holds: the window average equals the exact ground-state block entropy within $U$ for all four $\alpha$ ($2.4\times10^{-4}$, $4\times10^{-6}$, $2\times10^{-7}$, $2\times10^{-7}$). A time-dependent quasiparticle formula for the transient of genuine transition matrices is not derived here and remains open.

\paragraph{Summary of Protocol~II.}
The reference state changes the amplitude and the time dependence of $S_A$, $I_2$, $I_3$ and $I_4$. The late-time $S_A$ decreases strictly with $\alpha$ for both references, and so does the PE $I_2$, whereas the EE $I_2$ does not. For PE, the late-time $S_A$, $I_2$, $S(A|B)$, $I_3$ and $I_4$ equal the ground-state quantities of $\mathrm{GS}_1$ within the measured uncertainty (pre-revival), and this identification replaces a quasiparticle prediction for the late-time PE. The non-locality of the pairing appears as a failure of block-size saturation of the ground-state entropy (logarithmic growth at $\alpha=0.5$, algebraic saturation at $\alpha=1.5$) and as a slowly relaxing EE $I_3$ at $\alpha=0.5$; for $\alpha\ge3$ the residuals are exponentially small area-law remainders. The PE transients of $I_3$ and $I_4$ change sign, also at $n=2,3$. Window averages are finite-ring averages with small finite-size shifts ($\le10^{-4}$ for $S(A|B)$, $\le5\%$ for $I_3,I_4$ except at $\alpha=0.5$, where they are comparable to the dispersion). Pointwise values at $\alpha<2$ instead carry finite-size deviations of $(1$ to $3)\times10^{-2}$ between $N=5000$ and $10^4$, so the two kinds of number must not be quoted with the same uncertainty.

\subsection{Protocol I: quench between two local ground states in the long-range chain}
\label{sec:numerical}

Protocol~I uses Model~I (Sec.~\ref{subsec:s4_hamiltonian}, Eq.~\eqref{eq:lr_ising}, $\alpha=1$) on an open chain of $N=10^4$ sites, with consecutive blocks $A,B,C$ of $\ell=10$ sites anchored at the left end. The transition matrix is built from the ground states of the local ($g=0$) chain at $h_{x,1}=-2.1$ and $h_{x,2}=-1.9$ (reference: the second state), and both evolve under $H(h_x=-1.05,g)$ with $g\in\{0,0.25,0.5\}$; the initial states do not depend on $g$. The overlap rate is $\varepsilon_{12}\simeq1.05\times10^{-4}$, so $|\langle\psi_2|\psi_1\rangle|\simeq e^{-\varepsilon_{12}N}=O(1)$, and $\kappa_2(\mathbb 1+\Gamma_2\Gamma_1)=1.0006$, so the inversion is well conditioned. The covariance is evolved with $\mathcal R(t)=e^{\mathsf At}$, Eq.~\eqref{eq:Gamma_evolve}, and agrees with exact diagonalisation at $N=8$ ($\lesssim10^{-13}$ for $n=1,2,3$) and with dense Gaussian evolution at $N=300$ ($<10^{-13}$). These checks establish correctness, not thermodynamic convergence at $N=10^4$.

\begin{figure}[tbp]
\centering
\includegraphics[width=\textwidth]{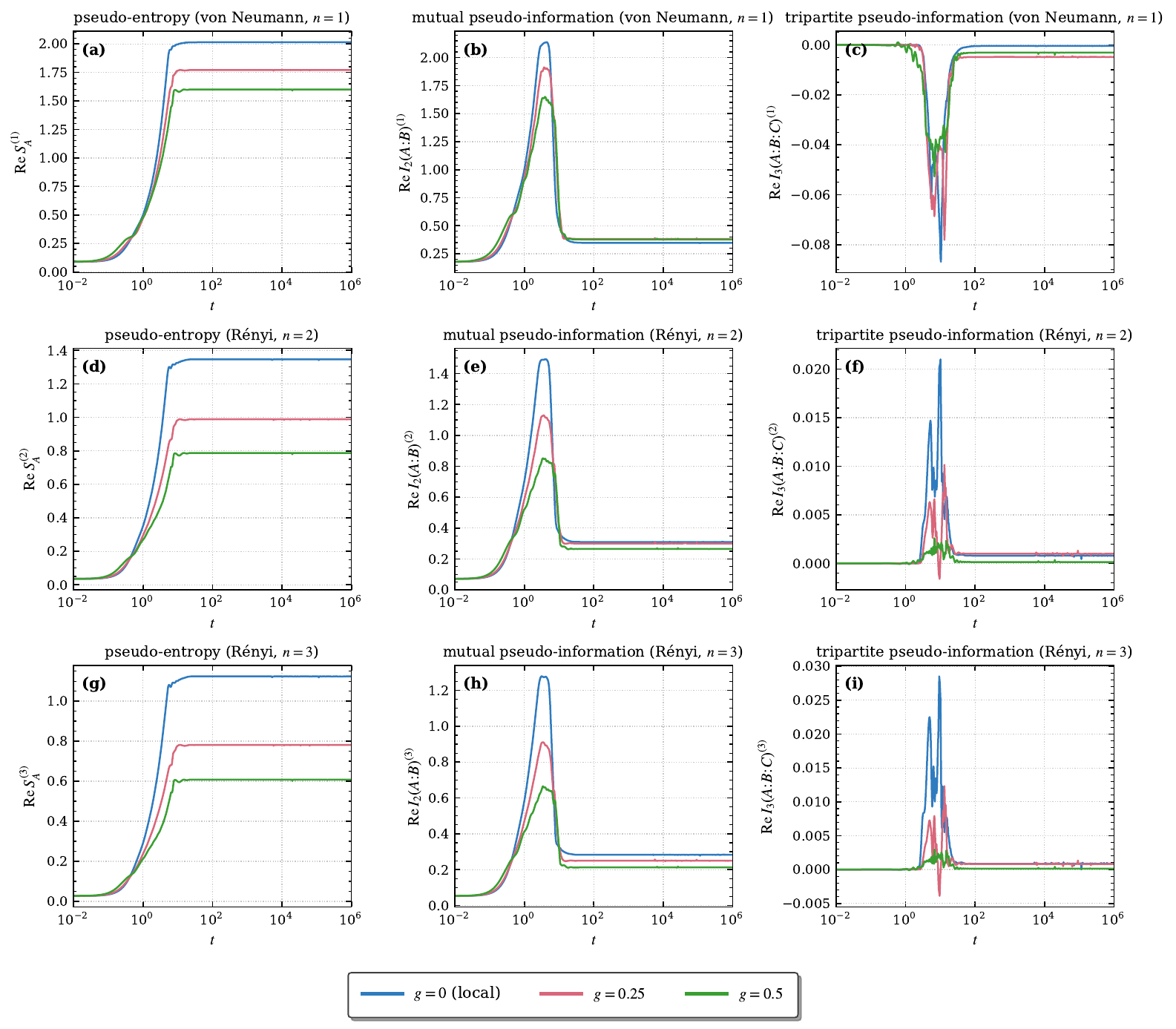}
\caption{Protocol~I, $N=10^4$, $\ell=10$, blocks at the left end. \textbf{Rows:} $\operatorname{Re}S_A^{(n)}$, $\operatorname{Re}I_2^{(n)}(A\!:\!B)$, $\operatorname{Re}I_3^{(n)}(A\!:\!B\!:\!C)$. \textbf{Columns:} $n=1,2,3$. \textbf{Curves:} $g=0$ (solid black), $g=0.25$ (dashed orange), $g=0.5$ (dash-dotted blue). $\operatorname{Re}I_3^{(1)}$ is negative during the transient, whereas $\operatorname{Re}I_3^{(2,3)}$ are predominantly positive.}
\label{fig:quench_T0}
\end{figure}

The late-time value of $\operatorname{Re}S_A^{(n)}$ in Fig.~\ref{fig:quench_T0} is reached around $t\sim10^{2}$ and stays flat up to $t=10^{6}$ at plot resolution. For $g=0$ this includes times beyond the boundary-reflection time $t\sim N/v_{\max}\sim5\times10^{3}$; at fixed $\ell$ the effect of reflections is suppressed by $\ell/N$ and is not resolved. For $g>0$, $|\partial_k\epsilon|\simeq2g/|k|$, so no single recurrence time exists (Sec.~\ref{subsec:s4_hamiltonian}). The peak of $\operatorname{Re}I_2^{(n)}(A\!:\!B)$ is reduced for $g=0.25,0.5$ relative to $g=0$. These statements are read from the figure, and no window average is tabulated for this protocol.

\paragraph{Injected energy.}
Varying $g$ changes the post-quench dispersion, the mode occupations and the injected energy. The excitation-energy density is
\begin{equation}
  e_{\rm exc}^{(a)}(g)=\frac1N\Big(\langle\psi_a|H_g|\psi_a\rangle-E_0(g)\Big)
  =\frac1N\Big(-\tfrac12\operatorname{Tr}\!\big[K_g^{T}G_a\big]+\tfrac12\sum_k\epsilon_k(g)\Big),
  \label{eq:eexc}
\end{equation}
with $G_a$ the polar factor of Eq.~\eqref{eq:Gamma_gs} for $h_{x,a}$ and $K_g$, $\epsilon_k$ as in Sec.~\ref{subsec:s4_hamiltonian}. At $N=2000$, $e_{\rm exc}^{(1,2)}=(0.0736,0.0604)$, $(0.0676,0.0551)$, $(0.0728,0.0611)$ for $g=0,0.25,0.5$, with the same values at four digits for $N=1000$. The density is non-monotonic in $g$ and differs by less than $1\%$ between $g=0$ and $g=0.5$, while the late-time $\operatorname{Re}S_A^{(n)}$ decreases monotonically with $g$. The suppression is therefore not accounted for by the injected energy and must come from the change of dispersion and mode occupations. Since $\alpha=1$ is not Kac rescaled, $g$ and $N$ are not independent controls (Sec.~\ref{subsec:s4_hamiltonian}), so the suppression cannot be attributed to the range of the coupling alone either.

\paragraph{R\'enyi dependence of \texorpdfstring{$I_3$}{I3}.}
For $n=1$, $\operatorname{Re}I_3^{(1)}$ is negative during the transient, with a minimum of order $-0.1$ at $t\sim10$ for $g=0$ and smaller amplitudes for $g>0$. For $n=2$ it is non-negative within plot resolution. For $n=3$ it is predominantly positive with small negative excursions ($\sim10^{-3}$) at $g=0.25$, and the $n=3$ amplitude exceeds the $n=2$ one. The R\'enyi index reweights the spectrum of $\tau_X$, so no sign is characteristic of the transition matrix as such. The signals are confined to the window in which wave packets are shared among $A$, $B$, $C$.

\paragraph{Limitations of Protocol~I.}
Only $A$ touches the physical boundary and reflections are not isolated; there is no scaling in $N$; $g$ and $N$ are tied; different values of $g$ mean different post-quench dispersions; and for disjoint unions $I_3$ measures fermionic, not spin, correlations. Protocol~I is therefore used only as a qualitative complement.

\subsection{Cross-protocol comparison and limitations}
\label{sec:quench_comparison}

The protocols probe different questions: Protocol~I compares two pre-quench ground states while the strength of a fixed-exponent tail is varied, and Protocol~II quenches from a product state while the pairing exponent and the reference are varied. Because the initial state and the reference fix the structure of $\tau$, absolute entropies cannot be compared as a protocol-independent function of non-locality. Within Protocol~II the two ingredients can nevertheless be read separately, because $N$, $\ell$, $J$, $D$, $h_1$ and the initial product state are fixed and only $\alpha$ and the reference are varied. At fixed $\alpha$, the comparison of the EE and PE references isolates the effect of the reference state. At fixed reference, the dependence on $\alpha$ isolates the effect of the range of the pairing; for the PE reference this includes the change of $|\mathrm{GS}_1\rangle$ itself, since the late-time value is the ground-state quantity of $H(\alpha)$ (Sec.~\ref{sec:lrk_late}). In Protocol~I this separation is not available, because $g$ and $N$ are tied and different values of $g$ mean different post-quench dispersions, so only trends within each protocol are compared. Three observations are common to both. First, pseudo-entropic quantities depend strongly on the reference state, on the range or strength of the non-local coupling, and on the block geometry. Second, sign-changing transients of $I_3$ and $I_4$ occur in free integrable chains, with signs that depend on the R\'enyi index. Third, late-time values are finite-ring averages, affected by boundary reflection and the tied scaling of $g$ and $N$ in Protocol~I, and by fast, low-weight modes at small $\alpha$ in Protocol~II. In Protocol~II the late-time PE is the ground-state quantity of the post-quench Hamiltonian (Sec.~\ref{sec:lrk_late}), so the quench-specific information is in the transient.

The main limitations are the missing $N$-scaling of Protocol~I; the absence of a closed-form time-dependent quasiparticle description of the PE transient; $W_{\rm post}$ averages available at $N=10^4$ only; the sign-undetermined $\alpha=0.5$ multipartite averages; the fermionic nature of disjoint-block quantities; and the finite-size deviations of $(1$ to $3)\times10^{-2}$ between $N=5000$ and $10^4$ in pointwise values at $\alpha<2$, which limit any claim about transient details at those exponents. Finite temperature is treated in Sec.~\ref{sec:tfd_unified}.


\section{Thermal Transition Matrices and TFD Dynamics in Non-Local Gaussian Chains}
\label{sec:tfd_unified}

The quench protocols of Sec.~\ref{sec:quench_dynamics} used pure reference states. Here the transition matrix is extended to finite temperature. Pseudo-entropy \cite{Nakata:2020luh} between TFD \cite{Doroudiani:2019llj,Ghasemi:2021jiy,Khorasani:2023usq} states at different times has been studied in quantum mechanics, random-matrix theory and two-dimensional CFTs, where its average is related to the SFF \cite{Caputa:2024gve}. For a single interval in a two-dimensional CFT, the real part of the pseudo-entropy between a TFD state and its time-evolved state starts at the thermal entropy, drops to a minimum, rises again and approaches the vacuum EE, which defines a subregion generalisation of the SFF \cite{Goto:2021kln}. We ask a different question: how do the thermal scale, the range of the pairing or interaction, and the reference state jointly control \emph{block-resolved} pseudo-entropy and its multipartite derivatives in integrable Gaussian chains with non-local couplings? Relative to Refs.~\cite{Goto:2021kln,Caputa:2024gve}, the new elements are the lattice setting with a non-local dispersion, in which the pairing range $\alpha$ enters the block pseudo-entropy through $\epsilon_k$; the multipartite quantities $I^{(n)}$ and $I_3^{(n)}$ of several blocks; and the exact late-time return rate, obtained mode by mode (Sec.~\ref{sec:tfd_kitaev}).

In both settings below every one-sided quantity is a functional of the single-particle spectrum at a complex ``occupation'' $\tanh(z\epsilon_k/2)$, so non-locality enters through the dispersion $\epsilon_k$ and its eigenvectors. The main findings are the following. (i) In a thermal-reference quench the thermal baseline raises $\operatorname{Re}S_A^{(n)}$ and suppresses the transient structure, and the pure-state results are recovered with corrections of order $e^{-\beta\Delta}$ (Sec.~\ref{sec:tfd_tfim}). (ii) In TFD evolution the one-sided block quantities are block-resolved thermal pseudo-entropies at complex inverse temperature $\beta+2it$, and the global overlap is an exactly solvable SFF whose time average is known in closed form (Sec.~\ref{sec:tfd_kitaev}). (iii) The return rate, the late-time one-sided block pseudo-entropy and the initial correlation between mirror blocks depend monotonically on the pairing range $\alpha$, and the freeze-out of mirror-block correlations at low temperature is controlled by the gap $\min_k\epsilon_k$. The late-time two-sided pseudo-information is not monotonic in $\alpha$ at $\beta J=0.5$.

\subsection{Thermal transition matrices and the two protocols}
\label{sec:tfd_definitions}

We fix an orthonormal basis $\{|s\rangle\}$ in which all Hamiltonians used here are real symmetric, and denote by $|\mathbb I\rangle=\sum_s|s\rangle_L\otimes|s\rangle_R$ the unnormalised maximally entangled state of the two copies (for the fermionic doubled space of Protocol~B the right-copy convention includes a phase, Sec.~\ref{sec:tfd_gaussian}). For a Hamiltonian $H$ the TFD state at inverse temperature $\beta$ ($T=1/\beta$, $k_B=1$) is
\begin{equation}
 \begin{aligned}
 |\mathrm{TFD}_{\beta}(H)\rangle&=Z(\beta)^{-1/2}\big(e^{-\beta H/2}\otimes\mathbb 1_R\big)|\mathbb I\rangle\\
 &=Z(\beta)^{-1/2}\sum_m e^{-\beta E_m/2}\,|m\rangle_L\otimes|m\rangle_R^{*},
 \end{aligned}
 \qquad Z(\beta)=\operatorname{Tr}e^{-\beta H},
 \label{eq:tfd_state_general}
\end{equation}
where $H|m\rangle=E_m|m\rangle$ and $|m\rangle^{*}$ is the complex conjugate of $|m\rangle$ in the basis $\{|s\rangle\}$. Tracing out either copy gives $\rho_\beta=e^{-\beta H}/Z(\beta)$. For two Hamiltonians $H_1,H_2$, with both states built on the same $|\mathbb I\rangle$, the left reduction of the transition matrix between $|\mathrm{TFD}_\beta(H_1)\rangle$ and $|\mathrm{TFD}_\beta(H_2)\rangle$ is
\begin{equation}
 \tau_L^{\rm TFD}(\beta)=\frac{e^{-\beta H_1/2}\,e^{-\beta H_2/2}}{\operatorname{Tr}\big(e^{-\beta H_1/2}e^{-\beta H_2/2}\big)}
 =\frac{\rho_{1,\beta/2}\,\rho_{2,\beta/2}}{\operatorname{Tr}\big(\rho_{1,\beta/2}\rho_{2,\beta/2}\big)},\qquad \rho_{a,b}\equiv\frac{e^{-bH_a}}{Z_a(b)}.
 \label{eq:tfd_reduced_transition}
\end{equation}
The normalisation is the trace of a product of two positive operators, hence strictly positive at every finite $\beta$. For $H_1=H_2=H$ this is the Gibbs state $\rho_\beta$, and for $\beta\to\infty$ it becomes the pure-state transition matrix $|g_1\rangle\langle g_2|/\langle g_2|g_1\rangle$ (non-degenerate ground states). If both copies evolve with the same $H_f$, the right-copy evolution is a unitary conjugation on a traced-out factor, so for every region $X$ in the left copy
\begin{equation}
 \tau_X(t)=\operatorname{Tr}_{\bar X}\Big[e^{-iH_ft}\,\tau_L^{\rm TFD}(\beta)\,e^{iH_ft}\Big].
 \label{eq:tfd_left_evolution}
\end{equation}

\paragraph{Observables.}
For a region $X$ we use $S_X^{(n)}=(1-n)^{-1}\operatorname{Log}\operatorname{Tr}\tau_X^{\,n}$, $S_X=\lim_{n\to1}S_X^{(n)}$, and
\begin{equation}
 I^{(n)}(A\!:\!B)=\operatorname{Re}\big(S_A^{(n)}+S_B^{(n)}-S_{AB}^{(n)}\big),\qquad
 I_3^{(n)}(A\!:\!B\!:\!C)=I^{(n)}(A\!:\!B)+I^{(n)}(A\!:\!C)-I^{(n)}(A\!:\!BC).
\end{equation}
The entropies are complex in general; as in Eq.~\eqref{eq:fw_In}, $I^{(n)}$ and $I_3^{(n)}$ are built from their real parts, and only real parts of the entropies are reported. The imaginary part $\operatorname{Im}S$ of the pseudo-entropy, discussed for real-time evolution in Ref.~\cite{Misumi:2026jha}, is not analysed here, and we give no geometric interpretation of it. For integer $n\ge2$, $\operatorname{Re}S^{(n)}=\ln|\operatorname{Tr}\tau^n|/(1-n)$ has no branch ambiguity; for $n=1$ we use the mode-wise principal logarithm (Sec.~\ref{sec:framework}), which depends on this convention (Sec.~\ref{sec:tfd_synthesis}).

\paragraph{Two protocols.}
Both are instances of Eq.~\eqref{eq:tfd_left_evolution} or its time-shifted analogue (Table~\ref{tab:tfd_protocols}). \emph{Protocol A} is a thermal-reference quench: the transition matrix is taken between the TFD states of two non-commuting local Hamiltonians $H_1\neq H_2$ and evolved with a post-quench $H_f$ whose non-locality is varied through $g$. \emph{Protocol B} evolves a single TFD state of the long-range-pairing Kitaev chain under $H^L+H^R$ and compares it with the initial TFD (``initial'' reference) or with itself (``self''), with the pairing range $\alpha$ varied. In A the non-Hermiticity of $\tau$ comes from $H_1\neq H_2$. In B it comes from the unequal times of bra and ket, which turns the one-sided matrix into a thermal operator at complex temperature. The protocols differ in Hamiltonian, boundary conditions, reference and observables, so absolute entropies are not compared between them.

\begin{table}[t]
\centering
\small
\begin{tabular}{@{}p{0.17\textwidth}p{0.38\textwidth}p{0.39\textwidth}@{}}
\toprule
 & \textbf{Protocol A} (Sec.~\ref{sec:tfd_tfim}) & \textbf{Protocol B} (Sec.~\ref{sec:tfd_kitaev}) \\
\midrule
Model & Jordan--Wigner-dressed long-range Ising-type chain, Eq.~\eqref{eq:lr_ising}, $\alpha=1$, $J=1$ & Long-range-pairing Kitaev chain, Eq.~\eqref{eq:lrk_ham} \\
State and reference & Left-reduced transition matrix between the TFD states of the local ($g=0$) Hamiltonians with $h_{x,1}=-2.1$, $h_{x,2}=-1.9$ & TFD state of $H_0=H_1$; reference: initial TFD or self \\
Dynamics & Quench: evolution with $H(h_x=-1.05,g)$ & No quench: evolution under $H_1^L+H_1^R$ \\
Source of non-Hermiticity & $H_1\neq H_2$ & Complex inverse temperature $\beta+2it$ (initial reference) \\
Geometry & Open chain; $A,B,C$ consecutive at the left end, $\ell=10$ & Antiperiodic ring, $N=10^4$; consecutive bulk blocks and their mirror blocks, $\ell=10$ \\
Controls & $g\in\{0,0.25,0.5\}$, $\beta\in\{0.5,1,5,10\}$, $n\in\{1,2,3\}$ & $\alpha\in\{0.5,1.5,3,\infty\}$, $\beta J\in\{0.5,1,5,10\}$, $n\in\{1,2,3\}$ \\
Time grid & log-spaced, $t\in[10^{-2},10^{6}]$ & log-spaced, $Jt\in[10^{-2},10^{6}]$; late-time window $\mathcal W=[10^5,10^6]\,J^{-1}$ \\
Observables & $S_A^{(n)}$, $I^{(n)}(A\!:\!B)$, $I_3^{(n)}$ & $S_A^{(n)}$, $I^{(n)}(A\!:\!B)$, $I_3^{(n)}$, two-sided $I^{(n)}(A_L\!:\!A_R)$ \\
Relation to pure states & Thermal extension of Protocol I (Sec.~\ref{sec:numerical}) & Same Hamiltonian family as Protocol II (Sec.~\ref{sec:lrk_entropy_results}); doubled-space dynamics \\
\bottomrule
\end{tabular}
\caption{The two finite-temperature protocols. In both, $\beta$ is the inverse temperature of the TFD state. System sizes: Protocol A uses $N=10^4$ for Figs.~\ref{fig:tfd_b05} and~\ref{fig:tfd_b1}, $N=2000$ for the $T=0$ comparison (Fig.~\ref{fig:tfd_diff}, Tab.~\ref{tab:tfd_dev}) and $N=1000$ for Tabs.~\ref{tab:tfd_energy} and the conditioning numbers; Protocol B uses $N=10^4$.}
\label{tab:tfd_protocols}
\end{table}

\subsection{Gaussian implementation, exact benchmarks and numerical controls}
\label{sec:tfd_gaussian}

\paragraph{Protocol A: covariances.}
Each factor $e^{-\beta H_a/2}/\operatorname{Tr}(\cdot)$ is Gaussian. In the Majorana basis of Sec.~\ref{sec:framework} its covariance is
\begin{equation}
 \Gamma_a=\begin{pmatrix}0&iG_a\\-iG_a^{T}&0\end{pmatrix},\qquad G_a=U_a\tanh(\beta\epsilon_a/4)\,W_a^{T},
 \label{eq:G_thermal}
\end{equation}
with $K_a=U_a\operatorname{diag}(\epsilon_a)W_a^{T}$ the singular-value decomposition of Eq.~\eqref{eq:K_entries}; $\tanh\to1$ gives the ground state of Eq.~\eqref{eq:Gamma_gs}. The normalised product has covariance \cite{Fagotti:2010yr}
\begin{equation}
 \Gamma_\tau(0)=\Gamma_1\star\Gamma_2=\mathbb{1}-(\mathbb{1}-\Gamma_1)(\mathbb{1}+\Gamma_2\Gamma_1)^{-1}(\mathbb{1}-\Gamma_2),
 \label{eq:tfd_composition}
\end{equation}
which is Eq.~\eqref{eq:Gamma_tau} with the mixed covariances~\eqref{eq:G_thermal}, and it evolves as $\Gamma_\tau(t)=\mathcal{R}(t)\Gamma_\tau(0)\mathcal{R}(t)^{T}$ with the propagator of Eq.~\eqref{eq:Gamma_evolve}. The opposite ordering of the factors gives $\Gamma_\tau^\dagger$, which for real Hamiltonians conjugates the spectrum of every restricted block and leaves $\operatorname{Re}S^{(n)}$ unchanged. The normalisation,
\begin{equation}
 \frac{\operatorname{Tr}\big(e^{-\beta H_1/2}e^{-\beta H_2/2}\big)}{\sqrt{Z_1(\beta)Z_2(\beta)}}=\frac{|\det(\mathbb 1+G_1G_2^{T})|}{2^{N}}\,\frac{Z_1(\beta/2)Z_2(\beta/2)}{\sqrt{Z_1(\beta)Z_2(\beta)}},\qquad Z_a(b)=\prod_k 2\cosh(b\,\epsilon_{a,k}/2),
\end{equation}
enters only the overlap $\langle\mathrm{TFD}_\beta(H_2)|\mathrm{TFD}_\beta(H_1)\rangle$. Since the normalisation is positive, $\mathbb 1+\Gamma_2\Gamma_1$ is invertible at every finite $\beta$, and it has the same singular values as $\mathbb 1+\Gamma_1\Gamma_2$. For $h_{x,1}=-2.1$, $h_{x,2}=-1.9$ at $N=1000$ the condition numbers are $\kappa_2=1.32,\,1.50,\,1.015,\,1.001$ for $\beta=0.5,\,1,\,5,\,10$ and $1.001$ for $\beta=\infty$, with smallest singular value $\ge1.05$. All computations use double precision.

\paragraph{Protocol B: doubled-space construction.}
Protocol B keeps an explicit pure Gaussian state in $L\otimes R$. In each momentum sector the state is described by a four-component Nambu spinor $\Psi_k$ (modes $\pm k$ of both copies) and a two-dimensional annihilator subspace. Let $W_\psi,W_\phi$ be the $4\times2$ matrices whose columns define the annihilators of the evolved state $|\psi\rangle$ and the reference $|\phi\rangle$. The transition covariance $G_k=\langle\phi|\Psi_k\Psi_k^\dagger|\psi\rangle/\langle\phi|\psi\rangle$ satisfies $G_kW_\phi=W_\phi$ and $W_\psi^\dagger G_k=W_\psi^\dagger$, and is a rank-two projector,
\begin{equation}
 G_k=W_\phi\big(W_\psi^\dagger W_\phi\big)^{-1}W_\psi^\dagger,
 \label{eq:tfd_oblique_projector}
\end{equation}
an oblique projector onto $\mathrm{span}(W_\phi)$ along $\mathrm{span}(W_\psi)^\perp$. It is singular only if the sector overlap vanishes, and for the TFD protocol that overlap is proportional to $\cosh\!\big((\beta+2it)\epsilon_k/2\big)/\cosh(\beta\epsilon_k/2)$, which does not vanish for $\beta>0$. Real-space blocks follow by Fourier transform and entropies from Eq.~\eqref{eq:lrk_entropy}. For $\phi=\psi(t)$ the construction reduces to the orthogonal projector of a pure state. We use the full fermionic Fock space of the antiperiodic ring without parity projection, so $Z(z)=\prod_k 2\cosh(z\epsilon_k/2)$ over all $N$ antiperiodic momenta.

\paragraph{Exact benchmark for the whole left copy.}
For the initial reference in Protocol B the one-sided transition matrix is $\tau_L(t)=e^{-zH}/Z(z)$ with $z=\beta+2it$ (Sec.~\ref{sec:tfd_kitaev}), so for integer $n\ge2$ the pseudo-R\'enyi entropy of the whole copy is
\begin{equation}
 \operatorname{Re}S_L^{(n)}(t)=\frac{\ln|Z(nz)|-n\ln|Z(z)|}{1-n},\qquad Z(z)=\prod_k2\cosh\frac{z\epsilon_k}{2}.
 \label{eq:tfd_wholecopy}
\end{equation}
Using $|2\cosh(z\epsilon/2)|^2=e^{\beta\epsilon}\big(1+2e^{-\beta\epsilon}\cos2\epsilon t+e^{-2\beta\epsilon}\big)$ the linear terms in $\beta\epsilon_k$ cancel, and the evaluated form is
\begin{equation}
 \operatorname{Re}S_L^{(n)}(t)=\frac{1}{2(1-n)}\sum_k\Big\{\ln\!\big[1+2e^{-n\beta\epsilon_k}\cos(2n\epsilon_kt)+e^{-2n\beta\epsilon_k}\big]-n\ln\!\big[1+2e^{-\beta\epsilon_k}\cos(2\epsilon_kt)+e^{-2\beta\epsilon_k}\big]\Big\},
 \label{eq:tfd_wholecopy_stable}
\end{equation}
which has no exponentials of positive argument and cannot overflow at large $n\beta\epsilon_k$; at $t=0$ it is the R\'enyi entropy of the free-fermion Gibbs state. This is a validation tool and does not replace block entropies. It agrees with the real-space Gaussian pipeline run with $\ell=N$ ($N=300$, $\beta J=1$, $n=2,3,4$, $\alpha=0.5,\infty$, 33 log-spaced times in $[10^{-2},10^{6}]$) and with exact diagonalisation of $e^{-zH}/Z(z)$ at $N=8$, with residual $\lesssim5\times10^{-13}$ for $Jt\le10^{3}$. At $Jt=10^{6}$ the residual grows to $\simeq3\times10^{-10}$ (Gaussian) and $\lesssim10^{-8}$ (ED). This is the double-precision rounding of the phase $\epsilon_kt$: at $\alpha=0.5$, $\epsilon_{\max}t\simeq1.4\times10^{8}$, where adjacent doubles differ by $3\times10^{-8}$. It is irrelevant for time averages, but pointwise values at $Jt\sim10^{6}$ are accurate only to this level. At $n=1$ the continuation $S=\operatorname{Log}Z-z\,\partial_z\operatorname{Log}Z$ is defined only up to the branch convention, so the benchmark is restricted to $n\ge2$. For Protocol A the whole-chain spectrum of $\tau_A(t)$ is time independent by unitarity of the conjugation in Eq.~\eqref{eq:tfd_tau}, which tests the propagator in the same way.

\paragraph{Validation against exact diagonalisation.}
(i) Exact diagonalisation of spin chains with $N=8$ (three blocks of two sites, non-commuting $H_1,H_2$, $\beta\in\{0.5,1,5,10\}$, three post-quench Hamiltonians including $g\neq0$ and $\alpha\neq1$) agrees with Protocol A for all regions, for $n=1,2,3$ and for the complex value at $n=1$, to better than $2\times10^{-13}$. (ii) A genuine doubled-space TFD on $L\otimes R$ ($N=4$, eight spins, evolved with $H_L+H_R$) reproduces the same values to the same accuracy, which confirms Eq.~\eqref{eq:tfd_left_evolution}. (iii) The banded large-$N$ implementation agrees with a dense Gaussian reference at $N=300$ to $10^{-13}$. (iv) The mode-wise formulas agree with the enumeration of all $2^{|X|}$ eigenvalues to $10^{-15}$, and the $\beta=400$ result coincides with $\beta=\infty$. (v) For Protocol B, exact diagonalisation of $2N=8$ fermionic modes, for the references $\psi(t)$, the initial TFD and the TFD of $H_1$ and for one- and two-sided blocks, confirms $(H_L-H_R)|\Omega\rangle=0$ (the right-copy conjugation is the pairing phase $e^{i\pi/2}$), $\operatorname{Tr}_R|\mathrm{TFD}\rangle\langle\mathrm{TFD}|=\rho_\beta$ and the overlap formula~\eqref{eq:tfd_overlap}. The pseudo-R\'enyi entropies at $n=2,3$ agree with ED to $\le3\times10^{-14}$, and $\ln|\langle\phi|\psi\rangle|^2$ agrees with $\sum_k\ln|\det K_k|$ to $3\times10^{-14}$. For $n=1$ the mode-wise principal logarithm differs from the principal logarithm of the many-body eigenvalues at isolated points (up to $10^{-1}$ here; Sec.~\ref{sec:framework}), and all $n=1$ results use the mode-wise definition.

\paragraph{Late-time estimators.}
Late-time values are statistics over $\mathcal W=[10^5,10^6]\,J^{-1}$. The log-spaced production grid places 300 points in $\mathcal W$, with spacing $8\times10^{2}$ to $8\times10^{3}\,J^{-1}$, far above the mode periods $2\pi/\epsilon_k\le6.3\,J^{-1}$. It therefore samples the quasi-periodic phases stroboscopically, and a zig-zag of the plotted curves in $\mathcal W$ must not be read as a physical frequency. We tested the sampling at $N=10^4$ for $\beta J=0.5,1$ and $\alpha=0.5,\infty$ against (a) 2000 independent uniformly distributed times in $\mathcal W$ (fixed seed) and, for the return rate $\lambda$ of Sec.~\ref{sec:tfd_kitaev}, (b) a contiguous window of width $10^{2}J^{-1}$ with spacing $\pi/(10\epsilon_{\max})$ and (c) the exact infinite-time mean, Eq.~\eqref{eq:tfd_lambdabar}. All three estimators of $\lambda$ agree with the exact mean to better than $8\times10^{-4}$ in relative terms, and the temporal standard deviation of $\lambda$ is the same on the dense window and on the log grid (1 to 2\% of $\bar\lambda$, including $\alpha=0.5$), so the oscillations are physical and small. For $\operatorname{Re}S_A^{(1)}$ and $\operatorname{Re}I^{(1)}(A_L\!:\!A_R)$ the log-grid and random-time means differ by up to $0.012$, comparable to the standard error of a 300-point sample ($\le0.008$). The values of $\operatorname{Re}S_A$ and $\operatorname{Re}I(A_L\!:\!A_R)$ in Table~\ref{tab:tfd_B} are therefore means over the 2000 random times, and those of $\lambda$ in Table~\ref{tab:tfd_lambda} are the exact means.

\subsection{Protocol A: thermal references in the long-range Ising-type quench}
\label{sec:tfd_tfim}

Protocol A replaces the pure-state polar factors of Protocol~I by the thermal matrices~\eqref{eq:G_thermal} and uses the same post-quench propagator, lattice ($N=10^4$, open chain), blocks and time grid as Sec.~\ref{sec:numerical}. The evolved transition matrix is
\begin{equation}
 \tau_A(t)=\frac{e^{-iH_ft}\,e^{-\beta H_1/2}\,e^{-\beta H_2/2}\,e^{iH_ft}}{\operatorname{Tr}\big(e^{-\beta H_1/2}e^{-\beta H_2/2}\big)},\qquad H_f=H(h_x=-1.05,g),
 \label{eq:tfd_tau}
\end{equation}
with parameters in Table~\ref{tab:tfd_protocols}, so the limitations of Protocol~I apply (blocks at the open boundary, no Kac rescaling at $\alpha=1$, $g$ and $N$ tied). The single-particle gap of the local initial Hamiltonians is $\Delta\simeq2(|h_{x,a}|-J)\approx2$ ($2.2$ and $1.8$). The values $\beta\in\{0.5,1,5,10\}$ span the crossover from $T\sim\Delta$ ($\beta=0.5$) to $T\ll\Delta$ ($\beta=5,10$, with thermal occupations $e^{-\beta\Delta}\simeq4.5\times10^{-5}$ and $2\times10^{-9}$).

\paragraph{Injected energy.}
Table~\ref{tab:tfd_energy} gives the energy density of the thermal states $\rho_{a,\beta}$ above the post-quench ground state, $e^{(a)}_{\rm exc}(\beta,g)=N^{-1}\big(-\tfrac12\operatorname{Tr}[K_g^T\tilde G_a]-E_0(g)\big)$ with $\tilde G_a=U_a\tanh(\beta\epsilon_a/2)W_a^T$ (Eq.~\eqref{eq:eexc}, $N=1000$). For $H_1=H_2$ these are the energies of the Gibbs state to which $\tau_A(0)$ reduces.

\begin{table}[t]
\centering
\small
\begin{tabular}{@{}lccc@{}}
\toprule
$g$ & $\beta=0.5$ & $\beta=1$ & $\beta\ge5$ \\
\midrule
$0$ & $(0.264,\,0.289)$ & $(0.099,\,0.098)$ & $(0.074,\,0.060)$ \\
$0.25$ & $(0.258,\,0.284)$ & $(0.094,\,0.093)$ & $(0.068,\,0.055)$ \\
$0.5$ & $(0.263,\,0.289)$ & $(0.100,\,0.101)$ & $(0.073,\,0.061)$ \\
\bottomrule
\end{tabular}
\caption{$e^{(1)}_{\rm exc},e^{(2)}_{\rm exc}$ for the two thermal states (post-quench $H_g$, $N=1000$). The $\beta\ge5$ column equals the pure-state values of Sec.~\ref{sec:numerical}.}
\label{tab:tfd_energy}
\end{table}

The energy density is dominated by the thermal energy at $\beta=0.5$ and depends only weakly and non-monotonically on $g$. We therefore do not attribute the $g$-dependence of the plateaus to injected energy alone: it also reflects the $g$-dependence of the post-quench mode occupations. No effective temperature is assigned to the late-time state, which is a generalised Gibbs ensemble.

\begin{figure}[t]
\centering
\includegraphics[width=\textwidth]{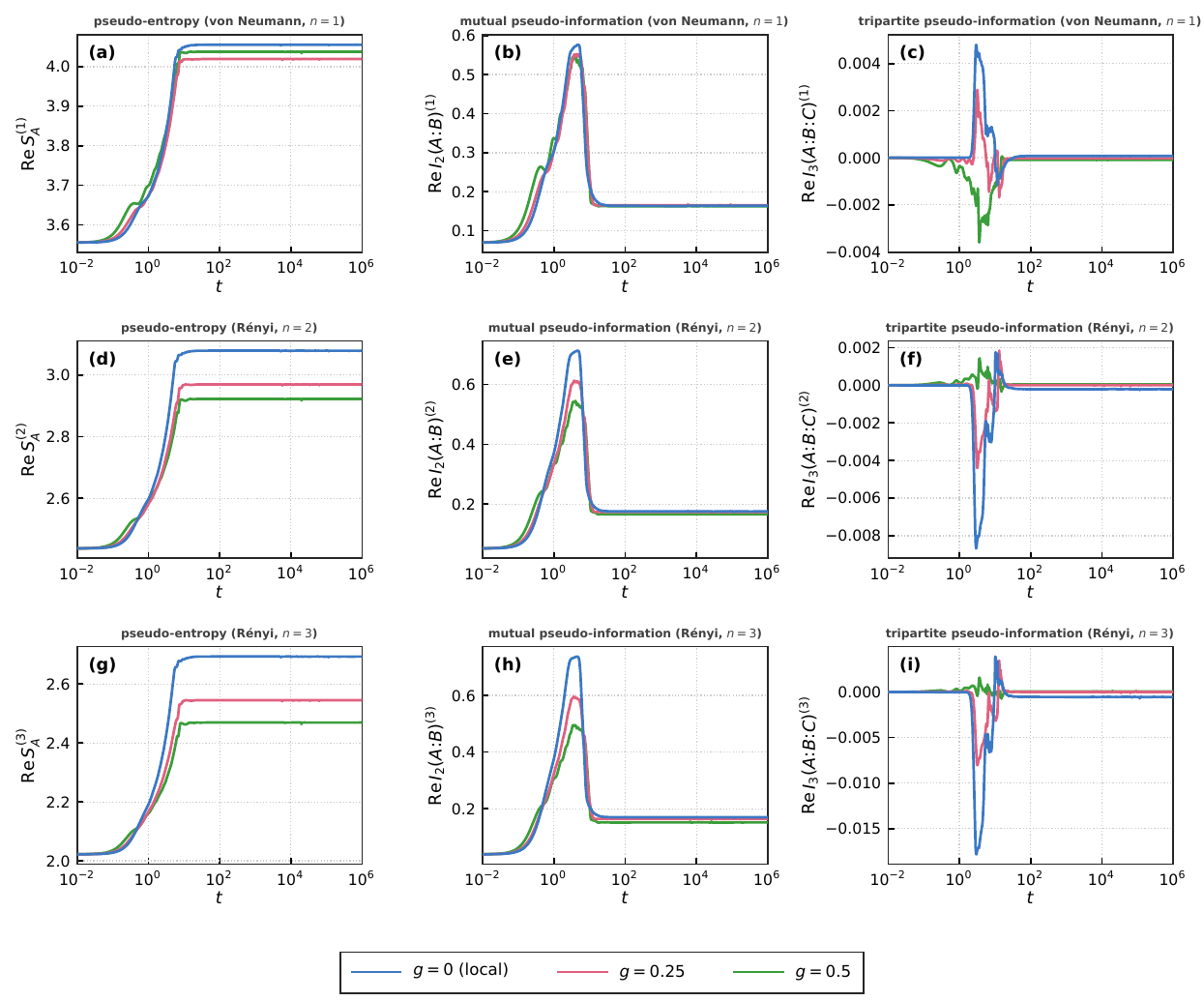}
\caption{Thermal-reference R\'enyi pseudo-entropy diagnostics at $\beta=0.5$ ($T=2\simeq\Delta$), $N=10^4$, $\ell=10$, $\alpha=1$. \textbf{Columns:} $\operatorname{Re}S_A^{(n)}$ (a,d,g), $\operatorname{Re}I_2^{(n)}(A\!:\!B)$ (b,e,h) and $\operatorname{Re}I_3^{(n)}(A\!:\!B\!:\!C)$ (c,f,i). \textbf{Rows:} $n=1$ (von Neumann, a to c), $n=2$ (d to f) and $n=3$ (g to i). \textbf{Curves:} $g=0$ (local, blue), $g=0.25$ (pink-red) and $g=0.5$ (green), all solid.}
\label{fig:tfd_b05}
\end{figure}

\begin{figure}[t]
\centering
\includegraphics[width=\textwidth]{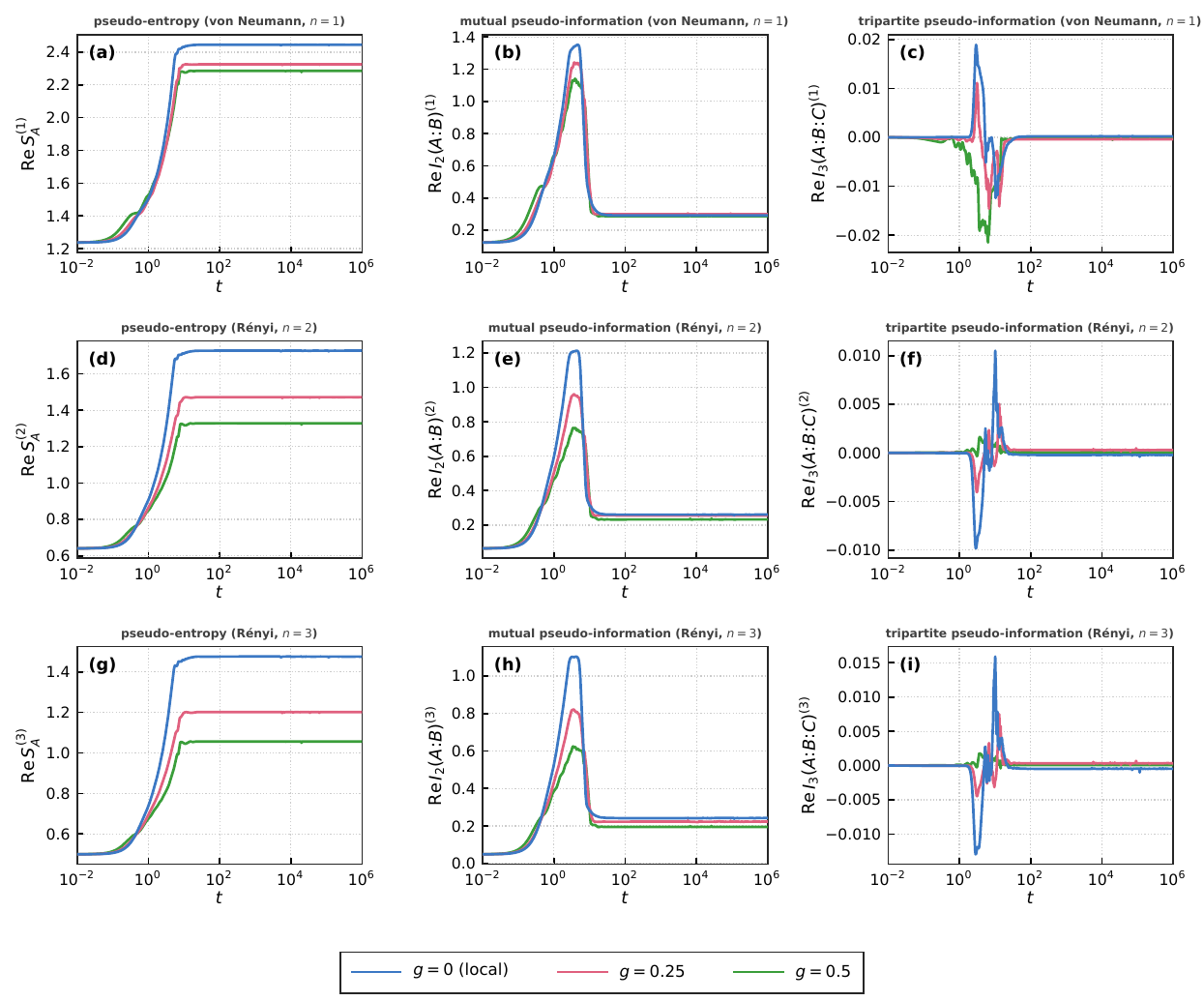}
\caption{Same as Fig.~\ref{fig:tfd_b05} for $\beta=1$ ($T=1$).}
\label{fig:tfd_b1}
\end{figure}

\paragraph{Thermal baseline.}
At $\beta=0.5$ (Fig.~\ref{fig:tfd_b05}) the thermal scale is comparable to the gap. The initial transition matrix contains a macroscopic quasiparticle population, so $\operatorname{Re}S_A^{(n)}$ starts from a high baseline ($3.56$ for $n=1$) set by the thermal entropy of the block. The relative growth after the quench is reduced, the peak of $\operatorname{Re}I^{(n)}(A\!:\!B)$ is broadened and lowered, and the amplitude of $\operatorname{Re}I_3^{(n)}$ is strongly reduced. The plateau of $\operatorname{Re}S_A^{(1)}$ ($\approx4.0$) depends only weakly on $g$ ($4.055$, $4.019$, $4.037$ for $g=0,0.25,0.5$, $N=2000$). At $\beta=1$ (Fig.~\ref{fig:tfd_b1}) the dynamic range of the mutual-information peak and the transient structure of $I_3^{(n)}$ are partly restored.

\begin{figure}[t]
\centering
\includegraphics[width=\textwidth]{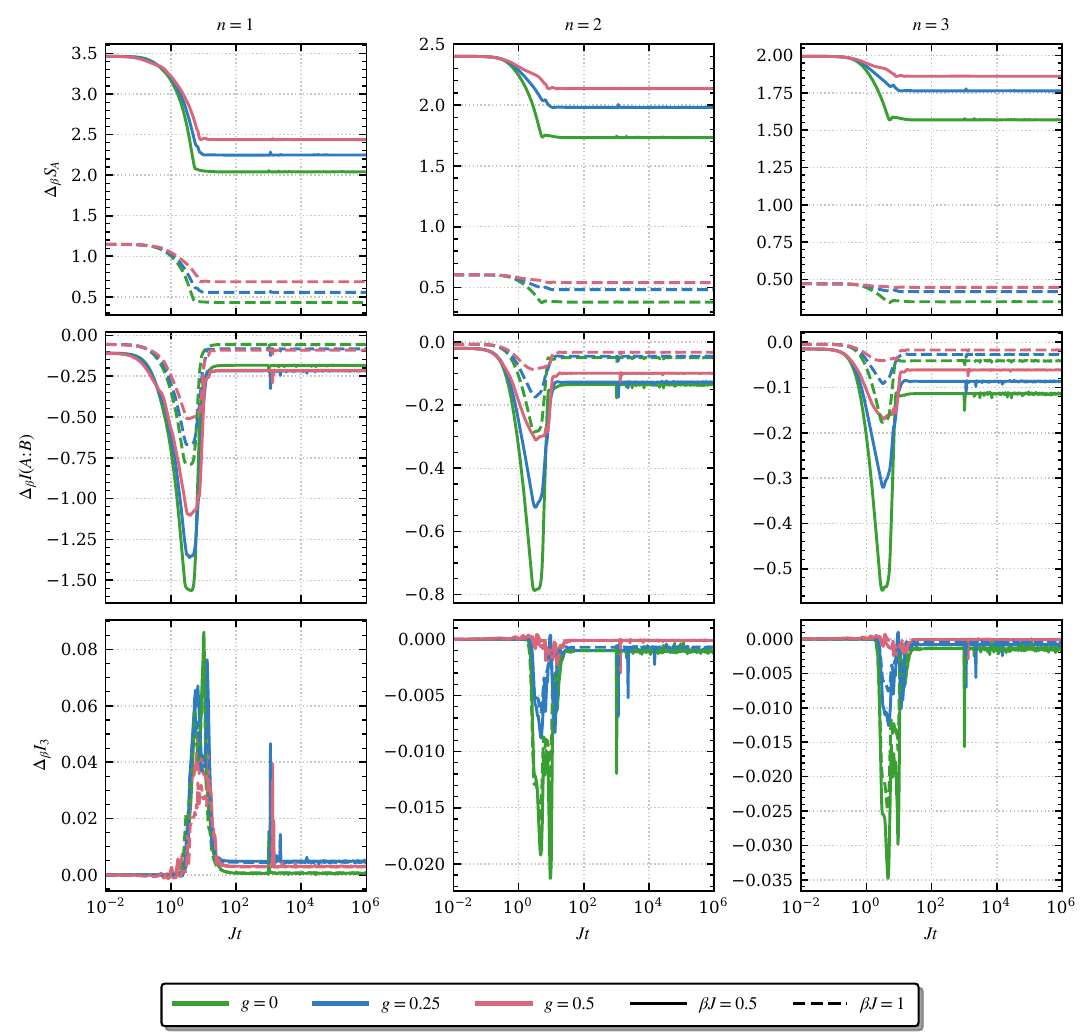}
\caption{Deviation from the pure-state quench, $\Delta_\beta X(t)=\operatorname{Re}X_\beta(t)-\operatorname{Re}X_\infty(t)$, for $\beta=0.5$ (solid) and $\beta=1$ (dashed), with $g=0,0.25,0.5$ in black, orange and blue ($N=2000$). \textbf{Rows:} $X=S_A^{(n)}$, $I^{(n)}(A\!:\!B)$, $I_3^{(n)}$. \textbf{Columns:} $n=1,2,3$. The $\beta=5,10$ deviations are given in Table~\ref{tab:tfd_dev}.}
\label{fig:tfd_diff}
\end{figure}

\paragraph{Approach to the pure-state limit.}
We plot $\Delta_\beta X(t)=\operatorname{Re}X_\beta(t)-\operatorname{Re}X_\infty(t)$ for $X\in\{S_A^{(n)},I^{(n)}(A\!:\!B),I_3^{(n)}\}$ (Fig.~\ref{fig:tfd_diff}, $N=2000$, 400 log-spaced points in $[10^{-2},10^6]$). At $g=0.5$ the late-time plateau of $\operatorname{Re}S_A^{(1)}$ is $4.04$ at $\beta=0.5$, $2.29$ at $\beta=1$ and $1.60$ for $\beta\ge5$ (the pure-state value), so $\Delta_\beta\approx2.4$ and $0.7$ at $\beta=0.5,1$. These plateaus are means over $[10^{5},10^{6}]$ and agree with the means over $[10^{2},10^{3}]$ to $3\times10^{-3}$. The dependence on $N$ is weak: at $\beta=0.5$, $g=0.5$ the plateau is $4.037$, $4.037$, $4.038$, $4.038$ for $N=1000,2000,4000,6000$.

For $\beta=5,10$ ($T\ll\Delta$) the rise time of $\operatorname{Re}S_A^{(n)}$, the position of the mutual-information peak and the transient sign changes of $I_3$ coincide with those of the pure-state quench of Sec.~\ref{sec:numerical}, as do the energy densities of Table~\ref{tab:tfd_energy}. Table~\ref{tab:tfd_dev} gives the largest deviation over $g$ and $n$ on the full time grid ($N=2000$, $\ell=10$); it occurs for $n=1$. For $\operatorname{Re}S_A$ it is reached at the earliest time $t=10^{-2}$ (the thermal correction to the initial block entropy), for $\operatorname{Re}I(A\!:\!B)$ at $t\simeq2.4$ to $2.8$, and for $\operatorname{Re}I_3$ at $t\simeq7$ to $13$. The pure-state curves peak at $2.0$, $2.1$ and $-0.09$ at $g=0$ ($1.6$, $1.6$, $-0.05$ at $g=0.5$) for $\operatorname{Re}S_A^{(1)}$, $\operatorname{Re}I^{(1)}(A\!:\!B)$, $\operatorname{Re}I_3^{(1)}$. The ratio of the deviation to $e^{-\beta\Delta}$ ($\Delta=2$) lies between $6.1$ and $12.9$ at both $\beta=5$ and $10$, consistent with the thermal occupation of the lowest mode controlling the deviation up to a block-size-dependent coefficient of order ten.

\begin{table}[t]
\centering
\small
\begin{tabular}{@{}lccc@{}}
\toprule
 & $\operatorname{Re}S_A$ & $\operatorname{Re}I(A\!:\!B)$ & $\operatorname{Re}I_3$ \\
\midrule
$\beta=5$ & $3.5\times10^{-4}$ & $4.6\times10^{-4}$ & $2.8\times10^{-4}$ \\
$\beta=10$ & $1.4\times10^{-8}$ & $2.7\times10^{-8}$ & $2.2\times10^{-8}$ \\
\bottomrule
\end{tabular}
\caption{Maximal deviation $\max_t|\operatorname{Re}X_\beta(t)-\operatorname{Re}X_{\infty}(t)|$ from the pure-state quench, maximised over $g\in\{0,0.25,0.5\}$ and $n\in\{1,2,3\}$ ($N=2000$).}
\label{tab:tfd_dev}
\end{table}

\subsection{Protocol B: doubled-space TFD evolution of the long-range Kitaev chain}
\label{sec:tfd_kitaev}

Protocol B uses the ring Hamiltonian of Eq.~\eqref{eq:lrk_ham} with $N=10^4$ and the dispersion of Sec.~\ref{sec:lrk_spectrum}, with $H=\sum_k\epsilon_k(\gamma_k^\dagger\gamma_k-\tfrac12)$ and $H_0=H_1=H$. The initial state $|\mathrm{TFD}_\beta(H)\rangle$ is evolved with $H^L+H^R$, a unitary evolution of a TFD state under the symmetric generator as in the eternal-black-hole setting of Ref.~\cite{Hartman:2013qma}, and not a quench. The TFD is invariant under $H_L-H_R$ but not under $H_L+H_R$, so
\begin{equation}
 |\psi(t)\rangle=e^{-i(H_L+H_R)t}|\mathrm{TFD}_\beta\rangle=e^{-2iH_Lt}|\mathrm{TFD}_\beta\rangle .
\end{equation}
The references are $|\phi\rangle=|\mathrm{TFD}_\beta\rangle$ (``initial'', a genuine transition matrix for $t>0$) and $|\phi\rangle=|\psi(t)\rangle$ (``self'', an ordinary density matrix). The two-sided observable
\begin{equation}
 I^{(n)}(A_L\!:\!A_R)=\operatorname{Re}\big(S^{(n)}_{A_L}+S^{(n)}_{A_R}-S^{(n)}_{A_LA_R}\big)
\end{equation}
between a block and its mirror block is a two-sided R\'enyi mutual information for the self-reference and at $t=0$, and a two-sided pseudo-information for the initial reference at $t>0$.

\paragraph{Complex inverse temperature.}
Since $|\psi(t)\rangle=e^{-2iH_Lt}|\mathrm{TFD}_\beta\rangle$, the left reduction with the initial reference is
\begin{equation}
 \tau_L^{\rm init}(t)=\frac{e^{-2iH t}\rho_\beta}{\operatorname{Tr}\big(e^{-2iHt}\rho_\beta\big)}=\frac{e^{-zH}}{Z(z)},\qquad z=\beta+2it,
\end{equation}
a thermal operator at complex inverse temperature. The one-sided $S_A^{(n)}$, $I^{(n)}(A\!:\!B)$ and $I_3^{(n)}$ are therefore block-resolved \emph{thermal pseudo-entropies} \cite{Caputa:2024gve} at complex $\beta$ (the $S(\beta+it)$ of Ref.~\cite{Caputa:2024gve} after $t\to2t$). The Gaussian covariance of each Nambu pair is $\tfrac12\big[\mathbb 1+\tanh(z\epsilon_k/2)\,h_k/\epsilon_k\big]$, with $h_k$ the Bogoliubov--de~Gennes matrix; it agrees with the left $2\times2$ block of $G_k$ in Eq.~\eqref{eq:tfd_oblique_projector} to $1.2\times10^{-15}$ at $t=0.01,1,5,100$ for $\beta J=1$ and $\alpha=0.5,3,\infty$. For the self-reference $\tau_L=\rho_\beta$ is stationary, since $[\rho_\beta,H_L]=0$.

\paragraph{SFF and return rate.}
The same identity gives the overlap $\langle\mathrm{TFD}_\beta|\psi(t)\rangle=Z(\beta+2it)/Z(\beta)$. With the normalised SFF $\mathcal F_\beta(t)=|Z(\beta+it)|^2/Z(\beta)^2$ one has $|\langle\mathrm{TFD}_\beta|\psi(t)\rangle|^2=\mathcal F_\beta(2t)$, and for free fermions $\mathcal F_\beta$ factorises over modes. The return rate is
\begin{equation}
 \lambda(t)\equiv-\frac1N\ln\mathcal F_\beta(2t)=-\frac1N\sum_k\ln\!\Big[1-\frac{\sin^2(\epsilon_kt)}{\cosh^2(\beta\epsilon_k/2)}\Big],\qquad
 \operatorname{sech}^2\frac{\beta\epsilon_k}{2}=\frac{4e^{-\beta\epsilon_k}}{(1+e^{-\beta\epsilon_k})^2}.
 \label{eq:tfd_overlap}
\end{equation}
The right-hand form of $\operatorname{sech}^2$ is the one evaluated, since written with $\cosh^2$ the expression overflows for $\beta\epsilon_k\gtrsim7\times10^{2}$, which is reached at $\alpha=0.5$ ($\epsilon_{\max}\simeq141J$) for $\beta J=10$. Eq.~\eqref{eq:tfd_overlap} reproduces $-N^{-1}\ln|\langle\mathrm{TFD}_\beta|\psi(t)\rangle|^2$ from the doubled-space state at $N=10^4$ to an absolute error $\le1.5\times10^{-16}$ for all $\beta J\in\{0.5,1,5,10\}$ and all $\alpha$ on the log grid in $\mathcal W$ (for example $\lambda=0.2304$ and $0.1583$ at $Jt=1$ and $10$ for $\beta J=1$, $\alpha=\infty$). This is an absolute error on a per-site quantity, so the doubled-space value is meaningful only for $\lambda\gg10^{-16}$; for the smallest rates ($\alpha=0.5$, $\beta J=10$, $\lambda\sim10^{-13}$) the closed form is the reference.

\begin{figure}[t]
\centering
\includegraphics[width=\textwidth]{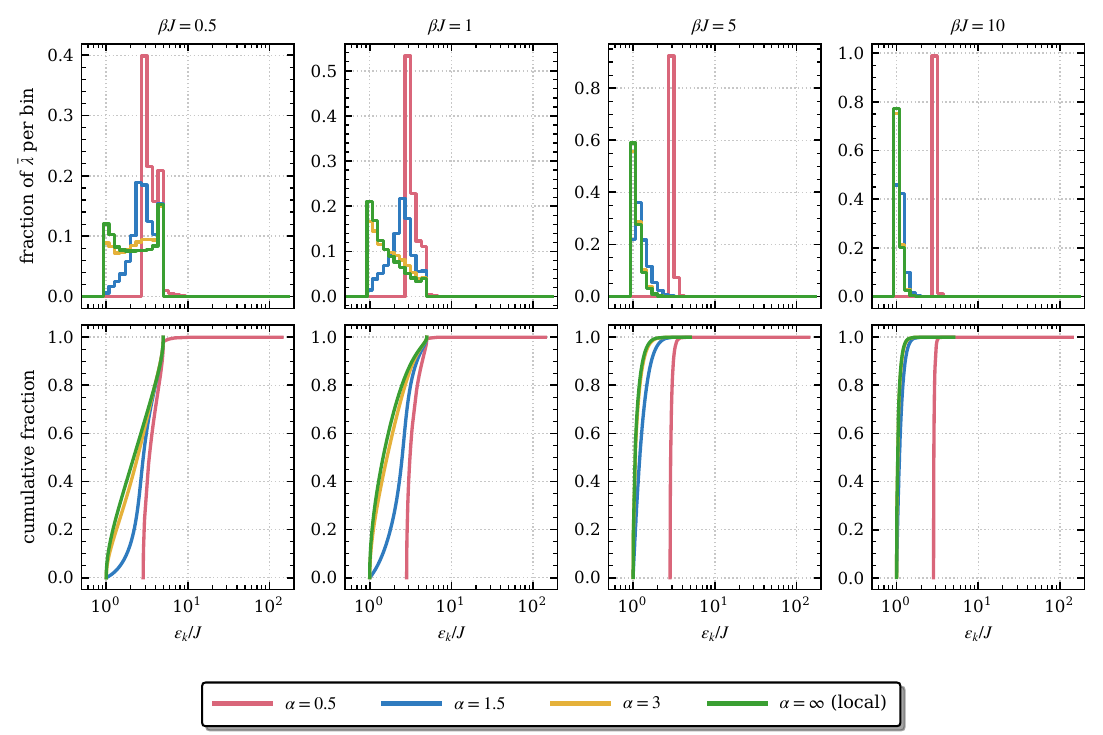}
\caption{Mode decomposition of the late-time return rate, Eq.~\eqref{eq:tfd_lambdabar}, for $N=10^4$ antiperiodic momenta. \textbf{Top:} fraction of $\bar\lambda$ carried by modes in logarithmic bins of $\epsilon_k$, for $\beta J=0.5,1,5,10$ (columns) and $\alpha=0.5,1.5,3,\infty$ (line styles). \textbf{Bottom:} cumulative fraction of $\bar\lambda$ carried by modes with $\epsilon_k\le\epsilon$.}
\label{fig:tfd_modes}
\end{figure}

Two exact properties follow from the mode factorisation. (a) Each mode factor lies in $[\tanh^2(\beta\epsilon_k/2),1]$, so $0\le\lambda(t)\le-N^{-1}\sum_k\ln\tanh^2(\beta\epsilon_k/2)$ at all times. (b) For $\epsilon_k>0$ the time average of $-\ln[1-\operatorname{sech}^2(y)\sin^2x]$ over $x$ is $2\ln(1+e^{-2y})$, so the infinite-time mean of $\lambda$ is
\begin{equation}
 \bar\lambda=\frac2N\sum_k\ln\!\big(1+e^{-\beta\epsilon_k}\big).
 \label{eq:tfd_lambdabar}
\end{equation}
No assumption about the commensurability of the $\epsilon_k$ is needed, since the logarithm of a product is a sum. The weight $w(\beta\epsilon)=2\ln(1+e^{-\beta\epsilon})$ decreases monotonically from $2\ln2$ at $\beta\epsilon=0$ and behaves as $2e^{-\beta\epsilon}$ for $\beta\epsilon\gg1$. Modes with $\epsilon_k\gg1/\beta$ therefore cannot dominate $\lambda$ at low temperature, and a handful of modes cannot dominate an intensive quantity at any temperature. Figure~\ref{fig:tfd_modes} shows how $\bar\lambda$ is distributed over $\epsilon_k$: at $\alpha=0.5$ the spectrum has a gap $\min_k\epsilon_k=2.84J$ and the weight sits at $\epsilon_k\simeq3$ to $10J$ for all $\beta$, while for $\alpha\ge1.5$ ($\min_k\epsilon_k\simeq J$) the weight moves towards the band bottom as $\beta$ grows.

\paragraph{Time scales.}
With the convention of Sec.~\ref{sec:lrk_spectrum} (modes $|k|\le2\pi/\ell$ excluded) the quasiparticle recurrence estimate $t_{\rm rev}=N/(2v_{\max})$ is $2.3\times10^{3}$, $3.6\times10^{3}$, $2.6\times10^{3}$, $2.5\times10^{3}\,J^{-1}$ for $\alpha=0.5,1.5,3,\infty$; for $\alpha<3/2$ it depends on the cutoff and is not reliable. It refers to block quantities and not to the overlap, whose exact long-time behaviour is quasi-periodic. All $t_{\rm rev}$ lie far below $Jt=10^{5}$, so late-time values are defined over $\mathcal W$ and are finite-ring averages, not $N\to\infty$ limits.

\begin{figure}[t]
\centering
\includegraphics[width=0.8\textwidth]{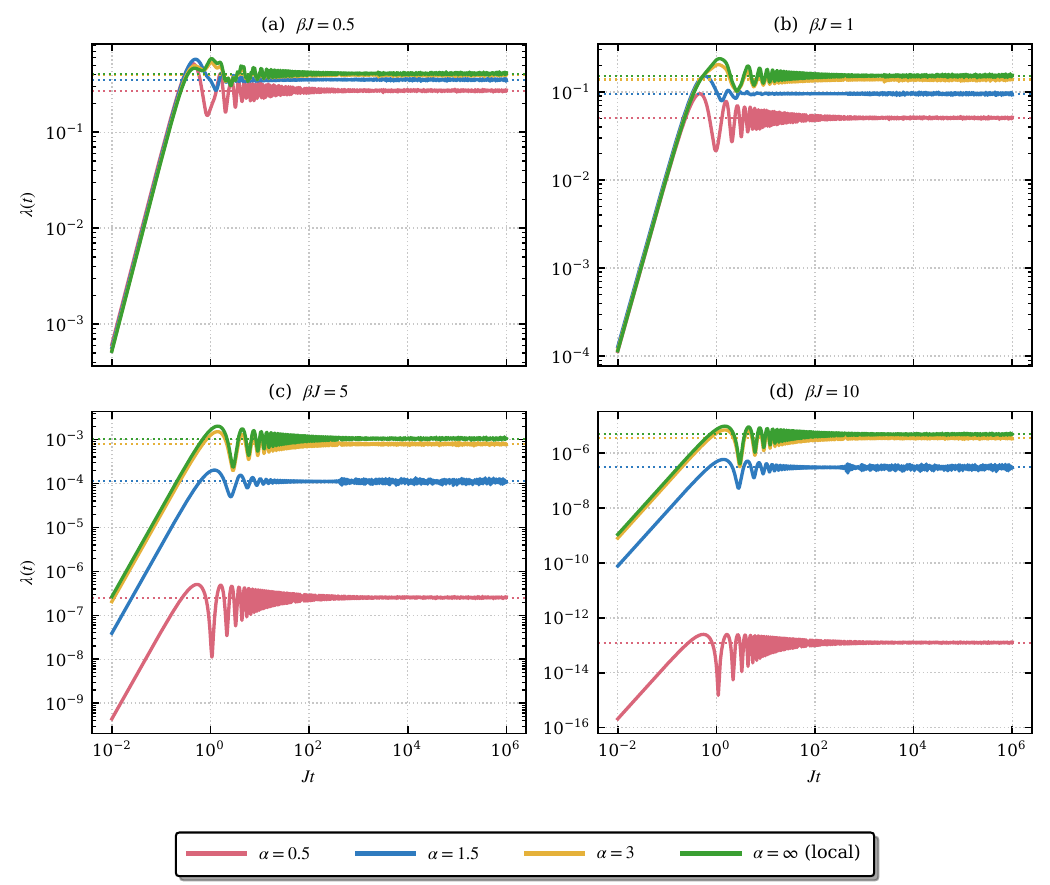}
\caption{Return rate $\lambda(t)$, Eq.~\eqref{eq:tfd_overlap}, for $\beta J=0.5,1,5,10$ and $\alpha=0.5,1.5,3,\infty$ ($N=10^4$), on the log-spaced grid. Dotted lines: the exact means $\bar\lambda$ of Eq.~\eqref{eq:tfd_lambdabar}.}
\label{fig:tfd_overlap_rate}
\end{figure}

Figure~\ref{fig:tfd_overlap_rate} and Table~\ref{tab:tfd_lambda} give the return rate. At high temperature the state moves far from its initial value ($\lambda\simeq0.41$ for $\alpha=\infty$ at $\beta J=0.5$). At low temperature the rate is small, because the TFD is dominated by the ground state (an eigenstate of $H_L+H_R$) and the weights in Eq.~\eqref{eq:tfd_lambdabar} are exponentially suppressed. The rate decreases by many orders of magnitude as $\beta J$ goes from $0.5$ to $10$, and at fixed $\beta J$ it decreases with decreasing $\alpha$. Fluctuations about $\bar\lambda$ at late times are small (1 to 2\% on the dense window) for every $\alpha$. This global overlap is a fidelity of an integrable Gaussian state and by itself says nothing about Lieb--Robinson-type bounds or chaos.

\begin{table}[t]
\centering
\small
\begin{tabular}{@{}lcccc@{}}
\toprule
$\beta J$ & $\alpha=0.5$ & $\alpha=1.5$ & $\alpha=3$ & $\alpha=\infty$ \\
\midrule
$0.5$ & $0.271$ & $0.353$ & $0.396$ & $0.409$ \\
$1$ & $0.0506$ & $0.0952$ & $0.138$ & $0.152$ \\
$5$ & $2.54\times10^{-7}$ & $1.12\times10^{-4}$ & $7.94\times10^{-4}$ & $1.05\times10^{-3}$ \\
$10$ & $1.25\times10^{-13}$ & $3.02\times10^{-7}$ & $3.54\times10^{-6}$ & $4.86\times10^{-6}$ \\
\bottomrule
\end{tabular}
\caption{Infinite-time mean of the return rate per site of one copy, $\bar\lambda$ from Eq.~\eqref{eq:tfd_lambdabar} ($N=10^4$). Means of $\lambda(t)$ over the log-grid points in $\mathcal W$ agree with these values to $\le1.5\%$ (largest at $\beta J=10$, $\alpha=1.5$).}
\label{tab:tfd_lambda}
\end{table}

\begin{figure}[t]
\centering
\includegraphics[width=\textwidth]{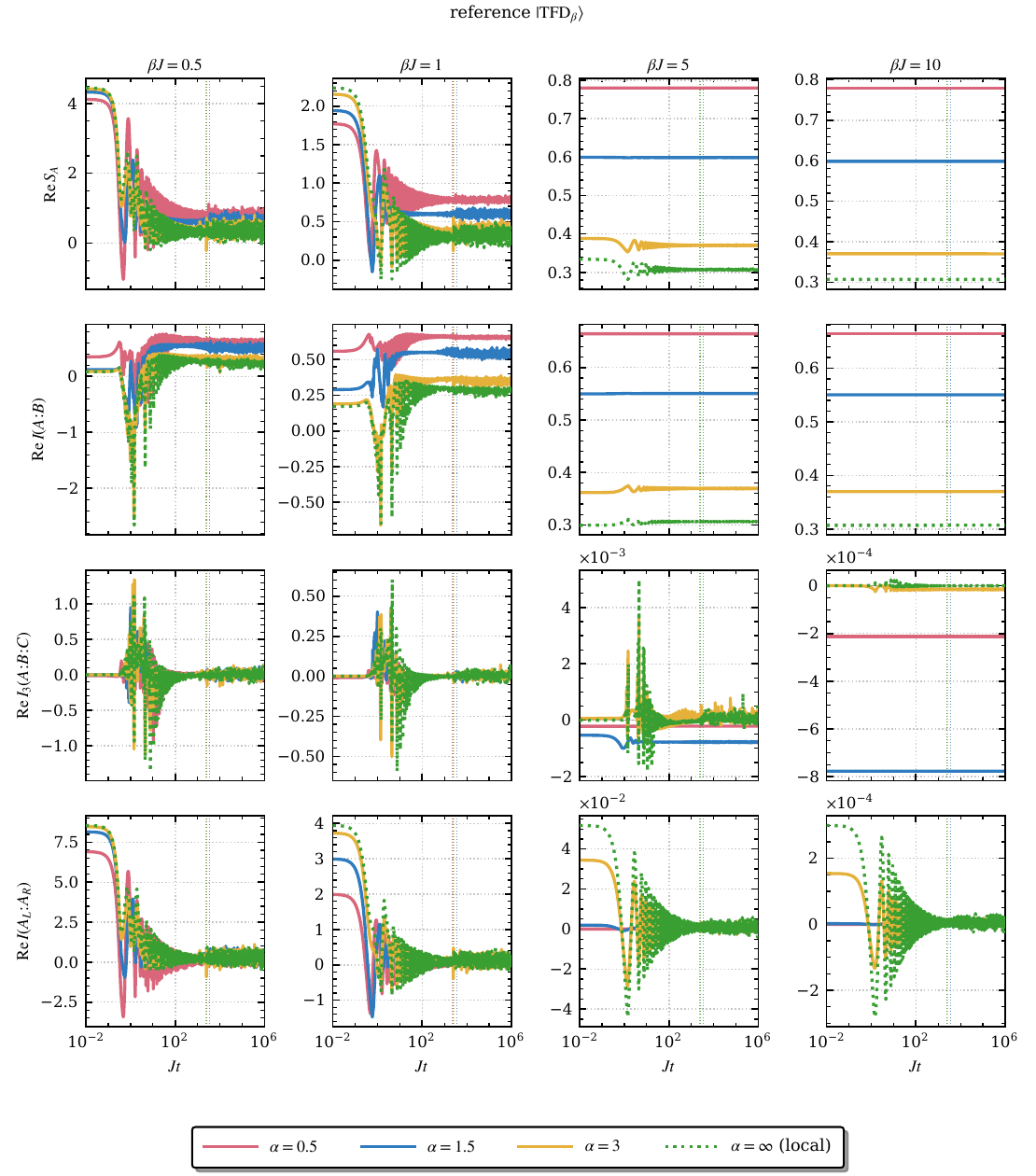}
\caption{Protocol B, initial TFD as reference, $n=1$: $\operatorname{Re}S_A^{(1)}$, $\operatorname{Re}I^{(1)}(A\!:\!B)$, $\operatorname{Re}I_3^{(1)}$ and the two-sided $\operatorname{Re}I^{(1)}(A_L\!:\!A_R)$ for $\beta J=0.5,1,5,10$ and $\alpha=0.5,1.5,3,\infty$.}
\label{fig:tfd_longrange_q1}
\end{figure}

\begin{figure}[t]
\centering
\includegraphics[width=\textwidth]{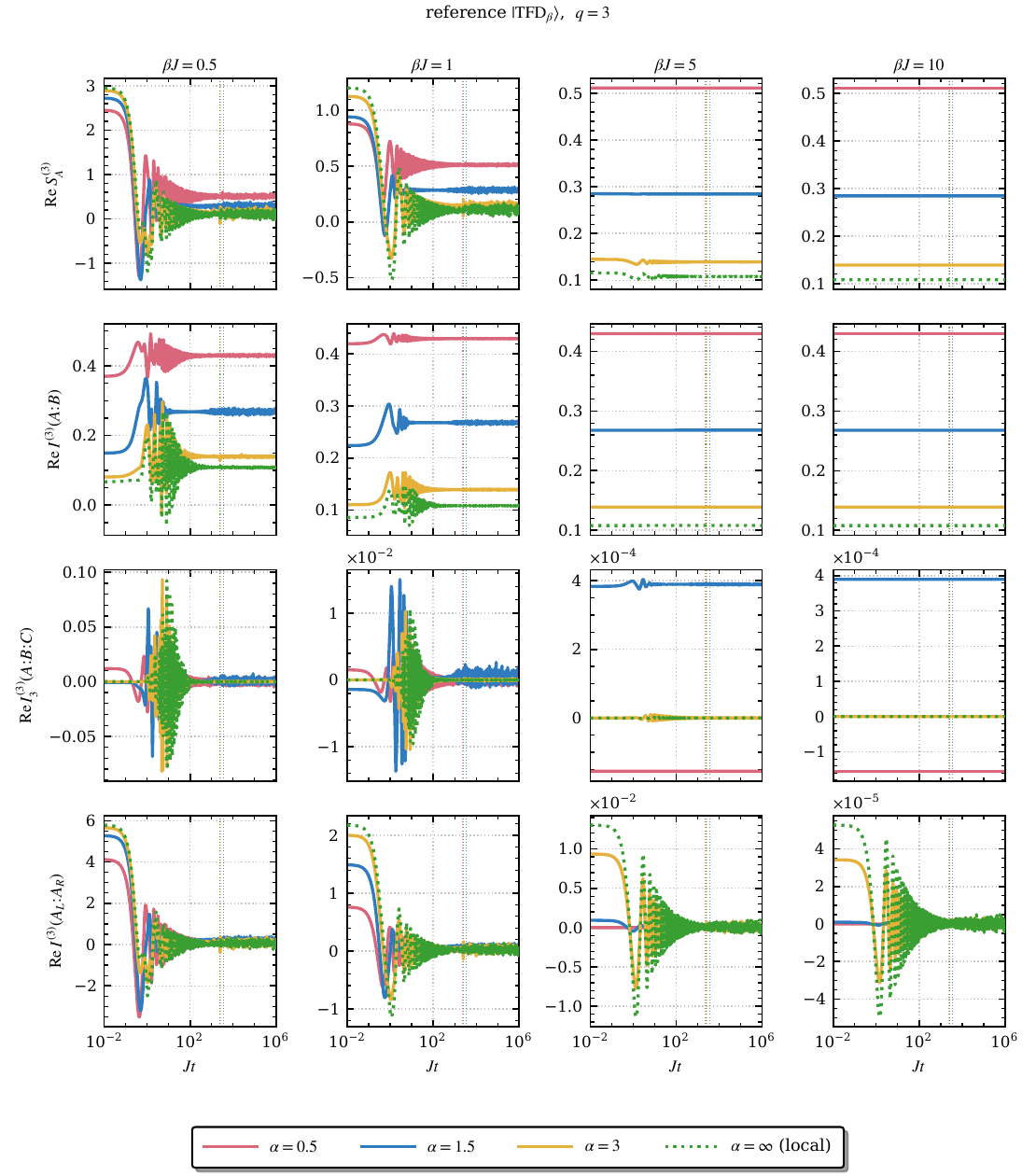}
\caption{Same as Fig.~\ref{fig:tfd_longrange_q1} for $n=3$.}
\label{fig:tfd_longrange_q3}
\end{figure}

\paragraph{Block pseudo-entropies and the pairing range.}
Figures~\ref{fig:tfd_longrange_q1} and~\ref{fig:tfd_longrange_q3} show $n=1$ and $n=3$ for the initial reference (the $n=2$ curves interpolate), and Table~\ref{tab:tfd_B} lists the $n=1$ values at all four temperatures. Higher R\'enyi indices reweight the transition spectrum and change the amplitudes and signs of the multipartite pseudo-information; the dependence of $\operatorname{Re}I_3^{(n)}$ on $n$ is non-monotonic, as expected for inclusion--exclusion combinations of non-Hermitian transition matrices.

\begin{table}[t]
\centering
\small
\begin{tabular}{@{}llcccc@{}}
\toprule
$\beta J$ & quantity & $\alpha=0.5$ & $\alpha=1.5$ & $\alpha=3$ & $\alpha=\infty$ \\
\midrule
$0.5$ & $\operatorname{Re}I(A_L\!:\!A_R)$ at $t=0$ & $6.92$ & $8.16$ & $8.49$ & $8.56$ \\
$0.5$ & minimum of $\operatorname{Re}I(A_L\!:\!A_R)$ & $-3.41$ & $-0.95$ & $-0.46$ & $-0.60$ \\
$0.5$ & late-time $\operatorname{Re}I(A_L\!:\!A_R)$ & $0.168$ & $0.376$ & $0.329$ & $0.313$ \\
$0.5$ & $\operatorname{Re}S_A$ at $t=0$ & $4.12$ & $4.33$ & $4.42$ & $4.45$ \\
$0.5$ & minimum of $\operatorname{Re}S_A$ & $-1.03$ & $0.02$ & $-0.010$ & $-0.15$ \\
$0.5$ & late-time $\operatorname{Re}S_A$ & $0.810$ & $0.625$ & $0.413$ & $0.358$ \\
\midrule
$1$ & $\operatorname{Re}I(A_L\!:\!A_R)$ at $t=0$ & $2.00$ & $3.00$ & $3.73$ & $3.95$ \\
$1$ & minimum of $\operatorname{Re}I(A_L\!:\!A_R)$ & $-1.38$ & $-1.48$ & $-0.68$ & $-0.78$ \\
$1$ & late-time $\operatorname{Re}I(A_L\!:\!A_R)$ & $0.026$ & $0.126$ & $0.137$ & $0.136$ \\
$1$ & $\operatorname{Re}S_A$ at $t=0$ & $1.77$ & $1.94$ & $2.16$ & $2.24$ \\
$1$ & minimum of $\operatorname{Re}S_A$ & $0.05$ & $-0.15$ & $-0.08$ & $-0.23$ \\
$1$ & late-time $\operatorname{Re}S_A$ & $0.784$ & $0.602$ & $0.381$ & $0.323$ \\
\midrule
$5$ & $\operatorname{Re}I(A_L\!:\!A_R)$ at $t=0$ & $2.1\times10^{-5}$ & $2.0\times10^{-3}$ & $0.034$ & $0.052$ \\
$5$ & minimum of $\operatorname{Re}I(A_L\!:\!A_R)$ & $-2.1\times10^{-5}$ & $-7.8\times10^{-4}$ & $-0.029$ & $-0.044$ \\
$5$ & late-time $\operatorname{Re}I(A_L\!:\!A_R)$ & $\approx3\times10^{-8}$ & $2.1\times10^{-4}$ & $9.6\times10^{-4}$ & $1.0\times10^{-3}$ \\
$5$ & $\operatorname{Re}S_A$ at $t=0$ & $0.78$ & $0.60$ & $0.39$ & $0.33$ \\
$5$ & minimum of $\operatorname{Re}S_A$ & $0.78$ & $0.60$ & $0.35$ & $0.28$ \\
$5$ & late-time $\operatorname{Re}S_A$ & $0.78$ & $0.60$ & $0.37$ & $0.31$ \\
\midrule
$10$ & $\operatorname{Re}I(A_L\!:\!A_R)$ at $t=0$ & $9.7\times10^{-12}$ & $2.2\times10^{-6}$ & $1.5\times10^{-4}$ & $3.0\times10^{-4}$ \\
$10$ & minimum of $\operatorname{Re}I(A_L\!:\!A_R)$ & $-9.6\times10^{-12}$ & $-1.2\times10^{-6}$ & $-1.3\times10^{-4}$ & $-2.8\times10^{-4}$ \\
$10$ & late-time $\operatorname{Re}I(A_L\!:\!A_R)$ & $\lesssim10^{-13}$ & $2.0\times10^{-7}$ & $3.8\times10^{-6}$ & $4.3\times10^{-6}$ \\
$10$ & $\operatorname{Re}S_A$ at $t=0$ & $0.78$ & $0.60$ & $0.37$ & $0.31$ \\
$10$ & minimum of $\operatorname{Re}S_A$ & $0.78$ & $0.60$ & $0.37$ & $0.31$ \\
$10$ & late-time $\operatorname{Re}S_A$ & $0.78$ & $0.60$ & $0.37$ & $0.31$ \\
\bottomrule
\end{tabular}
\caption{Protocol B (initial reference, $n=1$, $\ell=10$, $N=10^4$). Values at $t=0$ are evaluated exactly at $t=0$. Minima are the minima over the log grid. Late-time values are means over 2000 uniformly distributed random times in $\mathcal W$ (seed 12345), with standard errors $\le0.006$ (both quantities, $\beta J\le1$), $\le5\%$ of the value for $\beta J=10$ and $\alpha\ge1.5$, $\le4\%$ for $\beta J=5$ and $\alpha\ge1.5$ (the $\alpha=0.5$, $\beta J=5$ entry has a standard error of $30\%$). The $\alpha=0.5$, $\beta J=10$ entry for $I(A_L\!:\!A_R)$ is at the numerical floor of the mutual information ($\sim5\times10^{-14}$, set by the eigenvalue accuracy of three entropies of $\mathcal O(1)$).}
\label{tab:tfd_B}
\end{table}

The one-sided $\operatorname{Re}S_A$ and the mirror-block quantity become negative during the transient, which is allowed for pseudo-entropies. At $t=0$ the reference and the state coincide, $\tau_L=\rho_\beta$ is a density matrix, and $\operatorname{Re}S_A(0)\ge0$ is the thermal block entropy ($4.1$ to $4.4$ at $\beta J=0.5$, $1.8$ to $2.2$ at $\beta J=1$). The negative minima in Table~\ref{tab:tfd_B} are reached after a drop of several units from this value and follow from the complex temperature $\beta+2it$. At $\beta J=0.5$ and $1$ the late-time $\operatorname{Re}S_A$ lies far below the thermal value ($0.36$ to $0.81$ versus $4.1$ to $4.4$ at $\beta J=0.5$). For $\beta J\ge5$ the minimum of $\operatorname{Re}S_A$ is within $0.03$ of its late-time value, so the block pseudo-entropy has essentially no dynamics at low temperature: $\tau_L$ is then very close to the projector on the ground state of $H$, whose phase $e^{-2iE_0t}$ cancels, and $\operatorname{Re}S_A(t)$ equals the ground-state block EE up to $\mathcal O(e^{-\beta\min_k\epsilon_k})$.

\paragraph{Comparison with the two-dimensional CFT.} The one-sided $\operatorname{Re}S_A$ follows the same sequence as for a single interval in a two-dimensional CFT \cite{Goto:2021kln}: it starts at the thermal block entropy at $t=0$, drops to a minimum (negative here, after a drop of several units) and settles at a late-time value close to a ground-state block entropy. In the CFT the late-time limit is the vacuum EE; here it depends on the pairing exponent $\alpha$, as described next.

At late times the one-sided $\operatorname{Re}S_A$ is close to the values $0.78,0.60,0.37,0.31$ of the post-quench ground-state reference in Sec.~\ref{sec:lrk_entropy_results}: it coincides with them for $\beta J\ge5$, and exceeds them by up to $0.016$ at $\beta J=1$ and $0.05$ at $\beta J=0.5$. These values decrease monotonically with increasing $\alpha$ from $0.5$ to $\infty$, that is, the late-time block pseudo-entropy increases with the non-locality of the pairing. The ordering holds at every temperature with differences between neighbouring $\alpha$ far above the standard errors; at $\beta J\ge5$ it is the ground-state ordering, and it carries new information only at $\beta J=0.5,1$. The late-time two-sided pseudo-information is not monotonic in $\alpha$: at $\beta J=0.5$ it is $0.168,0.376,0.329,0.313$ for $\alpha=0.5,1.5,3,\infty$ (the maximum at $\alpha=1.5$ exceeds its neighbours by several standard errors), at $\beta J=1$ the values for $\alpha=1.5,3,\infty$ coincide within errors ($0.126,0.137,0.136$), and only for $\beta J\ge5$ is the ordering monotonic. The $t=0$ value of the mirror-block information is monotonic in $\alpha$ at every temperature.

\begin{figure}[t]
\centering
\includegraphics[width=\textwidth]{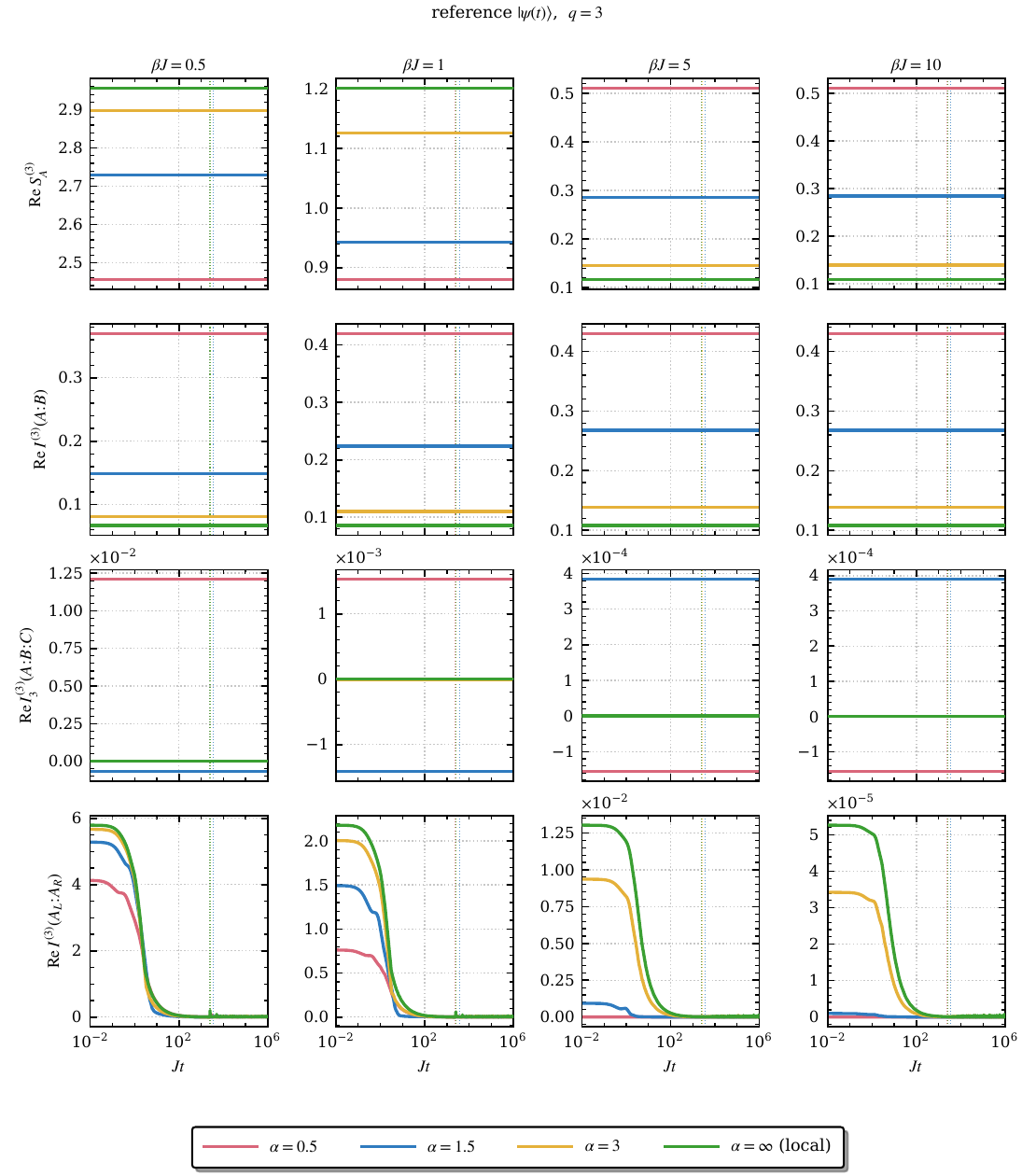}
\caption{Protocol B, self-reference, $n=3$. The one-sided quantities ($S_A$, $I(A\!:\!B)$, $I_3$) are constant to $\lesssim10^{-12}$, as required by $[\rho_\beta,H_L]=0$. The two-sided $I(A_L\!:\!A_R)$ nevertheless decreases with time.}
\label{fig:tfd_longrange_self_q3}
\end{figure}

\paragraph{Self-reference and two-sided correlations.}
For $\phi=\psi(t)$ the left reduction is $\rho_\beta$, so one-sided quantities must be stationary. Over the full time grid, for all $\beta J$, all $\alpha$ and $n=1,2,3$, the variations of $S_A$, $I(A\!:\!B)$ and $I_3$ are $\le10^{-12}$ (Fig.~\ref{fig:tfd_longrange_self_q3}). This tests the one-sided part of the implementation for the self-reference; the transition-matrix case is tested by the ED comparison and the analytic identities of Sec.~\ref{sec:tfd_gaussian}.

At high temperature the two-sided quantity is large at $t=0$ ($\operatorname{Re}I^{(1)}(A_L\!:\!A_R)=8.56$ at $\beta J=0.5$, $\alpha=\infty$, against a maximum $2\ell\ln2\simeq13.9$ for ten sites) and reflects strong thermal correlations between mirror blocks. It decreases with $\beta$ as the TFD approaches a product of ground states, and for $\beta J=10$ it is below $3\times10^{-4}$ at all times and for all $\alpha$. The freeze-out is faster at small $\alpha$: between $\beta J=5$ and $10$ the $t=0$ value drops by factors $\approx1.7\times10^2$, $2.2\times10^2$, $8.9\times10^2$, $2.2\times10^6$ for $\alpha=\infty,3,1.5,0.5$, giving effective activation exponents $\ln(\mathrm{ratio})/\Delta\beta J\approx1.03$, $1.08$, $1.36$, $2.92$. These are to be compared with the gap $\min_k\epsilon_k/J=1.000$, $1.000$, $1.004$, $2.835$ (the minimum over all $k$; over the $|k|>2\pi/\ell$ resolved by a block of $\ell=10$ sites it would be $1.81$, $2.03$, $2.55$, $2.84$). The exponent approaches the gap from above as $\beta$ grows: between $\beta J=10$ and $20$ it is $1.05$, $1.06$, $1.17$ for $\alpha=\infty,3,1.5$ (at $\alpha=0.5$ the value at $\beta J=20$ is at the numerical floor and carries no information). Thermal correlations between mirror blocks thus freeze out as $e^{-\beta\min_k\epsilon_k}$, much earlier at $\alpha=0.5$ because the pairing opens a larger gap, consistent with the exponential suppression $e^{-\beta\epsilon_k}$ of the mode weights in Eq.~\eqref{eq:tfd_lambdabar}.

For the self-reference the evolution factorises as $U_L(t)\otimes U_R(t)$, a local unitary for the bipartition $L|R$, so the entanglement across $L|R$ is conserved and $S(\rho_L)=S(\rho_R)$ is constant. The decrease of the genuine mutual information $I(A_L\!:\!A_R)$ (Fig.~\ref{fig:tfd_longrange_self_q3}) is therefore a redistribution of correlations between the mirror blocks and the rest of each copy, and the TFD entanglement is not destroyed. For the initial reference $I(A_L\!:\!A_R)$ is a pseudo-information with the negative values of Table~\ref{tab:tfd_B}, and it carries no such interpretation. At $\beta J=1$ the temporal standard deviation about the late-time value ($0.04$ to $0.12$) is comparable to the value itself.

\subsection{Joint interpretation and limitations}
\label{sec:tfd_synthesis}

Pseudo-entropic observables in these non-local chains depend jointly on the thermal scale, the dynamical protocol (quench versus symmetric TFD evolution) and the reference state that defines the transition matrix. In Protocol A, lowering the temperature removes the thermal baseline and recovers the pure-state results of Sec.~\ref{sec:numerical} with deviations of order $e^{-\beta\Delta}$ (Table~\ref{tab:tfd_dev}); the plateaus depend on $g$ through the post-quench dispersion and mode occupations, and not through the injected energy alone (Table~\ref{tab:tfd_energy}). In Protocol B the one-sided block quantities with the initial reference are thermal pseudo-entropies at complex temperature $\beta+2it$, resolved block by block, and the global overlap is an exactly solvable SFF whose long-time mean is a sum of strictly decreasing mode weights. The pairing range acts on block pseudo-entropies and mirror-block correlations through the same single-particle spectrum $\epsilon_k$. In both protocols the R\'enyi index reweights the transition spectrum and changes the sign of multipartite combinations such as $I_3^{(n)}$. Because the protocols differ in Hamiltonian, state preparation and geometry, no common ordering in $g$, $\alpha$, $\beta$ or $n$ is extracted.

The main limitations are: (i) both calculations are at fixed $N=10^4$ (the $T=0$ comparison of Protocol A at $N=2000$), with boundary reflections in Protocol A and fast low-weight modes at small $\alpha$ in Protocol B; (ii) Protocol B is a unitary TFD evolution and not a Hamiltonian quench; (iii) quantities over disjoint blocks in the Ising-type chain (for example $S_{A\cup C}$ in $I_3$) are fermionic and differ from spin-chain quantities under the non-local Jordan--Wigner map; (iv) the $n=1$ results use the mode-wise principal logarithm (Sec.~\ref{sec:tfd_definitions}), while integer $n\ge2$ real parts do not depend on it, and only real parts are reported; (v) late-time values are means over $\mathcal W$ estimated from random times, and pointwise values at $Jt\sim10^{6}$ are limited by the double-precision rounding of $\epsilon_kt$; (vi) the models are integrable, so these calculations characterise the redistribution of Gaussian correlations and do not probe non-integrable dynamics. Diagnostics of genuine chaos are discussed in Sec.~\ref{sec:conclusions} and Appendix~\ref{appc:archive}.


\section{Conclusions and outlook}
\label{sec:conclusions}

We have studied how non-locality and the choice of reference state shape the pseudo-entropy, the pseudo-R\'enyi entropies and the multipartite pseudo-information of the transition matrix $\tau^{1|2}=|\psi_1\rangle\langle\psi_2|/\langle\psi_2|\psi_1\rangle$ in Gaussian (quasi-free) systems, where every block quantity follows from a transition covariance matrix (Sec.~\ref{subsec:fw_gaussian}). The models are the non-local free scalar of Ref.~\cite{Shiba:2013jja}, long-range fermionic chains, and their thermal and TFD extensions. As in the Introduction, each statement is labelled exact, numerical within the stated range, or hypothesis. The central results are those of C2 (ground states with different non-locality scales), C3 (quench in long-range chains) and C4 (thermal and TFD constructions); C1 collects exact but elementary relations that support them, and C5 places the sign of the multipartite pseudo-information in the context of chaos. The scalar non-locality scale is $\Lambda_{1,2}$, to distinguish it from the block $A$.

\paragraph{Main results.}
\begin{enumerate}
  \item[\textbf{C1}] \textit{Framework: exact and elementary relations.} For two states of a bipartite system with $\langle\psi_2|\psi_1\rangle\neq0$, $\tau_X^{1|2}$ and $\tau_{\bar X}^{1|2}$ have the same non-zero spectrum, so $S^{(n)}(\tau_X^{1|2})=S^{(n)}(\tau_{\bar X}^{1|2})$ for all $n$ (Prop.~\ref{prop:complementarity}). Hence $I_3(A\!:\!B\!:\!C)\equiv0$ for a complete partition, and $I_3(A\!:\!B\!:\!C)=I_3(A\!:\!B\!:\!D)$ with $D=\overline{A\cup B\cup C}$. For Gaussian $\tau_X$ the spectrum factorises into single-mode weights $a_k=\tfrac12(1+\nu_k)$, $b_k=\tfrac12(1-\nu_k)$ with complex $\nu_k$. The spectral and mode-wise definitions of $S^{(1)}$ differ by $2\pi i\sum_{\boldsymbol s}m_{\boldsymbol s}\lambda_{\boldsymbol s}$ with integer $m_{\boldsymbol s}$ (Prop.~\ref{prop:spec_mode}), so $\operatorname{Re}S^{(n)}$ is branch independent for integer $n\ge2$, while our $n=1$ results use the mode-wise principal logarithm, Eq.~\eqref{eq:branch}. The identity was checked to $1.6\times10^{-13}$, and the two definitions differ at a sizeable fraction of times already for $\ell\ge3$, with $\max|\operatorname{Re}\Delta S|\le1.8\times10^{-3}$ in the long-range Kitaev quench (Table~\ref{tab:specmode}(a)). These relations are exact but elementary consequences of the definitions.

  \item[\textbf{C2}] \textit{Non-local scalar: exact and numerical results.} For two ground states with the same exponent $w$ and scales $\Lambda_{1,2}$ we obtained the transition correlators, Eqs.~\eqref{eq:s3_X} to~\eqref{eq:s3_R}, and the overlap $|\langle\psi_2|\psi_1\rangle|=e^{-N\varepsilon_{12}}$ with the closed-form rate of Eq.~\eqref{eq:s3_eps12}, which depends only on $\delta=\Lambda_1-\Lambda_2$. Its small-mismatch expansion gives the fidelity-susceptibility density $\chi_F/N=1/16$ for $w=1$ and $3/16$ for $w=2$ (Eq.~\eqref{eq:s3_eps12_exp}), and at large $|\delta|$ one has $\varepsilon_{12}\simeq|\delta|/(2\pi)-\tfrac12\ln2$ ($w=1$) and $|\delta|/4-\tfrac12\ln2$ ($w=2$). A similarity relation (Eq.~\eqref{eq:s3_similarity}) shows that, at fixed average kernel $\bar W$, $S^{(n)}(\tau_A^{1|2})$ depends on the mismatch only through the off-diagonal block $\Delta_{AB}$ coupling $A$ to its complement. This Proposition holds for bosonic Gaussian wave functionals with real, symmetric, positive-definite kernels. It is exact but elementary, and its general form is not new: related results exist for $\eta$-pseudo-Hermitian transition matrices \cite{Guo:2024wmj}, as stated in the Introduction. The overlap is extensive and drops out of all normalised quantities, so its decay and the suppression of the block pseudo-entropy are separate effects. Both exact results were verified with arbitrary-precision arithmetic (Sec.~\ref{subsec:s3_gaussian}, App.~\ref{app:overlap_rate}).

  \par\smallskip\noindent\emph{Numerical and hypothesised behaviour.} For $w=1$ and $\Lambda\sim10$ to $10^{3}$, $\operatorname{Re}S(\tau_A^{1|2})$ is non-monotonic in $\Lambda_2$ at fixed $\Lambda_1$: it is largest for comparable scales, with a smooth maximum slightly above $\Lambda_2=\Lambda_1$ (no cusp), and is suppressed when the scales differ (Sec.~\ref{subsec:s3_numerics}). The data satisfy $\Delta S_{12}\le0$, Eq.~\eqref{eq:s3_DeltaS}, on the grid scanned ($w=1$, $\Lambda_1=50$), but violate the stronger bound $\operatorname{Re}S(\tau_A^{1|2})\le\min(S_1,S_2)$ by up to $0.28$ ($w=1$) and $0.77$ ($w=2$) at $\Lambda_1=5$ (Sec.~\ref{subsec:s3_role}, App.~\ref{app:delta_S12}). Neither inequality is derived. For $w=1$ and $\Lambda_2<\Lambda_1$ the symplectic spectrum violates $\nu_k\ge\tfrac12$ (by $10^{-3}$ and below) and $\operatorname{Im}S$ is then branch dependent at the $10^{-3}$ level; for $w=2$ in the earlier scan all $\nu_k$ were real and $\ge\tfrac12$. The four-regime classification of the $\ell$ dependence (Sec.~\ref{subsec:asymptotic_regimes}) is an organising hypothesis. Its original bottleneck form $\operatorname{Re}S\sim\mathcal F(\min(\Lambda_1,\Lambda_2))$ is rejected by the data: the dependence on $\Lambda_1$ for $\Lambda_2<\Lambda_1$ is visible already at $\Lambda_1=200,400$, and the scaling collapse holds only to $5$ to $17\%$.

  \item[\textbf{C3}] \textit{Reference dependence and interaction range in dynamics.} In the long-range Kitaev chain quenched from a product state (Protocol~II) the reference changes both the amplitude and the time dependence of $S_A$, $I_2$, $I_3$, $I_4$. For the reference $|\mathrm{GS}_1\rangle$ the late-time values of all block quantities approach the ground-state values of $\mathrm{GS}_1$ within the measured uncertainty (fixed block, $N\to\infty$ then $t\to\infty$ by dephasing; on a finite ring, in the pre-revival window; Sec.~\ref{sec:lrk_late}, Table~\ref{tab:late}), which replaces a quasiparticle prediction for the stationary pseudo-entropy. The quasiparticle formula, Eq.~\eqref{eq:qp}, reproduces the saturation time of the self-reference entropy but not its transients (Sec.~\ref{sec:lrk_quasiparticle}). The late-time $S_A$ decreases strictly with the pairing exponent $\alpha$ for both references. The non-locality of the pairing shows up in the stationary data as a failure of block-size saturation of the ground-state entropy (logarithmic growth at $\alpha=0.5$, algebraic saturation at $\alpha=1.5$) and as a slowly relaxing self-reference $I_3$ at $\alpha=0.5$. A divergent group velocity at $\alpha<3/2$ does not imply the absence of an information cone \cite{VanRegemortel:2016}, and we ascribe no deviation to it. Since only $\alpha$ and the reference are varied in Protocol~II, the two effects can be read separately: at fixed $\alpha$ the comparison of the EE and PE references isolates the reference, and at fixed reference the dependence on $\alpha$ isolates the range of the pairing (for the PE reference this includes the change of $|\mathrm{GS}_1\rangle$ itself, whose ground-state quantity is the late-time value). This separation is not available in Protocol~I, where $g$ and $N$ are tied (Sec.~\ref{sec:quench_comparison}). In Protocol~I the suppression of the plateau of $\operatorname{Re}S_A^{(n)}$ with the tail strength $g$ is not explained by the injected energy density, which varies by less than $1\%$ and non-monotonically with $g$ (Sec.~\ref{sec:numerical}); since $\alpha=1$ is not Kac rescaled, this is not a variation of the interaction range.

  \item[\textbf{C4}] \textit{Thermal transition matrices and TFD dynamics.} For TFD states of two local Hamiltonians evolved with a long-range Hamiltonian (Protocol~A), raising the temperature raises the initial baseline of $\operatorname{Re}S_A^{(n)}$, lowers the peak of the mutual pseudo-information and reduces the amplitude of $\operatorname{Re}I_3^{(n)}$. For $\beta\ge5$ the pure-state quench is recovered, with maximal deviations $3.5\times10^{-4}$ ($\beta=5$) and $1.4\times10^{-8}$ ($\beta=10$) (Table~\ref{tab:tfd_dev}). For the doubled-space evolution of the long-range Kitaev chain (Protocol~B), the left reduction of the transition matrix with the initial reference is exactly $e^{-zH}/Z(z)$ at complex inverse temperature $z=\beta+2it$, so one-sided block quantities are block-resolved thermal pseudo-entropies \cite{Caputa:2024gve} (Sec.~\ref{sec:tfd_kitaev}). The overlap amplitude is $Z(\beta+2it)/Z(\beta)$, its modulus squared is the normalised SFF $\mathcal F_\beta(2t)$, and the late-time mean of the return rate is the exact sum $\bar\lambda=\tfrac2N\sum_k\ln(1+e^{-\beta\epsilon_k})$, Eq.~\eqref{eq:tfd_lambdabar}, in which each mode carries a weight that decreases monotonically with $\beta\epsilon_k$. The complex-temperature thermal pseudo-entropy is the construction of Ref.~\cite{Caputa:2024gve}, and the single-interval case in two-dimensional CFTs was studied in Ref.~\cite{Goto:2021kln}. Qualitatively, the one-sided $\operatorname{Re}S_A$ follows the same sequence as in the CFT: it starts at the thermal block entropy, drops to a minimum (negative here) and settles at a late-time value close to a ground-state block entropy, which depends on $\alpha$ (Sec.~\ref{sec:tfd_kitaev}); we do not claim a ramp or a plateau in the sense of the SFF for the block quantity. Our contribution here is the lattice setting with a non-local dispersion, the multipartite quantities of several blocks, and the exact late-time return rate obtained mode by mode, as stated in the Introduction. Because $e^{-i(H_L+H_R)t}=U_L\otimes U_R$ is a local unitary for the cut $L|R$, the entanglement between the two copies is conserved, so the decay of $I(A_L\!:\!A_R)$ for the self-reference is a redistribution of correlations between the mirror blocks and the rest of the system. For the initial reference it is a pseudo-information, and we do not interpret it as a loss of correlation.

  \item[\textbf{C5}] \textit{Sign of multipartite pseudo-information.} Sign-changing multipartite pseudo-information does not require chaotic or fast-scrambling dynamics. In the integrable long-range Kitaev chain, $\operatorname{Re}I_3$ and $\operatorname{Re}I_4$ with reference $|\mathrm{GS}_1\rangle$ oscillate between about $-0.11$ and $+0.14$ (largest for $\alpha=0.5$) and relax to the ground-state values (Sec.~\ref{sec:lrk_multi_results}). The sign changes also occur for $\operatorname{Re}I_3^{(2)}$ and $\operatorname{Re}I_3^{(3)}$, which are branch independent (Table~\ref{tab:specmode}(b)). In the Jordan--Wigner-dressed Protocol~I, $\operatorname{Re}I_3^{(1)}$ has a transient minimum of order $-0.1$, $\operatorname{Re}I_3^{(2)}$ is non-negative within plot resolution and $\operatorname{Re}I_3^{(3)}$ is predominantly positive. The sign is therefore fixed jointly by the reference state, the R\'enyi index and the block geometry, and is not a property of $\tau^{1|2}$ alone. Since $\tau^{1|2}$ is neither Hermitian nor positive, $I_3$ obeys neither SSA nor monogamy of mutual information \cite{Hayden:2011ag,Mollabashi:2021xsd}. Negativity of $I_3$ is thus neither a sufficient nor a necessary signature of scrambling in the cases studied. This does not contradict Ref.~\cite{He:2024jog}, which relates pseudo-entropy and pseudo-negativity to spectral signatures of chaos in SYK-type models and, to our reading, does not discuss the sign of $I_3$. Ordinary $I_3$ is itself negative in free quenches (our self-reference data, Sec.~\ref{sec:lrk_multi_results}, and Ref.~\cite{Caceffo:2023hns}), so what is specific to the transition matrix is the dependence on the reference state and on $n$. Exact diagonalisation of an interacting non-local Ising chain with $N\le16$ (App.~\ref{appc:archive}) gives GOE-like level statistics with a small, positive $\operatorname{Re}I_3$, but this is a single small-size sample. For disjoint blocks the multipartite quantities in the fermionic chains refer to fermionic modes, which in general differ from spin-block quantities \cite{Fagotti:2010yr}.
\end{enumerate}

\paragraph{Limitations.}
\begin{itemize}
  \item \emph{Size and finite-size effects.} Lattice results are at fixed $N=10^{4}$ and $\ell=10$; $I_3$ and $I_4$ were compared only at $\ell=10,20,40$ (Table~\ref{tab:ell}), and Protocol~I has no scaling in $N$. For $\alpha<2$, pointwise values differ by $(1$ to $3)\times10^{-2}$ between $N=5000$ and $10^{4}$ (isolated spikes from fast, low-weight modes), whereas window averages shift much less ($\le10^{-4}$ for $S(A|B)$, $\le5\%$ for $I_3$ and $I_4$ except at $\alpha=0.5$). The two kinds of number carry different uncertainties.
  \item \emph{Protocol~I geometry.} Only the block $A$ touches the open boundary, reflections are not isolated, and $g$ and $N$ are tied.
  \item \emph{Branch convention.} The $n=1$ results depend on the principal-branch prescription, Eq.~\eqref{eq:branch}; only integer $n\ge2$ real parts are branch independent.
  \item \emph{Non-local scalar.} Statements in C2 beyond the exact relations are numerical, in the scanned ranges ($w=1$ mainly). The bound on $\Delta S_{12}$ and the four-regime classification are not derived, and $\operatorname{Re}S\le\min(S_1,S_2)$ is violated. For $w=1$ at $\Lambda_2<\Lambda_1$ the symplectic spectrum violates $\nu_k\ge\tfrac12$ at the $10^{-3}$ level (Sec.~\ref{subsec:s3_spectrum}), so positivity of the spectrum cannot be assumed there. We attribute this to the non-positivity of $\tau_A^{1|2}$ and not to numerical error. The Proposition of C2 is bosonic and does not carry over to the fermionic chains without a separate derivation.
  \item \emph{Integrability and saturation.} All fermionic models are integrable and the interacting benchmark is restricted to $N\le16$, so we make no claim about chaos, as in the Introduction. Saturation of block entropies is read off from the computed data and never inferred from the single-particle gap, since the area law is reported to fail only for $\alpha\lesssim1$ \cite{Vodola:2014cgw}.
\end{itemize}

\paragraph{Outlook.}
\begin{enumerate}
  \item \textit{Matrix-product-state calculations.} Transition matrices of non-integrable chains with bare $Z_iZ_j$ couplings should be computed at larger sizes with TEBD or TDVP, at fixed injected energy density. Such states are not Gaussian, so the Gaussian treatment of disjoint blocks \cite{Fagotti:2010yr} does not carry over; disjoint spin blocks remain an open technical problem.
  \item \textit{Spectral statistics of $\tau_A^{1|2}$.} The statistics of the complex spectrum of $\tau_A^{1|2}$ itself, for instance through complex spacing ratios \cite{Sa:2020fpf}, should be compared between Gaussian and chaotic cases. The Gaussian structure of App.~\ref{app:structure} suggests that Gaussian transition matrices are not Ginibre-like, but this is untested.
  \item \textit{Mode analysis of $I_3$.} An eigenvalue $\lambda=|\lambda|e^{i\theta}$ contributes $\operatorname{Re}[-\lambda\operatorname{Log}\lambda]=-|\lambda|\,(\ln|\lambda|\cos\theta-\theta\sin\theta)$ to $\operatorname{Re}S^{(1)}$, so the phases of the single-mode weights $a_k,b_k$ enter beyond their moduli. A mode-resolved decomposition of $\operatorname{Re}I_3$ and $\operatorname{Re}I_4$ would test whether this explains the transient sign changes, which we have not done.
\end{enumerate}


\subsection*{Acknowledgments}
We would like to thank Mohsen Alishahiha for his helpful comments. We also acknowledge the use of AI tools for language editing and refinement of the manuscript.


\appendix
\section{Spectral Properties of Reduced Transition Matrices}
\label{app:eigenvalues}

This appendix collects the spectral properties of the reduced transition matrices used in Secs.~\ref{sec:framework}--\ref{sec:tfd_unified}. We write $\tau_A\equiv\tau_A^{1|2}=\operatorname{Tr}_{\bar A}\big(|\psi_1\rangle\langle\psi_2|\big)/\langle\psi_2|\psi_1\rangle$, with $\langle\psi_2|\psi_1\rangle\neq0$. The operator $\tau_A$ has unit trace, is in general non-Hermitian, and has a complex spectrum $\{\lambda_i\}$. Three properties are kept apart: non-Hermiticity, complexness of the spectrum, and the statistics of the spectrum. Only the first two are established for the models of the main text. The R\'enyi index is $n$ and the momentum is $q$ in the scalar model and $k$ in the fermionic chains, as in Sec.~\ref{sec:framework}.

\subsection{Complex spectra, branches and the real part of the pseudo-entropy}
\label{app:complex_spectra}

For integer $n\ge2$, $S^{(n)}_A=\frac{1}{1-n}\operatorname{Log}\operatorname{Tr}\tau_A^{\,n}$, and $\operatorname{Tr}\tau_A^{\,n}=\sum_i\lambda_i^{\,n}$ is a polynomial in the matrix elements. Hence
\begin{equation}
 \operatorname{Re}S^{(n)}_A=\frac{1}{1-n}\ln\big|\operatorname{Tr}\tau_A^{\,n}\big|
 \label{eq:app_renyi_real}
\end{equation}
does not depend on the branch of the logarithm, while $\operatorname{Im}S^{(n)}_A$ is defined only modulo $2\pi/|1-n|$.

\begin{figure}[tbp]
\centering
\includegraphics[width=0.62\textwidth]{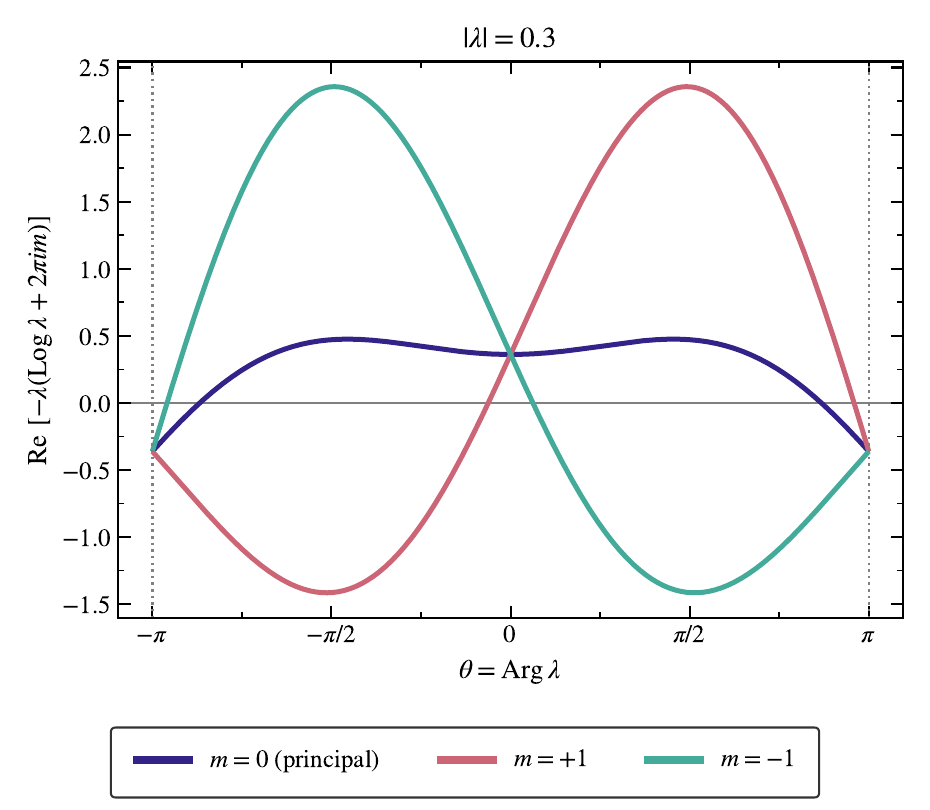}
\caption{$\operatorname{Re}[-\lambda(\operatorname{Log}\lambda+2\pi i m)]$, Eq.~\eqref{eq:app_complex_entropy}, versus $\theta=\operatorname{Arg}\lambda$ at $|\lambda|=0.3$, for $m=0$ (principal branch, black), $m=+1$ (red) and $m=-1$ (blue). Dotted lines: the cut at $\theta=\pm\pi$. The curves coincide at $\theta=0,\pm\pi$; elsewhere the branch dependence is $2\pi m\,r\sin\theta$.}
\label{fig:app_branches}
\end{figure}

For $n=1$, $S_A=\sum_i s(\lambda_i)$ with $s(\lambda)=-\lambda\operatorname{Log}\lambda$. Let $\operatorname{Log}_m\lambda\equiv\operatorname{Log}\lambda+2\pi i m$, $m\in\mathbb Z$, with $m=0$ the principal branch of Eq.~\eqref{eq:branch}, and write $\lambda=re^{i\theta}$, $r>0$, $\theta\in(-\pi,\pi]$. Then
\begin{equation}
 \operatorname{Re}\big[-\lambda\operatorname{Log}_m\lambda\big]
 =-r\ln r\cos\theta+r\,(\theta+2\pi m)\sin\theta .
 \label{eq:app_complex_entropy}
\end{equation}
The following statements are exact consequences of Eq.~\eqref{eq:app_complex_entropy}; Fig.~\ref{fig:app_branches} shows the branches $m=0,\pm1$.
\begin{enumerate}
 \item[(i)] All branches coincide on the real axis ($\sin\theta=0$). On the principal branch $\operatorname{Re}\,s$ is even in $\theta$ and continuous across the cut at $\theta=\pm\pi$; only $\operatorname{Im}\,s$ jumps.
 \item[(ii)] Changing the branch of one eigenvalue by $m$ shifts $\operatorname{Re}\,s$ by $2\pi m\operatorname{Im}\lambda$ and $\operatorname{Im}\,s$ by $-2\pi m\operatorname{Re}\lambda$.
 \item[(iii)] Since $\sum_i\lambda_i=1$, a uniform shift $m_i=m$ changes $\operatorname{Re}S_A$ by $2\pi m\sum_i\operatorname{Im}\lambda_i=0$ and $\operatorname{Im}S_A$ by the constant $-2\pi m$. For real $\tau_A$ the eigenvalues come in conjugate pairs, and a common shift of both members of a pair leaves $\operatorname{Re}\,s$ unchanged.
 \item[(iv)] A non-uniform assignment $\{m_i\}$ changes $\operatorname{Re}S_A$ by $2\pi\sum_i m_i\operatorname{Im}\lambda_i$, which is generally non-zero.
 \item[(v)] Zero eigenvalues do not contribute, since $s(\lambda)\to0$ for $r\to0^+$.
\end{enumerate}
Statement (iv) is the origin of the difference between the spectral and the mode-wise definitions (Sec.~\ref{app:spectrum_fermion}). The principal logarithm of a many-body eigenvalue $\lambda_{\boldsymbol s}$ differs from the sum of single-mode logarithms by $2\pi i\,m_{\boldsymbol s}$, $\operatorname{Log}\lambda_{\boldsymbol s}=\sum_k[s_k\operatorname{Log}a_k+(1-s_k)\operatorname{Log}b_k]+2\pi i\,m_{\boldsymbol s}$ (Sec.~\ref{sec:framework}), so that
\begin{equation}
 S_{\rm spec}-S_{\rm mode}=-2\pi i\sum_{\boldsymbol s}m_{\boldsymbol s}\lambda_{\boldsymbol s},\qquad
 \operatorname{Re}\big(S_{\rm spec}-S_{\rm mode}\big)=2\pi\sum_{\boldsymbol s}m_{\boldsymbol s}\operatorname{Im}\lambda_{\boldsymbol s}.
 \label{eq:app_mode_spec}
\end{equation}
Table~\ref{tab:specmode}(a) gives the size of this difference. Eq.~\eqref{eq:app_complex_entropy} describes one region. The combinations $I_3$ and $I_4$ are inclusion--exclusion sums over regions with different spectra, so it does not by itself fix their sign.

\subsection{Exceptional points}
\label{app:exceptional}

For a one-parameter family of transition matrices (time $t$ or a coupling), the restricted covariance $\Gamma_A$ (or $M_A$ in the bosonic case) is a complex matrix whose eigenvalue pairs $\pm\nu_k$ can coalesce \cite{Bergholtz:2019deh}. An \emph{exceptional point} (EP) is a parameter value at which two $\nu_k$ coalesce and the matrix is not diagonalisable \cite{Heiss:2012dx}.
\begin{enumerate}
 \item[(i)] \emph{Regularity.} $\operatorname{Tr}\tau_A^{\,n}$ is a symmetric polynomial in the eigenvalues, hence a polynomial in the entries of $\Gamma_A$. The same holds for $S_{\rm mode}=\sum_k s_{\rm f}(\nu_k)$ with $s_{\rm f}(\nu)=-a\operatorname{Log}a-b\operatorname{Log}b$, which is even in $\nu$ and analytic as long as no $a_k,b_k$ crosses the cut. These quantities are analytic across an EP, so an EP is not a singularity of $S^{(n)}$.
 \item[(ii)] \emph{Conditioning.} Near a second-order EP a perturbation of relative size $\varsigma$ splits the eigenvalues by $\mathcal O(\sqrt\varsigma)$. Individual $\nu_k$ computed in double precision then lose about half of their digits, while symmetric functions of them do not.
\end{enumerate}
The data are therefore evaluated through symmetric functions (Eq.~\eqref{eq:app_fermion_spectrum} and the traces below). A numerical EP diagnostic along a time series is $\min_{k\ne k'}\min_\pm|\nu_k\mp\nu_{k'}|$ together with the eigenvector condition number of $\Gamma_A$. At a bosonic EP the replica sum additionally requires $|\eta_k|<1$ (Sec.~\ref{app:spectrum_boson}).

\subsection{Gaussian transition matrices: fermionic modes}
\label{app:spectrum_fermion}

Let $\tau_A$ be a fermionic Gaussian operator on $|A|$ modes whose restricted Majorana covariance $\Gamma_A$ has eigenvalue pairs $\pm\nu_k\in\mathbb C$, $k=1,\dots,|A|$. The single-mode weights
\begin{equation}
 a_k=\frac{1+\nu_k}{2},\qquad b_k=\frac{1-\nu_k}{2},\qquad a_k+b_k=1 ,
\end{equation}
are complex in general and are not probabilities. The spectrum of $\tau_A$ is the multiset
\begin{equation}
 \lambda_{\boldsymbol s}=\prod_{k=1}^{|A|}a_k^{\,s_k}\,b_k^{\,1-s_k},\qquad \boldsymbol s\in\{0,1\}^{|A|},
 \label{eq:app_fermion_spectrum}
\end{equation}
so that $\sum_{\boldsymbol s}\lambda_{\boldsymbol s}=\prod_k(a_k+b_k)=1$ and
\begin{equation}
 \operatorname{Tr}\tau_A^{\,n}=\prod_k\big(a_k^{\,n}+b_k^{\,n}\big),\qquad
 \operatorname{Re}S^{(n)}_A=\frac{1}{1-n}\sum_k\ln\big|a_k^{\,n}+b_k^{\,n}\big|,
\end{equation}
which is Eq.~\eqref{eq:fw_gaussian_entropy}. If $\Gamma_A$ is not diagonalisable, Eq.~\eqref{eq:app_fermion_spectrum} still holds by continuity in the matrix elements.

Choosing additive logarithms, $\operatorname{Log}^{\rm add}\lambda_{\boldsymbol s}=\sum_k[s_k\operatorname{Log}a_k+(1-s_k)\operatorname{Log}b_k]$, gives the mode-wise definition of the main text,
\begin{equation}
 S_{\rm mode}=-\sum_{\boldsymbol s}\lambda_{\boldsymbol s}\sum_k\big[s_k\operatorname{Log}a_k+(1-s_k)\operatorname{Log}b_k\big]
 =-\sum_k\big[a_k\operatorname{Log}a_k+b_k\operatorname{Log}b_k\big],
\end{equation}
whereas $S_{\rm spec}=-\sum_{\boldsymbol s}\lambda_{\boldsymbol s}\operatorname{Log}\lambda_{\boldsymbol s}$ uses the principal logarithm of each many-body eigenvalue. They differ by Eq.~\eqref{eq:app_mode_spec}. For integer $n\ge2$ both give the same $\operatorname{Re}S^{(n)}$, Eq.~\eqref{eq:app_renyi_real}.

\subsection{Gaussian transition matrices: bosonic modes}
\label{app:spectrum_boson}

For the free scalar of Sec.~\ref{sec:nonlocal_pseudo} the transition matrix is a bosonic Gaussian operator. Normalise the covariance so that the vacuum has $\nu=\tfrac12$ and define
\begin{equation}
 \eta_k=\frac{\nu_k-\tfrac12}{\nu_k+\tfrac12}.
\end{equation}
Since $|\eta_k|<1$ if and only if $|\nu_k-\tfrac12|<|\nu_k+\tfrac12|$, the condition is equivalent to $\operatorname{Re}\nu_k>0$. If it holds for all $k$, the spectrum is the infinite geometric multiset
\begin{equation}
 \lambda_{\boldsymbol m}=\prod_k(1-\eta_k)\,\eta_k^{\,m_k},\qquad m_k=0,1,2,\dots,
\end{equation}
with $\sum_{\boldsymbol m}\lambda_{\boldsymbol m}=1$ and
\begin{equation}
 \operatorname{Tr}\tau_A^{\,n}=\prod_k\frac{1}{(\nu_k+\tfrac12)^n-(\nu_k-\tfrac12)^n},\qquad
 S_A=\sum_k\Big[(\nu_k+\tfrac12)\operatorname{Log}(\nu_k+\tfrac12)-(\nu_k-\tfrac12)\operatorname{Log}(\nu_k-\tfrac12)\Big],
\end{equation}
where $S_A$ again uses additive logarithms. For real $\nu_k>\tfrac12$ one has $0<\eta_k<1$ and the branch is immaterial; for complex $\nu_k$ the condition $\operatorname{Re}\nu_k>0$ must be checked. The fermionic formula \eqref{eq:app_fermion_spectrum} must not be used for the scalar model.

\subsection{What the Gaussian structure does and does not imply}
\label{app:structure}

For both statistics the spectrum is fixed by $|A|$ complex numbers $\nu_k$, whereas a generic non-Hermitian matrix of the same size has of order $d_A^2$ independent entries ($d_A=2^{|A|}$ for fermions). Gaussian transition matrices are therefore strongly structured and are not described by ensembles with independent entries such as Ginibre \cite{Ginibre:1965zz}; this says nothing about their local eigenvalue statistics. The factorisation \eqref{eq:app_fermion_spectrum} follows from the quasi-free form of the states and the quadratic Hamiltonians and is not equivalent to integrability. The sign-indefinite multipartite pseudo-information of the main text comes from inclusion--exclusion over regions with different mode sets $\{\nu_k^{(X)}\}$ and complex single-mode weights. It occurs in free models and so cannot by itself diagnose chaos (Sec.~\ref{sec:tfd_synthesis}). Its scaling with region size is not studied.

\subsection{Spectral statistics of transition matrices: an open test}
\label{app:outlook}

Appendix~\ref{appc:archive} uses the consecutive-gap ratio of real levels \cite{Atas:2013gvn}, which characterises $H$ and not $\tau_A$. Testing the spectrum of $\tau_A$ requires the complex spacing ratio $z=(\lambda^{\rm NN}-\lambda)/(\lambda^{\rm NNN}-\lambda)$ built from the nearest and next-to-nearest neighbour (NNN) in the complex plane \cite{Sa:2020fpf}. Its distribution is flat in the unit disk for uncorrelated eigenvalues and shows level repulsion for Ginibre-type spectra \cite{Sa:2020fpf,DusaWettig:2022}. Whether reduced transition matrices of interacting systems approach a Ginibre-type class is open. A meaningful test needs a defined family of transition matrices, symmetry-resolved sectors, trace-normalised spectra and spectral windows, since $|\lambda|$ spans many orders of magnitude. Related work links pseudo-entropy to SFFs in SYK models \cite{He:2024jog,Caputa:2024gve} and to random ensembles \cite{Chen:2025ibe}. None of this is computed here.

\subsection{Numerical checks of the statements of Sec.~\ref{sec:framework}}
\label{app:sec2_checks}

All checks use the long-range Kitaev quench of Sec.~\ref{sec:longrange_kitaev_results} ($N=10^{4}$, antiperiodic ring, $h_1=1.5J$, $D=J$, $h_0\to\infty$), $\alpha\in\{0.5,1.5,3,\infty\}$, and 300 log-spaced times in $[10^{-2},10^{3}]$, in double precision. The kernel $d_k=2D\operatorname{Im}\mathrm{Li}_\alpha(e^{ik})$ is evaluated from the convergent expansion of the polylogarithm and reproduces the stored data of Sec.~\ref{sec:longrange_kitaev_results} to $2\times10^{-12}$.
\begin{itemize}
  \item \emph{Proposition~\ref{prop:spec_mode}.} For $\ell=2,\dots,6$ both sides of Eq.~\eqref{eq:fw_spec_mode} were computed independently (enumerating the $2^\ell$ eigenvalues) and agree to $1.6\times10^{-13}$.
  \item \emph{Closed forms.} Eq.~\eqref{eq:fw_renyi23} agrees with $\frac1{1-n}\ln|\sum_{\boldsymbol s}\lambda_{\boldsymbol s}^n|$ to $1.3\times10^{-15}$ for $n=2,3$.
  \item \emph{Singular points.} For the subsets entering $I_3$ with $\ell=10$ and reference $|{\rm GS}_1\rangle$, $\min_{t,k}|1+\nu_k^2|\ge0.99$ and $\min_{t,k}|1+3\nu_k^2|\ge1.05$ on the sampled times, so the peaks of $\operatorname{Re}S^{(n)}$ are not near-misses of the zeros of $\operatorname{Tr}\tau^n$ for $n=2,3$.
  \item \emph{Branch-independent sign changes.} $\operatorname{Re}I_3^{(2)}$ and $\operatorname{Re}I_3^{(3)}$ change sign in the same quench (Table~\ref{tab:specmode}(b)), independently of the logarithm convention.
\end{itemize}

\begin{table}[tbp]
\centering\small
\begin{tabular}{@{}cccc@{}}
\toprule
\multicolumn{4}{@{}l}{(a) $S_{\rm spec}$ versus $S_{\rm mode}$, reference $|{\rm GS}_1\rangle$, over the four $\alpha$} \\
$\ell$ & fraction of times with some $m_{\boldsymbol s}\neq0$ & $\max|\operatorname{Re}\Delta S|$ & $\max|\operatorname{Im}\Delta S|$ \\
\midrule
2 & $0$--$0.003$ & $1.2\times10^{-4}$ & $1.1\times10^{-3}$ \\
3 & $0.13$--$0.24$ & $1.8\times10^{-3}$ & $4.6\times10^{-3}$ \\
4 & $0.33$--$0.43$ & $1.4\times10^{-3}$ & $5.0\times10^{-3}$ \\
5 & $0.43$--$0.51$ & $1.5\times10^{-3}$ & $2.7\times10^{-3}$ \\
6 & $0.50$--$0.60$ & $9.3\times10^{-4}$ & $1.3\times10^{-2}$ \\
\bottomrule
\end{tabular}

\vspace{1.2ex}
\begin{tabular}{@{}cccc@{}}
\toprule
\multicolumn{4}{@{}l}{(b) range of $\operatorname{Re}I_3^{(n)}$, $\ell=10$, reference $|{\rm GS}_1\rangle$} \\
$\alpha$ & $n=1$ & $n=2$ & $n=3$ \\
\midrule
0.5 & $[-0.084,+0.097]$ & $[-0.032,+0.028]$ & $[-0.060,+0.047]$ \\
1.5 & $[-0.055,+0.057]$ & $[-0.007,+0.007]$ & $[-0.010,+0.010]$ \\
3 & $[-0.014,+0.012]$ & $[-0.0014,+0.0012]$ & $[-0.0017,+0.0015]$ \\
$\infty$ & $[-0.009,+0.006]$ & $[-0.0006,+0.0007]$ & $[-0.0007,+0.0008]$ \\
\bottomrule
\end{tabular}
\caption{Numerical checks of Sec.~\ref{sec:framework}. (a) $\Delta S=S_{\rm spec}-S_{\rm mode}$, Eq.~\eqref{eq:app_mode_spec}, for a block of $\ell$ sites. (b) Ranges over time of $\operatorname{Re}I_3^{(n)}$ (the $n=1$ column is the mode-wise definition; the ranges for $n=2,3$ are taken on 400 log-spaced times, those for $n=1$ from the stored production data).}
\label{tab:specmode}
\end{table}


\section{Gaussian Transition Covariances and Asymptotic Scaling in the Non-Local Scalar Model}
\label{app:asymptotic_pseudo}

This appendix collects the Gaussian algebra behind Sec.~\ref{sec:nonlocal_pseudo} and the arguments behind the four-regime classification of Sec.~\ref{subsec:asymptotic_regimes}. Three kinds of statements are separated: (a)~\emph{exact identities}, which follow from the transition correlators \eqref{eq:s3_X}--\eqref{eq:s3_R}; (b)~\emph{asymptotic expectations}, stated as hypotheses and not derived; and (c)~\emph{numerical observations}, valid in the ranges of Sec.~\ref{subsec:s3_numerics}. We write $\omega_i\equiv\omega_{\Lambda_i}$ and
\begin{equation}
  f_w(q)\equiv(2-2\cos q)^{w/2},\qquad \omega_\Lambda(q)=e^{\Lambda f_w(q)/2},\qquad w\in\{1,2\}.
  \label{eq:as_fw}
\end{equation}

\subsection{Kernel and the two length scales}
\label{app:single_state_asymptotics}

For $|q|\ll1$, $f_w(q)=|q|^{w}\,[1+\mathcal O(q^{2})]$, hence
\begin{equation}
  \omega_\Lambda(q)=e^{\Lambda|q|^{w}/2}\,\big[1+\mathcal O\big(\Lambda|q|^{w+2}\big)\big],\qquad \Lambda|q|^{w+2}\ll1 .
  \label{eq:as_lowq}
\end{equation}
The exponent is of order one at $q_*\sim \Lambda^{-1/w}$, which defines an infrared length $\xi_{\rm IR}\sim \Lambda^{1/w}$ for $\Lambda\gg1$.

The single-state EE $S_i(\ell)\equiv S(\rho_A^{(i)})$ of a block of $\ell$ sites has a crossover at $\ell_*\sim \Lambda$ \cite{Shiba:2013jja,Pirmoradian:2025nxw}. This differs from $\xi_{\rm IR}$: for $w=2$ the two scale as $\Lambda$ and $\Lambda^{1/2}$, and for $w=1$ no relation between them is derived. Only $\ell_*\sim \Lambda$ is used. The single-state input is the pair of relations obtained in Refs.~\cite{Shiba:2013jja,Pirmoradian:2025nxw} from numerics supported by analytic estimates,
\begin{align}
  S_i(\ell)&\simeq c_1^{(w)}\Lambda_i\,\ell, \qquad 1\ll\ell\ll \Lambda_i,\quad \Lambda_i\gg1, \label{eq:as_vol}\\
  S_i(\ell)&\simeq c_2^{(w)}\Lambda_i^{2}, \qquad \ell\gg \Lambda_i\gg1, \label{eq:as_sat}
\end{align}
with $c_1^{(w)}\simeq w/2$ and $c_2^{(w)}$ a numerical constant (Sec.~\ref{subsec:s3_single_state}). They are not derived here and serve only to organise the regimes below.

\subsection{Similarity relation and the transmitted block}
\label{app:similarity}

Let $W_{1,2}$ be the frequency matrices of the two states, $\psi_a\propto\exp(-\tfrac12\phi^TW_a\phi)$, and
\begin{equation}
 \bar W=\tfrac12(W_1+W_2),\qquad \Delta=W_1-W_2,\qquad \mathsf S=e^{-\frac14\phi^T\Delta\phi}.
\end{equation}

\paragraph{Identity.}
Since $W_{1,2}=\bar W\pm\tfrac12\Delta$, one has $\psi_1=\mathsf S\,\bar\psi$ and $\psi_2=\mathsf S^{-1}\bar\psi$ with $\bar\psi\propto e^{-\frac12\phi^T\bar W\phi}$. The operator $\mathsf S$ is real and depends only on the $\phi_n$, so $\langle\psi_2|=\langle\bar\psi|\mathsf S^{-1}$, $\langle\psi_2|\psi_1\rangle=\langle\bar\psi|\bar\psi\rangle$, and
\begin{equation}
  \tau^{1|2}=\mathsf S\,\bar\rho\,\mathsf S^{-1},\qquad
  \bar\rho=\frac{|\bar\psi\rangle\langle\bar\psi|}{\langle\bar\psi|\bar\psi\rangle}.
  \label{eq:app_similarity}
\end{equation}
Thus $\tau^{1|2}$ is the image of a pure Hermitian Gaussian state under a non-unitary similarity transformation. In expectation values, $\operatorname{Tr}(\tau^{1|2}O)=\operatorname{Tr}(\bar\rho\,\mathsf S^{-1}O\,\mathsf S)$, and the map $O\to\mathsf S^{-1}O\,\mathsf S$ acts on the canonical operators as the complex symplectic shear
\begin{equation}
 \phi\to\phi,\qquad \pi\to\pi+\tfrac i2\Delta\phi,\qquad
 \Sigma=\begin{pmatrix}\mathbb 1&0\\ \tfrac i2\Delta&\mathbb 1\end{pmatrix}.
\end{equation}

\paragraph{Transmitted-block result.}
Let $A$ be a block and $B$ its complement. Then $\mathsf S=\mathsf S_A\mathsf S_B\mathsf S_{AB}$ with $\mathsf S_A=e^{-\frac14\phi_A^T\Delta_{AA}\phi_A}$, $\mathsf S_B=e^{-\frac14\phi_B^T\Delta_{BB}\phi_B}$ and $\mathsf S_{AB}=e^{-\frac12\phi_A^T\Delta_{AB}\phi_B}$, and all factors commute. $\mathsf S_A$ acts on $A$ only and passes through the partial trace over $B$. $\mathsf S_B$ drops out by cyclicity, $\operatorname{Tr}_B[\mathsf S_BO\,\mathsf S_B^{-1}]=\operatorname{Tr}_BO$. Therefore
\begin{equation}
  \tau_A^{1|2}=\mathsf S_A\,\hat\tau_A\,\mathsf S_A^{-1},\qquad
  \hat\tau_A=\operatorname{Tr}_B\!\big[\mathsf S_{AB}\,\bar\rho\,\mathsf S_{AB}^{-1}\big],
  \label{eq:app_tauhat}
\end{equation}
and $\tau_A^{1|2}$ and $\hat\tau_A$ have the same spectrum. For Gaussian operators $\mathsf S_A$ is a symplectic shear $\Sigma_A$ on the $2\ell$ canonical variables of $A$. The covariance transforms as $\Gamma\to\Sigma_A\Gamma\Sigma_A^T$ and, because $\Sigma_A^T\mathbb J\Sigma_A=\mathbb J$, $M=i\mathbb J\Gamma$ maps to $\Sigma_A^{-T}M\,\Sigma_A^{T}$, so the symplectic spectrum is unchanged. This avoids any domain question for the unbounded operator $\mathsf S_A$ \cite{Weedbrook:2011wxo}.

\begin{quote}
\textbf{Proposition B.1.} At fixed $\bar W$ the spectrum of $\tau_A^{1|2}$, and hence $S^{(n)}(\tau_A^{1|2})$ for every $n$ including the imaginary parts, depends on $\Delta=W_1-W_2$ only through its off-diagonal block $\Delta_{AB}$. If $\Delta_{AB}=0$ then $S^{(n)}(\tau_A^{1|2})=S^{(n)}(\bar\rho_A)$.
\end{quote}

Since $\tau^{1|2}$ has rank one, the same holds for $B$ (Proposition~\ref{prop:complementarity}). For the translation-invariant family, $\Delta_{mn}=\int\frac{dq}{2\pi}e^{iq(m-n)}[\omega_{\Lambda_1}(q)-\omega_{\Lambda_2}(q)]$ is non-zero for all pairs when $\Lambda_1\neq \Lambda_2$. So $\Delta_{AB}$ never vanishes and the mismatch enters through a \emph{cross-block} quantity, while the overlap rate below is an \emph{extensive} (bulk) one. In covariance form, with $\Delta'\equiv\Delta_{AB}\oplus\Delta_{BA}$ ($\Delta_{AA}=\Delta_{BB}=0$),
\begin{equation}
  X'=X,\qquad R'=\tfrac i4\,\bar W^{-1}\Delta',\qquad P'=\tfrac12\bar W-\tfrac18\,\Delta'\bar W^{-1}\Delta',
  \label{eq:app_Delta_prime}
\end{equation}
which reproduce the full $S(\tau_A^{1|2})$ to the precision of the arithmetic (Table~\ref{tab:s3_similarity}). The Proposition is elementary and not claimed to be new in general form: related statements for $\eta$-pseudo-Hermitian transition matrices are in Ref.~\cite{Guo:2024wmj}, and the behaviour under local operations is in Ref.~\cite{Nakata:2020luh}.

\subsection{Overlap rate}
\label{app:overlap_rate}

For commuting $W_{1,2}$ the Gaussian integral gives, per momentum mode,
\begin{equation}
 |\langle\psi_2|\psi_1\rangle|_q=\big[4\omega_1\omega_2/(\omega_1+\omega_2)^2\big]^{1/4}.
\end{equation}
With $\ln\omega_1-\ln\omega_2=\tfrac12\delta f_w$ and $\delta=\Lambda_1-\Lambda_2$, the bracket equals $\operatorname{sech}^2(\delta f_w/4)$, so $|\langle\psi_2|\psi_1\rangle|=e^{-N\varepsilon_{12}}$ with
\begin{equation}
  \varepsilon_{12}=\frac12\int_{-\pi}^{\pi}\frac{dq}{2\pi}\,\ln\cosh\frac{\delta f_w(q)}{4}\;\ge0 .
  \label{eq:app_eps12}
\end{equation}
It depends on $(\Lambda_1,\Lambda_2)$ only through $\delta$ and vanishes if and only if $\delta=0$. Using $\ln\cosh x=\tfrac12x^2-\tfrac1{12}x^4+\dots$ for small and $\ln\cosh x=|x|-\ln2+\mathcal O(e^{-2|x|})$ for large argument, together with
\begin{equation}
 \int\frac{dq}{2\pi}f_1^2=2,\quad \int\frac{dq}{2\pi}f_2^2=6,\quad
 \int\frac{dq}{2\pi}f_1=\frac4\pi,\quad \int\frac{dq}{2\pi}f_2=2,
\end{equation}
one finds
\begin{align}
 \varepsilon_{12}&=\frac{\delta^2}{64}\int\frac{dq}{2\pi}f_w^2+\mathcal O(\delta^4)
 =\begin{cases}\delta^2/32&(w=1)\\3\delta^2/32&(w=2)\end{cases}
 \label{eq:app_eps12_exp}\\
 \varepsilon_{12}&\simeq\frac{|\delta|}{8}\int\frac{dq}{2\pi}f_w-\frac{\ln2}{2}
 =\begin{cases}\dfrac{|\delta|}{2\pi}-\dfrac{\ln2}{2}&(w=1)\\[6pt]\dfrac{|\delta|}{4}-\dfrac{\ln2}{2}&(w=2)\end{cases}
 \notag
\end{align}
The second line holds for $|\delta|\to\infty$. The quadratic coefficient is the fidelity-susceptibility density with respect to $\Lambda$: with $\ln|\langle\psi(\Lambda)|\psi(\Lambda+\delta)\rangle|=-\tfrac12\chi_F\delta^2+\dots$ one has $\chi_F/N=2\varepsilon_{12}/\delta^2=1/16$ ($w=1$) and $3/16$ ($w=2$). All pseudo-entropies are ratios and do not depend on the factor $e^{-N\varepsilon_{12}}$.

\subsection{Transition correlators in momentum space}
\label{app:transition_covariance}

Because $[W_1,W_2]=0$, the correlators \eqref{eq:s3_X}--\eqref{eq:s3_R} of $\tau^{1|2}=|\psi_1\rangle\langle\psi_2|/\langle\psi_2|\psi_1\rangle$ are diagonal in momentum. With
\begin{equation}
  \Lambda_{\rm m}\equiv\tfrac12(\Lambda_1+\Lambda_2),\qquad \delta\equiv \Lambda_1-\Lambda_2 ,\qquad \omega_1+\omega_2=2e^{\Lambda_{\rm m}f_w/2}\cosh(\delta f_w/4),
\end{equation}
the symbols $x_q,p_q,r_q$ of Eq.~\eqref{eq:s3_purity} are
\begin{align}
  x_q&=\frac{e^{-\Lambda_{\rm m} f_w(q)/2}}{2\cosh[\delta f_w(q)/4]},\label{eq:as_x}\\
  p_q&=\frac{e^{+\Lambda_{\rm m} f_w(q)/2}}{2\cosh[\delta f_w(q)/4]},\label{eq:as_p}\\
  r_q&=\frac i2\tanh\!\Big[\frac{\delta}{4}f_w(q)\Big],\label{eq:as_r}
\end{align}
and the blocks are $X_{rs}=\int_{-\pi}^{\pi}\frac{dq}{2\pi}x_qe^{iq(r-s)}$, likewise for $P_{rs}$ and $R_{rs}$ (on a ring of $N$ sites, $\int\frac{dq}{2\pi}\to N^{-1}\sum_{q_k}$ and the matrices are circulant). These are exact, with the following consequences.
\begin{enumerate}
  \item[(i)] For $\delta=0$: $x_q=1/(2\omega_\Lambda)$, $p_q=\omega_\Lambda/2$, $r_q=0$.
  \item[(ii)] $x_q$ and $p_q$ are the ground-state symbols at the mean scale $\Lambda_{\rm m}$ times the common filter $\operatorname{sech}[\delta f_w/4]$. The mismatch generates $r_q$, which is odd in $\delta$, vanishes at $q=0$ and grows monotonically with $f_w(q)$.
  \item[(iii)] For $|\delta|f_w\gg1$: $x_q\simeq1/\omega_{\max}$, $p_q\simeq\omega_{\min}$, $r_q\simeq\tfrac i2\operatorname{sgn}\delta$. At high momentum the position correlator is set by the more non-local kernel and the momentum correlator by the less non-local one.
  \item[(iv)] $R$ is symmetric and purely imaginary for $\Lambda_1\neq \Lambda_2$. It reflects the non-Hermiticity of $\tau^{1|2}$ and not time-reversal breaking, since both wave functionals are real. A non-zero $R_A$ does not by itself imply a complex pseudo-entropy.
\end{enumerate}

\paragraph{Restriction and spectrum.}
The covariance $\Gamma_A$ of Eq.~\eqref{eq:s3_Gamma} is obtained by restricting the full-lattice matrices to $A$ \emph{after} they are formed; it cannot be assembled from restricted single-state covariances. The symplectic spectrum $\{\pm\nu_k\}$ is the spectrum of $M_A$, Eq.~\eqref{eq:s3_M}. The function $s(\nu)=(\nu+\tfrac12)\operatorname{Log}(\nu+\tfrac12)-(\nu-\tfrac12)\operatorname{Log}(\nu-\tfrac12)$ is not even in $\nu$ on the principal branch, so $S(\tau_A^{1|2})=\sum_ks(\nu_k)$ is evaluated with one representative per pair, chosen with $\operatorname{Re}\nu_k>0$. By Sec.~\ref{app:spectrum_boson} this is exactly the condition $|\eta_k|<1$ for convergence of the replica sum; for real $\nu_k\ge\tfrac12$ it gives $0\le\eta_k<1$ and a real $S$ without branch ambiguity.

The reality of the spectrum is numerical: for $w=2$ and the parameter sets of Fig.~\ref{fig:pe_scalar_combined} we find at $120$--$150$ digits $\nu_k\ge\tfrac12$ and $|\operatorname{Im}\nu_k|\lesssim10^{-140}$ (Sec.~\ref{subsec:s3_gaussian}). Nothing is claimed for $w=1$. Continuity in $\Lambda_1-\Lambda_2$ from the symmetric point does not guarantee a real spectrum, since EPs of the non-Hermitian $M_A$ can produce collisions (Sec.~\ref{app:exceptional}).

\subsection{Purity of the full-lattice operator and the absence of an extensive term}
\label{app:purity_density}

By Eqs.~\eqref{eq:as_x}--\eqref{eq:as_r},
\begin{equation}
  x_qp_q-r_q^{2}=\frac{1}{4\cosh^{2}(\delta f_w/4)}+\frac14\tanh^{2}\!\Big(\frac{\delta f_w}{4}\Big)=\frac14 ,
\end{equation}
so the $2\times2$ symbol has eigenvalues $\pm\tfrac12$ at every $q$ and for every $\Lambda_1,\Lambda_2$.
The entropy density therefore vanishes identically,
\begin{equation}
  \int\frac{dq}{2\pi}\,s\big(\tfrac12\big)=0 .
\end{equation}
At fixed $\Lambda_1,\Lambda_2$ no term linear in $\ell$ can survive as $\ell\to\infty$, and any ``volume-law'' behaviour is an
intermediate-size window, as for the single-state entropies
\eqref{eq:as_vol}--\eqref{eq:as_sat}.
That the remainder tends to a finite, $\ell$-independent constant is the Regime~II expectation below.
A proof would need a Szeg\H{o}--Widom-type analysis of the non-Hermitian block-Toeplitz symbol,
whose entropy functional is singular at $\nu=\tfrac12$; it is not attempted.

\subsection{Scaling expectations}
\label{app:four_regimes}

Pseudo-entropy depends on the full transition covariance and cannot be inferred from $S_1$ and $S_2$ alone. The following hypotheses (cf.\ Table~\ref{tab:s3_regimes}) are motivated by \eqref{eq:as_vol}--\eqref{eq:as_sat} and by the symbols \eqref{eq:as_x}--\eqref{eq:as_r}.

\paragraph{Regime~I ($\Lambda_1,\Lambda_2\gg\ell\gg1$).}
Both references are in their volume-law window. We expect $\operatorname{Re}S(\tau_A^{1|2})\sim C_{12}(\Lambda_1,\Lambda_2)\,\ell$ for $\ell\ll \Lambda_{1,2}$, with $C_{12}\to c_1^{(w)}\Lambda$ as $\Lambda_1,\Lambda_2\to \Lambda$ and otherwise fixed by the transition spectrum and not by $S_{1,2}$. By Sec.~\ref{app:purity_density} this holds only in a finite window in $\ell$.

\paragraph{Regime~II ($\ell\gg \Lambda_1,\Lambda_2\gg1$).}
Both single-state entropies are saturated, and the vanishing entropy density implies $\operatorname{Re}S(\tau_A^{1|2})\to S_\infty(\Lambda_1,\Lambda_2)$, independent of $\ell$ and to be extracted from the transition covariance.

\paragraph{Regimes~III and IV ($\Lambda_1\gg\ell\gg \Lambda_2\gg1$ and $\Lambda_2\gg\ell\gg \Lambda_1\gg1$).}
One reference is in the volume-law window and the other is saturated. By property~(iii) the high-momentum part of $\Gamma_A$ is controlled by the less non-local state. This suggests that the extensive contribution of the more non-local state is not inherited, and that $\operatorname{Re}S(\tau_A^{1|2})$ is controlled mainly by $\min(\Lambda_1,\Lambda_2)$ (the \emph{bottleneck} hypothesis). The numerics of Sec.~\ref{subsec:s3_numerics} support this only partly: for $\Lambda_2<\Lambda_1$ the curves for different $\Lambda_1$ coincide and depend on $\Lambda_2$ alone, whereas for $\Lambda_2>\Lambda_1$ a residual slow decrease with $\Lambda_2$ remains. A dependence on $\min(\Lambda_1,\Lambda_2)$ alone is therefore not established; a decisive test needs scale ratios well away from unity and a collapse analysis.

\subsection{Comparison with the average entropy}
\label{app:delta_S12}

Define
\begin{equation}
  \Delta S_{12}\equiv\operatorname{Re}S\big(\tau_A^{1|2}\big)-\tfrac12\Big[S\big(\rho_A^{(1)}\big)+S\big(\rho_A^{(2)}\big)\Big],
  \label{eq:as_DeltaS}
\end{equation}
which vanishes for $\Lambda_1=\Lambda_2$. The inequality $\Delta S_{12}\le0$ has been observed for transitions within one phase of free scalar theories \cite{Mollabashi:2020yie,Mollabashi:2021xsd}. It is empirical, not a theorem, and unrelated to SSA. Two statements must be distinguished:
\begin{equation}
  \text{(a)}\ \ \operatorname{Re}S\le\min(S_1,S_2),\qquad\qquad
  \text{(b)}\ \ \Delta S_{12}\le0\iff\operatorname{Re}S\le\tfrac12(S_1+S_2).
\end{equation}
(a) implies $\Delta S_{12}\le-\tfrac12|S_1-S_2|\le0$, but (b) does not imply (a): for $\operatorname{Re}S=\min(S_1,S_2)+\varsigma$ one has $\Delta S_{12}=\varsigma-\tfrac12|S_1-S_2|$, which can still be negative. Statement (a) does \emph{not} hold in the present family: in a scan at small non-locality ($\Lambda_1=5$, $\ell=6,16$, $2\lesssim \Lambda_2\lesssim9$) the pseudo-entropy exceeds $\min(S_1,S_2)$ by up to $\approx0.7$ (Sec.~\ref{subsec:asymptotic_regimes}). Hence (b) cannot be derived from (a), and $\Delta S_{12}\le0$ is not used in any argument of the main text. For the interacting spin chain $\Delta S_{12}$ can have either sign (Appendix~\ref{appc:sec:deltaS12}).


\section{Exploratory Finite-Size Study of an Interacting Non-Local Ising Chain}
\label{appc:archive}

\subsection{Purpose and scope}
\label{appc:sec:status}

The models of the main text are quadratic in Majorana operators. This appendix asks how an all-to-all coupling affects the ground-state pseudo-entropy and the quantities derived from it, $\Delta S_{12}$, $I(A\!:\!B)$ and $I_3(A\!:\!B\!:\!C)$, in a small spin chain whose Hamiltonian is not free-fermionic \cite{Pirmoradian:2025xxl}. We use ED for $N\le16$ spins and compare three controls: the integrable point, a local non-integrable point, and non-local points. The study is exploratory. With $N\le16$, one block geometry and ground-state references, it cannot establish scaling with $N$ or subsystem size, and it says nothing about the thermodynamic limit. Level statistics characterise $H$ and not the static ground-state transition matrices, so scrambling is not probed. ``Chaotic'' means only level statistics consistent with the GOE in the stated sectors.

\subsection{Model, normalization and integrability breaking}
\label{appc:sec:ising_model}

For $N$ spins with Pauli operators $X_i,Z_i$ we use
\begin{equation}
  H(J,h_x,h_z,g)=-J\sum_{i=1}^{N-1}Z_iZ_{i+1}-h_x\sum_{i=1}^{N}X_i-h_z\sum_{i=1}^{N}Z_i-\frac{g}{N}\sum_{i<j}Z_iZ_j ,
  \label{eq:ising_hamiltonian}
\end{equation}
an open chain with $g\ge0$. With $M_z=\sum_iZ_i$ and $Z_i^2=\mathbb 1$ the last term equals $-\frac{g}{2N}(M_z^{2}-N)$. In the fully polarized state its energy is $-g(N-1)/2$, which is extensive: this is the Kac normalization of a Curie--Weiss (Lipkin--Meshkov--Glick type) coupling \cite{Meshkov:1965btx}, whereas a prefactor $g/\sqrt N$ would give an energy growing as $N^{3/2}$. The sum includes the pairs $|i-j|=1$, which shifts $J$ by $g/N$; this overlap is not subtracted.

\paragraph{Notation and normalization.}
The reference states are the ground states of $H_a=H(J_a,\allowbreak h_{x,a},\allowbreak h_{z,a},\allowbreak g_a)$ with $a=1,2$. In the scans versus $J_2$, $J_1$ and $J_2$ are the nearest-neighbour couplings of $H_1$ and $H_2$; no next-nearest-neighbour coupling is used. The Mathematica scripts write the last term of Eq.~\eqref{eq:ising_hamiltonian} as
\begin{equation}
 -\frac{\tilde g}{\sqrt N}\sum_{i<j}Z_iZ_j ,\qquad \tilde g=\frac{g}{\sqrt N},
\end{equation}
so that $g=4\tilde g$ at $N=16$. All figures use the same four values $g=0$, $0.6$, $1.0$, $2.0$, i.e.\ $\tilde g=0$, $0.15$, $0.25$, $0.5$:
\begin{center}
\small
\begin{tabular}{@{}lccccc@{}}
\toprule
legend value $\tilde g$ & $0.01$ & $0.1$ & $0.15$ & $0.25$ & $0.5$ \\
$g$ of Eq.~\eqref{eq:ising_hamiltonian} & $0.04$ & $0.4$ & $0.6$ & $1.0$ & $2.0$ \\
\bottomrule
\end{tabular}
\end{center}

\paragraph{Integrability breaking and controls.}
For $h_z=g=0$ the model is the TFIM, free-fermionic after the Jordan--Wigner transformation. The terms $h_z\neq0$ and $g\neq0$ each break the quadratic structure: $Z_i$ carries a string and $Z_iZ_j$ is not bilinear. Only $g$ introduces all-to-all coupling, so changing $h_z$ or $g$ changes the strength of integrability breaking as well as the range of interaction. The three controls are (I)~the integrable point $h_z=g=0$; (L)~a \emph{local non-integrable} point $g=0$, $h_z=0.5$; (NL)~non-local points $g>0$ at the same $h_z$. Since $J=h_x=1$ is the critical point of the TFIM, finite-size crossover effects are expected near (I).

\paragraph{Entanglement regime of the reference states.}
For $H_1=H(1,1,0.5,g)$ and $A=\{1,\dots,4\}$ at $N=16$, $S(\rho_A^{(1)})$ is $6.0\times10^{-3}$, $2.0\times10^{-3}$, $1.1\times10^{-3}$ and $3.7\times10^{-4}$ for $g=0,\,0.6,\,1.0,\,2.0$. The $h_z=0.5$ references are close to product states, so all pseudo-entropic quantities here are small.

\subsection{Symmetries and level-spacing statistics}
\label{appc:sec:numerics}

Let $\Pi=\prod_iX_i$ be the spin flip and $\mathcal I$ the reflection $i\to N+1-i$. Since $\Pi Z_i\Pi=-Z_i$ and all interaction terms are bilinear in $Z$, $[\Pi,H]=0$ if and only if $h_z=0$; for uniform couplings $[\mathcal I,H]=0$ always, and $[\Pi,\mathcal I]=0$. Hence
\begin{equation}
  h_z=0:\ \ \text{four sectors }(\Pi,\mathcal I)=(\pm,\pm);\qquad h_z\neq0:\ \ \text{two sectors }\mathcal I=\pm .
\end{equation}
Level statistics are computed with all unitary symmetries resolved, in the sector $(\Pi,\mathcal I)=(+,+)$ for $h_z=0$ and $\mathcal I=+$ for $h_z\neq0$; mixing sectors produces spurious Poisson-like statistics. We use the ratio of consecutive spacings \cite{Oganesyan:2007wpd,Atas:2013gvn},
\begin{equation}
  r_n=\frac{\min(s_n,s_{n+1})}{\max(s_n,s_{n+1})},\qquad s_n=E_{n+1}-E_n ,
\end{equation}
which needs no unfolding, with $\langle r\rangle_{\rm P}=2\ln2-1\simeq0.3863$ (Poisson) and $\langle r\rangle_{\rm GOE}\simeq0.5307$ (large GOE matrices; the Wigner-surmise value $4-2\sqrt3\simeq0.5359$ applies to small matrices) \cite{Atas:2013gvn}. $H$ is real symmetric in the computational basis, so the relevant class is the GOE (see also Ref.~\cite{Haake:2010fgh}); the Ginibre ensemble applies to non-Hermitian matrices and is irrelevant for the spectrum of $H$. The average $\langle r\rangle$ is taken over the central half of the levels of each sector.

\begin{table}[tbp]
\centering
\small
\begin{tabular}{@{}lccc@{}}
\toprule
Point ($J=h_x=1$) & $N=10$ & $N=12$ & $N=14$ \\
\midrule
(I) integrable, $h_z=0$, $g=0$ & $0.409(27)$ & $0.390(12)$ & $0.411(6)$ \\
(L) local non-integrable, $h_z=0.5$, $g=0$ & $0.531(16)$ & $0.520(8)$ & $0.529(4)$ \\
(NL) $h_z=0.5$, $g=0.6$ & $0.519(15)$ & $0.530(8)$ & $0.543(4)$ \\
(NL) $h_z=0.5$, $g=2.0$ & $0.518(16)$ & $0.531(8)$ & $0.528(4)$ \\
\bottomrule
\end{tabular}
\caption{Symmetry-resolved $\langle r\rangle$ from the central half of the levels (Poisson: $0.386$; GOE: $0.531$). Sectors: $(\Pi,\mathcal I)=(+,+)$ for (I), with dimensions $272,\,1056,\,4160$; $\mathcal I=+$ for the other rows, with dimensions $528,\,2080,\,8256$. The number in parentheses is the standard error of the mean of $r_n$ in the last digits, computed assuming independent $r_n$.}
\label{appc:tab:rvalues}
\end{table}

Table~\ref{appc:tab:rvalues} shows that $\langle r\rangle$ at (I) is close to the Poisson value (it lies $0.004$--$0.025$ above it), and that all points with $h_z=0.5$ lie within about $0.015$ of the GOE value, the local control (L) being as GOE-like as the non-local points. Level statistics therefore do not distinguish (L) from (NL), whereas the pseudo-information does (below). They concern $H$ and do not imply that the ground-state transition matrices carry any chaotic feature.

\subsection{Reference states, block geometry and numerical controls}
\label{appc:sec:states}

The transition matrix $\tau^{1|2}$, its reduction $\tau_A^{1|2}$, the R\'enyi and von Neumann pseudo-entropies and the branch are defined in Sec.~\ref{sec:framework}. In ED, $S(\tau_A^{1|2})$ is evaluated from the eigenvalues of $\tau_A^{1|2}$, Eq.~\eqref{eq:entropy_sum} (spectral definition). $I(A\!:\!B)$ and $I_3(A\!:\!B\!:\!C)$ are the combinations \eqref{eq:fw_MI} and \eqref{eq:fw_I3} of $\operatorname{Re}S$, with the sign convention in which $I_3\le0$ is monogamy of mutual information for density matrices; for $\tau_A^{1|2}$ the sign is unconstrained. For $h_z=0$ the ground state is taken in the sector $\Pi=+1$; for $h_z\neq0$ it is unique. The overlap $\mathcal O_{12}=|\langle\psi_2|\psi_1\rangle|$ is monitored at every point.

\paragraph{Block geometry.}
Blocks are contiguous, ordered from site $1$, and the \emph{environment is never empty}:
\begin{itemize}
 \item $N=16$ (all figures): $A=\{1,\dots,4\}$, $B=\{5,\dots,8\}$, $C=\{9,\dots,12\}$, $D=\{13,\dots,16\}$, so $|A|+|B|+|C|=12<N$.
 \item $N$-scan (Table~\ref{appc:tab:i3N}): $\ell=3$, $A=\{1,2,3\}$, $B=\{4,5,6\}$, $C=\{7,8,9\}$, and $D$ the remaining $N-9\ge1$ sites.
\end{itemize}
This matters because for a complete partition $I_3$ vanishes identically (Proposition~\ref{prop:complementarity} and its Corollary): $\tau_X$ and $\tau_{\bar X}$ share the same non-zero spectrum, so $S_A=S_{BC}$, $S_B=S_{AC}$, $S_C=S_{AB}$ and $S_{ABC}=0$.

\paragraph{Complementarity test of the code.}
At $g=0.6$, $h_z=0.5$, $J_1=1$, $J_2=0.5$: (i)~for the complete partition $N=12$, $A,B,C$ of four sites each, $|I_3(A\!:\!B\!:\!C)|<10^{-15}$, and $S_A$ and $S_{BC}$ agree to machine precision; (ii)~at $N=16$ with $D\neq\emptyset$, $I_3(A\!:\!B\!:\!C)=3.17340922\times10^{-5}$ and $I_3(A\!:\!B\!:\!D)=3.17340922\times10^{-5}$ agree to $10^{-14}$, as statement~(b) of the Corollary requires.

\paragraph{Numerical controls.}
Ground states are obtained to relative tolerance $10^{-13}$ and, for $N=10,12$, cross-checked against dense diagonalization (four digits in $I_3$ even at $|I_3|\sim10^{-9}$). Reduced transition matrices are diagonalized densely; $\operatorname{Tr}\tau_A^{1|2}=1$ holds to $3\times10^{-15}$ and eigenvalues with $|\lambda|<10^{-15}$ are discarded ($0\operatorname{Log}0\equiv0$). Since the ground states are real, $\tau_A^{1|2}$ is real, its spectrum consists of complex-conjugate pairs and $\operatorname{Im}I_3$ vanishes to machine precision at all reported points; only $\operatorname{Re}I_3$ is shown.

\begin{table}[tbp]
\centering
\small
\begin{tabular}{@{}p{0.17\textwidth}p{0.05\textwidth}p{0.22\textwidth}p{0.22\textwidth}p{0.2\textwidth}@{}}
\toprule
Figure / table & $N$ & $H_1=(J_1,h_{x,1},h_{z,1},g_1)$ & $H_2=(J_2,h_{x,2},h_{z,2},g_2)$ & scanned; blocks \\
\midrule
Figs.~\ref{fig:pseudo_entropy_j2}, \ref{appc:mutual_combined}(a), \ref{appc:tripartite_combined}(a) & $16$ & $(J_1,1,0.5,g)$, $J_1\in\{1,2\}$ & $(J_2,1,0.5,g)$ & $J_2\in[0,3]$; $A$, $A,B$, $A,B,C$ \\
Figs.~\ref{appc:mutual_combined}(b), \ref{appc:tripartite_combined}(b) & $16$ & $(1,h_{x,1},0.5,g)$, $h_{x,1}\in\{1,2\}$ & $(1,h_{x,2},0.5,g)$ & $h_{x,2}\in[0,6]$; $A,B$, $A,B,C$ \\
Fig.~\ref{appc:deltaS}(a) & $16$ & $(1,1,0.5,g)$ & $(1,h_{x,2},0.5,g)$ & $h_{x,2}\in[-2,2]$; $A$ \\
Fig.~\ref{appc:deltaS}(b) & $16$ & $(1,1,0.5,1.0)$ & $(1,1,h_{z,2},g_2)$ & $g_2\in[-8,8]$; $A$ \\
Tables~\ref{appc:tab:i3N}, \ref{appc:tab:i3g} & $10$--$16$ & $(1,1,h_z,g)$ & $(0.5,1,h_z,g)$ & --; $A,B,C$ \\
Table~\ref{appc:tab:rvalues} & $10$--$14$ & $H(1,1,h_z,g)$ & --- & --- \\
\bottomrule
\end{tabular}
\caption{Parameters of the ED calculations. In every row $g_1=g_2=g\in\{0,0.6,1.0,2.0\}$ unless $g_2$ is the scanned variable; $A=\{1,\dots,4\}$, $B=\{5,\dots,8\}$, $C=\{9,\dots,12\}$ at $N=16$ and $\ell=3$ blocks in the $N$-scan (Sec.~\ref{appc:sec:states}). The $J_2$ and $h_{x,2}$ scans have two panels each ($J_1=1,2$ and $h_{x,1}=1,2$).}
\label{appc:tab:protocols}
\end{table}

\subsection{Static pseudo-entropy and the comparison with the average entropy}
\label{appc:sec:deltaS12}

We use $\Delta S_{12}$ as defined in Eq.~\eqref{eq:as_DeltaS}.

\begin{figure}[tbp]
\centering
\includegraphics[width=\textwidth]{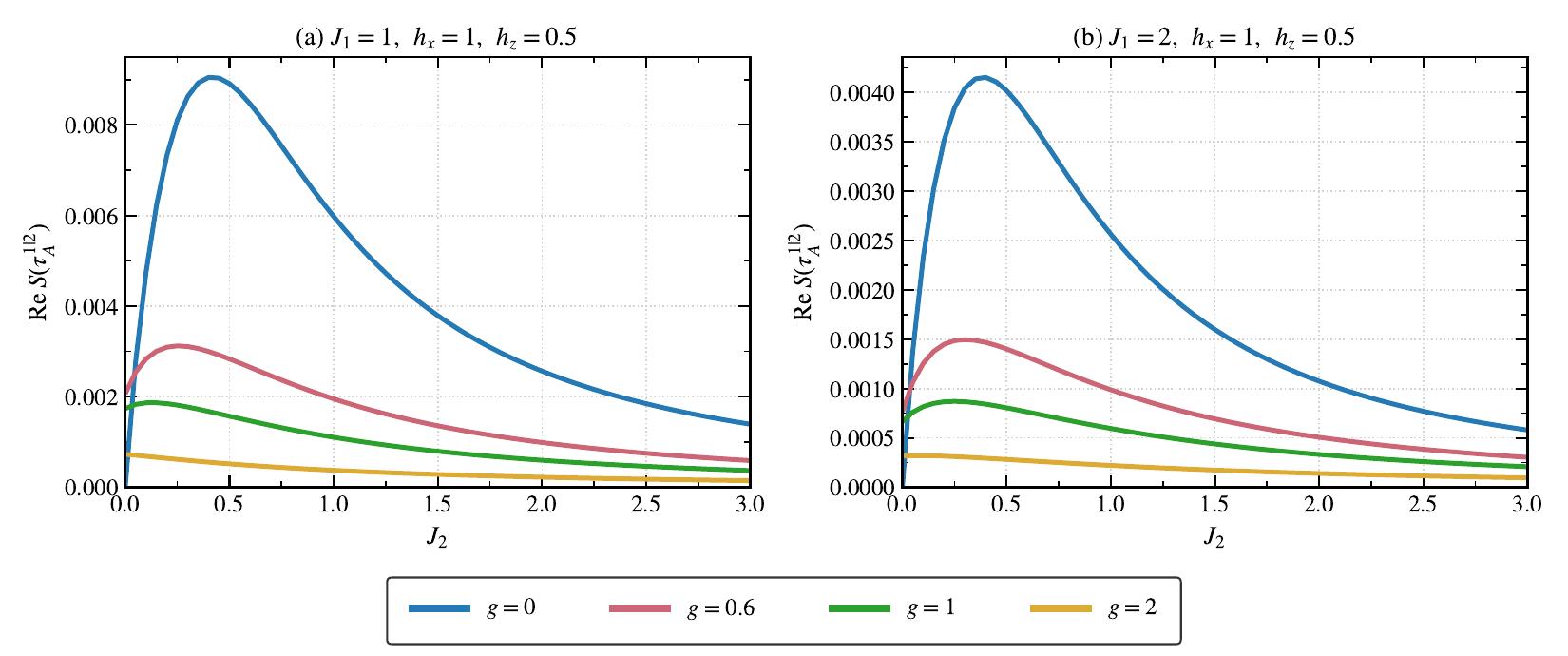}
\caption{Pseudo-entropy $\operatorname{Re}S(\tau_A^{1|2})$, $A=\{1,\dots,4\}$, versus $J_2$ at $N=16$ ($h_x=1$, $h_z=0.5$) for (a)~$J_1=1$ and (b)~$J_1=2$, with $g_1=g_2=g\in\{0,0.6,1.0,2.0\}$. The reference Hamiltonians are those of Table~\ref{appc:tab:protocols}. The imaginary part vanishes at all points.}
\label{fig:pseudo_entropy_j2}
\end{figure}

Figure~\ref{fig:pseudo_entropy_j2} shows a non-monotonic dependence of the pseudo-entropy on $J_2$ at $g=0$, with a maximum $9.1\times10^{-3}$ at $J_2=0.40$ for $J_1=1$ ($4.2\times10^{-3}$ at $J_2=0.40$ for $J_1=2$). For $g>0$ the maximum moves to smaller $J_2$ and decreases: $3.1\times10^{-3}$ ($J_2=0.25$), $1.9\times10^{-3}$ ($J_2=0.15$) and $7.3\times10^{-4}$ ($J_2=0$) for $g=0.6,\,1.0,\,2.0$ at $J_1=1$. These values are of the order of the entanglement entropies of the references, $S(\rho_A^{(1)})=6.0\times10^{-3},\,2.0\times10^{-3},\,1.1\times10^{-3},\,3.7\times10^{-4}$ (Sec.~\ref{appc:sec:ising_model}). Both $h_z$ and $g$ break free-fermion integrability, so the $g$ dependence is read against the local control $g=0$ of the same figure. Explanations in terms of reduced overlap or ``mode mixing'' would need the transition spectrum, which is not analysed here.

The sign of $\Delta S_{12}$ along this sweep is not definite. For $J_1=1$, $h_z=0.5$ and $g=0$, $\Delta S_{12}>0$ for $0<J_2\lesssim0.45$ (maximum $+1.1\times10^{-3}$ at $J_2\simeq0.2$) and $\Delta S_{12}<0$ for larger $J_2$, whereas for $g=0.6$ it is negative at all sampled $J_2\in[0.1,3]$.

\begin{figure}[tbp]
\centering
\begin{minipage}[b]{0.48\textwidth}
    \centering
    \includegraphics[width=\textwidth]{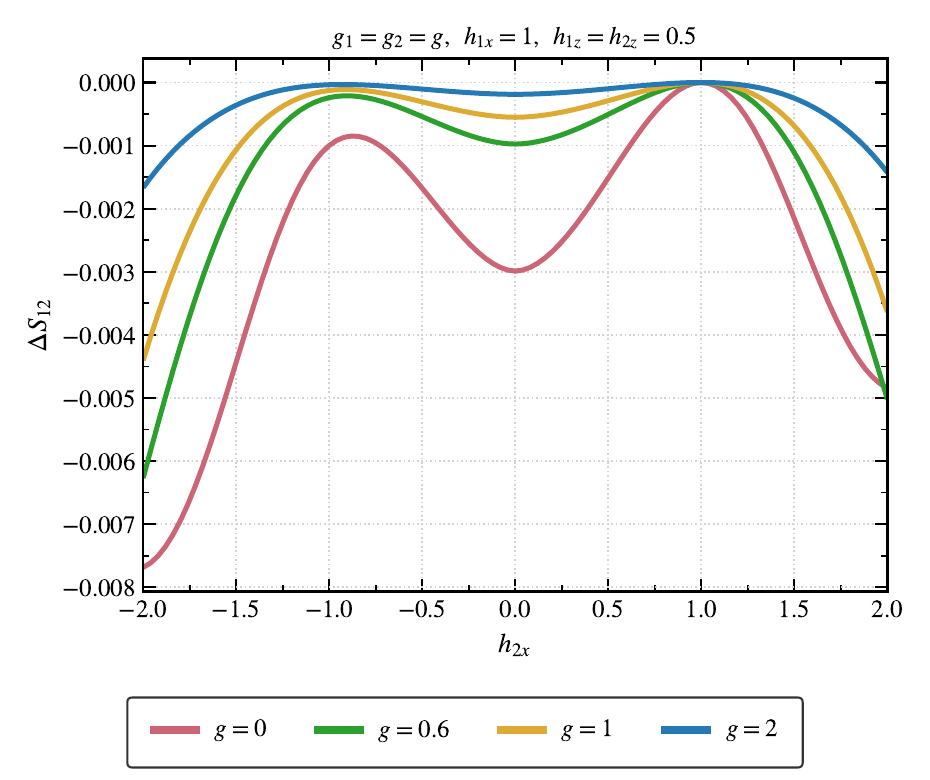}
    \centerline{(a)}
\end{minipage}
\hfill
\begin{minipage}[b]{0.48\textwidth}
    \centering
    \includegraphics[width=\textwidth]{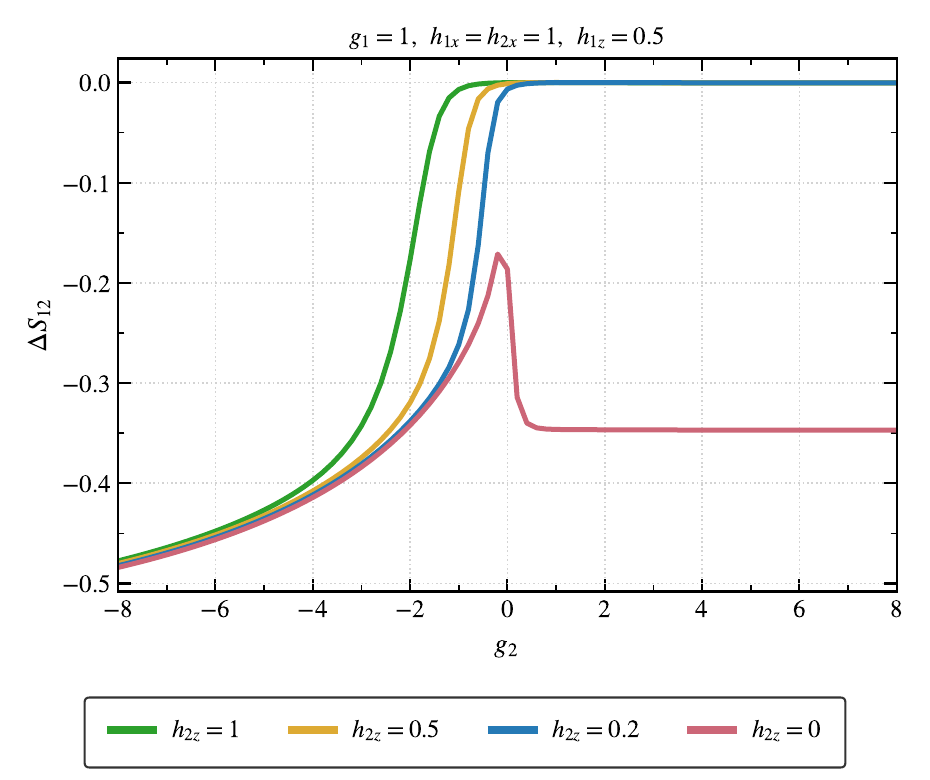}
    \centerline{(b)}
\end{minipage}
\caption{$\Delta S_{12}$ for the interacting chain ($N=16$, $A=\{1,\dots,4\}$). \textbf{(a)}~Versus the transverse field $h_{x,2}$ of $H_2$ for $g_1=g_2=g\in\{0,0.6,1.0,2.0\}$; fixed $h_{x,1}=1$, $h_{z,1}=h_{z,2}=0.5$, $J_1=J_2=1$. \textbf{(b)}~Versus the non-local coupling $g_2$ of $H_2$ for the longitudinal fields $h_{z,2}\in\{1,0.5,0.2,0\}$; fixed $g_1=1.0$, $h_{x,1}=h_{x,2}=1$, $h_{z,1}=0.5$. For $h_{z,2}=0$ the state $|\psi_2\rangle$ is the ground state in the sector $\Pi=+1$. Both curves vanish when $H_2=H_1$ (at $h_{x,2}=1$ in (a); at $g_2=1$, $h_{z,2}=0.5$ in (b)). Remaining parameters: Table~\ref{appc:tab:protocols}.}
\label{appc:deltaS}
\end{figure}

At all points shown in Fig.~\ref{appc:deltaS}, $\Delta S_{12}\le0$ within numerical accuracy. In panel~(a) the minimum is $-7.7\times10^{-3}$ at $g=0$ and its magnitude decreases with $g$ ($-6.3\times10^{-3}$, $-4.4\times10^{-3}$, $-1.7\times10^{-3}$ for $g=0.6,\,1.0,\,2.0$); in panel~(b) $\Delta S_{12}$ approaches $-0.48$ at $|g_2|=8$. Together with the positive values along the $J_2$ sweep at $g=0$, this shows that the inequality depends on the parameter set and is not a property of the interacting chain as such. This is consistent with free theories \cite{Mollabashi:2020yie,Mollabashi:2021xsd}, where the sign may depend on whether the two states lie in the same phase; $h_{x,2}$ crosses the critical region of the unperturbed chain in panel~(a). The sharp feature near $g_2\simeq-0.2$ for $h_{z,2}=0$ in panel~(b) is a finite-size effect: the two lowest levels of $H_2$ approach each other.

\subsection{Multipartite pseudo-information}
\label{appc:sec:chaos_diagnostics}

For density matrices $I(A\!:\!B)\ge0$, and $I_3\le0$ for holographic states, whereas generic spin-chain ground states do not satisfy $I_3\le0$; for $\tau_A^{1|2}$ none of these relations is guaranteed (Sec.~\ref{subsec:fw_inclusion}).

\begin{figure}[tbp]
\centering
\includegraphics[width=\textwidth]{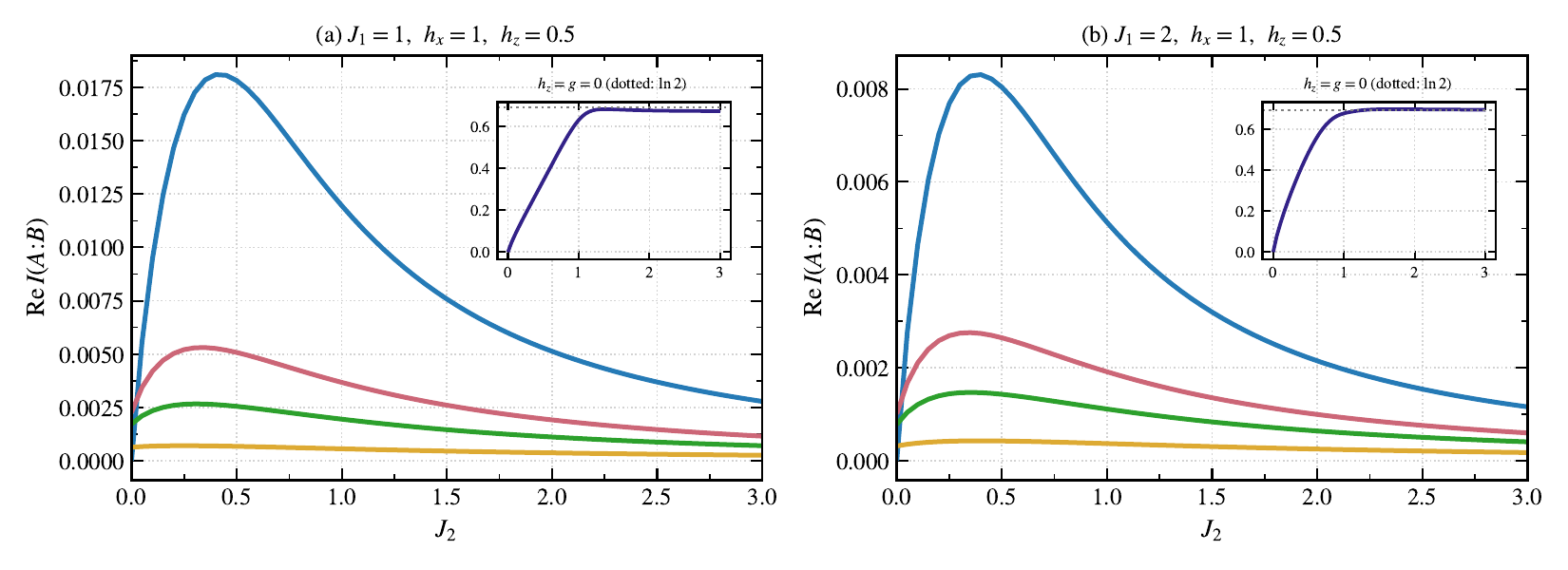}\\[1ex]
\includegraphics[width=\textwidth]{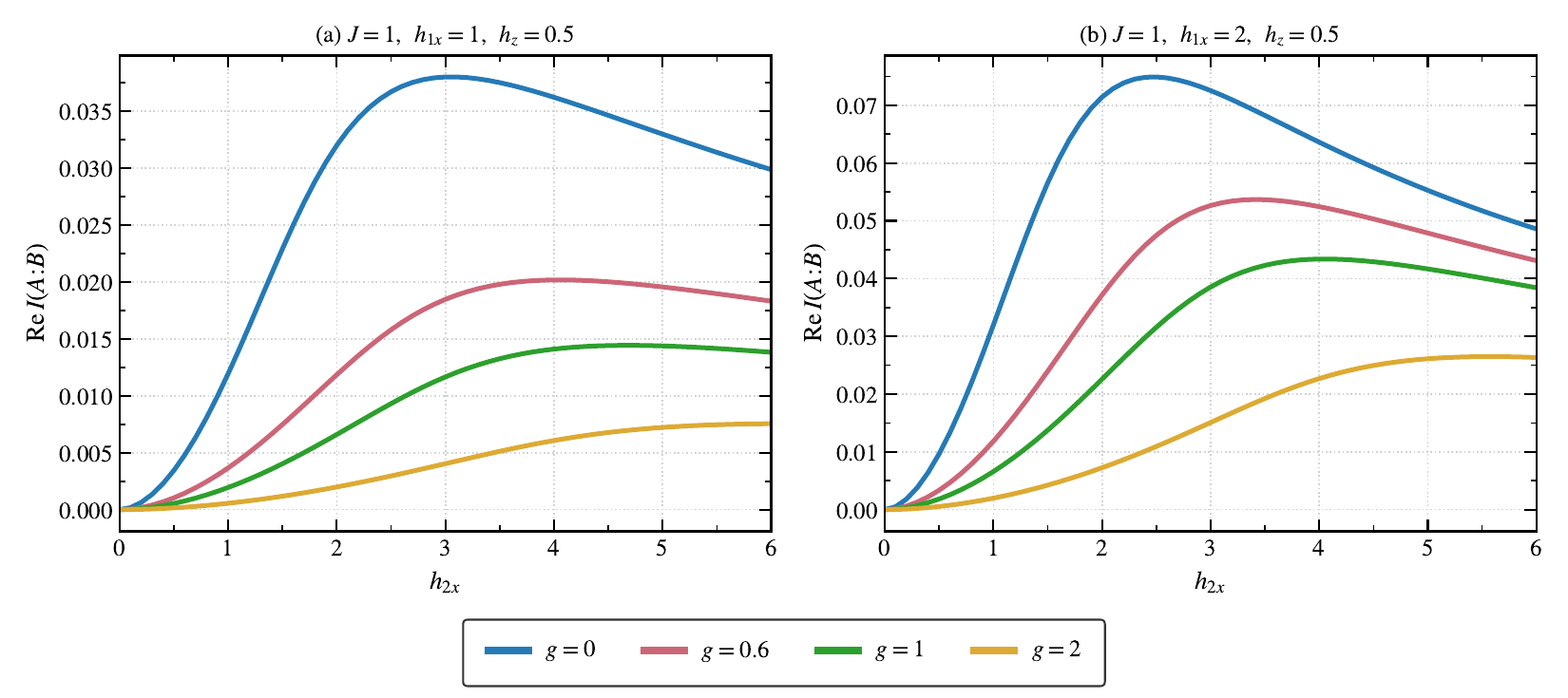}
\caption{Mutual pseudo-information $\operatorname{Re}I(A\!:\!B)$ between the adjacent blocks $A=\{1,\dots,4\}$, $B=\{5,\dots,8\}$ at $N=16$, $h_z=0.5$, $g\in\{0,0.6,1.0,2.0\}$. Top: versus $J_2$ for (a)~$J_1=1$, (b)~$J_1=2$; the insets show the integrable point $h_z=g=0$ (dotted line: $\ln2$). Bottom: versus $h_{x,2}$ for (a)~$h_{x,1}=1$, (b)~$h_{x,1}=2$ ($J=1$). Parameters as in Table~\ref{appc:tab:protocols}.}
\label{appc:mutual_combined}
\end{figure}

In the sampled parameter sets $\operatorname{Re}I(A\!:\!B)\ge-1.3\times10^{-15}$, i.e.\ non-negative to numerical precision, with a dependence on $J_2$ and $h_{x,2}$ similar to the ordinary mutual information. This positivity is not read as a constraint.

\begin{figure}[tbp]
\centering
\includegraphics[width=\textwidth]{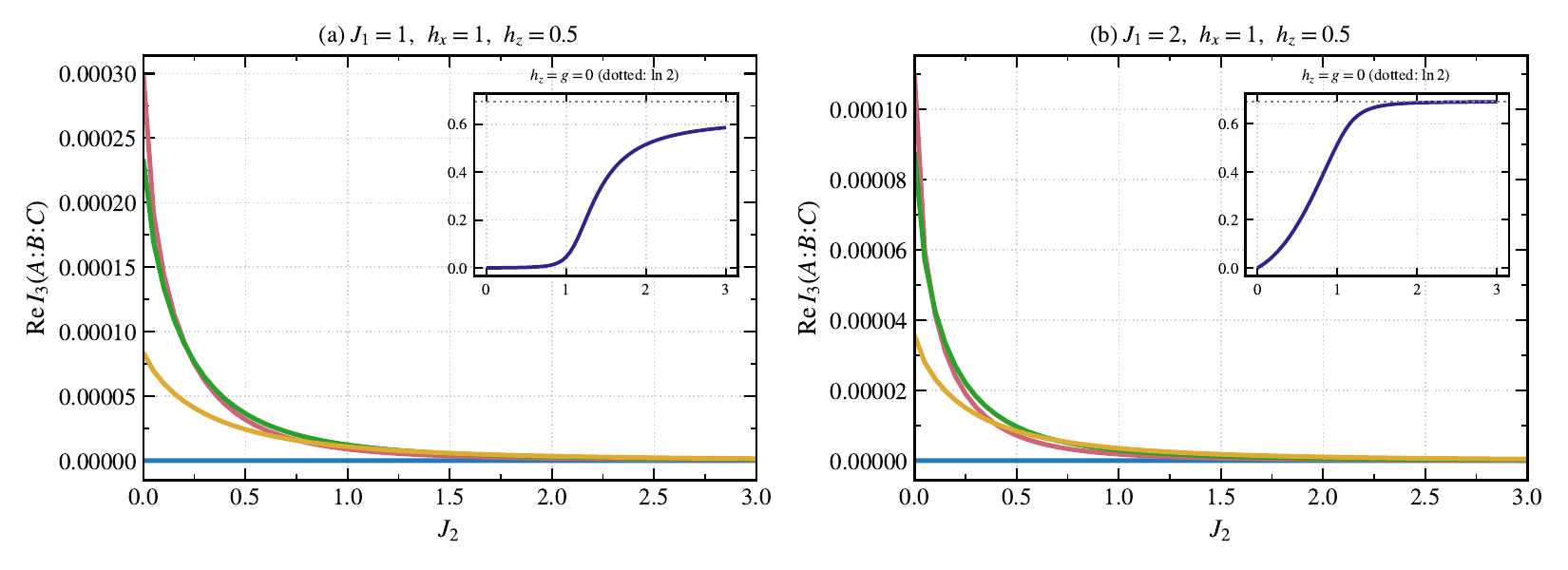}\\[1ex]
\includegraphics[width=\textwidth]{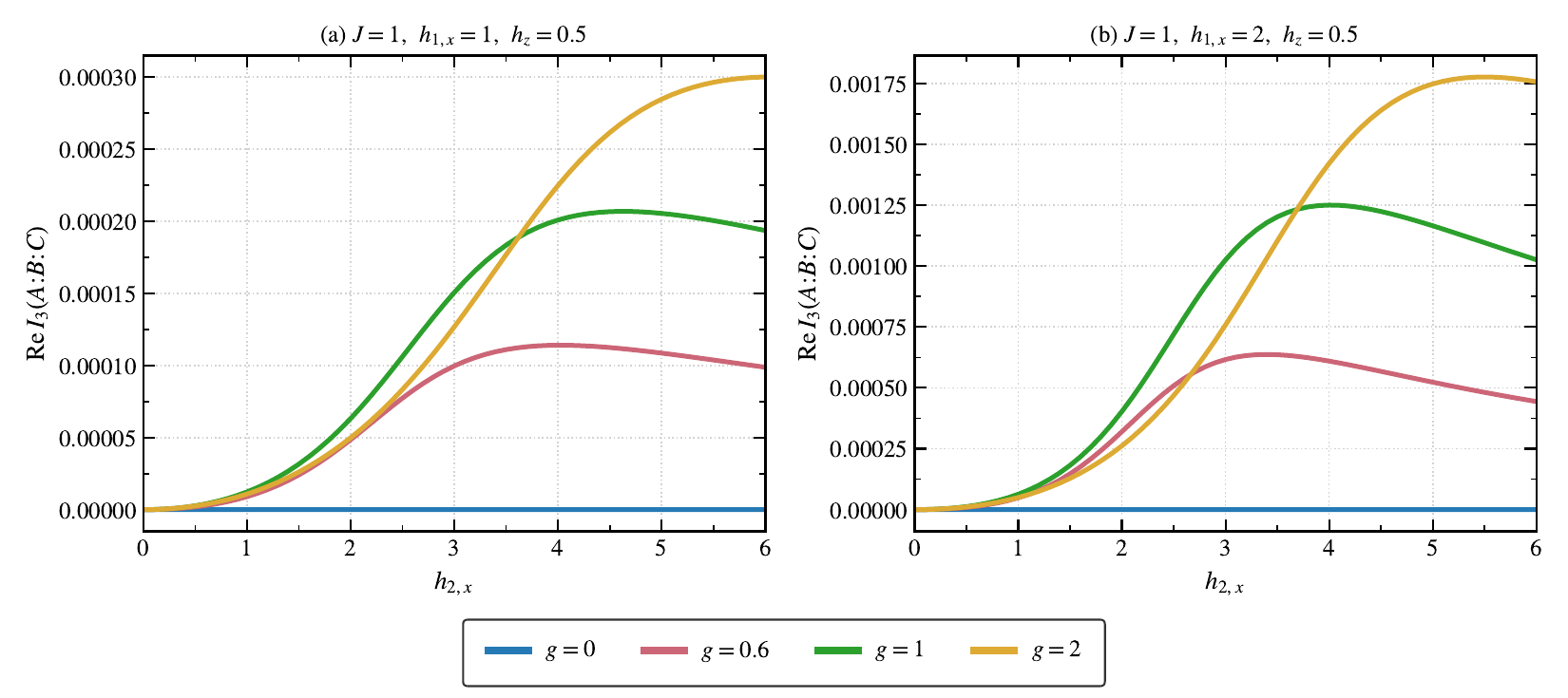}
\caption{Tripartite pseudo-information $\operatorname{Re}I_3(A\!:\!B\!:\!C)$ at $N=16$, with $A,B,C$ as in Sec.~\ref{appc:sec:states} and $D$ the environment, for $h_z=0.5$ and $g\in\{0,0.6,1.0,2.0\}$. Top: versus $J_2$ for (a)~$J_1=1$, (b)~$J_1=2$; the insets show the integrable point $h_z=g=0$, where $\operatorname{Re}I_3$ approaches $\ln2$ (dotted; Sec.~\ref{appc:sec:ghz}). Bottom: versus $h_{x,2}$ for (a)~$h_{x,1}=1$, (b)~$h_{x,1}=2$. The imaginary part vanishes (real ground states).}
\label{appc:tripartite_combined}
\end{figure}

For $h_z=0.5$ and $g>0$, $\operatorname{Re}I_3$ is positive: in the $J_2$ scans it lies in $[7\times10^{-7},\,3.0\times10^{-4}]$ ($J_1=1$) and $[1\times10^{-7},\,1.1\times10^{-4}]$ ($J_1=2$) and decreases with $J_2$; in the $h_{x,2}$ scans it reaches $3.0\times10^{-4}$ ($h_{x,1}=1$) and $1.8\times10^{-3}$ ($h_{x,1}=2$) (Fig.~\ref{appc:tripartite_combined}, Tables~\ref{appc:tab:i3N} and~\ref{appc:tab:i3g}). It depends strongly on the all-to-all coupling and not on the level statistics: at the local non-integrable control (L), $g=0$, the level statistics are as GOE-like as at (NL) (Table~\ref{appc:tab:rvalues}), yet $\operatorname{Re}I_3\in[-2.0\times10^{-8},\,4\times10^{-14}]$ in all scans, four to six orders of magnitude smaller and negative.

\begin{table}[tbp]
\centering
\small
\begin{tabular}{@{}lcccc@{}}
\toprule
$\operatorname{Re}I_3$ & $N=10$ & $N=12$ & $N=14$ & $N=16$ \\
\midrule
(I) $h_z=0$, $g=0$ & $1.96\times10^{-3}$ & $3.46\times10^{-3}$ & $3.99\times10^{-3}$ & $4.21\times10^{-3}$ \\
(L) $h_z=0.5$, $g=0$ & $-4.2\times10^{-9}$ & $-4.3\times10^{-9}$ & $-3.8\times10^{-9}$ & $-3.8\times10^{-9}$ \\
(NL) $h_z=0.5$, $g=0.6$ & $7.7\times10^{-6}$ & $3.15\times10^{-5}$ & $2.57\times10^{-5}$ & $2.05\times10^{-5}$ \\
(NL) $h_z=0.5$, $g=2.0$ & $2.21\times10^{-5}$ & $2.80\times10^{-5}$ & $2.33\times10^{-5}$ & $1.92\times10^{-5}$ \\
\midrule
$\mathcal O_{12}$ (I) & $0.878$ & $0.844$ & $0.811$ & $0.777$ \\
$\mathcal O_{12}$ (L) & $0.929$ & $0.914$ & $0.900$ & $0.886$ \\
$\mathcal O_{12}$ (NL, $g=0.6$) & $0.970$ & $0.964$ & $0.959$ & $0.953$ \\
$\mathcal O_{12}$ (NL, $g=2.0$) & $0.994$ & $0.993$ & $0.992$ & $0.991$ \\
\bottomrule
\end{tabular}
\caption{$\operatorname{Re}I_3$ and overlap $\mathcal O_{12}$ versus $N$ at fixed block size $\ell=3$ ($A,B,C$ as in Sec.~\ref{appc:sec:states}), $H_1=H(1,1,h_z,g)$, $H_2=H(0.5,1,h_z,g)$. $\operatorname{Im}I_3=0$ to machine precision at all entries.}
\label{appc:tab:i3N}
\end{table}

\begin{table}[tbp]
\centering
\small
\resizebox{\textwidth}{!}{%
\begin{tabular}{@{}lcccccccc@{}}
\toprule
$g$ & $0$ & $0.05$ & $0.1$ & $0.2$ & $0.4$ & $0.6$ & $1.0$ & $2.0$ \\
\midrule
$\operatorname{Re}I_3$ & $-2.0\times10^{-11}$ & $3.1\times10^{-7}$ & $1.9\times10^{-6}$ & $8.0\times10^{-6}$ & $2.2\times10^{-5}$ & $3.2\times10^{-5}$ & $3.6\times10^{-5}$ & $2.4\times10^{-5}$ \\
\bottomrule
\end{tabular}}
\caption{$\operatorname{Re}I_3$ versus $g$ at $N=16$, $\ell=4$ (blocks of Sec.~\ref{appc:sec:states}), $h_z=0.5$, $J_1=1$, $J_2=0.5$, $h_x=1$.}
\label{appc:tab:i3g}
\end{table}

Over a wider set of points ($h_z\in\{0.1,0.2,0.5\}$, $J_2\in[0.25,3]$, $N=16$, $\ell=4$) the local control $g=0$ gives $|\operatorname{Re}I_3|\le2.8\times10^{-6}$ with mostly negative sign, whereas $g=0.6$ and $2.0$ give positive values between $7\times10^{-7}$ and $9\times10^{-4}$. At fixed $\ell=3$ (Table~\ref{appc:tab:i3N}) the dependence on $N$ is within a factor $\lesssim4$ over $N=10$--$16$ and non-monotonic for $g=0.6$, so it does not allow an extrapolation. The negativity of the Gaussian models does not appear in the non-local rows; the negative sign at the local control is of order $10^{-9}$--$10^{-6}$ and is not interpreted.

\subsection{The $\ln2$ plateau at $h_z=0$: a quasi-GHZ \protect\footnotemark{} ground state}
\footnotetext{Greenberger-Horne-Zeilinger.}
\label{appc:sec:ghz}

The $\ln2$ plateau at $h_z=0$ belongs to the symmetry sector (a cat-like ground state), not to the transition between the two states, and is unrelated to the sign of $I_3$ in the Gaussian models.

The insets of Fig.~\ref{appc:tripartite_combined} (top row) show $\operatorname{Re}I_3\approx0.58$ ($J_1=1$) and $\approx0.69$ ($J_1=2$) at large $J_2$ for $h_z=g=0$. This reflects the $\mathbb Z_2$-symmetric ordered ground state and not a non-trivial multipartite structure of $\tau_A^{1|2}$. For $h_z=0$ and $J>h_x$ the ground state in the sector $\Pi=+1$ is the cat state $(|\!\Uparrow\rangle+|\!\Downarrow\rangle)/\sqrt2$ up to local dressing, and the two lowest levels are split only by a finite-size amount ($1.2\times10^{-7}$ at $N=16$, $J=3$, $h_x=1$). For an exact GHZ state every proper non-empty block has entropy $\ln2$, so with $D\neq\emptyset$
\begin{equation}
 I_3=3\ln2-3\ln2+S_{ABC}=\ln2,
\end{equation}
because $S_{ABC}=S_D=\ln2$; for a complete partition the same state gives $I_3=0$ (Sec.~\ref{appc:sec:states}). The computed values agree. For $N=16$, $\ell=4$, $J_1=2\to J_2=3$, $h_x=1$, $g=0$:
\begin{center}
\small
\begin{tabular}{@{}lcccc@{}}
\toprule
$h_z$ & $0$ & $0.01$ & $0.05$ & $0.5$ \\
\midrule
$\operatorname{Re}I_3$ & $0.6917$ & $<10^{-5}$ & $<10^{-5}$ & $<10^{-5}$ \\
\bottomrule
\end{tabular}
\end{center}
against $\ln2=0.6931$ (exactly $\ln2$ for the GHZ state at $N=16$). At fixed $\ell=3$ and the same $J_1,J_2$, $\operatorname{Re}I_3=0.590,\,0.686,\,0.689,\,0.689$ for $N=10,12,14,16$. A small $h_z$ lifts the near-degeneracy and selects a nearly product state, and $\operatorname{Re}I_3$ drops to the $10^{-5}$ scale of the other curves. For $J_1=1$, $|\psi_1\rangle$ sits at the critical point $J_1=h_x$ and is not cat-like, consistent with a plateau below $\ln2$.

\subsection{Limitations and outlook}
\label{appc:sec:outlook}

The study is limited by $N\le16$, a single block geometry, ground-state references, the weakly entangled regime of the $h_z=0.5$ references (Sec.~\ref{appc:sec:ising_model}), and level statistics evaluated for $H$ and not for $\tau_A^{1|2}$. A decisive test needs larger systems, a systematic scaling of $I_3$ with block and system size, references with larger entanglement (smaller $h_z$ with $g>0$), and a statistical analysis of the complex spectrum of $\tau_A^{1|2}$, for instance through complex spacing ratios.

A transition-matrix analogue of the out-of-time-order correlator, $\operatorname{Re}\operatorname{Tr}\big[\tau^{1|2}W(t)VW(t)V\big]$, requires specifying the Hamiltonian that generates $W(t)$, the normalization of $W$ and $V$, and a criterion for scrambling. Since $\tau^{1|2}$ is not a thermal state, the bound of Ref.~\cite{Maldacena:2015waa} does not carry over directly. This is left to future work.


\FloatBarrier

\end{document}